\pdfoutput=1
\documentclass[12pt,letterpaper]{article}
\providecommand{\fontchoice}{libertinus}  %
\providecommand{\fontchoice}{lm}
\usepackage{needspace}
\makeatletter
\renewcommand{\needspace}[1]{\par\penalty\z@\begingroup\setlength{\dimen@}{#1}\dimen@ii\pagegoal\advance\dimen@ii-\pagetotal\ifdim\dimen@>\dimen@ii\ifdim\dimen@ii>\z@\vfil\fi\penalty-\@M\fi\endgroup}
\makeatother
\usepackage{makecell}
\usepackage{iftex}
\ifPDFTeX
  \usepackage[T1]{fontenc}
  \usepackage[utf8]{inputenc}
\fi
\usepackage{amsmath,amssymb,amsthm,mathtools}
\IfFileExists{dsfont.sty}{\usepackage{dsfont}}{}
\usepackage{mleftright}\mleftright      %
\usepackage{ifthen}
\ifthenelse{\equal{\fontchoice}{palatino}}{\usepackage[sc]{mathpazo}}{}
\ifthenelse{\equal{\fontchoice}{newpx}}{\usepackage{newpxtext,newpxmath}}{}
\ifthenelse{\equal{\fontchoice}{charter}}{\usepackage[scaled=.98]{XCharter}\usepackage[charter,vvarbb]{newtxmath}}{}
\ifthenelse{\equal{\fontchoice}{times}}{\usepackage{txfonts}}{}
\ifthenelse{\equal{\fontchoice}{lm}}{\usepackage{lmodern}}{}
\ifthenelse{\equal{\fontchoice}{newtx}}{\usepackage{newtxtext}\usepackage[vvarbb]{newtxmath}}{}
\ifthenelse{\equal{\fontchoice}{stix}}{\usepackage{stix2}}{}
\ifthenelse{\equal{\fontchoice}{libertinus}}{%
  \ifPDFTeX\IfFileExists{libertinus.sty}{\usepackage{libertinus}\usepackage{libertinust1math}}{\usepackage[sc]{mathpazo}}%
  \fi}{}
\ifthenelse{\equal{\fontchoice}{erewhon}}{\usepackage{erewhon}\usepackage[utopia,vvarbb]{newtxmath}}{}
\ifthenelse{\equal{\fontchoice}{sourceserif}}{\usepackage{sourceserifpro}\usepackage[vvarbb]{newtxmath}}{}
\ifthenelse{\equal{\fontchoice}{palatinoeuler}}{\usepackage[sc]{mathpazo}\usepackage[mathcal]{eucal}}{}
\usepackage{iftex}
\ifPDFTeX
  \usepackage[protrusion=true,expansion=true,tracking=false,kerning=true]{microtype}
\else
  \usepackage[protrusion=true]{microtype}%
\fi
\usepackage{enumitem}
\setlist[enumerate]{topsep=2pt,itemsep=0pt,parsep=0pt}
\usepackage{booktabs,adjustbox,rotating,comment,array}
\usepackage{graphicx}

\usepackage{xcolor}
\usepackage{tikz}
\usetikzlibrary{fit}
\definecolor{navy}{HTML}{13294B}
\usepackage[font={small,stretch=1.1},labelfont=bf,labelsep=period,skip=6pt]{caption}
\usepackage[authoryear,round]{natbib}

\let\cgoldtext\text
\newcommand{\cguptext}{\renewcommand{\text}[1]{\cgoldtext{\upshape##1}}}
\newtheoremstyle{cgplain}{8pt plus 2pt minus 1pt}{8pt plus 2pt minus 1pt}
  {\itshape\cguptext\clubpenalty=10000\widowpenalty=10000}{}{\normalfont}{.}{.6em}
  {{\bfseries\thmname{#1}\thmnumber{ #2}}\thmnote{ (#3)}}
\newtheoremstyle{cgdef}{8pt plus 2pt minus 1pt}{8pt plus 2pt minus 1pt}
  {\normalfont\clubpenalty=10000\widowpenalty=10000}{}{\normalfont}{.}{.6em}
  {{\bfseries\thmname{#1}\thmnumber{ #2}}\thmnote{ (#3)}}
\newtheoremstyle{cgcont}{8pt plus 2pt minus 1pt}{8pt plus 2pt minus 1pt}
  {\itshape\cguptext}{}{\normalfont}{.}{.6em}
  {{\bfseries\thmname{#1}}\thmnote{ (#3)}}
\theoremstyle{cgplain}
\newtheorem{theorem}{Theorem}[section]
\newtheorem{proposition}[theorem]{Proposition}
\newtheorem{lemma}[theorem]{Lemma}
\newtheorem{corollary}[theorem]{Corollary}
\newtheorem{example}[theorem]{Example}
\newtheorem{definition}{Definition}[section]
\newtheorem{assumption}{Assumption}[section]
\theoremstyle{cgdef}
\newtheorem{remark}{Remark}[section]
\theoremstyle{cgcont}
\newtheorem*{excont}{Example \ref*{ex:scalar}}

\def\*#1{\mathbf{#1}}                 %
\ifPDFTeX\def\+#1{\boldsymbol{#1}}\else\def\+#1{\symbf{#1}}\fi   %
\newcommand{\pto}{\mathrel{\to_p}}
\newcommand{\dto}{\mathrel{\to_d}}
\newcommand{\spacingset}[1]{\renewcommand{\baselinestretch}{#1}\small\normalsize}


\makeatletter
\let\cg@widehat\widehat
\let\cg@widetilde\widetilde
\newcommand{\cg@accref}{\mathbf{w}}
\newif\ifcg@up
\def\cg@isup#1#2\@nil{\ifx#1\*\cg@uptrue\else\cg@upfalse\fi}
\def\cg@wide#1#2#3{%
  \setbox\z@\hbox{$\m@th#2#3$}\setbox\tw@\hbox{$\m@th#2\cg@accref$}%
  \ifdim\wd\z@<\wd\tw@
    \cg@isup#3\@empty\@nil
    \ifcg@up\dimen@\z@\else\dimen@.04em\fi
    \mathord{\hbox to\wd\z@{\hss\kern\dimen@\kern\dimen@$\m@th#2#1{\vphantom{#3}\hphantom{\cg@accref}}$\hss}\kern-\wd\z@\box\z@}%
  \else#1{#3}\fi}
\renewcommand{\widehat}[1]{\mathpalette{\cg@wide\cg@widehat}{#1}}
\renewcommand{\widetilde}[1]{\mathpalette{\cg@wide\cg@widetilde}{#1}}
\makeatother


\usepackage[margin=1in]{geometry}
\usepackage[section]{placeins}   %
\usepackage[bottom]{footmisc}    %
\definecolor{linkblue}{HTML}{0B57D0}
\usepackage[colorlinks,linkcolor=linkblue,citecolor=linkblue,urlcolor=linkblue]{hyperref}
\hypersetup{pdftitle={Interactive Effects with a Fixed Number of Units: Identification and Estimation},pdfauthor={Yousef Kaddoura}}
\numberwithin{equation}{section}
\makeatletter
\g@addto@macro\normalsize{%
  \setlength{\abovedisplayskip}{6pt plus 2pt minus 3pt}%
  \setlength{\belowdisplayskip}{6pt plus 2pt minus 3pt}%
  \setlength{\abovedisplayshortskip}{0pt plus 2pt}%
  \setlength{\belowdisplayshortskip}{4pt plus 2pt minus 2pt}}
\makeatother

\providecommand{\blind}{0}

\begin{document}

\if0\blind
{\title{\bf Interactive Effects with a Fixed Number of Units:\\ Identification and Estimation}
\author{Yousef Kaddoura\thanks{\"Orebro University School of Business, \"Orebro University, Sweden. E-mail: \href{mailto:yousef.kaddoura@oru.se}{yousef.kaddoura@oru.se}.}}
\date{}
\maketitle}\fi
\if1\blind
{\begin{center}\LARGE\bf Interactive Effects with a Fixed Number of Units:\\ Identification and Estimation\end{center}\medskip}\fi

\begin{abstract}
\noindent Panels of a few firms, markets or countries observed over many periods are common in finance and economics, and their units are tied together by unobserved factors that cannot be estimated consistently when the number of units is fixed. We show that the slope of a unit is nevertheless identified, under a rank condition on observable moments, when the other units can be divided into two groups that span the factors and whose errors are uncorrelated with each other, one with the regressor errors of the unit and the other with its outcome error. We also show that none of these three restrictions can in general be dropped, even when the errors of all units are uncorrelated, as there are then structures with the same contemporaneous second moments whose slopes are arbitrarily close to, but different from, the true one. Common correlated effects and principal components do not use these restrictions and are in general inconsistent, in which case their confidence intervals miss the slope with a probability that goes to one. We propose the cross group estimator, which proxies the factors with one group, instruments the proxy with the other and imposes only the identifying restrictions, and we develop a theory of inference for it that covers units that share donors. We also propose to evaluate estimators on real data by withholding observed factors, and in two applications in finance the cross group estimator reproduces the regressions on these factors, whereas the existing estimators do not and would suggest, wrongly, that euro area stock markets are more exposed to the dollar than their neighbours.
\end{abstract}


\vfill
\newpage
\spacingset{1.45}

\section{Introduction}\label{sec:intro}

Many panels in finance and economics consist of a few units observed over a long period. Studies of the comovement of national stock markets look at a few markets at a time, from the U.S. and Japan in \citet{ks1996} to the pairwise correlations of \citet{fr2002}, studies of the exchange rate exposure of firms and markets with the currencies of a few countries \citep{dt2006}, and studies of country and industry effects with the stock markets of a small group of countries \citep{heston1994}. In none of these cases is it natural to think of the number of units $N$ as growing, since the markets or currencies of interest are fixed, whereas the number of periods $T$ grows with every day of new data. The units of such panels are also tied together by common shocks, as a single factor accounts for nearly 70 percent of the variance of inflation across 22 OECD countries \citep{cm2010}, and bilateral exchange rates load on common dollar and carry factors \citep{lrv2011,verdelhan2018}. When the same factors drive the regressors, as in the heterogeneous panel model of \citet{pesaran2006}, least squares is in general inconsistent, and the question that we ask in this paper is what can be learnt about the slopes when the factors are unobserved and $N$ is fixed.

The usual way of handling unobserved factors is to estimate them, by the principal components (PC) of the data \citep{sw2002,bn2002,bai2003}, jointly with the slopes \citep{bai2009,mw2015}, or by the cross sectional averages of the observables, as in the common correlated effects (CCE) approach of \citet{pesaran2006} and its many extensions \citep[see, e.g.,][]{cp2015,krw2017,wpn2019,jkw2021}. Both approaches recover the factors up to a rotation and an error that combines the idiosyncratic errors of the units \citep{wu2015}, and it is the averaging over many units that makes this error disappear. With $N$ fixed there are not enough units to average over, and the error remains however large $T$ is, so that, as far as we know, none of the estimators that proxy the factors in this way is consistent when $N$ is fixed. The problem is therefore not the mirror image of that of short panels, in which $N$ grows with $T$ fixed and the averages still converge to the factors \citep{als2013,wpn2019,js2022,higgins2026},\footnote{\citet{kkw2026} use time averages, which allow $N$ to be fixed, but in a model in which the regressors share the loadings rather than the factors, which is a different problem from ours, since interchanging the roles of $N$ and $T$ then simply leads to the fixed $T$ case of CCE.} but it resembles the problem faced by synthetic control methods \citep[see, e.g.,][]{adh2010,hcw2012}, where a fixed number of control units cannot average away the idiosyncratic noise either, so that the estimator is in general biased when the pretreatment fit is imperfect and treatment is related to the unobserved factors \citep[see, e.g.,][]{fp2021}.

Our starting point is the observation that the factors themselves are not actually needed to learn the slopes. We show that the slopes depend on the factors only through their second moment, and the second moments of the data can be estimated consistently as $T$ grows, whatever $N$ is. What matters is which of these moments are contaminated by idiosyncratic noise, and while the moment of a unit with itself always is, the cross moment of two units whose errors are uncorrelated is not, since it contains only what the two units have in common. This suggests learning the common part of a unit from other units rather than from the unit itself, and it raises three questions, namely which restrictions on the dependence between units are needed for the slope to be identified, whether the estimators in use exploit them, and how to conduct inference when $N$ is fixed and the units share their donors, and our answers to them are the three contributions of this paper.

Our first contribution is an exact identification result which, as far as we know, is the first for the slope of a particular unit in panels with interactive effects and $N$ fixed. We show that the slope is identified from the contemporaneous second moments of the data if the other units can be divided into two groups that both span the factors and whose errors are uncorrelated with each other, one with the regressor errors of the unit and the other with its outcome error, while the errors within a group may be arbitrarily dependent, and if a rank condition on observable moments holds. We also show that none of these three restrictions can in general be dropped, as, even when the errors of all units are uncorrelated, the slope is then not even locally identified, and, with Gaussian data, no estimator can tell it apart from slopes arbitrarily close to it. Unlike in factor analysis \citep[see, e.g.,][]{anderson1956,williams2020}, the result concerns the slope itself rather than the separation of common and idiosyncratic variation, and it shows that, with too few units to average away the noise, what matters for the slope is how the units depend on one another, which the estimators in use do not exploit.

\begin{figure}[!t]
\centering
\includegraphics[width=\textwidth]{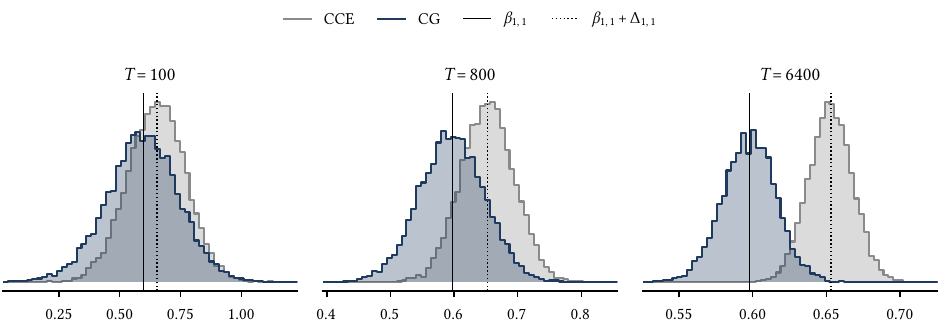}
\caption{CCE and CG with a fixed number of units. Distribution of the estimates of the first slope of the first unit in a panel of $N=6$ units, generated from DGP~1 of Section~\ref{sec:mc}, for $T=100$, 800 and 6400, together with the true slope $\beta_{1,1}$ and the probability limit $\beta_{1,1}+\Delta_{1,1}$ of CCE in Proposition~\ref{prop:cce}. The results are based on 10,000 replications.}
\label{fig:intro}
\end{figure}

Our second contribution is to show what this result implies for estimators that proxy the factors by weighted averages of the units, such as CCE and principal components. That such estimators require $N$ to be large is well understood, but what they deliver when $N$ is fixed has not been worked out, and the answer is that a proxy built from all units carries their noise, which is then multiplied by itself and by the noise of the unit of interest. These products converge to variances rather than to zero, so that both estimators converge to the slope plus a bias, which we give in closed form for CCE, that is in general nonzero and does not shrink as $T$ grows, even when the errors of all units are independent, and since their standard errors shrink at the rate $T^{-1/2}$, their confidence intervals end up excluding the true slope, so that more data make inference worse rather than better, as illustrated for CCE in Figure~\ref{fig:intro}.

Our third contribution is a new estimator, together with a theory of inference for it. The existing routes with $N$ fixed are of a different kind, as maximum likelihood estimation of the factor model of all units \citep[see, e.g.,][]{joreskog1967,browne1984,baili2014} requires the pattern of dependence between all units and the number of factors to be specified, while the transformed estimator of \citet{hsz2022} is for a slope that is common to all units. We therefore propose the cross group (CG) estimator, which imposes only the restrictions of our identification result, as for each unit it divides the other units into two donor groups and uses the average of one as a proxy for the factors and the average of the other as an instrument for the proxy, so that the products of noise that bias CCE and principal components never arise and, as illustrated in Figure~\ref{fig:intro}, its estimates concentrate around the true slope as $T$ grows. We show that the estimator is consistent and asymptotically normal with $N$ fixed under these restrictions and the corresponding rank conditions, without any further restriction on the dependence between the units, and since the unit estimators share donors, we derive their joint limit, which gives tests of slope homogeneity, of the mean slope when the slopes are random, as in \citet{swamy1970} and \citet{im2010}, and of the restrictions themselves, and which also allows several divisions of the donors to be combined to gain precision.

Our approach is related to the old idea of instrumenting one noisy measurement by another, which goes back to the errors in variables literature \citep{reiersol1945,geary1949} and to factor analysis \citep{anderson1956,madansky1964,hagglund1982,bollen1996,williams2020}. Proxies and instruments also appear in panels, where \citet{hlm2025} estimate a slope common to all units from a growing number of independent clusters and instruments built from defactored regressors or estimated factors are used when $N$ is large \citep{baing2010,norkute2021} or $T$ is short \citep{hnr1988}, and in the treatment of unobserved confounders by \citet{kp2014}, \citet{deaner2021,deaner2020} and recent work on synthetic control methods \citep{shi2023,qiu2023,fry2024}. These papers, however, estimate a single treatment effect or a slope that is common to all units, and none of them asks which restrictions on the dependence between units identify the slope of a particular unit when $N$ is fixed, let alone which of them are needed. As far as we know, the identification result, and in particular the finding that none of its three restrictions can be dropped, therefore has no counterpart in these literatures, and neither do the failure of CCE and principal components that it implies and the estimator with its inference for heterogeneous slopes that share donors.

These results also matter in samples of the size used in practice, as, in our Monte Carlo study with six units and 1000 periods, the nominal 5 percent test based on CCE rejects the true slope in 35 percent of the replications, against 6.5 percent for the CG estimator, while principal components are biased even more than CCE. Simulations, however, can only show how an estimator behaves when the model is true, and we therefore also propose a way of evaluating estimators of interactive effects models on real data, which exploits the fact that, in finance, many of the factors are observed. We first estimate the slopes with the observed factors as controls, which gives a benchmark, and then withhold these factors and treat them as unobserved, so that each estimator can be held against the benchmark on the same data, and we apply this design to two questions, the comovement of six foreign firms whose shares trade in New York with their U.S.\ peers and the currency exposure of 15 national stock markets, with factors from the data library of Kenneth French. The CG estimator, which uses only the returns of the units themselves, reaches the same conclusions as the regressions that control for the benchmark factors and rejects equality with the benchmark for one of the 21 units, whereas the estimates of CCE and principal components lie more than 1.96 standard errors from the benchmark for all six firms and for 12 of the 15 markets, and CCE would also suggest, wrongly, that the euro area markets are more exposed to the exchange rate than the other European markets.

The rest of the paper is organised as follows. In Section~\ref{sec:model}, we present the model and the identification result, and in Section~\ref{sec:fail} we show that estimators that proxy the factors by combinations of all units are in general inconsistent when $N$ is fixed, with CCE as the leading case. In Section~\ref{sec:cg}, we construct the CG estimator, and in Section~\ref{sec:theory} we derive its asymptotic properties. In Sections~\ref{sec:mc} and~\ref{sec:apps}, we report simulations and the two applications, and in Section~\ref{sec:concl} we conclude. All proofs are in the Appendix, where we also describe the data.

\section{Model and identification}\label{sec:model}
\subsection{Model and assumptions}
We observe a scalar variable $y_{i,t}\in\mathbb{R}$ and a vector of regressors $\*x_{i,t} \coloneqq (x_{i,t,1},\ldots,x_{i,t,k})'\in\mathbb{R}^{k\times 1}$ for units $i=1,\ldots,N$ over time periods $t=1,\ldots,T$, where $k$ is fixed, and consider the data generating process (DGP)
\begin{align}
y_{i,t} &= \*x_{i,t}'\+\beta_i+\+\gamma_i'\*f_t+\varepsilon_{i,t}, \label{eq:y}\\
\*x_{i,t} &= \+\Gamma_i'\*f_t+\*v_{i,t}, \label{eq:x}
\end{align}
where $\+\beta_i\in\mathbb{R}^{k\times 1}$ is a vector of unit specific slopes, $\*f_t\in\mathbb{R}^{m\times 1}$ is a vector of unobserved common factors with loadings $\+\gamma_i\in\mathbb{R}^{m\times 1}$ and $\+\Gamma_i\in\mathbb{R}^{m\times k}$, where $m$ is fixed, and $\varepsilon_{i,t}\in\mathbb{R}$ and $\*v_{i,t}\in\mathbb{R}^{k\times 1}$ are idiosyncratic errors, and where ``$a \coloneqq b$'' indicates that $a$ is defined by $b$. Our goal is to estimate the slopes $\+\beta_1,\ldots,\+\beta_N$ when $N\geq 3$ is fixed and $T\to\infty$, which is the relevant experiment for a handful of firms, countries or regions observed over a long period. Since the units are few and given, we treat the slopes and the loadings as nonrandom, which amounts to conditioning on the units at hand. The model is the heterogeneous panel data model of \citet{pesaran2006}, with the key difference that $N$ is fixed, and the feature that the factors enter the regressors as well is natural in the applications that we have in mind, as a movement in the market affects the returns of both a firm and its peer, and a global shock moves both the stock market of a country and its exchange rate. The difficulty that this creates is that the regressors are correlated with the composite error $e_{i,t} \coloneqq \+\gamma_i'\*f_t+\varepsilon_{i,t}$, so that least squares applied to \eqref{eq:y} is in general inconsistent, but it is also what makes the observables of the other units informative about the factors.

Following \citet{pesaran2006}, we collect the observables of unit $i$ in $\*z_{i,t} \coloneqq (y_{i,t},\*x_{i,t}')'\in\mathbb{R}^{(k+1)\times 1}$ and substitute \eqref{eq:x} into \eqref{eq:y}, which gives the factor model
\begin{align}
\*z_{i,t} = \*C_i'\*f_t+\*u_{i,t}, \label{eq:z}
\end{align}
where $\*C_i \coloneqq (\+\gamma_i+\+\Gamma_i\+\beta_i,\+\Gamma_i)\in\mathbb{R}^{m\times(k+1)}$ collects the loadings of the observables and $\*u_{i,t} \coloneqq (\varepsilon_{i,t}+\+\beta_i'\*v_{i,t},\*v_{i,t}')'\in\mathbb{R}^{(k+1)\times 1}$ their idiosyncratic components. Stacking over time, let $\*y_i \coloneqq (y_{i,1},\ldots,y_{i,T})'$, $\*X_i \coloneqq (\*x_{i,1},\ldots,\*x_{i,T})'$, $\*F \coloneqq (\*f_1,\ldots,\*f_T)'$ and $\*Z_i \coloneqq (\*y_i,\*X_i)$, and define $\+\varepsilon_i$, $\*V_i$ and $\*U_i$ analogously, so that
\begin{equation}\label{eq:mat}
\begin{aligned}
\*y_i &= \*X_i\+\beta_i + \*F\+\gamma_i + \+\varepsilon_i,\\
\*X_i &= \*F\+\Gamma_i + \*V_i,\\
\*Z_i &= \*F\*C_i + \*U_i.
\end{aligned}
\end{equation}
To ease the exposition, we introduce some notation, and if $\*A$ is a matrix, we let $\sigma_p(\*A)$ denote its $p$th largest singular value, $\*A^{+}$ its Moore--Penrose inverse, which is the ordinary inverse when $\*A$ is square and nonsingular, and $\|\*A\| \coloneqq \{\operatorname{tr}(\*A'\*A)\}^{1/2}$ its Frobenius norm. If $\*A$ has full column rank, $\*M_{\*A} \coloneqq \*I-\*A(\*A'\*A)^{-1}\*A'$ is the orthogonal projection on the orthogonal complement of its column space. We write $\*1_N$ for an $N\times1$ vector of ones, $\otimes$ for the Kronecker product, $\operatorname{diag}(\*A_1,\ldots,\*A_N)$ for the block diagonal matrix with the $\*A_j$ on its diagonal, and $\mathbf 1(\cdot)$ for the indicator function. All limits are taken as $T\to\infty$ with $N$ fixed, $\pto$ and $\dto$ signify convergence in probability and in distribution, respectively, and w.p.a.1 stands for with probability approaching one. With this notation in place, we can state the assumptions that we maintain throughout, unless stated otherwise.

\needspace{4\baselineskip}
\begin{assumption}[Idiosyncratic errors]\label{ass:errors}
\leavevmode
\begin{enumerate}[label=(\alph*)]
\item For every $i$, the processes $\{\varepsilon_{i,t}\}$ and $\{\*v_{i,t}\}$ are strictly stationary and strongly mixing, with mixing coefficients $\alpha_i(h)$ that satisfy $\sum_{h=1}^{\infty}\alpha_i(h)^{\delta/(2+\delta)}<\infty$ for some $\delta>0$.
\item $\mathbb{E}(\varepsilon_{i,t})=0$, $\mathbb{E}(\*v_{i,t})=\*0$, $\sigma^2_{\varepsilon,i} \coloneqq \mathbb{E}(\varepsilon_{i,t}^2)>0$, and $\+\Sigma_{v,i} \coloneqq \mathbb{E}(\*v_{i,t}\*v_{i,t}')$ is positive definite.
\item $\mathbb{E}(|\varepsilon_{i,t}|^{2+\delta})<\infty$ and $\mathbb{E}(\|\*v_{i,t}\|^{2+\delta})<\infty$ for the same $\delta$ as in part (a).
\end{enumerate}
\end{assumption}

\begin{assumption}[Factors]\label{ass:factors}
\leavevmode
\begin{enumerate}[label=(\alph*)]
\item $\sup_t\mathbb{E}(\|\*f_t\|^2)<\infty$.
\item $\*S_{f,T} \coloneqq T^{-1}\*F'\*F\pto\+\Sigma_f$, where $\+\Sigma_f$ is nonrandom and positive definite.
\item $\{\*f_t\}$ is independent of the joint process $\{(\varepsilon_{1,t},\*v_{1,t}',\ldots,\varepsilon_{N,t},\*v_{N,t}')'\}$ of the errors of all units.
\end{enumerate}
\end{assumption}

\begin{assumption}[Independence]\label{ass:independence}
The processes $\{\varepsilon_{1,t}\},\ldots,\{\varepsilon_{N,t}\}$ and $\{\*v_{1,t}\},\ldots,\{\*v_{N,t}\}$ are mutually independent.
\end{assumption}

To see what these assumptions require, note that Assumption \ref{ass:errors} allows for serial correlation of general form, and that, since strong mixing implies ergodicity, part (a) ensures that the own moments of the errors converge to their variances, while together with part (c) it delivers summable autocovariances by the covariance inequality of \citet{davydov1968}, in the form given by \citet[Corollary A.2, p.~278]{hh1980}, which gives $|\mathbb{E}(\varepsilon_{i,t}\varepsilon_{i,t+h})|\le8\alpha_i(h)^{\delta/(2+\delta)}\{\mathbb{E}(|\varepsilon_{i,t}|^{2+\delta})\}^{2/(2+\delta)}$, with the same bound for each element of $\mathbb{E}(\*v_{i,t}\*v_{i,t+h}')$. Assumption \ref{ass:factors} is mild, as the factors may be serially dependent and need be neither stationary nor mixing, and no rate is imposed on the convergence of $\*S_{f,T}$. Assumption \ref{ass:independence} makes the errors of different units independent, and $\{\varepsilon_{i,t}\}$ independent of $\{\*v_{i,t}\}$ within a unit, at all leads and lags, so that $\mathbb{E}(\*v_{i,t}\varepsilon_{i,s}) = \*0$ for all $t$ and $s$ and $\mathbb{E}(\*u_{i,t}\*u_{j,s}') = \*0$ for all $t$ and $s$ when $i\neq j$. It is much stronger than what we need, and we impose it only to keep the exposition simple, since, as we show in Section 4, the estimator only requires three restrictions on the correlation at the same date between the errors of a unit and those of two groups of other units, which is how we relax it in Assumption \ref{ass:clusters}.

\subsection{Identification with a fixed number of units}\label{sec:id}

With $N$ fixed, the individual realisations $\*f_1,\ldots,\*f_T$ cannot in general be estimated consistently, and we therefore look at what the second moments of the observables contain, and at what has to be assumed about the dependence between units for them to identify the slopes. Under Assumptions \ref{ass:errors}--\ref{ass:independence}, the second moments of the observables of units $i$ and $j$ satisfy $T^{-1}\*Z_i'\*Z_j\pto\+\Sigma_{ij}$, where
\begin{equation}\label{eq:Sigma}
\+\Sigma_{ij} \coloneqq \begin{cases}\*C_i'\+\Sigma_f\*C_j & \text{if } i\neq j,\\[2pt] \*C_i'\+\Sigma_f\*C_i + \+\Sigma_{u,i} & \text{if } i = j,\end{cases}
\end{equation}
and where the idiosyncratic covariance matrix of unit $i$ is given by
\begin{equation}\label{eq:Su}
\+\Sigma_{u,i} \coloneqq \mathbb{E}(\*u_{i,t}\*u_{i,t}') = \begin{pmatrix}\sigma^2_{\varepsilon,i} + \+\beta_i'\+\Sigma_{v,i}\+\beta_i & \+\beta_i'\+\Sigma_{v,i}\\ \+\Sigma_{v,i}\+\beta_i & \+\Sigma_{v,i}\end{pmatrix}.
\end{equation}
A second moment of two different units therefore contains only the common component, whereas the own moment $\+\Sigma_{ii}$ also contains $\+\Sigma_{u,i}$, and this is where the slope appears. Since the idiosyncratic part of $y_{i,t}$ is $\varepsilon_{i,t} + \+\beta_i'\*v_{i,t}$, the lower left block of $\+\Sigma_{u,i}$ is $\+\Sigma_{v,i}\+\beta_i$ and its lower right block is $\+\Sigma_{v,i}$, so that the slope is the inverse of the lower right block times the lower left block,
\begin{equation}\label{eq:beta}
\+\beta_i = \left\{(\*0,\*I_k)\+\Sigma_{u,i}(\*0,\*I_k)'\right\}^{-1}(\*0,\*I_k)\+\Sigma_{u,i}(1,\*0')',
\end{equation}
which is the basis for everything that follows. The slope thus depends on the second moments of the observables only through the two idiosyncratic blocks of $\+\Sigma_{u,i}$, and it is identified as soon as $\+\Sigma_{u,i}$ can be separated from the common part $\*C_i'\+\Sigma_f\*C_i$ of $\+\Sigma_{ii}$. Note in particular that the factors themselves are not needed for this, only their second moment.

If $\*F$ were observed, we could premultiply \eqref{eq:mat} by $\*M_{\*F}$, which gives $\*M_{\*F}\*X_i = \*M_{\*F}\*V_i$ and $\*M_{\*F}\*y_i = \*M_{\*F}\*V_i\+\beta_i + \*M_{\*F}\+\varepsilon_i$, and the infeasible estimator $\widetilde{\+\beta}_i \coloneqq (\*X_i'\*M_{\*F}\*X_i)^{-1}\*X_i'\*M_{\*F}\*y_i$ would then be built from the two moments
\begin{align}
\frac{1}{T}\*X_i'\*M_{\*F}\*X_i &= \underbrace{\frac{1}{T}\*V_i'\*V_i}_{\pto\,\+\Sigma_{v,i}} - \underbrace{\frac{1}{T}\*V_i'\*F}_{\pto\,\*0}\left(\frac{1}{T}\*F'\*F\right)^{-1}\underbrace{\frac{1}{T}\*F'\*V_i}_{\pto\,\*0}, \label{eq:den}\\
\frac{1}{T}\*X_i'\*M_{\*F}\*y_i &= \frac{1}{T}\*X_i'\*M_{\*F}\*X_i\+\beta_i + \underbrace{\frac{1}{T}\*V_i'\*M_{\*F}\+\varepsilon_i}_{\pto\,\*0}. \label{eq:num}
\end{align}
The denominator estimates the lower right block of $\+\Sigma_{u,i}$ and the numerator its lower left block, so that $\widetilde{\+\beta}_i$ is the sample counterpart of \eqref{eq:beta}. This construction has two features that we use below, the first being that the limits involve $\+\Sigma_f$ and averages over time, but not the individual realisations of the factors, so that the two idiosyncratic blocks can be estimated even though the factors cannot, and the second that every term in \eqref{eq:den} and \eqref{eq:num} is either a product of two different processes, which vanishes, or a product of a process with itself, which converges to a variance, and the only own product is that of the regressor error, which is the one we want.

\begin{figure}[!ht]
\centering
\begin{tikzpicture}[x=1cm,y=1cm,
  err/.style={draw=navy,rounded corners=2pt,minimum width=1.5cm,minimum height=0.72cm,inner sep=2pt},
  grp/.style={draw=navy,rounded corners=2pt,minimum width=2.5cm,minimum height=0.72cm,inner sep=2pt},
  yes/.style={navy,line width=0.9pt},
  no/.style={black!45,line width=0.6pt,dash pattern=on 3pt off 2.2pt},
  lab/.style={font=\small,inner sep=1.5pt}]
\node[err] (v) at (0,1.8) {$\*v_{i,t}$};
\node[err] (e) at (0,0) {$\varepsilon_{i,t}$};
\node[draw=black!45,rounded corners=4pt,inner sep=6pt,fit=(v)(e)] (unit) {};
\node[font=\small,anchor=east] at ([xshift=-4pt]unit.west) {unit $i$};
\node[grp] (A) at (6.2,1.8) {$\+\xi_{\mathcal A,t}$};
\node[grp] (B) at (6.2,0) {$\+\xi_{\mathcal B,t}$};
\node[font=\small,anchor=west] at ([xshift=4pt]A.east) {group $\mathcal A$};
\node[font=\small,anchor=west] at ([xshift=4pt]B.east) {group $\mathcal B$};
\draw[no] ([yshift=-3pt]v.east) -- node[lab,pos=0.74,below left,text=black!70] {$\mathsf V_{\mathcal B}$} ([yshift=3pt]B.west);
\draw[no] ([yshift=3pt]e.east) -- node[lab,pos=0.74,above left,text=black!70] {$\mathsf E_{\mathcal A}$} ([yshift=-3pt]A.west);
\draw[yes] ([yshift=4pt]v.east) -- node[lab,above] {$\mathsf V_{\mathcal A}$} ([yshift=4pt]A.west);
\draw[yes] ([yshift=-4pt]e.east) -- node[lab,below] {$\mathsf E_{\mathcal B}$} ([yshift=-4pt]B.west);
\draw[yes] (A.south) -- node[lab,right] {$\mathsf D$} (B.north);
\end{tikzpicture}
\caption{The three blocks and the five restrictions. A line stands for the restriction that two sets of errors are uncorrelated at the same date, solid for the three in $\mathcal R_{\mathcal A\mathcal B}$ and dashed for the other two.}
\label{fig:blocks}
\end{figure}
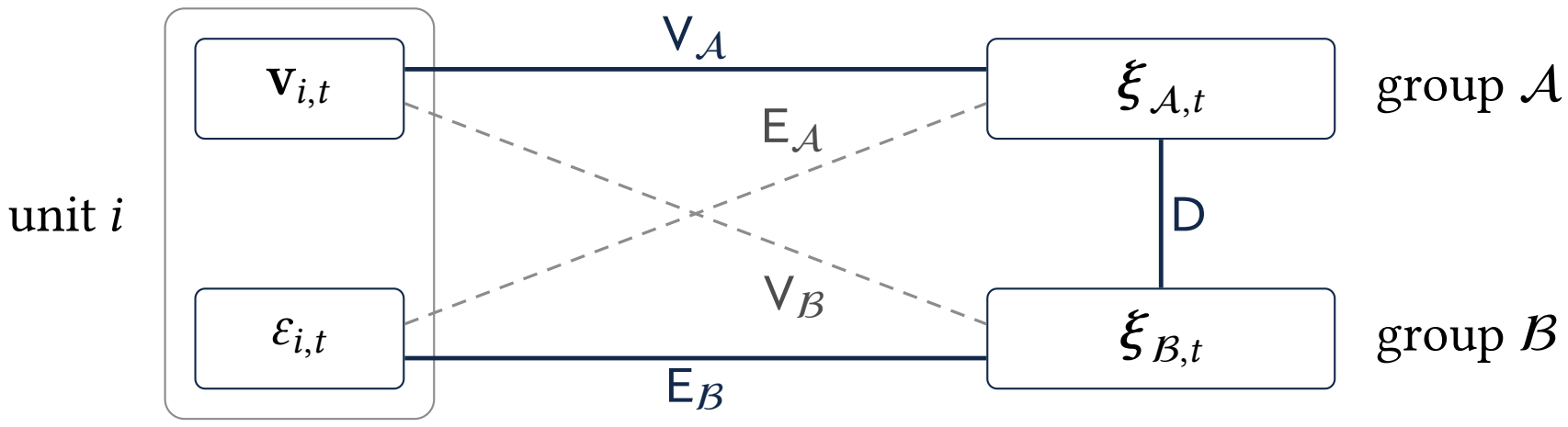

When the factors are unobserved, the common part of $\+\Sigma_{ii}$ has to be learnt from the other units, and whether this is possible depends on how the errors of the units are related to each other. We fix unit $i$ and divide the other units into two nonempty groups $\mathcal A$ and $\mathcal B$, which gives three blocks of units, $\{i\}$, $\mathcal A$ and $\mathcal B$, whose errors can be correlated at the same date in five ways, since unit $i$ has two errors. With $\+\xi_{j,t}\coloneqq(\varepsilon_{j,t},\*v_{j,t}')'$ collecting the errors of unit $j$ and $\+\xi_{\mathcal S,t}$ stacking those of the members of a group $\mathcal S$, the five restrictions that rule them out, and which we illustrate in Figure \ref{fig:blocks}, are
\begin{equation}\label{eq:five}
\begin{aligned}
\mathsf D&:\ \mathbb E(\+\xi_{\mathcal A,t}\+\xi_{\mathcal B,t}')=\*0,\\
\mathsf V_{\mathcal S}&:\ \mathbb E(\*v_{i,t}\+\xi_{\mathcal S,t}')=\*0\quad\text{and}\quad
\mathsf E_{\mathcal S}:\ \mathbb E(\varepsilon_{i,t}\+\xi_{\mathcal S,t}')=\*0,
\end{aligned}
\end{equation}
where $\mathcal S\in\{\mathcal A,\mathcal B\}$, and we call $\mathsf D$ the exclusion between the two groups, $\mathsf V_{\mathcal S}$ the regressor exclusion and $\mathsf E_{\mathcal S}$ the outcome exclusion between unit $i$ and $\mathcal S$. The question that we want to answer is which of these five restrictions are needed for the slope of unit $i$ to be identified.

Before we can state the result, we need some more notation, and we begin by stacking the errors of all units in $\+\xi_t\coloneqq(\+\xi_{1,t}',\ldots,\+\xi_{N,t}')'$. For a group of units $\mathcal S$, we similarly stack the idiosyncratic components and the observables of its members in $\*u_{\mathcal S,t}$ and $\*z_{\mathcal S,t}$, collect their loadings in $\*C_{\mathcal S}\coloneqq(\*C_j)_{j\in\mathcal S}$, and say that the group spans the factors if $\*C_{\mathcal S}$ has rank $m$, so that no combination of the factors leaves all its observables unaffected, in which case $\*C_{\mathcal S}^+=\*C_{\mathcal S}'(\*C_{\mathcal S}\*C_{\mathcal S}')^{-1}$. A structure $\theta$ consists of the parameters $\{\+\beta_j,\+\gamma_j,\+\Gamma_j\}_{j=1}^N$ and the joint law of $\{\*f_t\}$ and $\{\+\xi_t\}$, and the structures that we consider are the following.

\needspace{6\baselineskip}
\begin{definition}\label{def:Theta}
Fix a unit $i$ and two groups $\mathcal A$ and $\mathcal B$ that partition the other units.
\begin{enumerate}[label=(\alph*),leftmargin=*,itemsep=2pt]
\item $\Theta_i$ is the class of structures $\theta$ such that Assumptions \ref{ass:errors} and \ref{ass:factors} hold, $\{\+\xi_t\}$ is strictly stationary and strongly mixing with mixing coefficients $\alpha_\xi(h)$ that satisfy $\sum_{h=1}^\infty\alpha_\xi(h)^{\delta/(2+\delta)}<\infty$ for the same $\delta$ as in Assumption \ref{ass:errors}, $\mathbb E(\varepsilon_{j,t}\*v_{j,t})=\*0$ for every $j$, and $\mathcal A$ and $\mathcal B$ both span the factors.
\item For a set $\mathcal R$ of the five restrictions in \eqref{eq:five}, $\Theta_i(\mathcal R)$ is the class of structures in $\Theta_i$ under which the restrictions in $\mathcal R$ hold, while the others are left free.
\item $\Theta_i^\perp$ is the class of structures in $\Theta_i$ under which all five restrictions hold.
\end{enumerate}
\end{definition}

All these classes leave the dependence within $\mathcal A$ and $\mathcal B$ and across dates unrestricted, and a restriction that is not in $\mathcal R$ may or may not hold under a structure in $\Theta_i(\mathcal R)$, so that $\Theta_i^\perp\subseteq\Theta_i(\mathcal R)$ for every $\mathcal R$. For $\theta\in\Theta_i$, the second moments of the observables satisfy $T^{-1}\*Z_j'\*Z_\ell\pto\+\Sigma_{j\ell}$, where
\begin{equation}\label{eq:SigmaTheta}
\+\Sigma_{j\ell}\coloneqq\*C_j'\+\Sigma_f\*C_\ell+\+\Sigma_{u,j\ell}
\end{equation}
with $\+\Sigma_{u,j\ell}\coloneqq\mathbb E(\*u_{j,t}\*u_{\ell,t}')$, which is zero when $\mathbb E(\+\xi_{j,t}\+\xi_{\ell,t}')=\*0$, and we collect these limits in $\mathcal M(\theta)\coloneqq\{\+\Sigma_{j\ell}(\theta)\}_{j,\ell=1}^N$, which is everything that the contemporaneous second moments can reveal. The slope $\+\beta_i$ is identified from $\mathcal M$ at a structure $\theta$ of a class if every structure in the class with the same $\mathcal M$ as $\theta$ also has the same slope, and it is identified over the class if this holds at every $\theta$ in it. It is locally identified at $\theta$ if this holds at least for the structures whose slopes lie in some neighbourhood of $\+\beta_i(\theta)$ \citep[see, e.g.,][]{rothenberg1971}, so that it is not even locally identified when structures with the same $\mathcal M$ have slopes that are arbitrarily close to, but different from, $\+\beta_i(\theta)$.

To see what the restrictions can deliver, consider the three solid lines in Figure \ref{fig:blocks}, $\mathcal R_{\mathcal A\mathcal B}\coloneqq\{\mathsf D,\mathsf V_{\mathcal A},\mathsf E_{\mathcal B}\}$. Under $\mathsf D$ and $\mathsf V_{\mathcal A}$, the moments of $\mathcal A$ with $\mathcal B$ and with $\*x_{i,t}$ contain only the common component, and they give the combination $\+\Gamma_i'(\*C_{\mathcal B}^+)'\*z_{\mathcal B,t}$ of the observables of $\mathcal B$ that has the same common part as $\*x_{i,t}$. Subtracting this combination from $\*x_{i,t}$ leaves $\*v_{i,t}-\+\Gamma_i'(\*C_{\mathcal B}^+)'\*u_{\mathcal B,t}$, which no longer contains the factors and which, under $\mathsf E_{\mathcal B}$, is uncorrelated with $y_{i,t}-\*x_{i,t}'\+\beta_i=\+\gamma_i'\*f_t+\varepsilon_{i,t}$, and this gives $k$ linear equations in $\+\beta_i$, whose coefficient matrix
\begin{equation}\label{eq:rel}
\+\Sigma_{v,i}-\+\Gamma_i'(\*C_{\mathcal B}^+)'\mathbb E(\*u_{\mathcal B,t}\*v_{i,t}')
\end{equation}
equals $\+\Sigma_{v,i}$ when $\mathsf V_{\mathcal B}$ holds as well. This leads us to the first main result of the paper, which gives a simple answer to the question above, namely that three of the five restrictions suffice and that nothing less does, and in which $\mathcal R_{\mathcal B\mathcal A}\coloneqq\{\mathsf D,\mathsf V_{\mathcal B},\mathsf E_{\mathcal A}\}$ are the same three restrictions with the roles of the two groups interchanged.

\needspace{8\baselineskip}
\begin{proposition}[Minimal exclusions]\label{prop:id}
Fix a unit $i$ and two groups $\mathcal A$ and $\mathcal B$ that partition the other units.
\begin{enumerate}[label=(\alph*),leftmargin=*,itemsep=2pt]
\item \emph{Sufficiency}. Over the structures in $\Theta_i(\mathcal R_{\mathcal A\mathcal B})$ under which the matrix in \eqref{eq:rel} is nonsingular, $\+\beta_i$ is identified from $\mathcal M$, and the same holds with $\mathcal A$ and $\mathcal B$ interchanged.
\item \emph{Necessity}. Let $\mathcal R$ be a set of the five restrictions that includes neither $\mathcal R_{\mathcal A\mathcal B}$ nor $\mathcal R_{\mathcal B\mathcal A}$, and let $\theta\in\Theta_i(\mathcal R)$ be such that $\+\Gamma_i\neq\*0$, $\+\gamma_i\neq\*0$ and $\+\Sigma_\xi\coloneqq\mathbb E(\+\xi_t\+\xi_t')$ is positive definite, where, if $\mathcal R$ consists of $\mathsf D$ and one or both of the outcome exclusions, $\theta\in\Theta_i^\perp$. Then, for every $c>0$, there is a $\widetilde{\theta}\in\Theta_i(\mathcal R)$ with the same factor process as $\theta$ such that $\mathcal M(\widetilde{\theta})=\mathcal M(\theta)$ and $0<\|\+\beta_i(\widetilde{\theta})-\+\beta_i(\theta)\|<c$, so that $\+\beta_i$ is not even locally identified from $\mathcal M$ at $\theta$ over $\Theta_i(\mathcal R)$.
\end{enumerate}
\end{proposition}

The nonsingularity of \eqref{eq:rel} in part (a) is a relevance condition, as in instrumental variables, which requires the part of $\*x_{i,t}$ that $\mathcal B$ cannot reproduce to be correlated with $\*v_{i,t}$ in every direction, and which holds automatically under $\mathsf V_{\mathcal B}$, as \eqref{eq:rel} then equals $\+\Sigma_{v,i}$. Taken together, the two parts of Proposition \ref{prop:id} give an exact answer at the structures of part (b) under which all five restrictions hold, namely that a set $\mathcal R$ of the five restrictions identifies the slope there if and only if it includes $\mathcal R_{\mathcal A\mathcal B}$ or $\mathcal R_{\mathcal B\mathcal A}$, where the ``if'' follows from part (a), because, over $\Theta_i(\mathcal R_{\mathcal A\mathcal B})$, the matrix in \eqref{eq:rel} is a function of $\mathcal M$ and equals $\+\Sigma_{v,i}$ at these structures, and the ``only if'' follows from part (b), which concerns the five restrictions and the second moments of the data, a scope that we discuss in item (\textit{ii}) below. In other words, the two groups have to be uncorrelated with each other, one with the regressor errors of the unit and the other with its outcome error, whereas the two dashed lines in Figure \ref{fig:blocks} are not needed. Part (b) is in fact stronger, as a set that includes neither $\mathcal R_{\mathcal A\mathcal B}$ nor $\mathcal R_{\mathcal B\mathcal A}$ leaves the slope unidentified at every structure of part (b), and not only at those under which the restrictions that it leaves free happen to hold, unless it consists of $\mathsf D$ and outcome exclusions, a case to which we return below. As far as we know, Proposition \ref{prop:id} is the first result on which restrictions identify the slope of a particular unit in panels with interactive effects when $N$ is fixed.

To see why the other sets fail, note that, if the two groups, or both errors of the unit and one group, may be correlated, the blocks concerned merge into one side, and scaling the loadings on the side of unit $i$ by $\kappa>1$ and those on the other side by $1/\kappa$ leaves the cross moments between the sides unchanged, with the changes within each side absorbed by its idiosyncratic covariances, so that $\+\Sigma_{u,i}$ decreases by $(\kappa^2-1)\*C_i'\+\Sigma_f\*C_i$ and the slope becomes
\begin{equation}\label{eq:kappa}
\widetilde{\+\beta}_i=\+\beta_i-(\kappa^2-1)\left\{\+\Sigma_{v,i}-(\kappa^2-1)\+\Gamma_i'\+\Sigma_f\+\Gamma_i\right\}^{-1}\+\Gamma_i'\+\Sigma_f\+\gamma_i,
\end{equation}
which differs from $\+\beta_i$ unless $\+\Gamma_i'\+\Sigma_f\+\gamma_i=\*0$, in which case another perturbation moves the slope. If, instead, the outcome error of the unit, or its regressor errors, may be correlated with both groups, the loadings of $y_{i,t}$, or of $\*x_{i,t}$, can be changed and the change in the moments with the groups attributed to this correlation. In each case, the second moments cannot tell how much of the comovement of $y_{i,t}$ and $\*x_{i,t}$ is due to the slope and how much to the factors, so that the slope of a unit requires information on how the units depend on one another, which is the information that the existing estimators leave unused, as we show in Section \ref{sec:fail}.

Before we get to that, we note that Proposition \ref{prop:id} raises three further questions, which we answer in Appendix \ref{app:id}, and whose answers we state briefly here.
\begin{enumerate}[label=(\textit{\roman*}),leftmargin=*,itemsep=1pt,topsep=3pt]
\item Is the relevance condition of part (a) needed for identification? It is not, as, under $\mathcal R_{\mathcal A\mathcal B}$ and with $\+\Sigma_\xi$ positive definite, the slope is identified if and only if a matrix $\*L_i$ of second moments of unit $i$ and the two groups has rank $k+m$, and otherwise not even locally, as we show in Proposition \ref{prop:rank}. This rank condition holds whenever \eqref{eq:rel} is nonsingular, which is what the estimator of Section \ref{sec:cg} uses, and therefore always under $\mathsf V_{\mathcal B}$, whereas, when $\mathsf V_{\mathcal B}$ fails, it can hold although \eqref{eq:rel} is singular, but it can also fail, as the example in Remark \ref{rem:example} shows.
\item Is part (b) an artefact of looking at second moments only? It is not, as, when the factors and the errors are jointly Gaussian with mean zero and independent and identically distributed over time, $\widetilde\theta$ gives the data the same distribution as $\theta$, so that no estimator can tell the two slopes apart, and identification without the three restrictions therefore has to come from other restrictions or from features that such data do not have, such as dynamics or non-Gaussianity.
\item Do weaker sets of restrictions ever suffice? Under the conditions of part (b), only $\mathsf D$ with outcome exclusions can, and only when not all five restrictions hold, as $\mathsf D$ and $\mathsf E_{\mathcal A}$ then identify the slope for almost every value of the cross covariance that they leave free when $(k+1)|\mathcal A|\geq k+m$. As we show in Proposition \ref{prop:weak}, however, this slope cannot be extended continuously to the moments under which all five hold, whereas it is continuous there under $\mathcal R_{\mathcal A\mathcal B}$, which is why we impose the three restrictions.
\end{enumerate}

\section{Estimators that use all units}\label{sec:fail}

In Section \ref{sec:cg}, we construct an estimator that uses the restrictions of Proposition \ref{prop:id} and nothing more, but before doing so we show that the estimators in use do not work with $N$ fixed even under the most favourable case of independence. To that end, we maintain Assumption \ref{ass:independence} throughout this section, and show that these estimators are nevertheless in general inconsistent, because their proxy for the factors combines the observables of all units, so that it is multiplied by itself and contains the unit whose slope we estimate, which we call the target.

\subsection{General weights}\label{sec:general}

Let $\*Z \coloneqq (\*Z_1,\ldots,\*Z_N)$, $\*C \coloneqq (\*C_1,\ldots,\*C_N)$ and $\*U \coloneqq (\*U_1,\ldots,\*U_N)$ collect the observables, the loadings and the idiosyncratic components of all units, so that $\*Z=\*F\*C+\*U$ by \eqref{eq:mat}, and let $\widehat{\*H}$ be an $N(k+1)\times r$ matrix of weights that may depend on the data. Any proxy that combines the observables of all units can then be written as
\begin{equation}\label{eq:FhatH}
\widehat{\*F} \coloneqq \*Z\widehat{\*H}=\*F\*C\widehat{\*H}+\*U\widehat{\*H},
\end{equation}
which estimates the rotation $\*F\*C\widehat{\*H}$ of the factors with an error $\*U\widehat{\*H}$ that combines the errors of a fixed number of units, and therefore does not vanish however large $T$ is. Cross sectional averages are the case $\widehat{\*H}=\overline{\*H} \coloneqq N^{-1}(\*1_N\otimes\*I_{k+1})$, and the first $r$ principal components the case in which $\widehat{\*H}$ contains the eigenvectors of $T^{-1}\*Z'\*Z$ for its $r$ largest eigenvalues, and the estimator is
\begin{equation}\label{eq:generalest}
\widehat{\+\beta}_i(\widehat{\*H}) \coloneqq (\*X_i'\*M_{\widehat{\*F}}\*X_i)^{-1}\*X_i'\*M_{\widehat{\*F}}\*y_i.
\end{equation}

Since $\*y_i = \*X_i\+\beta_i + \*e_i$ with $\*e_i \coloneqq \*F\+\gamma_i + \+\varepsilon_i$, the estimation error depends on the data only through $T^{-1}\*X_i'\*X_i$, $T^{-1}\*X_i'\*e_i$ and the three moments that involve the proxy, namely $T^{-1}\widehat{\*F}'\widehat{\*F}=\widehat{\*H}'(T^{-1}\*Z'\*Z)\widehat{\*H}$, $T^{-1}\*X_i'\widehat{\*F}=(T^{-1}\*X_i'\*Z)\widehat{\*H}$ and $T^{-1}\widehat{\*F}'\*e_i=\widehat{\*H}'(T^{-1}\*Z'\*e_i)$, and to describe their limits, we note that, by \eqref{eq:Sigma}, $T^{-1}\*Z'\*Z\pto\+\Sigma_{zz}$, where
\begin{equation}\label{eq:Sigmazz}
\+\Sigma_{zz} \coloneqq \*C'\+\Sigma_f\*C+\+\Sigma_u
\end{equation}
and where $\+\Sigma_u \coloneqq \operatorname{diag}(\+\Sigma_{u,1},\ldots,\+\Sigma_{u,N})$ collects the idiosyncratic covariance matrices of the units.
Moreover, since $\*X_i = \*Z_i(\*0,\*I_k)'$ and $\*e_i = \*Z_i(1,-\+\beta_i')'$, \eqref{eq:Sigma} and \eqref{eq:Su} also give $T^{-1}\*X_i'\*Z\pto\+\Sigma_{xz,i} \coloneqq (\+\Sigma_{xz,i1},\ldots,\+\Sigma_{xz,iN})$ and $T^{-1}\*Z'\*e_i\pto\+\Sigma_{ze,i} \coloneqq (\+\Sigma_{ze,i1}',\ldots,\+\Sigma_{ze,iN}')'$, where the parts that belong to unit $j$ are
\begin{align*}
\+\Sigma_{xz,ij} & \coloneqq \+\Gamma_i'\+\Sigma_f\*C_j+\mathbf 1(j=i)(\+\Sigma_{v,i}\+\beta_i,\+\Sigma_{v,i}),\\
\+\Sigma_{ze,ij} & \coloneqq \*C_j'\+\Sigma_f\+\gamma_i+\mathbf 1(j=i)(\sigma^2_{\varepsilon,i},\*0')',
\end{align*}
so that only the part that belongs to the target itself carries idiosyncratic noise, while $T^{-1}\*X_i'\*X_i$ and $T^{-1}\*X_i'\*e_i$ converge to $\+\Sigma_{xx,i} \coloneqq \+\Gamma_i'\+\Sigma_f\+\Gamma_i+\+\Sigma_{v,i}$ and $\+\Sigma_{xe,i} \coloneqq \+\Gamma_i'\+\Sigma_f\+\gamma_i$. With this notation, we define
\begin{align}
\+\Delta_i(\*H) \coloneqq {}&
 \left[\+\Sigma_{xx,i}
  -\+\Sigma_{xz,i}\*H(\*H'\+\Sigma_{zz}\*H)^{-1}
    \*H'\+\Sigma_{xz,i}'\right]^{-1}\notag\\
&{}\times\left[\+\Sigma_{xe,i}
  -\+\Sigma_{xz,i}\*H(\*H'\+\Sigma_{zz}\*H)^{-1}
    \*H'\+\Sigma_{ze,i}\right],\label{eq:DeltaH}
\end{align}
which is the population counterpart of the estimation error when the proxy is computed with the weights $\*H$, and this leads us to the following proposition.

\begin{proposition}\label{prop:general}
Suppose that Assumptions \ref{ass:errors}--\ref{ass:independence} hold, that $\widehat{\*H}\pto\*H$, and that the limit of $T^{-1}(\*X_i,\*Z\widehat{\*H})'(\*X_i,\*Z\widehat{\*H})$ is positive definite. Then, as $T\to\infty$, $\widehat{\+\beta}_i(\widehat{\*H})\pto\+\beta_i+\+\Delta_i(\*H)$, and the two matrices that are inverted in \eqref{eq:DeltaH} are positive definite.
\end{proposition}

To see where the bias comes from, note that the two brackets in \eqref{eq:DeltaH} are the second moment of the regressors and their cross moment with the composite error after projection on the proxy, which would be $\+\Sigma_{v,i}$ and $\*0$ if the proxy measured the factors without error. With $N$ fixed, however, the noise $\*U\widehat{\*H}$ of the proxy combines the errors of a fixed number of units, and averaging over time removes the products of the errors of different units but not the product of an error with itself. Writing $\*H_j$ for the $j$th block of $k+1$ rows of $\*H$, such own products appear in two places,
\begin{equation}\label{eq:ownH}
\begin{aligned}
\frac{1}{T} \widehat{\*F}' \widehat{\*F}&\pto \*H'\+\Sigma_{zz}\*H
 =(\*C\*H)'\+\Sigma_f(\*C\*H)
   +\sum_{j=1}^N\*H_j'\+\Sigma_{u,j}\*H_j,\\
\frac{1}{T}\*X_i'\widehat{\*F}&\pto\+\Sigma_{xz,i}\*H =\+\Gamma_i'\+\Sigma_f\*C\*H
   +(\+\Sigma_{v,i}\+\beta_i,\+\Sigma_{v,i})\*H_i,\\
\frac{1}{T}\widehat{\*F}'\*e_i &\pto\*H'\+\Sigma_{ze,i}
 =(\*C\*H)'\+\Sigma_f\+\gamma_i
   +\*H_i'(\sigma^2_{\varepsilon,i},\*0')'.
\end{aligned}
\end{equation}
The sum in the first line is the own moment of the noise of the proxy, which arises because the proxy is multiplied by itself, and the terms in $\*H_i$ are the moments of this noise with that of the target, which is part of its own proxy, and since neither depends on $T$, $\+\Delta_i(\*H)$ is a fixed displacement from the slope, which leads us to the following corollary.

\needspace{5.6\baselineskip}
\begin{corollary}\label{cor:size}
Suppose that the conditions of Proposition \ref{prop:general} hold and that the $q$th element $\Delta_{i,q}(\*H)$ of $\+\Delta_i(\*H)$ is nonzero. Let $\widehat\varsigma_{i,q}$ be a standard error of the $q$th element $\widehat\beta_{i,q}(\widehat{\*H})$ of $\widehat{\+\beta}_i(\widehat{\*H})$, and let $\tau_{i,q} \coloneqq (\widehat\beta_{i,q}(\widehat{\*H})-\beta_{i,q})/\widehat\varsigma_{i,q}$. Then, as $T\to\infty$,
\begin{enumerate}[label=(\alph*),leftmargin=*,itemsep=2pt]
\item if $\widehat\varsigma_{i,q}\pto0$, then $\mathbb{P}(|\tau_{i,q}|\leq c)\to0$ for every fixed $c>0$,
\item if $T\widehat\varsigma_{i,q}^2\pto\varsigma_{i,q}^2\in(0,\infty)$, then $T^{-1/2}|\tau_{i,q}|\pto|\Delta_{i,q}(\*H)|/\varsigma_{i,q}$.
\end{enumerate}
\end{corollary}
Since the interval $\widehat\beta_{i,q}(\widehat{\*H})\pm c\,\widehat\varsigma_{i,q}$ covers $\beta_{i,q}$ exactly when $|\tau_{i,q}|\leq c$, part (a) implies that, whenever the standard error shrinks, the interval collapses on $\beta_{i,q}+\Delta_{i,q}(\*H)$ and eventually excludes the true slope, and part (b) that, at the usual rate $T^{-1/2}$, $|\tau_{i,q}|$ grows like $T^{1/2}|\Delta_{i,q}(\*H)|/\varsigma_{i,q}$, so that a bias that is invisible when $T$ is small becomes significant when $T$ is large.

\subsection{CCE}\label{sec:cce}

We consider the CCE estimator of \citet{pesaran2006} separately, because it is the most widely used of these estimators and its weights are known, so that its bias has a closed form. With $\overline{\*C} \coloneqq N^{-1}\sum_{j=1}^N\*C_j$ and $\overline{\*U} \coloneqq N^{-1}\sum_{j=1}^N\*U_j$, CCE replaces the factors by the cross sectional averages of the observables,
\begin{equation}\label{eq:Fhat}
\widehat{\*F} = \frac{1}{N}\sum_{j=1}^N\*Z_j = \*F\overline{\*C} + \overline{\*U},
\end{equation}
which is \eqref{eq:FhatH} with $\widehat{\*H}=\overline{\*H}$, and which estimates the rotation $\*F\overline{\*C}$ of the factors with an error $\overline{\*U}$ that does not vanish when $N$ is fixed. We denote the $t$th rows of $\widehat{\*F}$ and $\overline{\*U}$ by $\overline{\*z}_t'$ and $\overline{\*u}_t'$, and the CCE estimator is
\begin{equation}\label{eq:cce}
\widehat{\+\beta}_i^{\mathrm{CCE}} \coloneqq (\*X_i'\*M_{\widehat{\*F}}\*X_i)^{-1}\*X_i'\*M_{\widehat{\*F}}\*y_i,
\end{equation}
which is \eqref{eq:generalest} with $\widehat{\*H}=\overline{\*H}$. What CCE estimates is determined by the three moments that involve $\widehat{\*F}$, which by \eqref{eq:mat} and \eqref{eq:Fhat} can be written as
\begin{align}
\frac{1}{T}\widehat{\*F}'\widehat{\*F} &= \overline{\*C}'\underbrace{\frac{1}{T}\*F'\*F}_{\pto\,\+\Sigma_f}\overline{\*C} + \overline{\*C}'\underbrace{\frac{1}{T}\*F'\overline{\*U}}_{\pto\,\*0} + \underbrace{\frac{1}{T}\overline{\*U}'\*F}_{\pto\,\*0}\overline{\*C} + \underbrace{\frac{1}{T}\overline{\*U}'\overline{\*U}}_{\pto\,N^{-2}\sum_{j}\+\Sigma_{u,j}}, \label{eq:FF}\displaybreak[1]\\
\frac{1}{T}\*X_i'\widehat{\*F} &= \+\Gamma_i'\underbrace{\frac{1}{T}\*F'\*F}_{\pto\,\+\Sigma_f}\overline{\*C} + \+\Gamma_i'\underbrace{\frac{1}{T}\*F'\overline{\*U}}_{\pto\,\*0} + \underbrace{\frac{1}{T}\*V_i'\*F}_{\pto\,\*0}\overline{\*C} + \underbrace{\frac{1}{T}\*V_i'\overline{\*U}}_{\pto\,N^{-1}\mathbb{E}(\*v_{i,t}\*u_{i,t}')}, \label{eq:XF}\displaybreak[1]\\
\frac{1}{T}\widehat{\*F}'\*e_i &= \overline{\*C}'\underbrace{\frac{1}{T}\*F'\*F}_{\pto\,\+\Sigma_f}\+\gamma_i + \overline{\*C}'\underbrace{\frac{1}{T}\*F'\+\varepsilon_i}_{\pto\,\*0} + \underbrace{\frac{1}{T}\overline{\*U}'\*F}_{\pto\,\*0}\+\gamma_i + \underbrace{\frac{1}{T}\overline{\*U}'\+\varepsilon_i}_{\pto\,N^{-1}\mathbb{E}(\*u_{i,t}\varepsilon_{i,t})}, \label{eq:Fe}
\end{align}
where we have $\mathbb{E}(\*v_{i,t}\*u_{i,t}') = (\+\Sigma_{v,i}\+\beta_i,\+\Sigma_{v,i})$ and $\mathbb{E}(\*u_{i,t}\varepsilon_{i,t}) = (\sigma^2_{\varepsilon,i},\*0')'$. The terms that multiply the factors with the errors vanish, but the last term in each display does not, as it multiplies the noise of the averages with itself or with that of unit $i$, and these are the two own products in \eqref{eq:ownH} with averaging weights. CCE controls them through the factors $N^{-2}$ and $N^{-1}$, which is why its usual theory requires $N\to\infty$, and leaving unit $i$ out of the average removes the second own product but not the first. Let $\+\Sigma_{\overline{z}\overline{z}} \coloneqq \overline{\*C}'\+\Sigma_f\overline{\*C}+N^{-2}\sum_{j=1}^N\+\Sigma_{u,j}$, $\+\Sigma_{x\overline{z},i} \coloneqq \+\Gamma_i'\+\Sigma_f\overline{\*C}+N^{-1}(\+\Sigma_{v,i}\+\beta_i,\+\Sigma_{v,i})$ and $\+\Sigma_{\overline{z}e,i} \coloneqq \overline{\*C}'\+\Sigma_f\+\gamma_i+N^{-1}(\sigma_{\varepsilon,i}^2,\*0')'$ be the limits in \eqref{eq:FF}--\eqref{eq:Fe}, which are the three moments in \eqref{eq:ownH} with $\*H=\overline{\*H}$, and inserting them into \eqref{eq:DeltaH} leads us to the following proposition.

\begin{figure}[!b]
\centering
\includegraphics[width=0.85\textwidth]{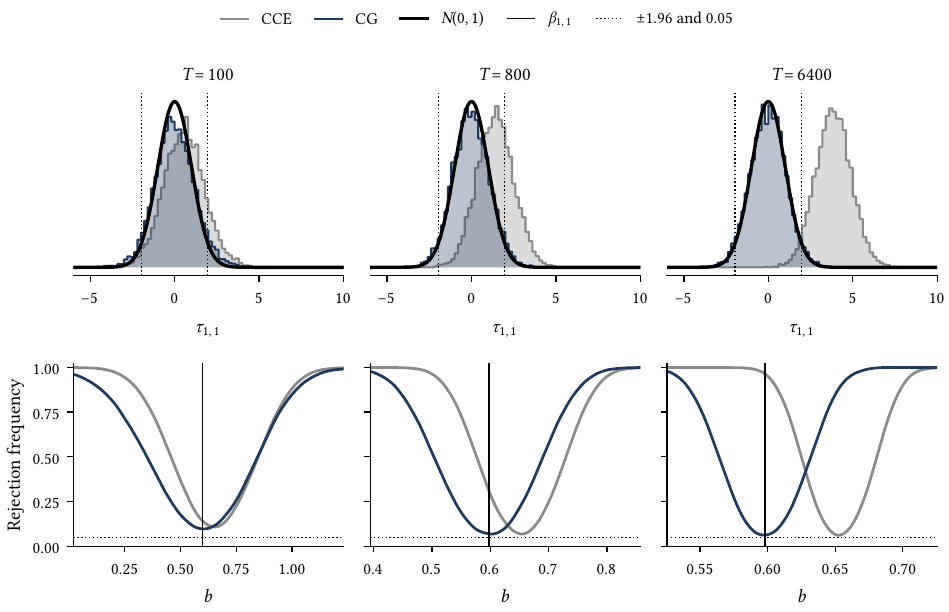}
\caption{Inference with CCE and CG, in the design of Figure \ref{fig:intro}. Panel (a): $\tau_{1,1}$, the $t$ statistic of the first slope of the first unit, with Bartlett standard errors. Panel (b): rejection frequency of the 5\% test of $\beta_{1,1}=b$ as a function of $b$, lightly smoothed. The dotted lines mark $\pm1.96$ and the nominal level. The results are based on 10,000 replications.}
\label{fig:cce}
\end{figure}

\needspace{5\baselineskip}
\begin{proposition}\label{prop:cce}
Suppose that Assumptions \ref{ass:errors}--\ref{ass:independence} hold. Then, as $T\to\infty$,
\begin{enumerate}[label=(\alph*),leftmargin=*,itemsep=4pt]
\item $\widehat{\+\beta}_i^{\mathrm{CCE}}\pto\+\beta_i + \+\Delta_i$, where
\begin{equation}\label{eq:Delta}
\+\Delta_i \coloneqq \left(\+\Sigma_{xx,i}
       -\+\Sigma_{x\overline{z},i}\+\Sigma_{\overline{z}\overline{z}}^{-1}\+\Sigma_{x\overline{z},i}'\right)^{-1}
   \left(\+\Sigma_{xe,i}
       -\+\Sigma_{x\overline{z},i}\+\Sigma_{\overline{z}\overline{z}}^{-1}\+\Sigma_{\overline{z} e,i}\right),
\end{equation}
and the two matrices that are inverted are positive definite,
\item if $\*C_j = \*C_1$ and $\+\Sigma_{u,j} = \+\Sigma_{u,1}$ for all $j$, then $\+\Delta_i = \*0$.
\end{enumerate}
\end{proposition}

Part (a) of Proposition \ref{prop:cce} is simply Proposition \ref{prop:general} with $\*H=\overline{\*H}$, except that no condition on the joint second moment is needed, because the average carries the idiosyncratic noise of every unit, which makes $\+\Sigma_{\overline{z}\overline{z}}$ positive definite on its own. Part (b) is a special case in which all units are identical in their second moments, which also makes their slopes and the loadings of their errors identical, so that each unit contributes the same share of noise to the average, and the distortion cancels. Although $\+\Delta_i$ has a closed form, it cannot be estimated from the moments that CCE uses, since it involves the slope itself, so that a bias correction offers no shortcut to the estimator of Section \ref{sec:cg}, but the scalar case, to which we return there, shows where the bias comes from, as the two own products then appear explicitly in its formula.

\needspace{8\baselineskip}
\begin{example}[The scalar case]\label{ex:scalar}
Let $k=m=1$, so that $x_{i,t} = \Gamma_if_t+v_{i,t}$ and $y_{i,t} = \beta_ix_{i,t}+\gamma_if_t+\varepsilon_{i,t}$, let $\sigma_f^2$ be the limit of $T^{-1}\sum_{t=1}^Tf_t^2$, and proxy the factor by the regressor average $\overline{\*x} \coloneqq N^{-1}\sum_{j=1}^N\*x_j$, a simplified version of CCE that leaves out the average of the dependent variable, with $\overline\Gamma \coloneqq N^{-1}\sum_{j=1}^N\Gamma_j\ne0$ and $\overline\sigma_v^2 \coloneqq N^{-2}\sum_{j=1}^N\sigma_{v,j}^2$. Regressing $\*y_i$ on $\*x_i$ and $\overline{\*x}$ gives
\begin{equation}\label{eq:eiv}
\widehat\beta_i\pto\beta_i+\frac{\gamma_i\sigma_f^2\,(\Gamma_i\overline\sigma_v^2-N^{-1}\overline\Gamma\sigma_{v,i}^2)}{(\overline\Gamma^2\sigma_f^2+\overline\sigma_v^2)(\Gamma_i^2\sigma_f^2+\sigma_{v,i}^2)-(\Gamma_i\overline\Gamma\sigma_f^2+N^{-1}\sigma_{v,i}^2)^2}.
\end{equation}
The numerator of the bias is a weighted difference of the two own products, $\overline\sigma_v^2$, the noise of the proxy with itself, and $N^{-1}\sigma_{v,i}^2$, the noise of the target in its own proxy. Without them, the bias would be zero, and with them, it vanishes only if $\gamma_i=0$ or if $\Gamma_i\overline\sigma_v^2=N^{-1}\overline\Gamma\sigma_{v,i}^2$.
\end{example}

Since $\+\Delta_i$ does not depend on $T$, more time periods do not help, and Corollary \ref{cor:size} applies with $\Delta_{i,q}(\overline{\*H})=\Delta_{i,q}$, as we illustrate in Figure \ref{fig:cce}. In panel (a), the distribution of the CCE statistic $\tau_{1,1}$ moves to the right as $T$ grows, with medians of $0.56$, $1.41$ and $3.85$ for $T=100$, 800 and 6400, roughly in proportion to $T^{1/2}$, so that the coverage of the nominal 95\% interval falls from 86\% to 70\% and then to 3\%. The $t$ statistic of the CG estimator of Section \ref{sec:cg}, on the other hand, stays close to the standard normal distribution, with coverage of 90\%, 93\% and 94\%. The rejection frequencies of the 5\% test of $\beta_{1,1}=b$ in panel (b) lead to the same conclusion, as both curves steepen as $T$ grows, but the CCE curve has its minimum at $\beta_{1,1}+\Delta_{1,1}$ rather than at $\beta_{1,1}$, so that with $T=6400$ it rejects the true slope in 97\% of the replications, whereas the CG curve has its minimum at the true slope.

\subsubsection{The rank condition}\label{sec:rank}

Suppose now that $\operatorname{rank}(\overline{\*C}) = m<k+1$, so that there are more averages than factors, in which case \citet{krw2017} show that the second moment matrix of the averages then becomes singular as $N\to\infty$, and handle this by rotating and rescaling the averages. Partition $\overline{\*C} = [\overline{\*C}_m,\overline{\*C}_{-m}]$, where, after reordering the observables if necessary, $\overline{\*C}_m$ is $m\times m$ and nonsingular, and let
\begin{equation}\label{eq:Bsplit}
\*B \coloneqq [\*B_m,\*B_{-m}] \coloneqq \begin{bmatrix}\overline{\*C}_m^{-1} & -\overline{\*C}_m^{-1}\overline{\*C}_{-m}\\ \*0_{(k+1-m)\times m} & \*I_{k+1-m}\end{bmatrix}
\end{equation}
and $\*D_N \coloneqq \operatorname{diag}(\*I_m,\sqrt N\*I_{k+1-m})$, so that $\overline{\*C}\*B_m = \*I_m$, $\overline{\*C}\*B_{-m} = \*0$ and $\widehat{\*F}\*B\*D_N = [\*F+\overline{\*U}\*B_m,\sqrt N\,\overline{\*U}\*B_{-m}]$, where, since $\*B\*D_N$ is nonsingular, the rotation leaves CCE unchanged. The first $m$ columns measure the factors with noise, while the remaining $k+1-m$ columns contain only noise, whose second moment before rescaling converges to $N^{-1}\*B_{-m}'\overline{\+\Sigma}_u\*B_{-m}$, with $\overline{\+\Sigma}_u \coloneqq N^{-1}\sum_{j=1}^N\+\Sigma_{u,j}$. This block vanishes as $N\to\infty$, which is the source of the singularity, and the factor $\sqrt N$ in $\*D_N$ multiplies it by $N$, so that the limit of $T^{-1}\*D_N\*B'\widehat{\*F}'\widehat{\*F}\*B\*D_N$ is nonsingular for every $N$ and tends to $\operatorname{diag}(\+\Sigma_f,\*B_{-m}'\overline{\+\Sigma}_u\*B_{-m})$ as $N\to\infty$. This is how \citet{krw2017} handle the singularity in their large $N$ analysis of CCE.

With $N$ fixed, the rescaling is not even needed, since $\+\Sigma_{\overline{z}\overline{z}}$ is positive definite already, but the reason is the noise term $N^{-2}\sum_{j=1}^N\+\Sigma_{u,j}$, which is one of the own products that produce $\+\Delta_i$, so that the matrix is invertible precisely because its noise does not vanish. Replacing this own moment by the cross moment of two averages over groups of other units whose errors are uncorrelated, as we do in the next section, resolves the trade off the other way round, as the noise then vanishes, but the matrix becomes singular when $m<k+1$, and its rank has to be estimated.

\section{The cross group estimator}\label{sec:cg}

Proposition \ref{prop:id}(a) suggests learning the common part of the target from cross moments between groups of units whose errors are uncorrelated. One possible route would be to fit the factor model of all units by maximum likelihood or minimum distance, as in \citet{joreskog1967}, \citet{browne1984} and \citet{baili2014}, which requires the pattern of dependence between all units and the number of factors to be specified, and whose properties for the slopes of the units with $N$ fixed we do not pursue, although we include it in the Monte Carlo study of Section \ref{sec:mc}. To that end, we propose a new estimator, namely the cross group (CG) estimator, which uses only the restrictions of Proposition \ref{prop:id}, so that the errors within each group may be arbitrarily dependent.

\subsection{Identification with two donor groups}\label{sec:groups}

For each target $i$, we choose two nonempty and disjoint groups $\mathcal{A}_i,\mathcal{B}_i\subset\{1,\ldots,N\}\setminus\{i\}$, which is possible because $N\geq 3$, and call them its donor groups, writing $\mathcal A$ and $\mathcal B$ when no confusion can arise. With $\overline{\*C}_{\mathcal{S}} \coloneqq |\mathcal{S}|^{-1}\sum_{j\in\mathcal{S}}\*C_j$ the average loadings of a group $\mathcal S$, averaging \eqref{eq:Sigma} over the donor groups gives the three cross moments
\begin{equation}\label{eq:groupmoments}
\begin{aligned}
\+\Sigma_{i\mathcal A}& \coloneqq \*C_i'\+\Sigma_f\overline{\*C}_{\mathcal A},\\
\+\Sigma_{\mathcal B i}& \coloneqq \overline{\*C}_{\mathcal B}'\+\Sigma_f\*C_i,\\
\+\Sigma_{\mathcal B\mathcal A}& \coloneqq \overline{\*C}_{\mathcal B}'\+\Sigma_f\overline{\*C}_{\mathcal A}.
\end{aligned}
\end{equation}
which, since the target and its two donor groups are disjoint, contain the common component but no idiosyncratic noise, so that what we need in addition is that each group spans the factors, which leads us to the following assumption.

\needspace{5\baselineskip}
\begin{assumption}[Rank]\label{ass:rank}
The donor groups do not depend on the data, $0\leq m\leq k+1$, and $\operatorname{rank}(\overline{\*C}_{\mathcal{A}_i}) = \operatorname{rank}(\overline{\*C}_{\mathcal{B}_i}) = m$ for every $i$, where $m=0$ means that there are no factors, in which case the terms in $\*f_t$ are absent from \eqref{eq:y} and \eqref{eq:x}, Assumption \ref{ass:factors} is void and the rank condition holds trivially.
\end{assumption}

Assumption \ref{ass:rank} is the CCE rank condition applied to each donor group, which allows fewer factors than observables, including none at all, and it implies the spanning condition of Proposition \ref{prop:id}, since $\operatorname{rank}(\overline{\*C}_{\mathcal S})\leq\operatorname{rank}(\*C_{\mathcal S})$. When $m\geq1$, it makes the Moore--Penrose inverse a right inverse, $\overline{\*C}_{\mathcal{A}}^{+} = \overline{\*C}_{\mathcal{A}}'(\overline{\*C}_{\mathcal{A}}\overline{\*C}_{\mathcal{A}}')^{-1}$, with $\overline{\*C}_{\mathcal{A}}\overline{\*C}_{\mathcal{A}}^{+} = \*I_m$, and the same for $\overline{\*C}_{\mathcal{B}}$, while $\+\Sigma_{\mathcal{B}\mathcal{A}}$ has rank $m$ and is therefore singular when $m<k+1$, and the following lemma makes part (a) of Proposition \ref{prop:id} explicit, as a formula that the estimator will mimic.

\needspace{4\baselineskip}
\begin{lemma}\label{lem:id}
Suppose that Assumptions \ref{ass:errors}--\ref{ass:rank} hold. Then
\begin{equation}\label{eq:identity}
\+\Sigma_{u,i} = \+\Sigma_{ii} - \+\Sigma_{i\mathcal{A}}\+\Sigma_{\mathcal{B}\mathcal{A}}^{+}\+\Sigma_{\mathcal{B}i},
\end{equation}
so that $\+\beta_i$ is identified by \eqref{eq:beta}.
\end{lemma}

To see why, note that $\overline{\*C}_{\mathcal B}\overline{\*C}_{\mathcal B}^{+}=\*I_m$ gives $\+\Sigma_{i\mathcal A}=\*C_i'(\overline{\*C}_{\mathcal B}^{+})'\+\Sigma_{\mathcal B\mathcal A}$ and $\overline{\*C}_{\mathcal A}\overline{\*C}_{\mathcal A}^{+}=\*I_m$ gives $\+\Sigma_{\mathcal Bi}=\+\Sigma_{\mathcal B\mathcal A}\overline{\*C}_{\mathcal A}^{+}\*C_i$, so that, since $\+\Sigma_{\mathcal B\mathcal A}\+\Sigma_{\mathcal B\mathcal A}^{+}\+\Sigma_{\mathcal B\mathcal A}=\+\Sigma_{\mathcal B\mathcal A}$, the subtracted term in \eqref{eq:identity} is the common part of $\+\Sigma_{ii}$,
\begin{align}
\+\Sigma_{i\mathcal A}\+\Sigma_{\mathcal B\mathcal A}^{+}\+\Sigma_{\mathcal B i}
 &=\*C_i'(\overline{\*C}_{\mathcal B}^{+})'\+\Sigma_{\mathcal B\mathcal A}\+\Sigma_{\mathcal B\mathcal A}^{+}\+\Sigma_{\mathcal B\mathcal A}\overline{\*C}_{\mathcal A}^{+}\*C_i\notag\\
 &=\*C_i'(\overline{\*C}_{\mathcal B}^{+})'\overline{\*C}_{\mathcal B}'\+\Sigma_f\overline{\*C}_{\mathcal A}\overline{\*C}_{\mathcal A}^{+}\*C_i\notag\\
 &=\*C_i'\+\Sigma_f\*C_i,\label{eq:cancelplus}
\end{align}
which leaves $\+\Sigma_{u,i}$. Neither donor group has to be large or to measure the factors accurately for this, as only the row spaces of $\overline{\*C}_{\mathcal A}$ and $\overline{\*C}_{\mathcal B}$ enter, and any generalised inverse of $\+\Sigma_{\mathcal B\mathcal A}$ would do in the population. The slope, however, only needs the lower left block of the right hand side of \eqref{eq:identity} to equal its lower right block times $\+\beta_i$, which, by Proposition \ref{prop:id}(a), requires only three of the five restrictions, and not that the two blocks are those of $\+\Sigma_{u,i}$. Since the asymptotic theory needs little more, we replace Assumption \ref{ass:independence} by the following restriction on the $\+\xi_{j,t}$ of Section \ref{sec:id}, in which $\overline{\*u}_{\mathcal S,t}\coloneqq|\mathcal S|^{-1}\sum_{j\in\mathcal S}\*u_{j,t}$ is the average of the idiosyncratic components of a group and $\+\Lambda_i\coloneqq\+\Gamma_i'(\overline{\*C}_{\mathcal B_i}^+)'$, with $\+\Lambda_i\coloneqq\*0$ when $m=0$.

\needspace{6\baselineskip}
\begin{assumption}[Exclusions]\label{ass:clusters}
\leavevmode
\begin{enumerate}[label=(\alph*)]
\item $\{\+\xi_t\}$ is strictly stationary and strongly mixing, with mixing coefficients $\alpha_\xi(h)$ that satisfy $\sum_{h=1}^\infty\alpha_\xi(h)^{\delta/(2+\delta)}<\infty$ for the same $\delta$ as in Assumption \ref{ass:errors}.
\item $\mathbb E(\*v_{j,t}\varepsilon_{j,t})=\*0$ for every $j$, and $\mathbb E(\|\*v_{j,t}\varepsilon_{j,t}\|^{2+\delta})$ and $\mathbb E(\|\+\xi_{j,t}\+\xi_{\ell,t}'\|^{2+\delta})$ are finite for all $j$ and $\ell\neq j$.
\item For every $i$, $\mathbb E(\*v_{i,t}\+\xi_{j,t}')=\*0$ for all $j\in\mathcal A_i$, $\mathbb E(\varepsilon_{i,t}\+\xi_{\ell,t}')=\*0$ for all $\ell\in\mathcal B_i$, and $\mathbb E(\+\xi_{j,t}\+\xi_{\ell,t}')=\*0$ for all $j\in\mathcal A_i$ and $\ell\in\mathcal B_i$.
\item For every $i$, $\+\Xi_i\coloneqq\+\Sigma_{v,i}-\+\Lambda_i\+\Sigma_{\mathcal B v,i}$ is nonsingular, where $\+\Sigma_{\mathcal B v,i}\coloneqq\mathbb E(\overline{\*u}_{\mathcal B_i,t}\*v_{i,t}')$.
\end{enumerate}
\end{assumption}

The key part of Assumption \ref{ass:clusters} is (c), which imposes the three restrictions of Proposition \ref{prop:id}(a) on the donor groups of every target, with $\mathcal A_i$ in the role of $\mathcal A$ and $\mathcal B_i$ in that of $\mathcal B$, and only at the same date, so that lead and lag effects between units, such as those created by nonsynchronous trading \citep[see, e.g.,][]{lm1990}, common shocks to volatility, arbitrary dependence within a donor group, and correlation of the outcome error of the target with the proxy group or of its regressor errors with the instrument group are all allowed. Part (d) is the counterpart of \eqref{eq:rel} for the averages, a relevance condition that can be checked in the data, since $\+\Xi_i$ is the limit of the matrix that the estimator inverts, and that holds automatically when the regressor errors of the target are uncorrelated with the instrument group as well, as then $\+\Sigma_{\mathcal B v,i}=\*0$ and $\+\Xi_i=\+\Sigma_{v,i}$. Parts (a) and (b) are conditions on the mixing and the moments of the errors, and all four parts hold for any division under Assumption \ref{ass:independence} \citep[see Theorem 5.2 of][]{bradley2005}.

\needspace{3\baselineskip}
\begin{remark}[Choice of donor groups]\label{rem:choice_groups}
Since the restrictions concern unobserved errors, the donor groups have to be chosen on economic grounds, much like instruments, and a small $N$ helps, as related units, such as firms with the same commodity exposure or countries that share a currency, can be kept together in one donor group and out of those of a related target. The two groups have different roles, as the proxy group may share shocks with the outcome of the target but not with its regressors, and the instrument group the other way round, so that a unit that is related to the target in only one of these ways can still be used. If the errors of all units are independent, any division whose groups span the factors will do, such as the circle split, which arranges the units on a circle and lets $\mathcal A_i$ consist of the next $\lfloor(N-1)/2\rfloor$ units and $\mathcal B_i$ of the rest.
\end{remark}

\subsection{The estimator}\label{sec:cgconstruction}

Since $T^{-1}\*Z_i'\*Z_j\pto\+\Sigma_{ij}$, the natural estimators of the moments in Lemma \ref{lem:id} are the moments of the averages of the observables over the two groups,
\begin{equation}\label{eq:proxies}
\begin{aligned}
\widehat{\*F}_{\mathcal{A}} & \coloneqq \frac{1}{|\mathcal{A}|}\sum_{j\in\mathcal{A}}\*Z_j = \*F\overline{\*C}_{\mathcal{A}} + \overline{\*U}_{\mathcal{A}},\\
\widehat{\*F}_{\mathcal{B}} & \coloneqq \frac{1}{|\mathcal{B}|}\sum_{j\in\mathcal{B}}\*Z_j = \*F\overline{\*C}_{\mathcal{B}} + \overline{\*U}_{\mathcal{B}},
\end{aligned}
\end{equation}
\looseness=-1 where $\overline{\*U}_{\mathcal{S}} \coloneqq |\mathcal{S}|^{-1}\sum_{j\in\mathcal{S}}\*U_j$, with $t$th rows $\widehat{\*f}_{\mathcal{S},t}'$ and $\overline{\*u}_{\mathcal{S},t}'$. Both averages measure the factors with noise, but the two noises are uncorrelated with each other, the first with the regressor errors of the target and the second with its outcome error, which is why the first can serve as a proxy for the factors and the second as its instrument, and, by \eqref{eq:mat} and \eqref{eq:proxies}, the moments behind the estimator are
\begin{align}
\frac{1}{T}\widehat{\*F}_{\mathcal B}'\widehat{\*F}_{\mathcal A} &= \overline{\*C}_{\mathcal B}'\underbrace{\frac{1}{T}\*F'\*F}_{\pto\,\+\Sigma_f}\overline{\*C}_{\mathcal A} + \overline{\*C}_{\mathcal B}'\underbrace{\frac{1}{T}\*F'\overline{\*U}_{\mathcal A}}_{\pto\,\*0} + \underbrace{\frac{1}{T}\overline{\*U}_{\mathcal B}'\*F}_{\pto\,\*0}\overline{\*C}_{\mathcal A} + \underbrace{\frac{1}{T}\overline{\*U}_{\mathcal B}'\overline{\*U}_{\mathcal A}}_{\pto\,\*0}, \label{eq:FBFA}\displaybreak[1]\\
\frac{1}{T}\*X_i'\widehat{\*F}_{\mathcal A} &= \+\Gamma_i'\underbrace{\frac{1}{T}\*F'\*F}_{\pto\,\+\Sigma_f}\overline{\*C}_{\mathcal A} + \+\Gamma_i'\underbrace{\frac{1}{T}\*F'\overline{\*U}_{\mathcal A}}_{\pto\,\*0} + \underbrace{\frac{1}{T}\*V_i'\*F}_{\pto\,\*0}\overline{\*C}_{\mathcal A} + \underbrace{\frac{1}{T}\*V_i'\overline{\*U}_{\mathcal A}}_{\pto\,\*0}, \label{eq:XFA}\\
\frac{1}{T}\widehat{\*F}_{\mathcal B}'\*e_i &= \overline{\*C}_{\mathcal B}'\underbrace{\frac{1}{T}\*F'\*F}_{\pto\,\+\Sigma_f}\+\gamma_i + \overline{\*C}_{\mathcal B}'\underbrace{\frac{1}{T}\*F'\+\varepsilon_i}_{\pto\,\*0} + \underbrace{\frac{1}{T}\overline{\*U}_{\mathcal B}'\*F}_{\pto\,\*0}\+\gamma_i + \underbrace{\frac{1}{T}\overline{\*U}_{\mathcal B}'\+\varepsilon_i}_{\pto\,\*0}, \label{eq:FBe}
\end{align}
and $T^{-1}\widehat{\*F}_{\mathcal B}'\*X_i\pto\overline{\*C}_{\mathcal B}'\+\Sigma_f\+\Gamma_i+\+\Sigma_{\mathcal B v,i}$, by the same steps. These are the counterparts of \eqref{eq:FF}--\eqref{eq:Fe} for CCE, and they differ only in the last term, which now pairs errors that Assumption \ref{ass:clusters}(c) makes uncorrelated, so that the own products behind $\+\Delta_i$ are never formed.

What remains is to invert the sample cross moment $\widehat{\+\Sigma}_{\mathcal B\mathcal A} \coloneqq T^{-1}\widehat{\*F}_{\mathcal B}'\widehat{\*F}_{\mathcal A}$, whose signal in \eqref{eq:FBFA} has rank $m$, so that, when $m<k+1$, $k+1-m$ of its singular values are $O_p(T^{-1/2})$ and reflect only sampling noise, and since, as \citet{stewart1969} shows, the Moore--Penrose inverse is continuous only along sequences that preserve the rank, inverting them would amplify the noise, so that we select the rank first. To that end, we write the singular value decomposition of the sample cross moment of target $i$ as
\begin{equation}\label{eq:trunc}
\widehat{\+\Sigma}_{\mathcal B\mathcal A}=\sum_{p=1}^{k+1}\widehat\sigma_{i,p}\widehat{\*w}_{\mathcal B,p}\widehat{\*w}_{\mathcal A,p}',
\end{equation}
with singular values $\widehat\sigma_{i,1}\geq\cdots\geq\widehat\sigma_{i,k+1}\geq0$ and left and right singular vectors $\widehat{\*w}_{\mathcal B,p}$ and $\widehat{\*w}_{\mathcal A,p}$, and, since $m$ is the same for all targets, we estimate it by the number of singular values that exceed a threshold when averaged over the targets,
\begin{equation}\label{eq:mhat}
\widehat m \coloneqq \sum_{p=1}^{k+1}\mathbf 1\left(\frac{1}{N}\sum_{i=1}^N\widehat\sigma_{i,p}>\vartheta_T\right),
\end{equation}
where $\vartheta_T\to 0$ and $T^{1/2}\vartheta_T\to\infty$, as with $\vartheta_T = T^{-1/2}\ln T$, so that the threshold eventually separates the singular values that converge to positive constants from those of order $T^{-1/2}$. Keeping only the $\widehat m$ leading singular values gives the truncated inverse
\begin{equation}\label{eq:dagger}
\widehat{\+\Sigma}_{\mathcal B\mathcal A}^{\dagger} \coloneqq \sum_{p=1}^{\widehat m}\frac{1}{\widehat\sigma_{i,p}}\widehat{\*w}_{\mathcal A,p}\widehat{\*w}_{\mathcal B,p}',
\end{equation}
\looseness=-1 with $\widehat{\+\Sigma}_{\mathcal B\mathcal A}^{\dagger} \coloneqq \*0$ if $\widehat m=0$, which is the Moore--Penrose inverse of the best rank $\widehat m$ approximation of $\widehat{\+\Sigma}_{\mathcal B\mathcal A}$. Selecting the number of averages is also a step in CCE, as in \citet{mw2023}, \citet{rvlw2025} and \citet{des2024}, but these approaches rely on $N$ being large, since with $N$ fixed the own second moment of the averages retains its noise, whereas the cross moment of two donor groups does not, and since the singular values depend on the units of measurement, the observables should be rescaled before they are averaged, in which case $\widehat\sigma_{i,\widehat m}$ indicates how clearly both donor groups span the factors, and a value close to $\vartheta_T$ is worth inspecting.

Replacing the population moments in \eqref{eq:identity} by their sample counterparts and using \eqref{eq:beta}, we obtain the CG estimator, which, like CCE, is a regression on residuals,
\begin{equation}\label{eq:est}
\widehat{\+\beta}_i \coloneqq (\*X_i'\*M_i\*X_i)^{-1}\*X_i'\*M_i\*y_i,
\end{equation}
but with the residual maker
\begin{equation}\label{eq:Mstar}
\*M_i \coloneqq \*I_T - \frac1T\widehat{\*F}_{\mathcal{A}}\widehat{\+\Sigma}_{\mathcal B\mathcal A}^{\dagger}\widehat{\*F}_{\mathcal{B}}'
\end{equation}
in place of $\*M_{\widehat{\*F}}$ in \eqref{eq:cce}, which projects along the instrument rather than orthogonally, so that the noise of the proxy is never multiplied by itself. When $\widehat m=k+1$, $\widehat{\+\Sigma}_{\mathcal B\mathcal A}^{\dagger}$ is the ordinary inverse, and when $\widehat m=0$, the estimator reduces to least squares, which is what happens w.p.a.1 when there are no factors. To see how it removes the bias, note that, as we show in Theorem \ref{thm:cg}, $\widehat m=m$ w.p.a.1, so that $\widehat{\+\Sigma}_{\mathcal B\mathcal A}^{\dagger}\pto\+\Sigma_{\mathcal B\mathcal A}^{+}$, and that the estimation error is
\begin{equation}\label{eq:cgerror}
\widehat{\+\beta}_i-\+\beta_i=\left(\frac1T\*X_i'\*M_i\*X_i\right)^{-1}\frac1T\*X_i'\*M_i\*e_i,
\end{equation}
so that inserting the limits of \eqref{eq:FBFA}--\eqref{eq:FBe} into the two brackets gives
\begin{equation}\label{eq:cglimits}
\begin{aligned}
\frac{1}{T}\*X_i'\*M_i\*X_i &\pto \+\Sigma_{xx,i}-\+\Gamma_i'\+\Sigma_f\overline{\*C}_{\mathcal A}\+\Sigma_{\mathcal B\mathcal A}^{+}(\overline{\*C}_{\mathcal B}'\+\Sigma_f\+\Gamma_i+\+\Sigma_{\mathcal Bv,i})=\+\Xi_i,\\
\frac{1}{T}\*X_i'\*M_i\*e_i &\pto \+\Sigma_{xe,i}-\+\Gamma_i'\+\Sigma_f\overline{\*C}_{\mathcal A}\+\Sigma_{\mathcal B\mathcal A}^{+}\overline{\*C}_{\mathcal B}'\+\Sigma_f\+\gamma_i=\*0,
\end{aligned}
\end{equation}
since $\+\Sigma_f\overline{\*C}_{\mathcal A}\+\Sigma_{\mathcal B\mathcal A}^{+}\overline{\*C}_{\mathcal B}'\+\Sigma_f=\+\Sigma_f$ by \eqref{eq:cancelplus}, which also gives $\+\Gamma_i'\+\Sigma_f\overline{\*C}_{\mathcal A}\+\Sigma_{\mathcal B\mathcal A}^{+}=\+\Lambda_i$. The second bracket thus converges to what it would be if the factors were observed, and the first to a nonsingular matrix, which is $\+\Sigma_{v,i}$ when the regressor errors of the target are uncorrelated with the instrument group as well, so that the counterpart of $\+\Delta_i(\*H)$ in \eqref{eq:DeltaH} is zero, as the scalar case also shows.

\needspace{9\baselineskip}
\begin{excont}[continued]
The CG estimator replaces the single average $\overline{\*x}$ in \eqref{eq:eiv} by the averages $\overline{\*x}_{\mathcal A}$ and $\overline{\*x}_{\mathcal B}$ over the two donor groups, with average loadings $\overline\Gamma_{\mathcal A}\overline\Gamma_{\mathcal B}\ne0$, and is given by
\begin{equation*}
\widehat\beta_i=\frac{\*x_i'\*y_i-(\*x_i'\overline{\*x}_{\mathcal A})(\overline{\*x}_{\mathcal B}'\*y_i)/(\overline{\*x}_{\mathcal B}'\overline{\*x}_{\mathcal A})}{\*x_i'\*x_i-(\*x_i'\overline{\*x}_{\mathcal A})(\overline{\*x}_{\mathcal B}'\*x_i)/(\overline{\*x}_{\mathcal B}'\overline{\*x}_{\mathcal A})}.
\end{equation*}
Since the errors of all units are independent, the target is in neither group and the two groups are disjoint, the four cross moments in this expression converge to $\Gamma_i\overline\Gamma_{\mathcal A}\sigma_f^2$, $\overline\Gamma_{\mathcal B}(\gamma_i+\Gamma_i\beta_i)\sigma_f^2$, $\overline\Gamma_{\mathcal B}\overline\Gamma_{\mathcal A}\sigma_f^2$ and $\overline\Gamma_{\mathcal B}\Gamma_i\sigma_f^2$, so that the two own products in \eqref{eq:eiv}, $N^{-1}\sigma_{v,i}^2$ and $\overline\sigma_v^2$, never appear, and the subtracted terms are exactly the factor parts of the moments of the target, which leaves $\sigma_{v,i}^2$ in the denominator and $\beta_i\sigma_{v,i}^2$ in the numerator, so that $\widehat\beta_i\pto\beta_i$.
\end{excont}

The estimator also has an instrumental variables interpretation, since \eqref{eq:proxies} gives $\*F = (\widehat{\*F}_{\mathcal A} - \overline{\*U}_{\mathcal A})\overline{\*C}_{\mathcal A}^{+}$, so that, with $\+\pi_i \coloneqq \overline{\*C}_{\mathcal A}^{+}\+\gamma_i$ and $\+\eta_i \coloneqq \+\varepsilon_i - \overline{\*U}_{\mathcal A}\+\pi_i$, the model in \eqref{eq:mat} becomes
\begin{equation}\label{eq:ivform}
\*y_i = \*X_i\+\beta_i + \widehat{\*F}_{\mathcal A}\+\pi_i + \+\eta_i,
\end{equation}
in which the proxy is endogenous, because its noise enters $\+\eta_i$. The CG estimator is the instrumental variables estimator of \eqref{eq:ivform} that treats $\*X_i$ as exogenous and instruments $\widehat{\*F}_{\mathcal A}\widehat{\*W}_{\mathcal A}$ by $\widehat{\*F}_{\mathcal B}\widehat{\*W}_{\mathcal B}$, where $\widehat{\*W}_{\mathcal A}$ and $\widehat{\*W}_{\mathcal B}$ collect the $\widehat m$ retained right and left singular vectors, which is valid because neither $\*V_i$ nor $\overline{\*U}_{\mathcal B}$ is correlated with $\+\eta_i$, and this is what Assumption \ref{ass:clusters}(c) asks for, while without the truncation the redundant combinations of the averages would act as instruments with no relevance, so that, similar to the partially identified models of \citet{phillips1989}, the limiting distribution could be nonstandard.

\needspace{4\baselineskip}
\begin{remark}[More than two donor groups]\label{rem:groups}
With several groups whose errors are mutually uncorrelated, every pair that spans the factors identifies the common part of $\+\Sigma_{ii}$, and when the errors of all units are independent, every division of the donors is valid, so that the estimates from several divisions, or from both orientations of one division, can be combined to gain precision, as we do in Section \ref{sec:splittest}. One could also weight all cross moments between the blocks optimally by GMM, but our concern is the bias that arises when $N$ is fixed rather than efficiency.
\end{remark}

\needspace{5\baselineskip}
\begin{remark}[Other weights]\label{rem:weights}
The cross moments in \eqref{eq:groupmoments} can be formed from any combinations $\widehat{\*F}_{\mathcal S}=\*Z_{\mathcal S}\widehat{\*H}_{\mathcal S}$ of the observables of each donor group, as long as $\*C_{\mathcal S}\*H_{\mathcal S}$ has rank $m$ in the limit, as we show in Corollary \ref{cor:weights}, so that principal components of each donor group, which remove the restriction $m\le k+1$ and the risk that the loadings cancel in the average, and standardised averages, which make $\widehat m$ invariant to the units of measurement, can be used as well.
\end{remark}

\section{Asymptotic theory}\label{sec:theory}

In Section~\ref{sec:clt}, we derive the joint limiting distribution of the unit estimators, which is the main object of our theory. In Section~\ref{sec:random}, we use this joint limit to test whether the slopes are equal and to estimate a common or a mean slope, and in Section~\ref{sec:splittest}, we test the exclusions and combine several divisions of the donors. Throughout, Assumption \ref{ass:clusters} takes the place of Assumption \ref{ass:independence}, we write $\*A_T=O_p(a_T)$ if $\|\*A_T\|/a_T$ is bounded in probability and $\*A_T=o_p(a_T)$ if $\|\*A_T\|/a_T\pto0$, and $\mathcal N(\cdot,\cdot)$ denotes the normal distribution.

\subsection{The unit slopes}\label{sec:clt}

By \eqref{eq:est}, the estimation error can be written as
\begin{equation}\label{eq:experr}
\sqrt T(\widehat{\+\beta}_i-\+\beta_i)
 =\left(\frac1T\*X_i'\*M_i\*X_i\right)^{-1}\frac{1}{\sqrt T}\*X_i'\*M_i\*e_i,
\end{equation}
whose denominator converges to $\+\Xi_i$ by \eqref{eq:cglimits}, while in the numerator $\*M_i$ removes the factors twice, from $\*e_i$ through the proxy and from $\*X_i$ through the instrument, which leaves the residuals
\begin{align}
\*g_{i,t}& \coloneqq \*x_{i,t}-\+\Lambda_i\widehat{\*f}_{\mathcal B,t}
 =\*v_{i,t}-\+\Lambda_i\overline{\*u}_{\mathcal B,t},\notag\\
\eta_{i,t}& \coloneqq y_{i,t}-\*x_{i,t}'\+\beta_i-\+\pi_i'\widehat{\*f}_{\mathcal A,t}
 =\varepsilon_{i,t}-\+\pi_i'\overline{\*u}_{\mathcal A,t},
 \label{eq:residuals}
\end{align}
where $\+\pi_i=\overline{\*C}_{\mathcal A}^{+}\+\gamma_i$ is the coefficient of the proxy in \eqref{eq:ivform} and $\+\Lambda_i=\+\Gamma_i'(\overline{\*C}_{\mathcal B}^{+})'$ that of the instrument in the regressors. Since estimating $\+\pi_i$ and $\+\Lambda_i$, which enter through the retained singular vectors, does not affect the limit, the limiting distribution of $\sqrt T(\widehat{\+\beta}_i-\+\beta_i)$ is that of $T^{-1/2}\sum_{t=1}^T\+\psi_{i,t}$, with the score
\begin{equation}\label{eq:score}
\+\psi_{i,t} \coloneqq \+\Xi_i^{-1}\*g_{i,t}\eta_{i,t},
\end{equation}
which has mean zero because $\*g_{i,t}\eta_{i,t}=\*v_{i,t}\varepsilon_{i,t}-\*v_{i,t}\overline{\*u}_{\mathcal A,t}'\+\pi_i-\+\Lambda_i\overline{\*u}_{\mathcal B,t}\varepsilon_{i,t}+\+\Lambda_i\overline{\*u}_{\mathcal B,t}\overline{\*u}_{\mathcal A,t}'\+\pi_i$, in which the last three terms have mean zero by the three restrictions of Assumption \ref{ass:clusters}(c) and $\mathbb E(\*v_{i,t}\varepsilon_{i,t})=\*0$ by part (b), and which reduces to the score of least squares when $m=0$. Since targets that share donors have correlated scores, we consider the unit estimators jointly, and, with $\+\psi_t \coloneqq (\+\psi_{1,t}',\dots,\+\psi_{N,t}')'$ and $\*G_h \coloneqq \mathbb{E}(\+\psi_t\+\psi_{t-h}')$, we define the long run covariance matrix
\begin{equation}\label{eq:Omega}
\+\Omega \coloneqq \lim_{T\to\infty}\frac1T
 \sum_{t=1}^T\sum_{s=1}^T\mathbb{E}(\+\psi_t\+\psi_s')
 =\*G_0+\sum_{h=1}^{\infty}(\*G_h+\*G_h'),
\end{equation}
which exists, as we show in Appendix~\ref{app:aux}, and we also consider the mean group estimator $\widehat{\+\beta}_{\mathrm{MG}} \coloneqq N^{-1}\sum_{i=1}^N\widehat{\+\beta}_i$ of $\overline{\+\beta} \coloneqq N^{-1}\sum_{i=1}^N\+\beta_i$, whose long run covariance matrix is $\+\Omega_{\mathrm{MG}} \coloneqq N^{-2}\sum_{i=1}^N\sum_{j=1}^N\+\Omega_{ij}$, with $\+\Omega_{ij}$ the $(i,j)$th $k\times k$ block of $\+\Omega$, which leads us to the following theorem.

\needspace{6.5\baselineskip}
\begin{theorem}\label{thm:cg}
Suppose that Assumptions \ref{ass:errors}, \ref{ass:factors}, \ref{ass:rank} and \ref{ass:clusters} hold, and that $\vartheta_T\to 0$ and $T^{1/2}\vartheta_T\to\infty$. Then, as $T\to\infty$,
\begin{enumerate}[label=(\alph*),leftmargin=*,itemsep=2pt]
\item $\mathbb{P}(\widehat m = m)\to 1$,
\item $\widehat{\+\beta}_i-\+\beta_i = T^{-1}\sum_{t=1}^T\+\psi_{i,t}+o_p(T^{-1/2})$ for every $i$,
\item $\sqrt{T}\left((\widehat{\+\beta}_1 - \+\beta_1)',\dots,(\widehat{\+\beta}_N - \+\beta_N)'\right)'\dto \mathcal N(\*0,\+\Omega)$,
\item $\sqrt{T}(\widehat{\+\beta}_{\mathrm{MG}} - \overline{\+\beta})\dto \mathcal N(\*0,\+\Omega_{\mathrm{MG}})$.
\end{enumerate}
\end{theorem}
\medskip

By part (a) of Theorem \ref{thm:cg}, the number of factors is selected consistently, and, by part (b), the estimator then behaves as if the number of factors and the combinations of the averages that span them were known, including the case without factors, in which it is least squares w.p.a.1. No rate is needed for $\*S_{f,T}$, as the factors only enter through their cross moments with the errors and the signal in \eqref{eq:FBFA}, but the result is pointwise in the loadings and does not cover the case in which $\sigma_m(\+\Sigma_{\mathcal B\mathcal A})$ is close to zero, to which we return in Section \ref{sec:mc}. The absence of bias comes with a larger variance, as, when the errors of the three blocks are independent, so that $\+\Xi_i=\+\Sigma_{v,i}$, the contemporaneous variance of the score is
\begin{align}
\mathbb{E}(\+\psi_{i,t}\+\psi_{i,t}')
 ={}&\+\Sigma_{v,i}^{-1}\mathbb E(\*v_{i,t}\*v_{i,t}'\varepsilon_{i,t}^2)\+\Sigma_{v,i}^{-1}+\+\pi_i'\+\Sigma_{\overline{u},\mathcal A}\+\pi_i\+\Sigma_{v,i}^{-1}\notag\\
 &\qquad+(\sigma^2_{\varepsilon,i}+\+\pi_i'\+\Sigma_{\overline{u},\mathcal A}\+\pi_i)\+\Sigma_{v,i}^{-1}\+\Lambda_i\+\Sigma_{\overline{u},\mathcal B}\+\Lambda_i'\+\Sigma_{v,i}^{-1},\label{eq:varpsi}
\end{align}
where $\+\Sigma_{\overline{u},\mathcal S} \coloneqq \mathbb{E}(\overline{\*u}_{\mathcal S,t}\overline{\*u}_{\mathcal S,t}')$, in which the first term is the variance of the infeasible score with known factors and the other two from the noise of the averages, which shrinks with their size.\footnote{With $\{\varepsilon_{i,t}\}$ independent of $\{\*v_{i,t}\}$, \eqref{eq:varpsi} is $(\sigma^2_{\varepsilon,i}+\+\pi_i'\+\Sigma_{\overline{u},\mathcal A}\+\pi_i)\+\Sigma_{v,i}^{-1}(\+\Sigma_{v,i}+\+\Lambda_i\+\Sigma_{\overline{u},\mathcal B}\+\Lambda_i')\+\Sigma_{v,i}^{-1}$, against $\sigma^2_{\varepsilon,i}\+\Sigma_{v,i}^{-1}$ with known factors.}

For the standard errors, we replace $\+\Xi_i$, $\+\Lambda_i$ and $\eta_{i,t}$ by $T^{-1}\*X_i'\*M_i\*X_i$, $\widehat{\+\Lambda}_i \coloneqq T^{-1}\*X_i'\widehat{\*F}_{\mathcal A}\widehat{\+\Sigma}_{\mathcal B\mathcal A}^{\dagger}$ and the $t$th element $\widehat\eta_{i,t}$ of $\*M_i(\*y_i-\*X_i\widehat{\+\beta}_i)$, which gives the feasible score
\begin{equation}\label{eq:psihat}
\widehat{\+\psi}_{i,t} \coloneqq \left(\frac1T\*X_i'\*M_i\*X_i\right)^{-1}(\*x_{i,t}-\widehat{\+\Lambda}_i\widehat{\*f}_{\mathcal B,t})\widehat\eta_{i,t},
\end{equation}
and, with $\widehat{\+\psi}_t \coloneqq (\widehat{\+\psi}_{1,t}',\dots,\widehat{\+\psi}_{N,t}')'$ and $\widehat{\*G}_h \coloneqq T^{-1}\sum_{t=h+1}^T\widehat{\+\psi}_t\widehat{\+\psi}_{t-h}'$, we estimate $\+\Omega$ by the Bartlett estimator of \citet{nw1987},
\begin{equation}\label{eq:hac}
\widehat{\+\Omega} \coloneqq \widehat{\*G}_0+\sum_{h=1}^{b_T}
 \left(1-\frac{h}{b_T+1}\right)(\widehat{\*G}_h+\widehat{\*G}_h'),
\end{equation}
whose consistency we establish in the following proposition.

\begin{proposition}\label{prop:hac}
Suppose that the conditions of Theorem \ref{thm:cg} hold, that, for some $\nu>0$, $\mathbb{E}(\|\+\xi_{j,t}\|^{4+\nu})$, $\mathbb{E}(\|\*v_{j,t}\varepsilon_{j,t}\|^{4+\nu})$ and $\mathbb{E}(\|\+\xi_{j,t}\+\xi_{\ell,t}'\|^{4+\nu})$ are finite for all $j$ and $\ell\neq j$, that $\sum_{h=1}^{\infty}\alpha_{\xi}(h)^{\nu/(4+\nu)}<\infty$, and that $b_T\to\infty$ with $b_T=o(T^{1/3})$. Then, as $T\to\infty$, $\widehat{\+\Omega}\pto\+\Omega$.
\end{proposition}

The higher moments in Proposition \ref{prop:hac} are needed because $\widehat{\+\Omega}$ is built from products of scores, and the rate on $b_T$, which the usual rules of thumb satisfy, bounds the sampling error of the Bartlett estimator, so that the $t$ statistic of any fixed combination $\*a'(\+\beta_1',\ldots,\+\beta_N')'$ with $\*a'\+\Omega\*a>0$, such as a single slope or the mean slope, is asymptotically standard normal. Nothing in this theory hinges on the donor averages, as the proxy and the instrument can be any combinations $\widehat{\*F}_{\mathcal S} \coloneqq \*Z_{\mathcal S}\widehat{\*H}_{\mathcal S}$ of the observables of each donor group, which leads us to the following corollary.

\begin{corollary}\label{cor:weights}
Suppose that the proxy and the instrument of every target are $\widehat{\*F}_{\mathcal S} \coloneqq \*Z_{\mathcal S}\widehat{\*H}_{\mathcal S}$ for $\mathcal S=\mathcal A_i,\mathcal B_i$, where $\widehat{\*H}_{\mathcal S}$ has $r_{\mathcal S}\ge m$ columns, and that the sum in \eqref{eq:mhat} runs over $p\le\min_i\min(r_{\mathcal A_i},r_{\mathcal B_i})$. Suppose also that the donor groups do not depend on the data and that there are nonrandom matrices $\*H_{\mathcal S}$ and orthogonal matrices $\widehat{\*R}_{\mathcal S}$ such that $\widehat{\*H}_{\mathcal S}\widehat{\*R}_{\mathcal S}\pto\*H_{\mathcal S}$ and $\operatorname{rank}(\*C_{\mathcal S}\*H_{\mathcal S})=m$. Then Theorem \ref{thm:cg} and Proposition \ref{prop:hac} continue to hold under their remaining conditions, with these conditions in place of Assumption \ref{ass:rank}, and with $\overline{\*C}_{\mathcal S}$ and $\overline{\*u}_{\mathcal S,t}$ replaced by $\*C_{\mathcal S}\*H_{\mathcal S}$ and $\*H_{\mathcal S}'\*u_{\mathcal S,t}$ in $\+\pi_i$, $\+\Lambda_i$, $\+\Xi_i$, and hence in part (d) of Assumption \ref{ass:clusters}, and in the score.
\end{corollary}
\medskip

No rate is needed for $\widehat{\*H}_{\mathcal S}$, because the weights multiply the sample moments from the outside, and the rotation $\widehat{\*R}_{\mathcal S}$ is allowed because the estimator does not change when the proxy or the instrument is postmultiplied by an orthogonal matrix, so that the corollary covers the rescaled averages that we use in Section \ref{sec:apps}, which make $\widehat m$ invariant to the units of measurement, as well as principal components of each donor group, which allow up to $\min(|\mathcal A_i|,|\mathcal B_i|)(k+1)$ factors rather than $k+1$.

\subsection{Common and random slopes}\label{sec:random}

So far, we have treated the slopes as specific to each unit, but with $N$ fixed the joint limit in Theorem \ref{thm:cg}(c) also allows us to test whether they are equal, which, unlike in the large $N$ case studied by \citet{py2008}, involves a fixed number of restrictions. To test this, let $\widehat{\+\beta} \coloneqq (\widehat{\+\beta}_1',\ldots,\widehat{\+\beta}_N')'$ and $\*R \coloneqq (\*I_{N-1},-\*1_{N-1})\otimes\*I_k$, so that $\*R\widehat{\+\beta}$ stacks the differences $\widehat{\+\beta}_i-\widehat{\+\beta}_N$, and consider the Wald statistic
\begin{equation}\label{eq:wald}
\mathcal W \coloneqq T(\*R\widehat{\+\beta})'(\*R\widehat{\+\Omega}\*R')^{-1}\*R\widehat{\+\beta},
\end{equation}
which, by Theorem \ref{thm:cg}(c) and Proposition \ref{prop:hac}, leads to the following corollary.

\medskip
\begin{corollary}\label{cor:homog}
Suppose that the conditions of Proposition \ref{prop:hac} hold, and that $\*R\+\Omega\*R'$ is positive definite. Then, as $T\to\infty$, $\mathcal W\dto\chi^2_{k(N-1)}$ if $\+\beta_1 = \cdots = \+\beta_N$, and $\mathcal W\pto\infty$ otherwise.
\end{corollary}
\medskip

The number of restrictions $L \coloneqq k(N-1)$ can nevertheless be large relative to $T$, in which case the $\chi^2$ approximation ignores the sampling variability of $\widehat{\+\Omega}$, and we then also use the series estimator $\widehat{\+\Omega}_K \coloneqq K^{-1}\sum_{j=1}^K\widehat{\+\lambda}_j\widehat{\+\lambda}_j'$ of \citet{sun2013}, with $\widehat{\+\lambda}_j \coloneqq T^{-1/2}\sum_{t=1}^T2^{1/2}\cos\{\pi j(t-1/2)/T\}\widehat{\+\psi}_t$ and $K \coloneqq \max\{\lceil T^{2/3}\rceil,L+5\}$, and compare $(K-L+1)\mathcal W/(KL)$, with $\widehat{\+\Omega}_K$ in place of $\widehat{\+\Omega}$, with the $F$ distribution with $L$ and $K-L+1$ degrees of freedom, as a finite sample refinement whose validity for the estimated score we do not establish. Now, if the slopes are equal, the moments can also be pooled, as in the pooled CCE estimator of \citet{pesaran2006}, which gives
\begin{equation}\label{eq:pooled}
\widehat{\+\beta}_{\mathrm{P}} \coloneqq \left(\sum_{i=1}^N\*X_i'\*M_i\*X_i\right)^{-1}\sum_{i=1}^N\*X_i'\*M_i\*y_i,
\end{equation}
where each target keeps its own donor groups and residual maker, and, with $\+\phi_{i,t}\coloneqq\*g_{i,t}\eta_{i,t}$, $\overline{\+\phi}_t\coloneqq N^{-1}\sum_{i=1}^N\+\phi_{i,t}$ and $\overline{\+\Xi}\coloneqq N^{-1}\sum_{i=1}^N\+\Xi_i$, the numerator of $\widehat{\+\beta}_{\mathrm P}-\+\beta$ is driven by $\overline{\+\phi}_t$, whose long run covariance matrix is
\begin{equation*}
\+\Omega_{\mathrm P}\coloneqq\lim_{T\to\infty}\frac1T\sum_{t=1}^T\sum_{s=1}^T\mathbb E(\overline{\+\phi}_t\overline{\+\phi}_s'),
\end{equation*}
which leads us to the following theorem.

\begin{theorem}\label{thm:pooled}
Suppose that Assumptions \ref{ass:errors}, \ref{ass:factors}, \ref{ass:rank} and \ref{ass:clusters} hold, that $\+\beta_i=\+\beta$ for all $i$, that $\overline{\+\Xi}$ is nonsingular, and that $\vartheta_T\to0$ and $T^{1/2}\vartheta_T\to\infty$. Then, as $T\to\infty$, $\sqrt T(\widehat{\+\beta}_{\mathrm P}-\+\beta)=\overline{\+\Xi}^{-1}T^{-1/2}\sum_{t=1}^T\overline{\+\phi}_t+o_p(1)\dto \mathcal N(\*0,\overline{\+\Xi}^{-1}\+\Omega_{\mathrm P}(\overline{\+\Xi}^{-1})')$.
\end{theorem}

Since $\+\phi_{i,t}=\+\Xi_i\+\psi_{i,t}$, Theorem \ref{thm:pooled} gives
\begin{equation}\label{eq:pooledweights}
\sqrt T(\widehat{\+\beta}_{\mathrm P}-\+\beta)=\overline{\+\Xi}^{-1}\frac1N\sum_{i=1}^N\+\Xi_i\sqrt T(\widehat{\+\beta}_i-\+\beta)+o_p(1),
\end{equation}
so that the pooled estimator weights the units by $\+\Xi_i$, whereas the mean group estimator weights them equally, with standard errors from the Bartlett estimator of the average of the feasible scores. If the slopes differ, however,
\begin{equation}\label{eq:pooledhet}
\widehat{\+\beta}_{\mathrm P}\pto\overline{\+\Xi}^{-1}\frac1N\sum_{i=1}^N\+\Xi_i\+\beta_i,
\end{equation}
which need not equal $\overline{\+\beta}$, so that Corollary \ref{cor:homog} is a natural check before pooling.

Now, if the slopes are instead random, as in \citet{swamy1970} and \citet{pesaransmith1995}, with
\begin{equation}\label{eq:randomslope}
\+\beta_i = \+\beta+\+\zeta_i,
\end{equation}
the parameter of interest is the mean slope $\+\beta$, while $\*C_i$ and $\*u_{i,t}$ now depend on the realised slope of unit $i$, which leads us to the following assumption.

\needspace{4\baselineskip}
\begin{assumption}[Random slopes]\label{ass:random}
The deviations $\+\zeta_1,\ldots,\+\zeta_N$ are independent and identically distributed, with mean $\*0$ and covariance matrix $\+\Omega_\zeta \coloneqq \mathbb{E}(\+\zeta_i\+\zeta_i')$, and jointly independent of $\{\+\xi_{1,t}\},\ldots,\{\+\xi_{N,t}\}$ and $\{\*f_t\}$. Assumptions \ref{ass:errors} and \ref{ass:factors} and parts (a) to (c) of Assumption \ref{ass:clusters} hold, and Assumption \ref{ass:rank} and part (d) of Assumption \ref{ass:clusters} hold with probability one.
\end{assumption}

The rank condition in Assumption \ref{ass:random} holds for every realisation of the slopes when the averages of the $\+\Gamma_j$ over each donor group have rank $m$, which requires $m\leq k$, and, with $s_q^2 \coloneqq (N-1)^{-1}\sum_{i=1}^N(\widehat\beta_{i,q}-\widehat\beta_{\mathrm{MG},q})^2$, where $\widehat\beta_{i,q}$, $\widehat\beta_{\mathrm{MG},q}$ and $\beta_q$ are the $q$th elements of $\widehat{\+\beta}_i$, $\widehat{\+\beta}_{\mathrm{MG}}$ and $\+\beta$, the $t$ statistic of the unit estimates,
\begin{equation}\label{eq:tstat}
\tau_q \coloneqq \frac{\sqrt N(\widehat\beta_{\mathrm{MG},q}-\beta_q)}{s_q}
\end{equation}
leads us to the following theorem, in which $t_{N-1}$ is the Student $t$ distribution with $N-1$ degrees of freedom.

\needspace{6\baselineskip}
\begin{theorem}\label{thm:random}
Suppose that Assumption \ref{ass:random} holds, and that $\vartheta_T\to 0$ and $T^{1/2}\vartheta_T\to\infty$. Then, as $T\to\infty$,
\begin{enumerate}[label=(\alph*),leftmargin=*,itemsep=2pt]
\item $\widehat{\+\beta}_i-\+\beta_i = O_p(T^{-1/2})$ for every $i$, and the conclusions of Theorem \ref{thm:cg} hold conditionally on $\+\zeta_1,\ldots,\+\zeta_N$,
\item $\widehat{\+\beta}_{\mathrm{MG}}-\+\beta = N^{-1}\sum_{i=1}^N\+\zeta_i+O_p(T^{-1/2})$,
\item if, in addition, $\+\zeta_i\sim \mathcal N(\*0,\+\Omega_\zeta)$ and the $q$th diagonal element of $\+\Omega_\zeta$ is positive, then $\tau_q\dto t_{N-1}$.
\end{enumerate}
\end{theorem}

By part (a) of Theorem \ref{thm:random}, each unit estimator still estimates the realised slope of its own unit, but, by part (b), neither the mean group estimator nor, by \eqref{eq:pooledhet}, the pooled estimator is consistent for $\+\beta$, since $N$ draws of the slope are all there is, so that the conventional statistic
\begin{equation}\label{eq:zstat}
z_q \coloneqq \frac{\widehat\beta_{\mathrm{MG},q}-\beta_q}{\widehat\varsigma_{\mathrm{MG},q}},
\end{equation}
with $\widehat\varsigma_{\mathrm{MG},q}^2$ the $q$th diagonal element of $T^{-1}N^{-2}\sum_{i=1}^N\sum_{j=1}^N\widehat{\+\Omega}_{ij}$, diverges whenever $N^{-1}\sum_{i=1}^N\zeta_{i,q}\neq0$, as its standard error shrinks at the rate $T^{-1/2}$. By part (c), the unit estimates instead behave like $N$ independent draws centred at $\+\beta$, so that $\tau_q$ has the $t_{N-1}$ limit, as in \citet{im2010}, and the two sided test at the 5\% level remains conservative when the deviations are independent normal with different variances, by the result of \citet{bakirov2006}.

\subsection{Testing the exclusions and combining divisions}\label{sec:splittest}

The restrictions of Assumption \ref{ass:clusters}(c) concern unobserved errors and cannot be verified directly, but what happens to the CG estimator when they fail gives them a testable implication. To that end, suppose that the exclusion between the two donor groups of every target holds, but that the regressor errors of target $i$ may be correlated with the errors of its proxy group and its outcome error with those of its instrument group, as measured by $\+\Sigma_{v\mathcal A,i}\coloneqq\mathbb E(\*v_{i,t}\overline{\*u}_{\mathcal A,t}')$ and $\+\Sigma_{\mathcal B\varepsilon,i}\coloneqq\mathbb E(\overline{\*u}_{\mathcal B,t}\varepsilon_{i,t})$, the two covariances that Assumption \ref{ass:clusters}(c) sets to zero. The probability limits of $T^{-1}\*X_i'\*M_i\*X_i$ and $T^{-1}\*X_i'\*M_i\*e_i$ then become
\begin{align}
\+\Xi_i^*&\coloneqq\+\Xi_i-\+\Sigma_{v\mathcal A,i}\overline{\*C}_{\mathcal A}^+\+\Gamma_i-\+\Sigma_{v\mathcal A,i}\+\Sigma_{\mathcal B\mathcal A}^+\+\Sigma_{\mathcal B v,i},\label{eq:Xi}\\
\+\mu_i&\coloneqq-\+\Sigma_{v\mathcal A,i}\+\pi_i-\+\Lambda_i\+\Sigma_{\mathcal B\varepsilon,i}-\+\Sigma_{v\mathcal A,i}\+\Sigma_{\mathcal B\mathcal A}^+\+\Sigma_{\mathcal B\varepsilon,i},\label{eq:misspec}
\end{align}
which reduce to $\+\Xi_i$ and $\*0$ when the restrictions hold, and this leads us to the following proposition.

\needspace{5\baselineskip}
\begin{proposition}\label{prop:misspec}
Suppose that Assumptions \ref{ass:errors}, \ref{ass:factors} and \ref{ass:rank} and parts (a) and (b) of Assumption \ref{ass:clusters} hold, that $\mathbb E(\+\xi_{j,t}\+\xi_{\ell,t}')=\*0$ for all $j\in\mathcal A_{i'}$ and $\ell\in\mathcal B_{i'}$ and every $i'$, that $\vartheta_T\to0$ and $T^{1/2}\vartheta_T\to\infty$, and that $\+\Xi_i^*$ is nonsingular. Then, as $T\to\infty$, $\widehat{\+\beta}_i\pto\+\beta_i+(\+\Xi_i^*)^{-1}\+\mu_i$.
\end{proposition}

Since $\+\Xi_i^*-\+\Xi_i$ and $\+\mu_i$ are of the order of the violated covariances, the bias is approximately $\+\Xi_i^{-1}(-\+\Sigma_{v\mathcal A,i}\+\pi_i-\+\Lambda_i\+\Sigma_{\mathcal B\varepsilon,i})=\+\Xi_i^{-1}\mathbb E(\*g_{i,t}\eta_{i,t})$ for small violations, and, since a correlated donor enters it with weight $1/|\mathcal A_i|$ or $1/|\mathcal B_i|$ rather than $1/N$, a violation can bias the CG estimator more than CCE. The bias involves only the regressor errors of the target with the proxy group and its outcome error with the instrument group, which are the two covariances that, by Proposition \ref{prop:id}, identification restricts, and since different divisions of the donors generally have different limits when a restriction fails, the restrictions are testable.

To exploit this, let $(\mathcal A_{i,d},\mathcal B_{i,d})$, $d=1,\ldots,D$, be $D\geq2$ divisions of the donors of target $i$, with estimators $\widehat{\+\beta}_{i,d}$ and scores $\+\psi_{i,t,d}$ computed with the same $\widehat m$ and stacked over the divisions in $\widehat{\+\beta}_i^{\mathcal D}$ and $\+\psi_{i,t}^{\mathcal D}$, whose long run covariance matrix $\+\Omega_i^{\mathcal D}$ and its Bartlett estimator $\widehat{\+\Omega}_i^{\mathcal D}$ are defined as in \eqref{eq:Omega} and \eqref{eq:hac}. With the $kD\times k$ matrix $\*E \coloneqq \*1_D\otimes\*I_k$, which stacks $D$ identity matrices, we combine the divisions by minimum distance and compare them through a $J$ statistic of overidentifying restrictions, which take the familiar forms of the minimum distance estimator of \citet{chamberlain1982} and the overidentification test of \citet{hansen1982}, respectively, although their properties here follow from the joint limit of the divisions,
\begin{align}
\widehat{\+\beta}_i^{\mathrm{MD}} &\coloneqq \left\{\*E'(\widehat{\+\Omega}_i^{\mathcal D})^{-1}\*E\right\}^{-1}\*E'(\widehat{\+\Omega}_i^{\mathcal D})^{-1}\widehat{\+\beta}_i^{\mathcal D},\label{eq:md}\\
\mathcal J_i &\coloneqq T(\widehat{\+\beta}_i^{\mathcal D}-\*E\widehat{\+\beta}_i^{\mathrm{MD}})'(\widehat{\+\Omega}_i^{\mathcal D})^{-1}(\widehat{\+\beta}_i^{\mathcal D}-\*E\widehat{\+\beta}_i^{\mathrm{MD}}),\label{eq:splitstat}
\end{align}
which, since all divisions estimate the same slope when the exclusions hold, leads us to the following corollary.

\needspace{6.6\baselineskip}
\begin{corollary}\label{cor:split}
\leavevmode
\begin{enumerate}[label=(\alph*),leftmargin=*,itemsep=2pt]
\item If the conditions of Proposition \ref{prop:hac} hold for every division, and $\+\Omega_i^{\mathcal D}$ is positive definite, then, as $T\to\infty$, $\sqrt T(\widehat{\+\beta}_i^{\mathrm{MD}}-\+\beta_i)\dto\mathcal N(\*0,\{\*E'(\+\Omega_i^{\mathcal D})^{-1}\*E\}^{-1})$, whose covariance matrix is no larger than that of any $\widehat{\+\beta}_{i,d}$, and $\mathcal J_i\dto\chi^2_{k(D-1)}$.
\item If the $\widehat{\+\beta}_{i,d}$ converge in probability to limits that are not all equal, as in Proposition \ref{prop:misspec}, and $\widehat{\+\Omega}_i^{\mathcal D}$ is nonsingular w.p.a.1 with a largest eigenvalue that is $o_p(T)$, then, as $T\to\infty$, $\mathcal J_i\pto\infty$.
\end{enumerate}
\end{corollary}

By part (a) of Corollary \ref{cor:split}, combining divisions can only add precision, and the natural candidates are the two orientations $(\mathcal A_i,\mathcal B_i)$ and $(\mathcal B_i,\mathcal A_i)$ of a division. The second orientation interchanges the roles of the two groups, and it therefore requires the regressor errors of the target to be uncorrelated with $\mathcal B_i$ and its outcome error with $\mathcal A_i$, which Assumption \ref{ass:clusters} does not ask for, so that the two orientations can be combined only when all five restrictions hold, as they do when the three blocks are uncorrelated. By part (b), the divisions can also be compared, and for $D=2$ the statistic reduces to a comparison of two estimators in the spirit of \citet{hausman1978},
\[
\mathcal J_i=T(\widehat{\+\beta}_{i,1}-\widehat{\+\beta}_{i,2})'\widehat{\+\Omega}_{\mathrm{H},i}^{-1}(\widehat{\+\beta}_{i,1}-\widehat{\+\beta}_{i,2}),
\]
with $\widehat{\+\Omega}_{\mathrm{H},i}$ the Bartlett estimator computed from the difference of the two feasible scores, so that $\mathcal J_i\dto\chi^2_k$ when both divisions satisfy the exclusions and $\mathcal J_i\pto\infty$ when their limits differ, where the eigenvalue condition in part (b) holds, for example, when the sample second moments of the feasible scores are bounded in probability, since $b_T=o(T^{1/3})$, and since its variance is that of the difference of the two scores, the test does not require either estimator to be efficient.

To see what the test can detect, note that, by Proposition \ref{prop:misspec}, a violated restriction shifts each estimator by $(\+\Xi_i^*)^{-1}\+\mu_i$, which depends on the whole division, through the donor group in which the offending donor sits, the sizes of the groups and the loadings of their averages, so that the test is consistent when these shifts differ across the divisions, whereas a violation that shifts them all equally leaves no difference to detect. When the two divisions are the two orientations of one division, a rejection means that at least one of them is invalid, which leaves open that the other is valid, and the orientation to keep is then the one that the reasoning of Remark \ref{rem:choice_groups} supports. More generally, the divisions worth comparing are those that differ in the units whose independence is in doubt, as when one keeps two related units in the same donor group and the other separates them, and since such doubts come from economic reasoning about the units, the divisions should be few and fixed in advance, as choosing them after seeing the data creates a pretest problem that the theory does not cover. The comparison is also uninformative when there are no factors, since every division then gives least squares and $\+\Omega_i^{\mathcal D}$ is singular.

\section{Monte Carlo study}\label{sec:mc}

The theory of the previous sections makes a sharp prediction, namely that, with $N$ fixed, the confidence intervals of CCE and principal components shrink around the wrong value, whereas those of the CG estimator shrink around the slope, and in this section we ask whether this prediction holds in samples of the size used in practice, what the CG estimator gives up in return, and how it fares when the conditions on which it rests, a detectable factor structure and the exclusions, are put under strain.

\subsection{Design}\label{sec:mcdesign}

In all designs, the data are generated from \eqref{eq:y} and \eqref{eq:x} with $k=2$ regressors and, unless stated otherwise, $m=2$ factors, so that the truncation of the inverse is active. The factors are independent AR(1) processes with coefficient $0.5$ and unit variance, the loadings are $\+\Gamma_i=\*I_2$ and $\+\gamma_i=(1,1)'$ and the slopes $\+\beta_i=(1,1)'$, each plus a deviation drawn from $\mathcal U(-0.5,0.5)$, and the error variances are drawn from $\mathcal U(0.5,1.5)$. These parameters are drawn once and held fixed across replications, in keeping with a theory that conditions on the units at hand, and, since the units differ in their loadings and noise, the CCE bias $\+\Delta_i$ of Proposition \ref{prop:cce} is not zero, with an average absolute value of $0.060$, $0.020$, $0.013$ and $0.006$ for $N=6$, 10, 20 and 50. Each idiosyncratic error is its standard deviation times an independent copy of the unit variance process
\begin{equation}\label{eq:mcerror}
u_{i,t} \coloneqq \varpi_1u_{i,t-1}+\left(\frac{1-\varpi_1^2}{1+2\varpi_2^2+\varpi_3^2}\right)^{1/2}\left\{\omega_{i,t}+\varpi_2(\omega_{i-1,t}+\omega_{i+1,t})+\varpi_3\varphi_{c(i),t}\right\},
\end{equation}
where $\omega_{i,t}$ and $\varphi_{c,t}$ are independent standard normal, the units are arranged on a circle, and $c(i)$ is the cluster of unit $i$, with clusters $\{1,2\},\{3,4\},\ldots$ of neighbouring units, and the seven designs, each of which changes one feature of the baseline, are the following.
\begin{enumerate}[label={},leftmargin=1.5em,itemsep=1pt,topsep=4pt]
\item \textbf{DGP 1} (baseline): $\varpi_1=0.5$ and $\varpi_2=\varpi_3=0$, so that the errors of different units are independent.
\item \textbf{DGP 2} (persistence): DGP 1 with $\varpi_1=0.8$.
\item \textbf{DGP 3} (GARCH): DGP 1 with GARCH(1,1) innovations with coefficients $0.05$, $0.1$ and $0.85$.
\item \textbf{DGP 4} (one factor): DGP 1 with $m=1$.
\item \textbf{DGP 5} (clusters): DGP 1 with $\varpi_3=1$, so that the errors are correlated at $0.5$ within clusters.
\item \textbf{DGP 6} (neighbours): DGP 1 with $\varpi_2=0.5$, so that the errors are correlated at $0.67$ between neighbours and at $0.17$ two positions apart.
\item \textbf{DGP 7} (weak factor): DGP 1 with the loadings of all units on the second factor multiplied by $0.3$.
\end{enumerate}
Dependence within clusters respects a partition of the units, as allowed for by Assumption \ref{ass:clusters}, whereas dependence between neighbours does not.

We compare CCE, principal components (PC), which project out the first $\max(\widehat m,1)$ principal components of all observables, the CG estimator with $\vartheta_T=T^{-1/2}\ln T$, the infeasible estimator with known factors (IF) and, as the alternative of Section \ref{sec:cg}, Gaussian quasi maximum likelihood (QML) of the factor model of all units, with the true number of factors and an idiosyncratic covariance matrix that is block diagonal by unit. The CG estimator uses the circle split of Remark \ref{rem:choice_groups} when the errors are independent, and, in DGP 5 and DGP 6, the donor groups that a researcher who knows which units are related would choose, namely the cluster split, which keeps clusters whole and leaves out the partner of the target, and the buffered split, which leaves out the two nearest units on either side of the target, while CG-c denotes the circle split, which ignores the dependence.

We report the bias, measured by the absolute Monte Carlo median of the estimation error, since the CG estimator, like other just identified instrumental variables estimators, need not have finite moments, together with the median absolute error (MAE) and the size of the 5\% test based on Bartlett standard errors with the bandwidth $b_T=\lfloor4(T/100)^{2/9}\rfloor$ of \citet{nw1994}, all averaged over the units and the slopes, but not the size of PC, whose usual standard errors are not valid with $N$ fixed. We use $T\in\{50,100,200,500,1000\}$, with $T=2000$ and 5000 added in DGP 7, $N\in\{6,10,20,50\}$ when the errors are independent and $N\in\{6,10,20\}$ otherwise, and 1000 replications.

\subsection{Results}\label{sec:mcresults}

The baseline in Table \ref{tab:d1} shows the problem that motivates the paper. With $N=6$, the bias of CCE does not shrink as $T$ grows, so that its test rejects the true slope more and more often, in about a third of the replications when $T=1000$, as Corollary \ref{cor:size} predicts and Figure \ref{fig:cce} illustrates, and PC does worse still. The problem fades as $N$ grows, since the bias shrinks roughly like $1/N$, which is why it matters in exactly the small panels that we have in mind. The CG estimator, by contrast, is essentially unbiased, and its test has close to the size of the infeasible test with known factors. What it gives up is some precision, since its proxy and its instrument average over fewer units than CCE, and QML, which is given the true number of factors and the correct pattern of dependence between the units, is somewhat more precise, as we see in Table \ref{tab:qml}, where combining the two orientations of the donor groups as in Corollary \ref{cor:split}, which is allowed here because the errors of the three blocks are uncorrelated, closes most of this gap, although the estimated weights make its test somewhat oversized in short samples. In Table \ref{tab:errors}, the same picture emerges with persistent or conditionally heteroskedastic errors and with a single factor.

The CG estimator does rely on detecting the factors, and in Table \ref{tab:weak} we see what happens when one of them is weak. Until $T$ is large enough for the weak factor to clear the threshold, the CG estimator treats it as noise, so that it is biased and its test rejects too often, whereas, on the same panels and with the true number of factors, it is unbiased and its test has close to the right size once $T$ is moderately large, so that the difficulty lies in selecting the number of factors rather than in the estimator, and a retained or discarded singular value close to the threshold therefore deserves a closer look.

\begin{figure}[!t]
\centering
\includegraphics[width=0.92\textwidth]{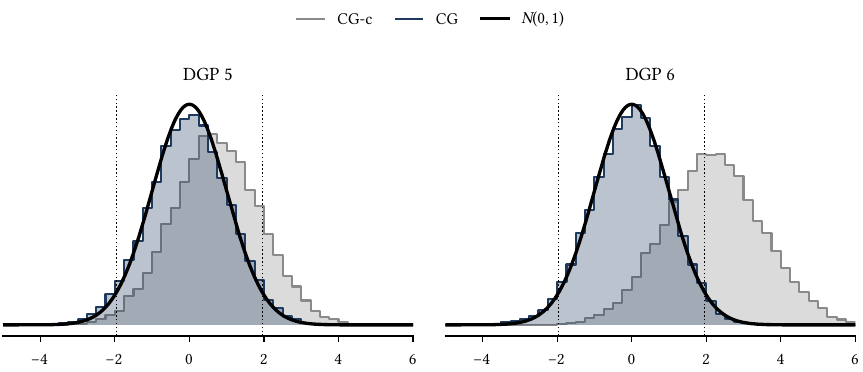}
\caption{$t$ statistics under dependence. $s_{i,q}\tau_{i,q}$ for the CG estimator with donor groups that respect the dependence (CG) and with the circle split (CG-c), pooled over the units and the slopes, for $N=10$ and $T=1000$, where $s_{i,q}$ is the sign of the Monte Carlo mean of the CG-c estimation error, so that a bias of either sign appears as a shift to the right. The dotted lines are at $\pm1.96$. The results are based on 1000 replications.}
\label{fig:tstats}
\end{figure}

The more demanding test comes when the errors of different units are dependent, and in Table \ref{tab:dep} and Figure \ref{fig:tstats} we see that what matters is not the dependence itself but whether the donor groups respect it. When they do, the CG estimator behaves as in the baseline, whereas when they do not, it is biased however long the sample, and it can then be biased more than CCE, since a correlated donor enters its smaller averages with a larger weight, which is the mechanism behind Proposition \ref{prop:misspec}. QML is biased in the same way when its blocks are misspecified, as we see in Table \ref{tab:qml}, and recovers when they follow the clusters, so that, in these designs, it needs to know more about the dependence between the units than the CG estimator.

\begin{figure}[!t]
\centering
\includegraphics[width=\textwidth]{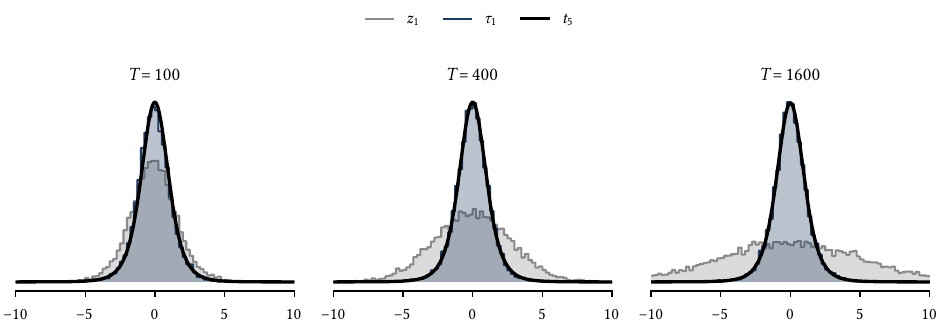}
\caption{Tests of the mean slope under random slopes for $N=6$. The statistic $\tau_1$ in \eqref{eq:tstat}, computed from the CG estimates, and the conventional statistic $z_1$ in \eqref{eq:zstat}, together with the $t_{N-1}$ density. The design is that of Table \ref{tab:random}, with $T=100$, 400 and 1600. The results are based on 10,000 replications.}
\label{fig:random}
\end{figure}

Since the errors cannot be observed, the remaining question is whether a poor choice of donor groups can be detected, and in Table \ref{tab:split} we see that the test of the exclusions is close to its nominal size and gains power as $T$ grows, with the least power where a poor choice matters least. The tests that concern the panel as a whole behave as the theory suggests, as the test of slope homogeneity with the $F$ refinement comes close to its nominal size in Table \ref{tab:homog} once $T$ is large relative to the number of restrictions, whereas its $\chi^2$ version rejects far too often, and, when the slopes are random, the test of the mean slope based on $\tau_1$ keeps its size even with $N=6$, whereas the conventional test rejects the true mean slope more and more often as $T$ grows, as we see in Table \ref{tab:random} and Figure \ref{fig:random}. Taken together, the simulations suggest how to use the CG estimator, which is how we proceed in the applications, namely by choosing the donor groups on economic grounds and checking this choice with the test of the exclusions and the singular values behind $\widehat m$.

{\centering\sc Insert Tables \ref{tab:d1}--\ref{tab:split} about here\par}

\section{Applications}\label{sec:apps}

The panels that motivate this paper are common in finance, where a handful of firms, markets or currencies is observed daily or weekly over decades, and in which many of the factors are observed, such as those in the data library of Kenneth French, which gives us a benchmark on real data that simulations cannot provide. In each application, we first estimate the slopes with the observed factors as controls, then withhold these factors and ask which estimator, using only the data on the units themselves, recovers the benchmark. The two applications differ in how strongly the units are linked, as in the first only one pair of units is linked, whereas in the second seven of the 15 units share a currency, which is where the noise of a target enters a proxy built from all units with the largest weight.

To make this comparison precise, we write both applications in the form
\begin{equation}\label{eq:emp}
\begin{aligned}
y_{i,t} &= \mu_i + \beta_i x_{i,t} + \+\delta_i'\*h_t + \+\gamma_i'\*f_t + \varepsilon_{i,t},\\
x_{i,t} &= a_i + \*c_i'\*h_t + \+\Gamma_i'\*f_t + v_{i,t},
\end{aligned}
\end{equation}
where $\*h_t$ contains observed controls that are kept throughout and $\*f_t$ the observed factors that are withheld. The reference estimates $\widehat\beta_i^{\mathrm{ref}}$ are obtained by least squares with both $\*h_t$ and $\*f_t$ as controls, and we then estimate $\beta_i$ with $\*h_t$ alone as controls by least squares, CCE, principal components (PC), which projects out the first $\max(\widehat m,1)$ principal components of the observables of all units, and the CG estimator, after partialling out the intercepts and the kept controls and rescaling the returns by scales that are common to all units, so that the singular values do not depend on the units of measurement. Since all estimators use the same data, we judge their distance from the reference by
\begin{equation}\label{eq:diffstat}
\tau_i^{\mathrm{ref}} \coloneqq \frac{\widehat\beta_i-\widehat\beta_i^{\mathrm{ref}}}{\widehat\varsigma_i^{\mathrm{ref}}},
\end{equation}
where, in the spirit of \citet{hausman1978}, the standard error $\widehat\varsigma_i^{\mathrm{ref}}$ of the difference comes from the Bartlett estimator applied to the difference of the two scores, or, for PC, whose estimated weights change its limiting distribution, from the moving block bootstrap of \citet{kunsch1989}. For the CG estimator, $\tau_i^{\mathrm{ref}}$ is asymptotically standard normal when the exclusions hold, so that it tests equality with the reference, whereas for the other estimators, which converge to the slope plus a bias, it diverges, and we therefore speak of a large standardized gap when $|\tau_i^{\mathrm{ref}}|>1.96$, reserving rejections for the CG estimator. In both applications, $\beta_i$ measures comovement net of the factors, as in the reference regression, and we argue the exclusions on economic grounds and test them.

\subsection{Foreign firms and their U.S.\ peers}\label{sec:emp}

Separating linkages between markets from common shocks is a long standing question in international finance. \citet{heston1994} and \citet{gk1998} ask whether the comovement of national stock markets reflects country or industry effects, \citet{ks1996} why the Japanese and U.S.\ markets move together, and \citet{fr2002} show that much of what looks like contagion is interdependence once the higher volatility of markets in crisis is accounted for. We ask the same question at the level of individual firms, for six pairs of a foreign firm whose shares trade in New York and a U.S.\ peer in the same industry, namely Toyota and Ford, Novartis and Merck, SAP and Oracle, BHP and Freeport-McMoRan, BP and Chevron, and Royal Bank of Canada and JPMorgan Chase. The pairs are of interest in their own right, so that $N=6$ is fixed, while $T$ is large with daily data.

In \eqref{eq:emp}, $y_{i,t}$ is the daily excess return of foreign firm $i$ and $x_{i,t}$ that of its peer, both in percent,\footnote{In both applications, we take the prices of the stocks and funds, adjusted for dividends and splits, from Yahoo Finance, the factors and the risk free rate from the data library of Kenneth French, and the exchange rates from the Federal Reserve Economic Data of the Federal Reserve Bank of St.\ Louis, all downloaded on 9 December 2026.} $\*f_t$ is the market excess return, and $\*h_t$ contains eleven further controls, the size, value, profitability and investment factors of \citet{ff2015}, the momentum factor of \citet{carhart1997} and the daily log changes of six major currencies against the U.S.\ dollar, for the 6171 trading days between 2 January 2001 and 31 December 2025 that we describe in Appendix~\ref{app:data}. The slope $\beta_i$ measures how much the return of firm $i$ moves with that of its peer once the market and the other factors are held fixed, and since the market moves both returns, a regression that omits it attributes part of the common market movement to the peer. The reference is the right benchmark only if no common factor remains once the market is controlled for, and two checks support this, as the rank selection rule finds no factor with the market among the controls and one without it, and the eigenvalue ratio of \citet{ah2013} gives no indication of a remaining factor in the residuals of the reference regressions.

\begin{figure}[!t]
\centering
\includegraphics{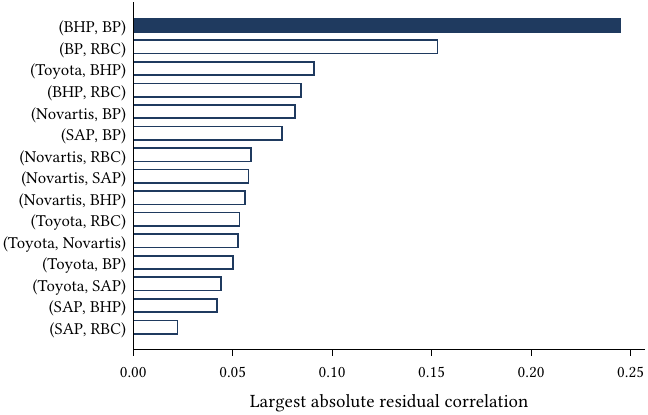}
\caption{Residual dependence between the firms. For each pair of firms, we plot the largest absolute correlation between the residuals of the target or peer return of one firm and those of the other, from least squares with all twelve observed controls, with the pair that is kept together in the donor groups filled.}
\label{fig:empdep}
\end{figure}

The donor groups follow from what we know about the firms, which come from six different industries, cars, pharmaceuticals, software, mining, oil and banking. All of them respond to market wide shocks, but firm specific news, such as a product recall at Toyota or a drug approval at Novartis, is unlikely to move the returns of firms in other industries, and the one exception is easy to anticipate, as BHP and BP are both natural resource firms whose returns respond to commodity prices. We therefore keep BHP and BP together, in one donor group of every other target and in neither donor group of each other, and divide the remaining four firms on a circle, so that, for Toyota, the proxy group consists of Novartis and SAP and the instrument group of BHP, BP and Royal Bank of Canada. Since the market is observed here, this reasoning can be checked, and in Figure \ref{fig:empdep} we see that the pair that we singled out has by far the largest residual correlation, while the test of Section~\ref{sec:splittest} points the same way, as, compared with the circle split, which separates BHP and BP, our donor groups give significantly different estimates for exactly the three firms whose donors change.

In Table \ref{tab:emp}, the reference slopes are modest, except for BP, whose return moves closely with that of Chevron even after the market is accounted for, as one would expect of two oil majors exposed to the same oil price. Without the market, least squares overstates every slope, and CCE removes much of this bias but not all of it, with a large standardized gap for all six firms, while PC does worse, even though its first component tracks the withheld market closely, since, like the averages, it carries the noise of every firm, the target included. The CG estimates, in contrast, are close to the reference for all six firms, with a mean absolute gap of $0.011$ against $0.060$ for CCE and a single rejection, so that, without access to the market factor, the CG estimator reaches the same conclusions about the six pairs as the regressions that control for it, and its intervals, although wider than those of CCE, are centred where they should be.

\begin{figure}[!t]
\centering
\includegraphics{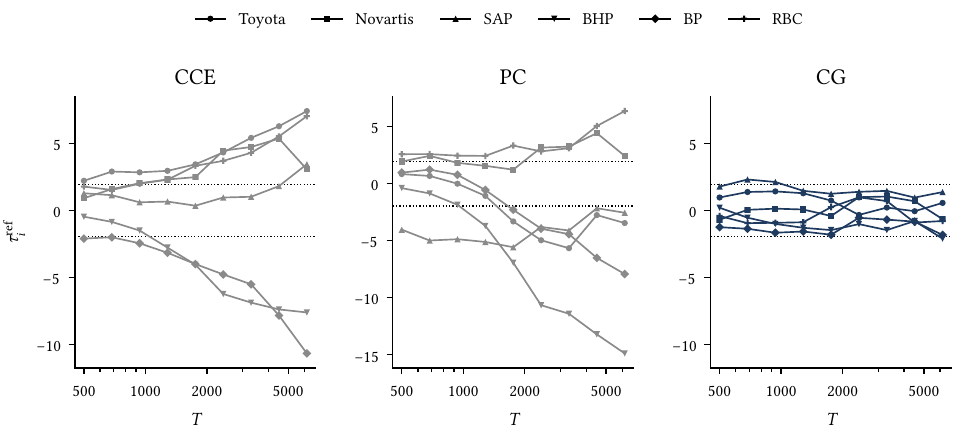}
\caption{Difference statistics as the sample grows. $\tau_i^{\mathrm{ref}}$ in \eqref{eq:diffstat} for the six firms, computed from the first $T$ trading days of the sample, for CCE, PC and the CG estimator, with the market withheld. CCE and the CG estimator share the vertical axis, and PC, whose statistics are larger, has its own. The dotted lines are at $\pm1.96$, and the horizontal axes are logarithmic.}
\label{fig:empexp}
\end{figure}

In a short sample, the bias of CCE is hard to detect, and in Figure \ref{fig:empexp} we see how it emerges as the sample grows, as, with two years of data, the CCE statistics give little reason for concern, but they move away from zero as $T$ grows, and the PC statistics do the same, whereas the CG statistics stay close to zero, with a single one outside the cutoffs in the full sample. A less obvious consequence appears when we include the market among the controls, so that there is no factor left to remove, as we do in the last three columns of Table \ref{tab:emp}, since the CG estimator recognises this, selects $\widehat m=0$ and coincides with the reference, whereas CCE still projects out averages that contain the noise of the target and moves away from the reference for all six firms, so that, with $N$ fixed, adding proxies for the factors to a regression biases the slopes even when there is nothing to remove.

What would have happened had we ignored the link between BHP and BP? With the circle split, which makes each of them a donor of the other, equality with the reference is rejected for the three firms whose donor groups are affected, and, more generally, the CG estimator departs from the reference far more often when the donors are assigned in a way that separates BHP and BP than when they are kept together. The conclusions also survive when we repeat the comparison in five subperiods of five years, each with its own reference, as we do in Table \ref{tab:periods}, where the CG estimator is closest to the reference in four of the five and no closer than CCE in 2016--2020, when the residuals of Royal Bank of Canada become correlated with those of the natural resource firms, which is plausible for a bank in a commodity dependent economy during the oil price collapses of that period.

\begin{center}
{\sc Insert Tables \ref{tab:emp} and \ref{tab:periods} about here}
\end{center}

\subsection{The currency exposure of national stock markets}\label{sec:emp2}

Following \citet{ad1984}, the exposure of an asset to a currency is the slope of its dollar return on the exchange rate. Exposure is central to international portfolio choice and to corporate hedging, yet, as \citet{jorion1990} and \citet{dt2006} document, it has proved hard to measure, and one difficulty is that exchange rates have a large common component, as \citet{lrv2011} identify a dollar factor and a carry factor in currency returns, which \citet{verdelhan2018} shows account for a large share of the variation in bilateral exchange rates. A regression of a country's stock returns on its exchange rate therefore mixes the response to the country's own currency with the response to global shocks that move the dollar and stock markets together, and with the portfolio flows through which, in the model of \citet{hr2006}, equity returns and exchange rates are jointly determined. The natural remedy is to control for a dollar factor built as an average over the same countries, but with few countries this is essentially CCE, with the target in its own average, and since many of the currencies of interest move together, or are the same, this is where we should expect the fixed $N$ bias to be largest.

We use the U.S.\ listed iShares MSCI country funds for Japan, Australia, Canada, Mexico, Brazil, the United Kingdom, Switzerland, Sweden, Germany, France, Italy, Spain, the Netherlands, Belgium and Austria, which cover the major developed markets with floating currencies and the two largest Latin American markets, so that $N=15$ is again fixed. In \eqref{eq:emp}, $y_{i,t}$ is the weekly excess return of the fund for country $i$ in dollars and $x_{i,t}$ the appreciation of its currency against the dollar, both in percent, $\*h_t$ contains the U.S.\ market, size and value factors of \citet{ff1993}, and $\*f_t$ the corresponding developed market factors of \citet{ff2012}, for the 1340 weeks between January 2001 and August 2026 that we describe in Appendix~\ref{app:data}. Since the dollar return of a fund is approximately its local return plus $x_{i,t}$, an exposure of one means that local prices do not react to the currency, and an exposure below one that they fall when the currency appreciates, as one would expect for markets dominated by exporters, and since the developed market factors are themselves dollar returns, the exposures are measured net of the dollar component of global equity returns. Since, with one regressor, the two averages can span at most two factors, the comparison with a reference that controls for three developed market factors presumes that these act on the exposures through fewer, and two checks support this, as the rank selection rule finds one factor with the developed factors withheld and none with them included, and restoring the developed factors one at a time shows that the developed market factor does nearly all the work, which matches the single factor that the CG estimator retains, and although the developed market factors include 13 of our targets, each enters them with its small weight in the developed market rather than with the weight of $1/16$ that CCE gives it, so that we expect the resulting bias in the reference to be small.

We choose the donor groups by currency area, since, beyond their common movement against the dollar, the European currencies move together, trivially so for the seven members of the euro area and closely so for the pound, the Swiss franc and the Swedish krona, the currencies of Australia, Canada, Mexico and Brazil are all tied to commodity prices and to the risk appetite of international investors, and the yen forms a third group. We keep each of these three blocks whole and let the two blocks other than its own serve as the donor groups of a target. The fund for Hong Kong is not used, because its currency is pegged to the dollar, while the fund for Singapore, whose exchange rate is managed, is added to the Asian block as a donor but not used as a target, since a donor only needs to load on the factors, whereas a target needs idiosyncratic variation in its own exchange rate.

\begin{figure}[!t]
\centering
\includegraphics{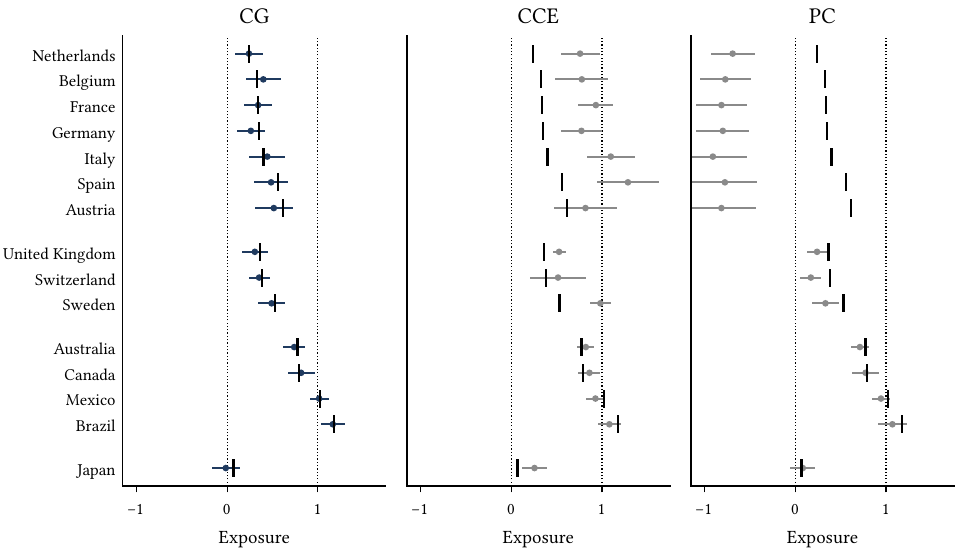}
\caption{Currency exposure of national stock markets. CG estimates (left), CCE estimates (middle) and PC estimates (right), each with its 95\% confidence interval, with the developed market factors withheld. The black ticks are the reference estimates. The countries are grouped by region, the euro area, the other European countries, the commodity exporting and emerging markets, and Japan, and ordered by the reference estimate within each region. The dotted lines mark exposures of zero and one, and at an exposure of one local prices do not react to the currency.}
\label{fig:etf}
\end{figure}

The reference exposures in Table \ref{tab:etf} and Figure \ref{fig:etf} are economically coherent, as Japan has an exposure close to zero, so that a dollar investor in Japanese stocks is almost fully insulated from the yen, which is consistent with a market dominated by exporters whose earnings in yen fall when the yen strengthens, the European markets have exposures between $0.24$ and $0.62$, so that local prices absorb part of a currency appreciation, and in the commodity exporting and emerging markets stock prices and currencies largely move together, with exposures between $0.77$ and $1.18$.

Without the developed factors, least squares overstates every exposure, and CCE, as anticipated, does worse still, with euro area exposures between $0.76$ and $1.29$ against reference values between $0.24$ and $0.62$. The reason is visible in the construction, since seven of the 16 regressors in the average are the same exchange rate, so that the noise of a euro area target enters its own average with a weight of $7/16$ rather than $1/16$, and even the most favourable version of CCE, which leaves the whole block of the target out of the average, stays five times further from the reference than the CG estimator and still makes the euro area markets look more exposed than their European neighbours. PC is affected even more, as its first component closely tracks the euro exchange rate, so that projecting it out removes most of the regressor of seven of the targets and leaves negative euro area exposures. The CG estimator, on the other hand, whose donor groups exclude the target's own currency area, is close to the reference for all 15 countries, with a mean absolute gap of $0.045$ against $0.324$ for CCE and no rejection, and, as we see in Figure \ref{fig:etf}, it reproduces the pattern of exposures described above without the developed market factors.

These differences lead to different economic conclusions, as we see when we compare the mean exposure of the seven euro area markets with that of the other three European markets, which bears on how the euro changed currency exposures, a question studied by \citet{bk2006}. With the reference estimates and with the CG estimator, the two means are essentially equal, whereas with CCE they are $0.92$ and $0.68$, with a standardized difference of $3.1$, so that a researcher using CCE would conclude, wrongly, that the euro area markets are markedly more exposed than their European neighbours. Since $N$ is fixed, the panel tests of Section~\ref{sec:random} apply as well, and they add two findings, namely that equal exposure across the seven euro area markets is rejected, so that sharing a currency does not by itself make markets equally exposed, and that the mean exposure of the 15 markets is $0.50$, well below one, so that local prices on average absorb about half of a currency appreciation.

These conclusions do not depend on how the weeks are defined or on any single target, as, with weeks ending on any weekday, or with one target left out at a time, the mean absolute gap of the CG estimator stays below $0.08$ and that of CCE above $0.29$. The donor groups matter here as they did for the firms, as separating the euro area from the other European countries, which places closely related currencies in different donor groups, raises the mean absolute gap of the CG estimator to $0.595$, the counterpart of separating BHP and BP, so that in both applications the CG estimator performs well when the donor groups respect the economic links between the units and poorly when they do not, which is what the theory and the simulations lead us to expect.

\begin{center}
{\sc Insert Table \ref{tab:etf} about here}
\end{center}

\section{Conclusion}\label{sec:concl}

With a fixed number of units, the factors of a panel with interactive effects cannot in general be estimated consistently, but the slopes can still be learnt, and in this paper we show that two groups of other units whose errors are uncorrelated with each other, one with the regressor errors of the unit and the other with its outcome error, suffice under a rank condition on observable moments, and that, when the errors of the units are uncorrelated, nothing less among such restrictions does. Estimators that proxy the factors by averages of all units, CCE and principal components among them, do not use this information and are in general inconsistent even when the errors of all units are independent, whereas the cross group estimator uses it and comes with a theory of inference that covers units that share donors, slope homogeneity, random slopes and the restrictions themselves. Like any instrumental variables method, it asks the researcher to choose the donor groups on economic grounds, but this choice can be checked, and in our applications the estimator recovers the conclusions of regressions on observed factors when the donor groups respect the economic links between the units. A selection of the number of factors that adapts to weak factors and identification from the dynamics of the data are natural next steps.

\section*{Declaration of generative AI and AI-assisted technologies}

During the preparation of this work, the author used Claude (Anthropic) to edit the language of the manuscript, to check derivations and to write and verify the code for the simulations and applications. After using this tool, the author reviewed and edited the content as needed and takes full responsibility for the content of the published article.

\bibliographystyle{abbrvnat}
\setlength{\bibsep}{2pt plus 1pt}

\clearpage
\begin{table}[p]
\spacingset{1}\centering\footnotesize\setlength{\tabcolsep}{3pt}
\caption{Bias, MAE and size with independent errors (DGP 1).}\label{tab:d1}
\begin{tabular*}{\textwidth}{@{\extracolsep{\fill}}@{}rr@{\hspace{8pt}}cccc@{\hspace{8pt}}cccc@{\hspace{8pt}}ccc@{\hspace{8pt}}c@{}}
\toprule
 & & \multicolumn{4}{c}{Bias} & \multicolumn{4}{c}{MAE} & \multicolumn{3}{c}{Size} & \\
\cmidrule(lr){3-6}\cmidrule(lr){7-10}\cmidrule(lr){11-13}
$N$ & $T$ & CCE & PC & CG & IF & CCE & PC & CG & IF & CCE & CG & IF & $\widehat m=m$ \\
\midrule
6 & 50 & 0.063 & 0.143 & 0.011 & 0.005 & 0.141 & 0.194 & 0.202 & 0.130 & 0.167 & 0.106 & 0.149 & 0.952 \\
 & 100 & 0.060 & 0.141 & 0.006 & 0.004 & 0.105 & 0.170 & 0.140 & 0.090 & 0.146 & 0.084 & 0.106 & 1.000 \\
 & 200 & 0.060 & 0.135 & 0.005 & 0.003 & 0.083 & 0.153 & 0.097 & 0.065 & 0.158 & 0.073 & 0.086 & 1.000 \\
 & 500 & 0.060 & 0.131 & 0.003 & 0.003 & 0.067 & 0.141 & 0.061 & 0.040 & 0.228 & 0.067 & 0.072 & 1.000 \\
 & 1000 & 0.061 & 0.130 & 0.001 & 0.001 & 0.063 & 0.136 & 0.044 & 0.029 & 0.354 & 0.065 & 0.064 & 1.000 \\
\addlinespace
10 & 50 & 0.021 & 0.067 & 0.009 & 0.008 & 0.138 & 0.154 & 0.169 & 0.136 & 0.151 & 0.133 & 0.146 & 0.969 \\
 & 100 & 0.020 & 0.064 & 0.005 & 0.004 & 0.097 & 0.116 & 0.116 & 0.096 & 0.117 & 0.100 & 0.109 & 1.000 \\
 & 200 & 0.020 & 0.064 & 0.003 & 0.003 & 0.068 & 0.094 & 0.080 & 0.067 & 0.094 & 0.081 & 0.084 & 1.000 \\
 & 500 & 0.019 & 0.063 & 0.002 & 0.002 & 0.046 & 0.078 & 0.052 & 0.042 & 0.093 & 0.071 & 0.072 & 1.000 \\
 & 1000 & 0.020 & 0.062 & 0.002 & 0.001 & 0.035 & 0.071 & 0.036 & 0.030 & 0.104 & 0.063 & 0.063 & 1.000 \\
\addlinespace
20 & 50 & 0.014 & 0.030 & 0.019 & 0.007 & 0.135 & 0.135 & 0.144 & 0.135 & 0.154 & 0.145 & 0.146 & 0.689 \\
 & 100 & 0.013 & 0.033 & 0.006 & 0.004 & 0.095 & 0.100 & 0.104 & 0.095 & 0.113 & 0.106 & 0.106 & 0.952 \\
 & 200 & 0.012 & 0.031 & 0.003 & 0.003 & 0.068 & 0.073 & 0.074 & 0.067 & 0.093 & 0.083 & 0.085 & 1.000 \\
 & 500 & 0.013 & 0.032 & 0.002 & 0.002 & 0.043 & 0.052 & 0.046 & 0.042 & 0.079 & 0.069 & 0.070 & 1.000 \\
 & 1000 & 0.013 & 0.031 & 0.002 & 0.002 & 0.031 & 0.043 & 0.033 & 0.029 & 0.081 & 0.063 & 0.064 & 1.000 \\
\addlinespace
50 & 50 & 0.009 & 0.013 & 0.006 & 0.006 & 0.128 & 0.127 & 0.133 & 0.127 & 0.150 & 0.142 & 0.144 & 0.990 \\
 & 100 & 0.007 & 0.011 & 0.004 & 0.004 & 0.089 & 0.090 & 0.093 & 0.089 & 0.111 & 0.106 & 0.107 & 1.000 \\
 & 200 & 0.006 & 0.010 & 0.003 & 0.003 & 0.063 & 0.064 & 0.066 & 0.063 & 0.088 & 0.085 & 0.085 & 1.000 \\
 & 500 & 0.006 & 0.011 & 0.002 & 0.002 & 0.040 & 0.041 & 0.041 & 0.039 & 0.075 & 0.072 & 0.072 & 1.000 \\
 & 1000 & 0.006 & 0.011 & 0.001 & 0.001 & 0.029 & 0.030 & 0.029 & 0.028 & 0.069 & 0.065 & 0.065 & 1.000 \\
\bottomrule
\end{tabular*}
\par\smallskip
\parbox{\linewidth}{\footnotesize\emph{Notes:} We report the bias, measured by the absolute value of the Monte Carlo median of $\widehat\beta_{i,q}-\beta_{i,q}$, the median absolute error (MAE), the size of the 5\% test based on $\tau_{i,q}$ and the frequency with which the number of factors is selected correctly ($\widehat m=m$), with the first three averaged over the $N$ units and the $k=2$ slopes. PC projects out the first $\max(\widehat m,1)$ principal components of the observables of all units, and we do not report its size, since its usual standard errors treat the components as known. The CG estimator uses the circle split, and IF is the infeasible estimator with known factors. The results are based on 1000 replications.}
\end{table}
\begin{table}[p]
\spacingset{1}\centering\small
\caption{Size under persistence, conditional heteroskedasticity and one factor (DGPs 2 to 4).}\label{tab:errors}
\begin{tabular*}{\textwidth}{@{\extracolsep{\fill}}@{}rr@{\hspace{14pt}}ccc@{\hspace{14pt}}ccc@{\hspace{14pt}}ccc@{}}
\toprule
 & & \multicolumn{3}{c}{DGP~2 (persistence)} & \multicolumn{3}{c}{DGP~3 (GARCH)} & \multicolumn{3}{c}{DGP~4 (one factor)} \\
\cmidrule(lr){3-5}\cmidrule(lr){6-8}\cmidrule(lr){9-11}
$N$ & $T$ & CCE & CG & IF & CCE & CG & IF & CCE & CG & IF \\
\midrule
6 & 50 & 0.298 & 0.196 & 0.285 & 0.175 & 0.103 & 0.141 & 0.160 & 0.121 & 0.135 \\
 & 100 & 0.237 & 0.154 & 0.210 & 0.156 & 0.086 & 0.111 & 0.127 & 0.101 & 0.107 \\
 & 200 & 0.206 & 0.138 & 0.173 & 0.169 & 0.077 & 0.083 & 0.109 & 0.083 & 0.088 \\
 & 500 & 0.216 & 0.118 & 0.131 & 0.239 & 0.068 & 0.071 & 0.125 & 0.068 & 0.070 \\
 & 1000 & 0.258 & 0.107 & 0.114 & 0.356 & 0.064 & 0.070 & 0.161 & 0.063 & 0.064 \\
\addlinespace
10 & 50 & 0.289 & 0.231 & 0.276 & 0.156 & 0.128 & 0.141 & 0.160 & 0.132 & 0.142 \\
 & 100 & 0.216 & 0.183 & 0.201 & 0.122 & 0.099 & 0.112 & 0.118 & 0.097 & 0.101 \\
 & 200 & 0.177 & 0.156 & 0.169 & 0.099 & 0.086 & 0.088 & 0.103 & 0.084 & 0.086 \\
 & 500 & 0.147 & 0.127 & 0.133 & 0.095 & 0.070 & 0.071 & 0.109 & 0.070 & 0.068 \\
 & 1000 & 0.135 & 0.109 & 0.115 & 0.111 & 0.066 & 0.067 & 0.139 & 0.065 & 0.064 \\
\addlinespace
20 & 50 & 0.282 & 0.259 & 0.275 & 0.153 & 0.146 & 0.143 & 0.151 & 0.135 & 0.137 \\
 & 100 & 0.211 & 0.196 & 0.205 & 0.112 & 0.106 & 0.107 & 0.111 & 0.103 & 0.103 \\
 & 200 & 0.175 & 0.163 & 0.168 & 0.091 & 0.082 & 0.088 & 0.089 & 0.082 & 0.081 \\
 & 500 & 0.139 & 0.129 & 0.130 & 0.082 & 0.071 & 0.072 & 0.079 & 0.070 & 0.072 \\
 & 1000 & 0.119 & 0.109 & 0.111 & 0.085 & 0.065 & 0.066 & 0.076 & 0.065 & 0.065 \\
\addlinespace
50 & 50 & 0.282 & 0.268 & 0.273 & 0.150 & 0.142 & 0.144 & 0.152 & 0.139 & 0.139 \\
 & 100 & 0.216 & 0.204 & 0.208 & 0.114 & 0.109 & 0.109 & 0.111 & 0.104 & 0.104 \\
 & 200 & 0.172 & 0.166 & 0.168 & 0.090 & 0.087 & 0.087 & 0.086 & 0.083 & 0.083 \\
 & 500 & 0.134 & 0.131 & 0.131 & 0.074 & 0.072 & 0.072 & 0.071 & 0.069 & 0.069 \\
 & 1000 & 0.114 & 0.110 & 0.111 & 0.068 & 0.064 & 0.065 & 0.067 & 0.066 & 0.065 \\
\bottomrule
\end{tabular*}
\par\smallskip
\parbox{\linewidth}{\footnotesize\emph{Notes:} We report the size of the 5\% test, defined as in Table \ref{tab:d1}, which is why PC is not shown, and the CG estimator uses the circle split. The number of factors is selected correctly in at least 67.8\% of the replications when $T=50$, with the lowest values for $N=20$, and in at least 94.9\% from $T=100$ on. The results are based on 1000 replications.}
\end{table}

\begin{table}[p]
\spacingset{1}\centering\small
\caption{A weak factor (DGP 7).}\label{tab:weak}
\begin{tabular*}{\textwidth}{@{\extracolsep{\fill}}@{}rr@{\hspace{10pt}}cccc@{\hspace{10pt}}cccc@{\hspace{10pt}}c@{}}
\toprule
 & & \multicolumn{4}{c}{Bias} & \multicolumn{4}{c}{Size} & \\
\cmidrule(lr){3-6}\cmidrule(lr){7-10}
$N$ & $T$ & CCE & PC & CG & \makecell{CG\\($m$ known)} & CCE & CG & \makecell{CG\\($m$ known)} & IF & $\widehat m=m$ \\
\midrule
6 & 50 & 0.065 & 0.087 & 0.029 & 0.016 & 0.177 & 0.130 & 0.080 & 0.149 & 0.000 \\
 & 100 & 0.063 & 0.089 & 0.029 & 0.012 & 0.151 & 0.099 & 0.059 & 0.107 & 0.000 \\
 & 200 & 0.063 & 0.089 & 0.031 & 0.009 & 0.157 & 0.089 & 0.053 & 0.085 & 0.000 \\
 & 500 & 0.063 & 0.088 & 0.028 & 0.003 & 0.238 & 0.094 & 0.054 & 0.067 & 0.000 \\
 & 1000 & 0.062 & 0.087 & 0.027 & 0.001 & 0.363 & 0.110 & 0.057 & 0.066 & 0.001 \\
 & 2000 & 0.062 & 0.091 & 0.024 & 0.001 & 0.544 & 0.142 & 0.057 & 0.063 & 0.163 \\
 & 5000 & 0.062 & 0.326 & 0.001 & 0.001 & 0.781 & 0.055 & 0.055 & 0.057 & 1.000 \\
\addlinespace
10 & 50 & 0.021 & 0.048 & 0.040 & 0.009 & 0.155 & 0.135 & 0.095 & 0.141 & 0.000 \\
 & 100 & 0.020 & 0.048 & 0.036 & 0.003 & 0.116 & 0.114 & 0.079 & 0.107 & 0.000 \\
 & 200 & 0.020 & 0.049 & 0.038 & 0.003 & 0.098 & 0.111 & 0.071 & 0.085 & 0.000 \\
 & 500 & 0.019 & 0.048 & 0.037 & 0.003 & 0.092 & 0.138 & 0.064 & 0.072 & 0.000 \\
 & 1000 & 0.020 & 0.049 & 0.037 & 0.002 & 0.105 & 0.184 & 0.061 & 0.067 & 0.000 \\
 & 2000 & 0.020 & 0.048 & 0.038 & 0.001 & 0.142 & 0.275 & 0.061 & 0.060 & 0.013 \\
 & 5000 & 0.020 & 0.091 & 0.001 & 0.001 & 0.241 & 0.060 & 0.060 & 0.057 & 1.000 \\
\addlinespace
20 & 50 & 0.014 & 0.027 & 0.018 & 0.009 & 0.150 & 0.136 & 0.114 & 0.144 & 0.000 \\
 & 100 & 0.014 & 0.029 & 0.019 & 0.006 & 0.111 & 0.105 & 0.091 & 0.107 & 0.000 \\
 & 200 & 0.012 & 0.027 & 0.018 & 0.003 & 0.095 & 0.095 & 0.082 & 0.090 & 0.000 \\
 & 500 & 0.012 & 0.027 & 0.018 & 0.003 & 0.079 & 0.088 & 0.068 & 0.070 & 0.000 \\
 & 1000 & 0.012 & 0.028 & 0.019 & 0.001 & 0.082 & 0.098 & 0.063 & 0.065 & 0.000 \\
 & 2000 & 0.012 & 0.028 & 0.019 & 0.001 & 0.092 & 0.126 & 0.060 & 0.060 & 0.000 \\
 & 5000 & 0.012 & 0.027 & 0.017 & 0.001 & 0.139 & 0.193 & 0.059 & 0.058 & 0.137 \\
\addlinespace
50 & 50 & 0.008 & 0.026 & 0.026 & 0.007 & 0.148 & 0.140 & 0.135 & 0.141 & 0.000 \\
 & 100 & 0.007 & 0.026 & 0.025 & 0.004 & 0.111 & 0.114 & 0.105 & 0.108 & 0.000 \\
 & 200 & 0.006 & 0.027 & 0.025 & 0.003 & 0.088 & 0.105 & 0.085 & 0.086 & 0.000 \\
 & 500 & 0.006 & 0.026 & 0.025 & 0.002 & 0.074 & 0.118 & 0.070 & 0.071 & 0.000 \\
 & 1000 & 0.005 & 0.026 & 0.025 & 0.001 & 0.069 & 0.154 & 0.064 & 0.065 & 0.001 \\
 & 2000 & 0.006 & 0.011 & 0.004 & 0.001 & 0.068 & 0.084 & 0.061 & 0.060 & 0.836 \\
 & 5000 & 0.005 & 0.011 & 0.001 & 0.001 & 0.075 & 0.057 & 0.057 & 0.058 & 1.000 \\
\bottomrule
\end{tabular*}
\par\smallskip
\parbox{\linewidth}{\footnotesize\emph{Notes:} DGP~7 is DGP~1 with the loadings of all units on the second factor multiplied by $0.3$, and all entries are defined as in Table \ref{tab:d1}, while CG ($m$ known) is the CG estimator computed from the same panels with the true number of factors instead of $\widehat m$. The results are based on 1000 replications.}
\end{table}
\begin{table}[p]
\spacingset{1}\centering\footnotesize\setlength{\tabcolsep}{3.5pt}
\caption{Dependent errors and the choice of donor groups (DGPs 5 and 6).}\label{tab:dep}
\begin{tabular*}{\textwidth}{@{\extracolsep{\fill}}@{}rr@{\hspace{6pt}}cccc@{\hspace{6pt}}ccc@{\hspace{12pt}}cccc@{\hspace{6pt}}ccc@{}}
\toprule
 & & \multicolumn{7}{c}{DGP~5 (clusters)} & \multicolumn{7}{c}{DGP~6 (neighbours)} \\
\cmidrule(lr){3-9}\cmidrule(lr){10-16}
 & & \multicolumn{4}{c}{Bias} & \multicolumn{3}{c}{Size} & \multicolumn{4}{c}{Bias} & \multicolumn{3}{c}{Size} \\
\cmidrule(lr){3-6}\cmidrule(lr){7-9}\cmidrule(lr){10-13}\cmidrule(lr){14-16}
$N$ & $T$ & CCE & PC & CG & CG-c & CCE & CG & CG-c & CCE & PC & CG & CG-c & CCE & CG & CG-c \\
\midrule
6 & 50 & 0.052 & 0.187 & 0.023 & 0.106 & 0.178 & 0.088 & 0.123 & 0.063 & 0.312 & 0.084 & 0.321 & 0.180 & 0.081 & 0.138 \\
 & 100 & 0.053 & 0.169 & 0.006 & 0.109 & 0.159 & 0.075 & 0.125 & 0.066 & 0.287 & 0.079 & 0.324 & 0.156 & 0.070 & 0.191 \\
 & 200 & 0.053 & 0.163 & 0.005 & 0.112 & 0.163 & 0.065 & 0.164 & 0.066 & 0.277 & 0.086 & 0.326 & 0.170 & 0.076 & 0.321 \\
 & 500 & 0.051 & 0.156 & 0.005 & 0.112 & 0.225 & 0.060 & 0.287 & 0.067 & 0.272 & 0.082 & 0.320 & 0.267 & 0.125 & 0.575 \\
 & 1000 & 0.053 & 0.154 & 0.003 & 0.111 & 0.319 & 0.057 & 0.406 & 0.066 & 0.269 & 0.083 & 0.323 & 0.388 & 0.191 & 0.722 \\
\addlinespace
10 & 50 & 0.030 & 0.093 & 0.012 & 0.037 & 0.154 & 0.119 & 0.124 & 0.045 & 0.175 & 0.029 & 0.171 & 0.162 & 0.093 & 0.118 \\
 & 100 & 0.030 & 0.092 & 0.006 & 0.040 & 0.120 & 0.095 & 0.104 & 0.045 & 0.165 & 0.013 & 0.168 & 0.135 & 0.071 & 0.132 \\
 & 200 & 0.028 & 0.092 & 0.004 & 0.040 & 0.105 & 0.078 & 0.096 & 0.044 & 0.161 & 0.008 & 0.171 & 0.130 & 0.063 & 0.201 \\
 & 500 & 0.029 & 0.090 & 0.002 & 0.041 & 0.109 & 0.068 & 0.114 & 0.044 & 0.159 & 0.006 & 0.171 & 0.164 & 0.062 & 0.375 \\
 & 1000 & 0.028 & 0.089 & 0.002 & 0.041 & 0.140 & 0.065 & 0.157 & 0.043 & 0.158 & 0.003 & 0.170 & 0.234 & 0.056 & 0.572 \\
\addlinespace
20 & 50 & 0.016 & 0.039 & 0.019 & 0.026 & 0.153 & 0.140 & 0.141 & 0.028 & 0.062 & 0.027 & 0.069 & 0.155 & 0.124 & 0.138 \\
 & 100 & 0.016 & 0.038 & 0.006 & 0.021 & 0.113 & 0.104 & 0.106 & 0.025 & 0.066 & 0.009 & 0.075 & 0.119 & 0.094 & 0.118 \\
 & 200 & 0.017 & 0.039 & 0.003 & 0.020 & 0.093 & 0.081 & 0.087 & 0.028 & 0.067 & 0.004 & 0.077 & 0.099 & 0.075 & 0.128 \\
 & 500 & 0.015 & 0.039 & 0.002 & 0.021 & 0.086 & 0.072 & 0.091 & 0.026 & 0.064 & 0.002 & 0.076 & 0.105 & 0.070 & 0.192 \\
 & 1000 & 0.016 & 0.039 & 0.002 & 0.021 & 0.091 & 0.063 & 0.100 & 0.026 & 0.065 & 0.002 & 0.076 & 0.127 & 0.063 & 0.305 \\
\bottomrule
\end{tabular*}
\par\smallskip
\parbox{\linewidth}{\footnotesize\emph{Notes:} All entries are defined as in Table \ref{tab:d1}. The CG estimator uses donor groups that respect the dependence, namely the cluster split in DGP~5 and the buffered split in DGP~6, and CG-c uses the circle split, which does not. With $N=6$, no split respects the dependence in DGP~6, and the CG estimator then uses $\mathcal A_i=\{i+2\}$ and $\mathcal B_i=\{i-2\}$, whose errors are correlated with those of unit $i$ and with each other at $0.17$. The results are based on 1000 replications.}
\end{table}
\begin{table}[p]
\spacingset{1}\centering\footnotesize\setlength{\tabcolsep}{3.5pt}
\caption{Quasi maximum likelihood and the combined CG estimator (DGPs 1, 5 and 6).}\label{tab:qml}
\begin{tabular*}{\textwidth}{@{\extracolsep{\fill}}@{}rr@{\hspace{6pt}}cccccc@{\hspace{10pt}}ccc@{\hspace{10pt}}cc@{}}
\toprule
 & & \multicolumn{6}{c}{DGP~1 (independent)} & \multicolumn{3}{c}{DGP~5 (clusters)} & \multicolumn{2}{c}{DGP~6 (neighbours)} \\
\cmidrule(lr){3-8}\cmidrule(lr){9-11}\cmidrule(lr){12-13}
 & & \multicolumn{3}{c}{Bias} & \multicolumn{3}{c}{MAE} & \multicolumn{3}{c}{Bias} & \multicolumn{2}{c}{Bias} \\
\cmidrule(lr){3-5}\cmidrule(lr){6-8}\cmidrule(lr){9-11}\cmidrule(lr){12-13}
$N$ & $T$ & QML & CG & CG-MD & QML & CG & CG-MD & QML & QML-c & CG & QML & CG \\
\midrule
6 & 50 & 0.008 & 0.011 & 0.024 & 0.157 & 0.202 & 0.168 & 0.042 & 0.009 & 0.023 & 0.124 & 0.084 \\
 & 100 & 0.006 & 0.006 & 0.014 & 0.109 & 0.140 & 0.117 & 0.036 & 0.007 & 0.006 & 0.120 & 0.079 \\
 & 200 & 0.004 & 0.005 & 0.007 & 0.077 & 0.097 & 0.083 & 0.041 & 0.003 & 0.005 & 0.118 & 0.086 \\
 & 500 & 0.002 & 0.003 & 0.004 & 0.047 & 0.061 & 0.051 & 0.038 & 0.003 & 0.005 & 0.118 & 0.082 \\
 & 1000 & 0.002 & 0.001 & 0.003 & 0.034 & 0.044 & 0.037 & 0.036 & 0.002 & 0.003 & 0.119 & 0.083 \\
\addlinespace
10 & 50 & 0.009 & 0.009 & 0.037 & 0.149 & 0.169 & 0.159 & 0.024 & 0.008 & 0.012 & 0.084 & 0.029 \\
 & 100 & 0.004 & 0.005 & 0.020 & 0.104 & 0.116 & 0.110 & 0.026 & 0.005 & 0.006 & 0.075 & 0.013 \\
 & 200 & 0.003 & 0.003 & 0.010 & 0.071 & 0.080 & 0.076 & 0.026 & 0.004 & 0.004 & 0.077 & 0.008 \\
 & 500 & 0.002 & 0.002 & 0.005 & 0.046 & 0.052 & 0.048 & 0.026 & 0.002 & 0.002 & 0.076 & 0.006 \\
 & 1000 & 0.002 & 0.002 & 0.003 & 0.032 & 0.036 & 0.034 & 0.025 & 0.001 & 0.002 & 0.075 & 0.003 \\
\addlinespace
20 & 50 & 0.007 & 0.019 & 0.038 & 0.140 & 0.144 & 0.146 & 0.013 & 0.005 & 0.019 & 0.032 & 0.027 \\
 & 100 & 0.004 & 0.006 & 0.016 & 0.098 & 0.104 & 0.103 & 0.012 & 0.004 & 0.006 & 0.030 & 0.009 \\
 & 200 & 0.003 & 0.003 & 0.009 & 0.069 & 0.074 & 0.072 & 0.011 & 0.002 & 0.003 & 0.032 & 0.004 \\
 & 500 & 0.002 & 0.002 & 0.004 & 0.044 & 0.046 & 0.045 & 0.011 & 0.001 & 0.002 & 0.031 & 0.002 \\
 & 1000 & 0.001 & 0.002 & 0.003 & 0.030 & 0.033 & 0.031 & 0.011 & 0.002 & 0.002 & 0.030 & 0.002 \\
\bottomrule
\end{tabular*}
\par\smallskip
\parbox{\linewidth}{\footnotesize\emph{Notes:} Bias and MAE are defined as in Table \ref{tab:d1}. QML is the Gaussian quasi maximum likelihood estimator of the factor model of all units, similar to \citet{joreskog1967}, computed by the EM algorithm of \citet{rt1982}, with the true number of factors and an idiosyncratic covariance matrix that is block diagonal by unit, and QML-c is the same estimator with blocks given by the clusters of DGP~5, which is the correct pattern there. The CG estimator uses the donor groups of Tables \ref{tab:d1} and \ref{tab:dep}, CG-MD combines the CG estimates from the two orientations of the circle split by minimum distance, as in Corollary \ref{cor:split}, and all estimators are computed from the same simulated panels as in those tables. The results are based on 1000 replications.}
\end{table}
\begin{table}[p]
\spacingset{1}\centering\small
\caption{Size and power of the Wald test of slope homogeneity (DGP 1).}\label{tab:homog}
\begin{tabular*}{0.9\textwidth}{@{\extracolsep{\fill}}@{}rr@{\hspace{12pt}}ccc@{\hspace{12pt}}cc@{}}
\toprule
 & & \multicolumn{3}{c}{Size} & \multicolumn{2}{c}{Power, CG ($F$ statistic)} \\
\cmidrule(lr){3-5}\cmidrule(lr){6-7}
$N$ & $T$ & \makecell{CCE\\($F$ statistic)} & \makecell{CG\\($F$ statistic)} & \makecell{CG\\($\chi^2$ statistic)} & $\lambda=0.25$ & $\lambda=0.5$ \\
\midrule
6 & 50 & 0.131 & 0.083 & 0.716 & 0.091 & 0.186 \\
 & 100 & 0.126 & 0.076 & 0.460 & 0.138 & 0.377 \\
 & 200 & 0.101 & 0.065 & 0.278 & 0.266 & 0.754 \\
 & 500 & 0.104 & 0.062 & 0.151 & 0.577 & 0.998 \\
 & 1000 & 0.110 & 0.047 & 0.096 & 0.909 & 1.000 \\
\addlinespace
10 & 50 & 0.164 & 0.133 & 0.993 & 0.161 & 0.253 \\
 & 100 & 0.112 & 0.110 & 0.912 & 0.130 & 0.224 \\
 & 200 & 0.083 & 0.075 & 0.573 & 0.200 & 0.686 \\
 & 500 & 0.092 & 0.070 & 0.303 & 0.563 & 0.996 \\
 & 1000 & 0.117 & 0.068 & 0.176 & 0.924 & 1.000 \\
\addlinespace
20 & 50 & 0.229 & 0.218 & 1.000 & 0.323 & 0.500 \\
 & 100 & 0.128 & 0.117 & 1.000 & 0.167 & 0.440 \\
 & 200 & 0.081 & 0.070 & 0.989 & 0.179 & 0.553 \\
 & 500 & 0.081 & 0.055 & 0.738 & 0.816 & 1.000 \\
 & 1000 & 0.087 & 0.070 & 0.410 & 0.999 & 1.000 \\
\bottomrule
\end{tabular*}
\par\smallskip
\parbox{\linewidth}{\footnotesize\emph{Notes:} We report the rejection frequencies of the 5\% Wald test of $\+\beta_1=\cdots=\+\beta_N$ in DGP~1, where the slopes are $(1,1)'$ plus $\lambda$ times deviations drawn once from $\mathcal U(-0.5,0.5)$, with $\lambda=0$ for the size. The $F$ statistic is the refinement of Section \ref{sec:random} following \citet{sun2013}, which uses the series estimator of the long run covariance matrix with $K=\max\{\lceil T^{2/3}\rceil,L+5\}$ and $L=k(N-1)$ and $F$ critical values, computed from the CCE or the CG estimates, and the $\chi^2$ statistic is the test of Corollary \ref{cor:homog}, which uses the Bartlett estimator and $\chi^2_L$ critical values. The results are based on 1000 replications.}
\end{table}
\begin{table}[p]
\spacingset{1}\centering\small
\caption{Tests of the mean slope with random slopes (DGP 1).}\label{tab:random}
\begin{tabular*}{0.72\textwidth}{@{\extracolsep{\fill}}@{}rr@{\hspace{12pt}}cc@{\hspace{12pt}}c@{\hspace{12pt}}c@{}}
\toprule
 & & \multicolumn{2}{c}{$\tau_1$} & $z_1$ & \\
\cmidrule(lr){3-4}\cmidrule(lr){5-5}
$N$ & $T$ & CCE & CG & CG & IQR \\
\midrule
6 & 50 & 0.080 & 0.050 & 0.182 & 0.254 \\
 & 100 & 0.089 & 0.051 & 0.220 & 0.185 \\
 & 200 & 0.081 & 0.045 & 0.342 & 0.170 \\
 & 500 & 0.099 & 0.057 & 0.539 & 0.160 \\
 & 1000 & 0.107 & 0.063 & 0.659 & 0.149 \\
\addlinespace
10 & 50 & 0.063 & 0.047 & 0.230 & 0.151 \\
 & 100 & 0.074 & 0.052 & 0.305 & 0.124 \\
 & 200 & 0.056 & 0.039 & 0.436 & 0.126 \\
 & 500 & 0.097 & 0.070 & 0.614 & 0.121 \\
 & 1000 & 0.073 & 0.051 & 0.683 & 0.111 \\
\addlinespace
20 & 50 & 0.062 & 0.048 & 0.301 & 0.100 \\
 & 100 & 0.061 & 0.048 & 0.345 & 0.090 \\
 & 200 & 0.055 & 0.041 & 0.430 & 0.080 \\
 & 500 & 0.060 & 0.047 & 0.611 & 0.078 \\
 & 1000 & 0.067 & 0.051 & 0.722 & 0.080 \\
\bottomrule
\end{tabular*}
\par\smallskip
\parbox{\linewidth}{\footnotesize\emph{Notes:} We report the rejection frequencies of 5\% tests of the true mean slope $\beta_1$ in DGP~1 with $\+\beta_i=(1,1)'+\+\zeta_i$, $\+\zeta_i\sim\mathcal N(\*0,0.25^2\*I_2)$ and $m=2$. The test based on $\tau_1$ uses the statistic in \eqref{eq:tstat} with $t_{N-1}$ critical values, whereas the conventional test based on $z_1$ uses the statistic in \eqref{eq:zstat}, which ignores the variation of the slopes across units, with normal critical values. In the last column, we report the Monte Carlo interquartile range (IQR) of $\widehat\beta_{\mathrm{MG},1}-\beta_1$ instead of its standard deviation, since a just identified instrumental variables estimator need not have finite moments. The results are based on 1000 replications.}
\end{table}
\begin{table}[p]
\spacingset{1}\centering\small
\caption{Size and power of the test of the exclusions (DGPs 1, 5 and 6).}\label{tab:split}
\begin{tabular*}{0.8\textwidth}{@{\extracolsep{\fill}}@{}rr@{\hspace{12pt}}ccc@{\hspace{12pt}}cc@{}}
\toprule
 & & \multicolumn{3}{c}{Size} & \multicolumn{2}{c}{Power} \\
\cmidrule(lr){3-5}\cmidrule(lr){6-7}
$N$ & $T$ & DGP~1 & DGP~5 & DGP~6 & DGP~5 & DGP~6 \\
\midrule
6 & 50 & 0.081 & 0.077 & -- & 0.147 & -- \\
 & 100 & 0.072 & 0.064 & -- & 0.228 & -- \\
 & 200 & 0.063 & 0.061 & -- & 0.405 & -- \\
 & 500 & 0.061 & 0.061 & -- & 0.767 & -- \\
 & 1000 & 0.056 & 0.065 & -- & 0.951 & -- \\
\addlinespace
10 & 50 & 0.105 & 0.094 & 0.060 & 0.148 & 0.326 \\
 & 100 & 0.086 & 0.079 & 0.052 & 0.252 & 0.513 \\
 & 200 & 0.072 & 0.069 & 0.052 & 0.482 & 0.739 \\
 & 500 & 0.068 & 0.071 & 0.055 & 0.844 & 0.922 \\
 & 1000 & 0.064 & 0.068 & 0.054 & 0.974 & 0.977 \\
\addlinespace
20 & 50 & 0.124 & 0.119 & 0.102 & 0.360 & 0.412 \\
 & 100 & 0.092 & 0.089 & 0.070 & 0.462 & 0.577 \\
 & 200 & 0.077 & 0.073 & 0.065 & 0.572 & 0.828 \\
 & 500 & 0.068 & 0.070 & 0.063 & 0.667 & 0.986 \\
 & 1000 & 0.065 & 0.065 & 0.062 & 0.755 & 1.000 \\
\bottomrule
\end{tabular*}
\par\smallskip
\parbox{\linewidth}{\footnotesize\emph{Notes:} We report the rejection frequencies of the 5\% test based on $\mathcal J_i$ in \eqref{eq:splitstat} with two divisions, with $\chi^2_2$ critical values and the bandwidth of Table \ref{tab:d1}, averaged over the $N$ targets. For the size, both divisions satisfy the exclusions, namely the circle split and the alternating split in DGP~1, and, in DGP~5 and DGP~6, the cluster split and the buffered split, each compared with itself with the two groups interchanged. For the power, the split that respects the dependence is compared with the circle split, and with $N=6$, no split respects the dependence in DGP~6. The results are based on 1000 replications.}
\end{table}
\begin{table}[p]
\spacingset{1}\centering\footnotesize
\caption{Peer return slopes of six foreign firms (2001 to 2025).}\label{tab:emp}
\setlength{\tabcolsep}{5.5pt}
\begin{tabular}{@{}lccccccccc@{}}
\toprule
 & & \multicolumn{4}{c}{Market withheld} & & \multicolumn{3}{c}{Market included} \\
\cmidrule(lr){3-6} \cmidrule(lr){8-10}
Firm / peer & Reference & OLS & CCE & PC & CG & & CCE & PC & CG \\
\midrule
Toyota / Ford & 0.053 & 0.199 & 0.104 & 0.025 & 0.057 & & 0.106 & 0.051 & 0.053 \\
 & (0.012) & (0.016) & (0.013) & (0.014) & (0.014) & & (0.012) & (0.012) & (0.012) \\[2pt]
Novartis / Merck & 0.178 & 0.319 & 0.199 & 0.194 & 0.174 & & 0.196 & 0.178 & 0.178 \\
 & (0.017) & (0.025) & (0.015) & (0.019) & (0.018) & & (0.015) & (0.018) & (0.017) \\[2pt]
SAP / Oracle & 0.181 & 0.396 & 0.216 & 0.135 & 0.195 & & 0.213 & 0.180 & 0.181 \\
 & (0.027) & (0.033) & (0.021) & (0.028) & (0.030) & & (0.021) & (0.027) & (0.027) \\[2pt]
BHP / Freeport-McMoRan & 0.276 & 0.401 & 0.221 & 0.024 & 0.261\rlap{$^{**}$} & & 0.208 & $-$0.681 & 0.276 \\
 & (0.013) & (0.018) & (0.012) & (0.019) & (0.015) & & (0.012) & (0.081) & (0.013) \\[2pt]
BP / Chevron & 0.637 & 0.742 & 0.497 & 0.465 & 0.620\rlap{$^{*}$} & & 0.501 & 0.487 & 0.637 \\
 & (0.019) & (0.020) & (0.020) & (0.026) & (0.021) & & (0.020) & (0.030) & (0.019) \\[2pt]
Royal Bank of Canada / JPMorgan & 0.065 & 0.326 & 0.123 & 0.128 & 0.054 & & 0.090 & 0.076 & 0.065 \\
 & (0.016) & (0.022) & (0.015) & (0.017) & (0.022) & & (0.016) & (0.017) & (0.016) \\[2pt]
\midrule
Mean absolute gap & & 0.165 & 0.060 & 0.096 & 0.011 & & 0.056 & 0.187 & 0.000 \\
$|\tau_i^{\mathrm{ref}}|>1.96$ & & 6 & 6 & 6 & 1 & & 6 & 3 & -- \\
$\widehat m$ & & & & & 1 & & & & 0 \\
\bottomrule
\end{tabular}
\par\smallskip
\parbox{\linewidth}{\footnotesize\emph{Notes:} We report estimates of $\beta_i$ in \eqref{eq:emp} from 6171 daily observations (2001 to 2025), with Bartlett standard errors (bandwidth 10) in parentheses, or bootstrap standard errors for PC. The reference is least squares with all twelve observed controls, and with the market withheld, OLS is least squares with the remaining eleven. The stars mark $|\tau_i^{\mathrm{ref}}|$ in \eqref{eq:diffstat} above $1.645$, $1.96$ and $2.576$, which for the CG estimator are rejections of equality with the reference at the 10\%, 5\% and 1\% levels and for the other estimators standardized distances, as explained in Section \ref{sec:apps}. The mean absolute gap averages $|\widehat\beta_i-\widehat\beta_i^{\mathrm{ref}}|$ over the six firms. With the market included, the CG estimator selects $\widehat m=0$ and coincides with the reference.}
\end{table}
\begin{table}[p]
\spacingset{1}\centering\footnotesize
\caption{Peer return slopes in five year subperiods (market withheld).}\label{tab:periods}
\begin{tabular}{lcccccccccccc}
\toprule
 & & & & \multicolumn{4}{c}{Mean absolute gap} & & \multicolumn{4}{c}{$|\tau_i^{\mathrm{ref}}|>1.96$} \\
\cmidrule(lr){5-8} \cmidrule(lr){10-13}
Period & $T$ & $\widehat m$ & & OLS & CCE & PC & CG & & OLS & CCE & PC & CG \\
\midrule
2001--2005 & 1236 & 1 & & 0.118 & 0.036 & 0.078 & 0.023 & & 6 & 5 & 3 & 0 \\
2006--2010 & 1242 & 1 & & 0.211 & 0.057 & 0.105 & 0.019 & & 6 & 4 & 5 & 0 \\
2011--2015 & 1235 & 1 & & 0.228 & 0.052 & 0.093 & 0.030 & & 6 & 5 & 4 & 2 \\
2016--2020 & 1227 & 1 & & 0.249 & 0.054 & 0.131 & 0.054 & & 6 & 2 & 4 & 1 \\
2021--2025 & 1231 & 1 & & 0.117 & 0.064 & 0.098 & 0.015 & & 6 & 5 & 4 & 0 \\
\bottomrule
\end{tabular}
\par\smallskip
\parbox{\linewidth}{\footnotesize\emph{Notes:} We compute the gaps and the statistics relative to the reference of the same subperiod, and $\widehat m$ is the number of factors selected by the CG estimator. All other entries are defined as in Table \ref{tab:emp}.}
\end{table}
\begin{table}[p]
\spacingset{1}\centering\footnotesize
\caption{Currency exposure of 15 national stock markets (2001 to 2026).}\label{tab:etf}
\begin{tabular}{lccccc}
\toprule
 & & \multicolumn{4}{c}{Developed factors withheld} \\
\cmidrule(lr){3-6}
Country & Reference & OLS & CCE & PC & CG \\
\midrule
Japan & 0.07 & 0.23 & 0.26 & 0.08 & $-$0.01 \\
 & (0.05) & (0.06) & (0.06) & (0.06) & (0.07) \\[1pt]
Australia & 0.77 & 0.95 & 0.82 & 0.71 & 0.74 \\
 & (0.04) & (0.04) & (0.04) & (0.05) & (0.05) \\[1pt]
Canada & 0.79 & 1.02 & 0.86 & 0.78 & 0.82 \\
 & (0.06) & (0.06) & (0.06) & (0.07) & (0.07) \\[1pt]
Mexico & 1.02 & 1.11 & 0.93 & 0.94 & 1.01 \\
 & (0.05) & (0.04) & (0.05) & (0.05) & (0.05) \\[1pt]
Brazil & 1.18 & 1.25 & 1.08 & 1.07 & 1.17 \\
 & (0.06) & (0.06) & (0.06) & (0.07) & (0.06) \\[1pt]
United Kingdom & 0.36 & 0.64 & 0.53 & 0.24 & 0.31 \\
 & (0.03) & (0.04) & (0.03) & (0.05) & (0.07) \\[1pt]
Switzerland & 0.38 & 0.55 & 0.52 & 0.17 & 0.35 \\
 & (0.05) & (0.06) & (0.15) & (0.05) & (0.05) \\[1pt]
Sweden & 0.53 & 0.83 & 0.98 & 0.33 & 0.49 \\
 & (0.04) & (0.04) & (0.05) & (0.07) & (0.07) \\[1pt]
Germany & 0.35 & 0.75 & 0.77 & $-$0.80 & 0.26 \\
 & (0.05) & (0.05) & (0.11) & (0.14) & (0.07) \\[1pt]
France & 0.34 & 0.74 & 0.93 & $-$0.81 & 0.34 \\
 & (0.04) & (0.05) & (0.09) & (0.14) & (0.07) \\[1pt]
Italy & 0.40 & 0.85 & 1.10 & $-$0.91 & 0.44 \\
 & (0.06) & (0.06) & (0.13) & (0.18) & (0.09) \\[1pt]
Spain & 0.56 & 0.94 & 1.29 & $-$0.78 & 0.48 \\
 & (0.05) & (0.06) & (0.17) & (0.18) & (0.09) \\[1pt]
Netherlands & 0.24 & 0.63 & 0.76 & $-$0.69 & 0.24 \\
 & (0.05) & (0.05) & (0.10) & (0.12) & (0.07) \\[1pt]
Belgium & 0.33 & 0.72 & 0.78 & $-$0.77 & 0.40 \\
 & (0.07) & (0.06) & (0.14) & (0.14) & (0.09) \\[1pt]
Austria & 0.62 & 1.10 & 0.82 & $-$0.81 & 0.51 \\
 & (0.06) & (0.07) & (0.17) & (0.19) & (0.10) \\[1pt]
\midrule
Mean absolute gap & & 0.292 & 0.324 & 0.614 & 0.045 \\
$|\tau_i^{\mathrm{ref}}|>1.96$ & & 15 & 12 & 12 & 0 \\
$\widehat m$ & & & & & 1 \\
\bottomrule
\end{tabular}
\par\smallskip
\parbox{\linewidth}{\footnotesize\emph{Notes:} We report the slope of the weekly excess return of each country fund on the appreciation of its currency against the dollar, from 1340 weekly observations (2001 to 2026), with Bartlett standard errors (bandwidth 7) in parentheses, or bootstrap standard errors for PC, and stars as in Table \ref{tab:emp}. The reference is least squares with the U.S.\ and the developed market factors, and with the developed factors withheld, OLS is least squares with the U.S.\ factors alone. Singapore is a donor but not a target, and with the developed factors included, the CG estimator selects $\widehat m=0$ and coincides with the reference.}
\end{table}
\clearpage

\clearpage
\appendix
\allowdisplaybreaks[1]
\emergencystretch=2.5em
\spacingset{1.1}
\setcounter{figure}{0}\renewcommand{\thefigure}{A\arabic{figure}}
\setcounter{table}{0}\renewcommand{\thetable}{A\arabic{table}}
\begin{center}\Large\bfseries Appendix\end{center}

\noindent In this appendix, we prove the results of the paper in the order in which they appear. We collect three basic results that are used throughout in Appendix~\ref{app:prelim}, prove the results of Sections~\ref{sec:model}--\ref{sec:theory} in Appendices~\ref{app:id}--\ref{app:cg}, and gather the lemmas that these proofs rely on in Appendix~\ref{app:aux}, so that the main arguments are not interrupted, while in Appendix~\ref{app:data} we describe the data of the applications and in Table~\ref{tab:roadmap} we list where each result is proved and what it relies on. Throughout, $\|\*A\| = \{\operatorname{tr}(\*A'\*A)\}^{1/2}$ is the Frobenius norm of a matrix $\*A$ and $\|\*A\|_2$ its spectral norm, all limits are taken as $T\to\infty$ with $N$, $k$ and $m$ fixed, $C$ is a finite constant that may change from line to line, and, for a random vector $\*a$, $\|\*a\|_{2+\delta} \coloneqq \{\mathbb E(\|\*a\|^{2+\delta})\}^{1/(2+\delta)}$.

\begin{table}[h]
\centering\small
\caption{Where the results are proved.}\label{tab:roadmap}
\begin{tabular}{@{}lll@{}}
\toprule
Result & Proof & Relies on\\
\midrule
Propositions~\ref{prop:id}, \ref{prop:rank} and~\ref{prop:weak} & Appendix~\ref{app:id} & Lemmas~\ref{lem:moments} and~\ref{lem:real}\\
Propositions~\ref{prop:general} and~\ref{prop:cce}, Corollary~\ref{cor:size} & Appendix~\ref{app:fail} & Lemmas~\ref{lem:avg} and~\ref{lem:general}\\
Lemma~\ref{lem:id} & Appendix~\ref{app:cg} & Proposition~\ref{prop:id}\\
Theorem~\ref{thm:cg} and Proposition~\ref{prop:hac} & Appendix~\ref{app:cg} & Lemmas~\ref{lem:moments}, \ref{lem:avg}, \ref{lem:svd} and~\ref{lem:score}\\
Corollary~\ref{cor:weights} & Appendix~\ref{app:cg} & Theorem~\ref{thm:cg}, Proposition~\ref{prop:hac}\\
Corollary~\ref{cor:homog}, Theorems~\ref{thm:pooled} and~\ref{thm:random} & Appendix~\ref{app:cg} & Theorem~\ref{thm:cg}, Proposition~\ref{prop:hac}\\
Proposition~\ref{prop:misspec} & Appendix~\ref{app:cg} & Lemmas~\ref{lem:moments}, \ref{lem:avg} and~\ref{lem:svd}\\
Corollary~\ref{cor:split} & Appendix~\ref{app:cg} & Theorem~\ref{thm:cg}, Proposition~\ref{prop:hac}\\
\bottomrule
\end{tabular}
\end{table}

\section{Preliminaries}\label{app:prelim}

The main paper states its results for estimators that use all units under Assumption~\ref{ass:independence}, and those for the CG estimator under Assumption~\ref{ass:clusters}. Together with Assumption~\ref{ass:errors}, Assumption~\ref{ass:independence} implies Assumption~\ref{ass:clusters} for any division into donor groups. Indeed, the $2N$ processes $\{\varepsilon_{j,t}\}$ and $\{\*v_{j,t}\}$ are then independent, so that, by \citet[Theorem 5.2]{bradley2005}, which bounds the mixing coefficients of a collection of independent processes by the sum of their mixing coefficients, $\+\xi_t$ is strongly mixing with $\alpha_\xi(h)\le2\sum_{j=1}^N\alpha_j(h)$, and $(a+b)^r\le a^r+b^r$ for $a,b\ge0$ and $0<r\le1$ gives $\sum_{h=1}^\infty\alpha_\xi(h)^{\delta/(2+\delta)}<\infty$, while independence gives $\mathbb E(\varepsilon_{j,t}\*v_{j,t})=\*0$, $\|\*v_{j,t}\varepsilon_{j,t}\|_{2+\delta}=\|\*v_{j,t}\|_{2+\delta}\|\varepsilon_{j,t}\|_{2+\delta}$ and, for $j\neq\ell$, $\|\+\xi_{j,t}\+\xi_{\ell,t}'\|_{2+\delta}=\|\+\xi_{j,t}\|_{2+\delta}\|\+\xi_{\ell,t}\|_{2+\delta}$, which are finite by Assumption \ref{ass:errors}(c), and $\mathbb E(\+\xi_{j,t}\+\xi_{\ell,t}')=\*0$ for $j\neq\ell$, so that part (c) holds and $\+\Xi_i=\+\Sigma_{v,i}$ in part (d). We therefore work with parts (a) and (b) of Assumption \ref{ass:clusters} throughout, which covers both cases, and use parts (c) and (d) only where the donor groups enter.

We begin with three basic results that will be used repeatedly. The first concerns double sums over time, and it states that, if $\{\*a_t\}$ is a stationary vector process, then $\|\mathbb{E}(\*a_t\*a_s')\|$ depends only on $|t-s|$, and counting the pairs $(t,s)$ with $t-s = h$ gives
\begin{align}
\frac1T\sum_{t=1}^T\sum_{s=1}^T\|\mathbb{E}(\*a_t\*a_s')\|
 &=\sum_{h=-(T-1)}^{T-1}\left(1-\frac{|h|}T\right)\|\mathbb{E}(\*a_t\*a_{t-|h|}')\|\notag\\
 &\le2\sum_{h=0}^{\infty}\|\mathbb{E}(\*a_t\*a_{t-h}')\|.\label{sumbound}
\end{align}
The second is that $|\operatorname{tr}(\*A'\*B)|\le\|\*A\|\|\*B\|$ if $\*A$ and $\*B$ are of the same dimension, which is the Cauchy--Schwarz inequality applied to $\operatorname{tr}(\*A'\*B)=\operatorname{vec}(\*A)'\operatorname{vec}(\*B)$, since $\|\*A\|=\|\operatorname{vec}(\*A)\|$. Taking $\*A = \*I_p$, we obtain in particular $|\operatorname{tr}(\*B)|\le\sqrt p\|\*B\|$ for any $p\times p$ matrix $\*B$.

The third result is what turns the mixing conditions into summable autocovariances. Recall that $\+\xi_t=(\+\xi_{1,t}',\ldots,\+\xi_{N,t}')'$ stacks the errors of all units, so that, by Assumption~\ref{ass:clusters}(a), $\+\xi_t$ is strictly stationary and strongly mixing, with coefficients that satisfy
\begin{align}
\sum_{h=1}^{\infty}\alpha_\xi(h)^{\delta/(2+\delta)}
 &<\infty.\label{mixxi}
\end{align}
Now let $\*a_t \coloneqq c(\+\xi_t)$ be a $p\times1$ process obtained by applying the same measurable function $c(\cdot)$ to $\+\xi_t$ at every date. It is strictly stationary, and, since the $\sigma$ fields that it generates are contained in those generated by $\+\xi_t$, it is strongly mixing with coefficients that are at most $\alpha_\xi(h)$. Strong mixing implies ergodicity, so that the ergodic theorem gives
\begin{align}
\frac1T\sum_{t=1}^T\*a_t\pto\mathbb E(\*a_t)\label{ergodic}
\end{align}
whenever $\mathbb E(\|\*a_t\|)<\infty$. If, in addition, $\|\*a_t\|_{2+\delta}<\infty$, the covariance inequality of \citet{davydov1968}, in the form given by \citet[Corollary A.2, p.~278]{hh1980} with both exponents equal to $2+\delta$, applied to each of the $p^2$ elements of $\mathbb E(\*a_t\*a_{t-h}')-\mathbb E(\*a_t)\mathbb E(\*a_t)'$, gives
\begin{align}
\|\mathbb E(\*a_t\*a_{t-h}')-\mathbb E(\*a_t)\mathbb E(\*a_t)'\|
 &\le8p\,\alpha_\xi(h)^{\delta/(2+\delta)}\|\*a_t\|_{2+\delta}^2,\label{davydov}
\end{align}
where we have used that each element of $\*a_t$ is at most $\|\*a_t\|$ in absolute value, and that the Frobenius norm of a $p\times p$ matrix is at most $p$ times its largest element. By \eqref{mixxi}, it follows that
\begin{align}
\sum_{h=0}^{\infty}\|\mathbb E(\*a_t\*a_{t-h}')\|&<\infty\quad\text{if }\mathbb E(\*a_t)=\*0\text{ and }\|\*a_t\|_{2+\delta}<\infty.\label{summ}
\end{align}
All the processes that we need to consider, namely $\varepsilon_{j,t}$, $\*v_{j,t}$, $\*u_{j,t}$, the averages of $\*u_{j,t}$ over groups of units, the residuals in \eqref{eq:residuals} and the score, are of this form. For all of them except the score, the $2+\delta$ moments follow from Assumption~\ref{ass:errors}(c) and Minkowski's inequality, as, for example, $\|\*u_{j,t}\|_{2+\delta}\le\|\varepsilon_{j,t}\|_{2+\delta}+(\|\+\beta_j\|+1)\|\*v_{j,t}\|_{2+\delta}$. The score and the moments of the errors of two different units are products of errors, and their $2+\delta$ moments follow from Assumption~\ref{ass:clusters}(b), as shown in Lemmas \ref{lem:moments} and \ref{lem:score}.

\section{Proof of Proposition~\ref{prop:id} and further identification results}\label{app:id}

We begin with the notation and with what the five restrictions mean for the second moments, which we use throughout this appendix, then prove Proposition \ref{prop:id}, and finally answer the three questions that we raise after it in Section \ref{sec:id}.

To that end, we recall that $\*C=(\*C_1,\ldots,\*C_N)$, and let $\*u_t\coloneqq(\*u_{1,t}',\ldots,\*u_{N,t}')'$ and $\+\Psi\coloneqq\mathbb E(\*u_t\*u_t')$, whose $(j,\ell)$ block is $\+\Sigma_{u,j\ell}$. The conditions that define $\Theta_i$ in Definition \ref{def:Theta} are Assumptions \ref{ass:errors} and \ref{ass:factors} together with part (a) of Assumption \ref{ass:clusters} and the orthogonality $\mathbb E(\varepsilon_{j,t}\*v_{j,t})=\*0$ in part (b) of that assumption, which is all that the proofs of parts (a), (b) and (d) of Lemma \ref{lem:moments} use of part (b). Under $\theta\in\Theta_i$, Lemma \ref{lem:moments}(d) therefore gives $T^{-1}\*Z_j'\*Z_\ell\pto\+\Sigma_{j\ell}$ for every pair of units, the diagonal blocks of $\+\Psi$ have the form \eqref{eq:Su} by \eqref{idform}, and, by \eqref{eq:SigmaTheta}, the matrix whose $(j,\ell)$ block is $\+\Sigma_{j\ell}$ is
\begin{equation}\label{idnM}
\mathcal M(\theta)=\*C'\+\Sigma_f\*C+\+\Psi.
\end{equation}
Next, we write the five restrictions in \eqref{eq:five} as restrictions on the blocks of $\+\Psi$. Since $\*u_{\ell,t}=(\varepsilon_{\ell,t}+\+\beta_\ell'\*v_{\ell,t},\*v_{\ell,t}')'$, we have $\*u_{\ell,t}=\*Q_\ell\+\xi_{\ell,t}$ with $\*Q_\ell\coloneqq\begin{psmallmatrix}1&\+\beta_\ell'\\\*0&\*I_k\end{psmallmatrix}$, which is nonsingular, while $\*v_{i,t}=(\*0,\*I_k)\*u_{i,t}$ and $\varepsilon_{i,t}=(1,-\+\beta_i')\*u_{i,t}$, so that
\begin{align}
\mathbb E(\*v_{i,t}\+\xi_{\ell,t}')\*Q_\ell'&=\mathbb E(\*v_{i,t}\*u_{\ell,t}')\notag\\
&=(\*0,\*I_k)\+\Sigma_{u,i\ell},\label{idnvxi}\\
\mathbb E(\varepsilon_{i,t}\+\xi_{\ell,t}')\*Q_\ell'&=\mathbb E(\varepsilon_{i,t}\*u_{\ell,t}')\notag\\
&=(1,-\+\beta_i')\+\Sigma_{u,i\ell}.\label{idnexi}
\end{align}
Since $\*Q_\ell$ is nonsingular, the left hand sides are zero if and only if $\mathbb E(\*v_{i,t}\+\xi_{\ell,t}')$ and $\mathbb E(\varepsilon_{i,t}\+\xi_{\ell,t}')$ are, so that $\mathsf V_{\mathcal S}$ and $\mathsf E_{\mathcal S}$ hold if and only if
\begin{align}
(\*0,\*I_k)\+\Sigma_{u,i\ell}&=\*0\quad\text{for all }\ell\in\mathcal S,\label{idnreg}\\
(1,-\+\beta_i')\+\Sigma_{u,i\ell}&=\*0'\quad\text{for all }\ell\in\mathcal S,\label{idnout}
\end{align}
respectively, and, since $\+\Sigma_{u,j\ell}=\*Q_j\mathbb E(\+\xi_{j,t}\+\xi_{\ell,t}')\*Q_\ell'$, $\mathsf D$ holds if and only if $\+\Sigma_{u,j\ell}=\*0$ for all $j\in\mathcal A$ and $\ell\in\mathcal B$. Recall also that, by \eqref{eq:beta}, the slope of unit $i$ is $\+\beta_i=\{(\*0,\*I_k)\+\Sigma_{u,i}(\*0,\*I_k)'\}^{-1}(\*0,\*I_k)\+\Sigma_{u,i}(1,\*0')'$.

\subsection*{Proof of Proposition~\ref{prop:id}}
\begin{proof}
Consider (a). To show that two structures in $\Theta_i(\mathcal R_{\mathcal A\mathcal B})$ under which the matrix in \eqref{eq:rel} is nonsingular have the same slope when they have the same $\mathcal M$, it is enough to write $\+\beta_i$ as a function of the blocks of $\mathcal M$ alone, in the same way for every such structure. To that end, we let $\theta\in\Theta_i(\mathcal R_{\mathcal A\mathcal B})$, so that $\mathsf D$, $\mathsf V_{\mathcal A}$ and $\mathsf E_{\mathcal B}$ hold, and proceed in three steps. In the first, we write the moments between the three blocks in terms of the structure, as these are the moments that the three restrictions clear of idiosyncratic covariances. In the second, we use them to remove the common component from the moments of unit $i$, which is needed because, by \eqref{eq:beta}, the slope is a function of $\+\Sigma_{u,i}$, whereas the moments of unit $i$ only give $\+\Sigma_{ii}=\*C_i'\+\Sigma_f\*C_i+\+\Sigma_{u,i}$. In the third, we solve what is left for the slope.

We start with the first step, and collect the blocks of $\mathcal M(\theta)$ that involve unit $i$, $\mathcal A$ and $\mathcal B$ in
\begin{align}
\+\Upsilon_{i\mathcal A}&\coloneqq(\+\Sigma_{i\ell})_{\ell\in\mathcal A},\notag\\
\+\Upsilon_{\mathcal B\mathcal A}&\coloneqq(\+\Sigma_{j\ell})_{j\in\mathcal B,\ell\in\mathcal A},\notag\\
\+\Upsilon_{\mathcal B i}&\coloneqq(\+\Sigma_{ji})_{j\in\mathcal B},\label{idnUps}
\end{align}
which contain moments of units in different blocks only. With $\+\Psi_{i\mathcal A}\coloneqq(\+\Sigma_{u,i\ell})_{\ell\in\mathcal A}$ and $\+\Psi_{\mathcal B i}\coloneqq(\+\Sigma_{u,ji})_{j\in\mathcal B}$, \eqref{eq:SigmaTheta} and $\mathsf D$ give
\begin{align}
\+\Upsilon_{i\mathcal A}&=\*C_i'\+\Sigma_f\*C_{\mathcal A}+\+\Psi_{i\mathcal A},\notag\\
\+\Upsilon_{\mathcal B\mathcal A}&=\*C_{\mathcal B}'\+\Sigma_f\*C_{\mathcal A},\notag\\
\+\Upsilon_{\mathcal B i}&=\*C_{\mathcal B}'\+\Sigma_f\*C_i+\+\Psi_{\mathcal B i},\label{idnUps2}
\end{align}
in which, by \eqref{idnreg} for $\mathcal A$ and by the transpose of \eqref{idnout} for $\mathcal B$, as $\+\Sigma_{u,ji}=\+\Sigma_{u,ij}'$,
\begin{align}
(\*0,\*I_k)\+\Psi_{i\mathcal A}&=\*0,\notag\\
\+\Psi_{\mathcal B i}(1,-\+\beta_i')'&=\*0.\label{idnzero}
\end{align}
This completes the first step.

Next up is the second step, in which we first recover the combination of the observables of $\mathcal B$ that has the same common part as $\*x_{i,t}$, and then subtract it. Since $\*C_{\mathcal B}'$ has full column rank and $\+\Sigma_f\*C_{\mathcal A}$ has full row rank, the Moore--Penrose inverse of their product is
\begin{align}
\+\Upsilon_{\mathcal B\mathcal A}^+&=(\+\Sigma_f\*C_{\mathcal A})^+(\*C_{\mathcal B}')^+\notag\\
&=\*C_{\mathcal A}^+\+\Sigma_f^{-1}(\*C_{\mathcal B}^+)',\label{idnMP}
\end{align}
and since $(\*0,\*I_k)\*C_i'=\+\Gamma_i'$ and $\*C_{\mathcal A}\*C_{\mathcal A}^+=\*I_m$, the first lines of \eqref{idnUps2} and \eqref{idnzero} give
\begin{align}
(\*0,\*I_k)\+\Upsilon_{i\mathcal A}\+\Upsilon_{\mathcal B\mathcal A}^+&=\+\Gamma_i'\+\Sigma_f\*C_{\mathcal A}\*C_{\mathcal A}^+\+\Sigma_f^{-1}(\*C_{\mathcal B}^+)'\notag\\
&=\+\Gamma_i'(\*C_{\mathcal B}^+)',\label{idnLam}
\end{align}
which is the combination of the observables of $\mathcal B$ in Section \ref{sec:id}, and which the left hand side expresses through blocks of $\mathcal M$. We now subtract the common component from the moments of unit $i$ by letting
\begin{equation}\label{idnUpsi}
\+\Upsilon_i\coloneqq\+\Sigma_{ii}-\+\Upsilon_{i\mathcal A}\+\Upsilon_{\mathcal B\mathcal A}^+\+\Upsilon_{\mathcal B i},
\end{equation}
which only involves blocks of $\mathcal M(\theta)$. Since $\+\Sigma_{ii}=\*C_i'\+\Sigma_f\*C_i+\+\Sigma_{u,i}$ by \eqref{eq:SigmaTheta} and \eqref{idform}, and since $(\*C_{\mathcal B}^+)'\*C_{\mathcal B}'=\*I_m$, \eqref{idnLam} and the third line of \eqref{idnUps2} give
\begin{align}
(\*0,\*I_k)\+\Upsilon_i&=(\*0,\*I_k)\+\Sigma_{ii}-\+\Gamma_i'(\*C_{\mathcal B}^+)'\+\Upsilon_{\mathcal B i}\notag\\
&=\+\Gamma_i'\+\Sigma_f\*C_i+(\*0,\*I_k)\+\Sigma_{u,i}-\+\Gamma_i'(\*C_{\mathcal B}^+)'(\*C_{\mathcal B}'\+\Sigma_f\*C_i+\+\Psi_{\mathcal B i})\notag\\
&=(\*0,\*I_k)\+\Sigma_{u,i}-\+\Gamma_i'(\*C_{\mathcal B}^+)'\+\Psi_{\mathcal B i},\label{idnrows}
\end{align}
so that the factors no longer appear, which completes the second step.

Only the third step remains, in which we solve \eqref{idnrows} for the slope by multiplying it from the right by $(1,-\+\beta_i')'$, which removes both terms on its right hand side, and by $(\*0,\*I_k)'$, which gives the matrix in \eqref{eq:rel}. By \eqref{eq:Su}, $(\*0,\*I_k)\+\Sigma_{u,i}=(\+\Sigma_{v,i}\+\beta_i,\+\Sigma_{v,i})$, so that $(\*0,\*I_k)\+\Sigma_{u,i}(1,-\+\beta_i')'=\+\Sigma_{v,i}\+\beta_i-\+\Sigma_{v,i}\+\beta_i=\*0$ and $(\*0,\*I_k)\+\Sigma_{u,i}(\*0,\*I_k)'=\+\Sigma_{v,i}$, while $\+\Psi_{\mathcal B i}(1,-\+\beta_i')'=\*0$ by \eqref{idnzero} and $\+\Psi_{\mathcal B i}(\*0,\*I_k)'=\mathbb E(\*u_{\mathcal B,t}\*v_{i,t}')$. Postmultiplying \eqref{idnrows} by $(1,-\+\beta_i')'$ and by $(\*0,\*I_k)'$ therefore gives
\begin{align}
(\*0,\*I_k)\+\Upsilon_i(1,-\+\beta_i')'&=\*0,\notag\\
(\*0,\*I_k)\+\Upsilon_i(\*0,\*I_k)'&=\+\Sigma_{v,i}-\+\Gamma_i'(\*C_{\mathcal B}^+)'\mathbb E(\*u_{\mathcal B,t}\*v_{i,t}').\label{idnblocks}
\end{align}
The second line is the matrix in \eqref{eq:rel}, which is therefore a block of $\+\Upsilon_i$, and since $(1,-\+\beta_i')'=(1,\*0')'-(\*0,\*I_k)'\+\beta_i$, the first line is
\begin{equation}\label{idnlin}
(\*0,\*I_k)\+\Upsilon_i(1,\*0')'=(\*0,\*I_k)\+\Upsilon_i(\*0,\*I_k)'\+\beta_i,
\end{equation}
which are the $k$ linear equations in $\+\beta_i$ of Section \ref{sec:id}. When the matrix in \eqref{eq:rel} is nonsingular, they have the unique solution
\begin{equation}\label{idnbeta}
\+\beta_i(\theta)=\left\{(\*0,\*I_k)\+\Upsilon_i(\*0,\*I_k)'\right\}^{-1}(\*0,\*I_k)\+\Upsilon_i(1,\*0')',
\end{equation}
which is \eqref{eq:beta} with $\+\Upsilon_i$ in place of $\+\Sigma_{u,i}$. Since $\+\Upsilon_i$ is a function of the blocks of $\mathcal M$ alone, any $\widetilde{\theta}\in\Theta_i(\mathcal R_{\mathcal A\mathcal B})$ with $\mathcal M(\widetilde{\theta})=\mathcal M(\theta)$ has the same $\+\Upsilon_i$, and hence, by \eqref{idnbeta}, the same slope. If $\mathsf V_{\mathcal B}$ holds as well, then $\mathbb E(\*u_{\mathcal B,t}\*v_{i,t}')=\*0$, so that the matrix in \eqref{eq:rel} is $\+\Sigma_{v,i}$. With $\mathcal A$ and $\mathcal B$ interchanged, the argument is the same, which establishes (a).

Next up is part (b), in which $\mathcal R$ includes neither $\mathcal R_{\mathcal A\mathcal B}$ nor $\mathcal R_{\mathcal B\mathcal A}$, and which states that, at $\theta$, the moments cannot distinguish the slope of unit $i$ from slopes that are arbitrarily close to it. To show this, we find, for every $\rho>0$ that is small enough, a vector $\+\vartheta\in\mathbb R^k$ and a structure $\widetilde\theta$ such that
\begin{enumerate}[label=(\textit{\roman*}),leftmargin=*,itemsep=1pt,topsep=3pt]
\item $\widetilde\theta\in\Theta_i$ and $\widetilde\theta$ has the same factor process as $\theta$,
\item $\mathcal M(\widetilde\theta)=\mathcal M(\theta)$,
\item the restrictions in $\mathcal R$ hold under $\widetilde\theta$,
\item $\+\beta_i(\widetilde\theta)=\+\beta_i(\theta)+\+\vartheta$, where $\+\vartheta\neq\*0$ and $\+\vartheta\to\*0$ as $\rho\to0$.
\end{enumerate}
These four items give the result. Indeed, by (\textit{i}) and (\textit{iii}), $\widetilde\theta$ is a structure in $\Theta_i(\mathcal R)$ with the same factor process as $\theta$, by (\textit{ii}), it has the same moments, and by (\textit{iv}), for any given $c>0$,
\begin{equation*}
0<\|\+\beta_i(\widetilde\theta)-\+\beta_i(\theta)\|=\|\+\vartheta\|<c
\end{equation*}
for every $\rho$ that is small enough, where the first inequality holds because $\+\vartheta\neq\*0$ and the second because $\+\vartheta\to\*0$.

Items (\textit{i}) and (\textit{ii}) are taken care of by Lemma \ref{lem:real} in Appendix \ref{app:aux}, which turns new loadings that are close to the old ones into a structure with these two properties. To see this, let $\widetilde{\*C}$ be new loadings that depend on $\rho$ and converge to $\*C$ as $\rho\to0$, and let
\begin{equation}\label{idnPsit}
\widetilde{\+\Psi}\coloneqq\mathcal M(\theta)-\widetilde{\*C}'\+\Sigma_f\widetilde{\*C},
\end{equation}
with $(j,\ell)$ block $\widetilde{\+\Sigma}_{u,j\ell}$, which converges to $\+\Psi$ by \eqref{idnM}. By the lemma, for every $\rho$ that is small enough there is then a structure $\widetilde\theta\in\Theta_i$ with the same factor process as $\theta$, with loadings $\widetilde{\*C}$ and with $\mathcal M(\widetilde\theta)=\widetilde{\*C}'\+\Sigma_f\widetilde{\*C}+\widetilde{\+\Psi}=\mathcal M(\theta)$, which is (\textit{i}) and (\textit{ii}). The lemma also shows what (\textit{iii}) and (\textit{iv}) require of $\widetilde{\+\Psi}$, as the slope of unit $i$ under $\widetilde\theta$ is
\begin{equation}\label{idnslope}
\widetilde{\+\beta}_i=\left\{(\*0,\*I_k)\widetilde{\+\Sigma}_{u,ii}(\*0,\*I_k)'\right\}^{-1}(\*0,\*I_k)\widetilde{\+\Sigma}_{u,ii}(1,\*0')',
\end{equation}
and $\mathsf V_{\mathcal S}$, $\mathsf E_{\mathcal S}$ and $\mathsf D$ hold under $\widetilde\theta$ if and only if \eqref{idnreg}, \eqref{idnout} and $\widetilde{\+\Sigma}_{u,j\ell}=\*0$ for all $j\in\mathcal A$ and $\ell\in\mathcal B$ hold with $\widetilde{\+\Sigma}_{u,i\ell}$ and $\widetilde{\+\beta}_i$ in place of $\+\Sigma_{u,i\ell}$ and $\+\beta_i$. It therefore remains to choose $\+\vartheta$ and the new loadings such that (\textit{iii}) and (\textit{iv}) hold, and we do this in two steps. In the first, we show that (\textit{iii}) and (\textit{iv}) hold if and only if $\+\vartheta$ and the new loadings solve the four equations in \eqref{idncond} below, which is needed because (\textit{iii}) and (\textit{iv}) are requirements on the blocks of $\widetilde{\+\Psi}$, which we do not choose directly, whereas \eqref{idncond} only involves $\+\vartheta$ and the loadings, which we do choose. In the second, we solve these equations in four cases, which together cover every set that includes neither $\mathcal R_{\mathcal A\mathcal B}$ nor $\mathcal R_{\mathcal B\mathcal A}$.

Consider the first step. We write the new loadings of a group $\mathcal S$ as $\widetilde{\*C}_{\mathcal S}$ and those of unit $i$ as
\begin{equation}\label{idnCi}
\widetilde{\*C}_i\coloneqq\left(\widetilde{\+\gamma}_i+\widetilde{\+\Gamma}_i(\+\beta_i+\+\vartheta),\widetilde{\+\Gamma}_i\right),
\end{equation}
so that
\begin{align}
\widetilde{\*C}_i(\*0,\*I_k)'&=\widetilde{\+\Gamma}_i,\notag\\
\widetilde{\*C}_i(1,-(\+\beta_i+\+\vartheta)')'&=\widetilde{\+\gamma}_i,\label{idnsel}
\end{align}
just as $\*C_i(\*0,\*I_k)'=\+\Gamma_i$ and $\*C_i(1,-\+\beta_i')'=\+\gamma_i$ under $\theta$, and we let $\+\Upsilon_{i\mathcal S}\coloneqq(\+\Sigma_{i\ell})_{\ell\in\mathcal S}$, $\+\Psi_{i\mathcal S}\coloneqq(\+\Sigma_{u,i\ell})_{\ell\in\mathcal S}$, $\widetilde{\+\Psi}_{i\mathcal S}\coloneqq(\widetilde{\+\Sigma}_{u,i\ell})_{\ell\in\mathcal S}$ and note that $\+\Sigma_{xx,i}=(\*0,\*I_k)\+\Sigma_{ii}(\*0,\*I_k)'$. We start with (\textit{iv}), that is, with the requirement that the slope $\widetilde{\+\beta}_i$ in \eqref{idnslope} equals $\+\beta_i+\+\vartheta$. Since $(1,-(\+\beta_i+\+\vartheta)')'=(1,\*0')'-(\*0,\*I_k)'(\+\beta_i+\+\vartheta)$, \eqref{idnslope} gives $\widetilde{\+\beta}_i=\+\beta_i+\+\vartheta$ if and only if $(\*0,\*I_k)\widetilde{\+\Sigma}_{u,ii}(1,-(\+\beta_i+\+\vartheta)')'=\*0$, and, since $\widetilde{\+\Sigma}_{u,ii}=\+\Sigma_{ii}-\widetilde{\*C}_i'\+\Sigma_f\widetilde{\*C}_i$ by \eqref{idnPsit},
\begin{align}
(\*0,\*I_k)\widetilde{\+\Sigma}_{u,ii}(1,-(\+\beta_i+\+\vartheta)')'&=(\*0,\*I_k)\+\Sigma_{ii}(1,-(\+\beta_i+\+\vartheta)')'-\widetilde{\+\Gamma}_i'\+\Sigma_f\widetilde{\+\gamma}_i\notag\\
&=(\*0,\*I_k)\+\Sigma_{ii}(1,-\+\beta_i')'-\+\Sigma_{xx,i}\+\vartheta-\widetilde{\+\Gamma}_i'\+\Sigma_f\widetilde{\+\gamma}_i\notag\\
&=\+\Gamma_i'\+\Sigma_f\+\gamma_i-\+\Sigma_{xx,i}\+\vartheta-\widetilde{\+\Gamma}_i'\+\Sigma_f\widetilde{\+\gamma}_i,\label{idns1}
\end{align}
where the first equality uses \eqref{idnsel}, and the last uses $\+\Sigma_{ii}=\*C_i'\+\Sigma_f\*C_i+\+\Sigma_{u,i}$ and $(\*0,\*I_k)\+\Sigma_{u,i}(1,-\+\beta_i')'=\*0$. The new slope is therefore $\+\beta_i+\+\vartheta$ if and only if the right hand side of \eqref{idns1} is zero, which is the first line of \eqref{idncond}.

Next up is (\textit{iii}), and we start with the restrictions between unit $i$ and a group $\mathcal S$. By \eqref{idnPsit}, $\widetilde{\+\Psi}_{i\mathcal S}=\+\Upsilon_{i\mathcal S}-\widetilde{\*C}_i'\+\Sigma_f\widetilde{\*C}_{\mathcal S}$, so that, by \eqref{idnsel},
\begin{align}
(\*0,\*I_k)\widetilde{\+\Psi}_{i\mathcal S}&=(\*0,\*I_k)\+\Upsilon_{i\mathcal S}-\widetilde{\+\Gamma}_i'\+\Sigma_f\widetilde{\*C}_{\mathcal S},\notag\\
(1,-(\+\beta_i+\+\vartheta)')\widetilde{\+\Psi}_{i\mathcal S}&=(1,-\+\beta_i')\+\Upsilon_{i\mathcal S}-\+\vartheta'(\*0,\*I_k)\+\Upsilon_{i\mathcal S}-\widetilde{\+\gamma}_i'\+\Sigma_f\widetilde{\*C}_{\mathcal S},\label{idns2}
\end{align}
while, under $\theta$, $\+\Upsilon_{i\mathcal S}=\*C_i'\+\Sigma_f\*C_{\mathcal S}+\+\Psi_{i\mathcal S}$ by \eqref{eq:SigmaTheta}, and hence
\begin{align}
(\*0,\*I_k)\+\Upsilon_{i\mathcal S}&=\+\Gamma_i'\+\Sigma_f\*C_{\mathcal S}+(\*0,\*I_k)\+\Psi_{i\mathcal S},\notag\\
(1,-\+\beta_i')\+\Upsilon_{i\mathcal S}&=\+\gamma_i'\+\Sigma_f\*C_{\mathcal S}+(1,-\+\beta_i')\+\Psi_{i\mathcal S}.\label{idns3}
\end{align}
If $\mathsf V_{\mathcal S}\in\mathcal R$, then $\mathsf V_{\mathcal S}$ holds under $\theta$, so that $(\*0,\*I_k)\+\Psi_{i\mathcal S}=\*0$ by \eqref{idnreg}, and the first lines of \eqref{idns2} and \eqref{idns3} give $(\*0,\*I_k)\widetilde{\+\Psi}_{i\mathcal S}=\+\Gamma_i'\+\Sigma_f\*C_{\mathcal S}-\widetilde{\+\Gamma}_i'\+\Sigma_f\widetilde{\*C}_{\mathcal S}$, so that $\mathsf V_{\mathcal S}$ holds under the new structure if and only if $\widetilde{\+\Gamma}_i'\+\Sigma_f\widetilde{\*C}_{\mathcal S}=\+\Gamma_i'\+\Sigma_f\*C_{\mathcal S}$, which is the second line of \eqref{idncond}. In the same way, if $\mathsf E_{\mathcal S}\in\mathcal R$, then $(1,-\+\beta_i')\+\Psi_{i\mathcal S}=\*0'$ by \eqref{idnout}, and the second lines give $(1,-(\+\beta_i+\+\vartheta)')\widetilde{\+\Psi}_{i\mathcal S}=\+\gamma_i'\+\Sigma_f\*C_{\mathcal S}-\+\vartheta'(\*0,\*I_k)\+\Upsilon_{i\mathcal S}-\widetilde{\+\gamma}_i'\+\Sigma_f\widetilde{\*C}_{\mathcal S}$, so that $\mathsf E_{\mathcal S}$ holds under the new structure, whose slope is $\+\beta_i+\+\vartheta$, if and only if $\widetilde{\+\gamma}_i'\+\Sigma_f\widetilde{\*C}_{\mathcal S}=\+\gamma_i'\+\Sigma_f\*C_{\mathcal S}-\+\vartheta'(\*0,\*I_k)\+\Upsilon_{i\mathcal S}$, which is the third line. Only the exclusion between the groups remains. If $\mathsf D\in\mathcal R$, then $\+\Upsilon_{\mathcal B\mathcal A}=\*C_{\mathcal B}'\+\Sigma_f\*C_{\mathcal A}$ by \eqref{idnUps2}, and since the blocks of $\widetilde{\+\Psi}$ between the units of $\mathcal B$ and those of $\mathcal A$ are $\+\Upsilon_{\mathcal B\mathcal A}-\widetilde{\*C}_{\mathcal B}'\+\Sigma_f\widetilde{\*C}_{\mathcal A}$, $\mathsf D$ holds under the new structure if and only if $\widetilde{\*C}_{\mathcal B}'\+\Sigma_f\widetilde{\*C}_{\mathcal A}=\*C_{\mathcal B}'\+\Sigma_f\*C_{\mathcal A}$, which is the fourth line. Collecting these results, the new structure has slope $\+\beta_i+\+\vartheta$ and satisfies the restrictions in $\mathcal R$ if and only if
\begin{align}
\widetilde{\+\Gamma}_i'\+\Sigma_f\widetilde{\+\gamma}_i&=\+\Gamma_i'\+\Sigma_f\+\gamma_i-\+\Sigma_{xx,i}\+\vartheta,\notag\\
\widetilde{\+\Gamma}_i'\+\Sigma_f\widetilde{\*C}_{\mathcal S}&=\+\Gamma_i'\+\Sigma_f\*C_{\mathcal S}\quad\text{if }\mathsf V_{\mathcal S}\in\mathcal R,\notag\\
\widetilde{\+\gamma}_i'\+\Sigma_f\widetilde{\*C}_{\mathcal S}&=\+\gamma_i'\+\Sigma_f\*C_{\mathcal S}-\+\vartheta'(\*0,\*I_k)\+\Upsilon_{i\mathcal S}\quad\text{if }\mathsf E_{\mathcal S}\in\mathcal R,\notag\\
\widetilde{\*C}_{\mathcal B}'\+\Sigma_f\widetilde{\*C}_{\mathcal A}&=\*C_{\mathcal B}'\+\Sigma_f\*C_{\mathcal A}\quad\text{if }\mathsf D\in\mathcal R.\label{idncond}
\end{align}
This completes the first step, as (\textit{iii}) and (\textit{iv}) hold if and only if \eqref{idncond} holds with a $\+\vartheta$ that is nonzero and goes to zero with $\rho$. Note that the moments within unit $i$, within $\mathcal A$ and within $\mathcal B$ do not appear in \eqref{idncond}, because no restriction concerns them, so that whatever the new loadings do to these moments is absorbed by the corresponding blocks of $\widetilde{\+\Psi}$, which is why the loadings of the units of a group can be changed together.

We now move on to the second step, in which we solve \eqref{idncond}. For every $\mathcal R$, we need a $\+\vartheta$ and new loadings, as functions of $\rho$ and of a vector $\*a\in\mathbb R^k$ that we pick below, such that the lines of \eqref{idncond} that $\mathcal R$ requires hold, $\+\vartheta\neq\*0$, and $\+\vartheta\to\*0$ and $\widetilde{\*C}\to\*C$ as $\rho\to0$, where the last is what Lemma \ref{lem:real} requires. Which lines are required, and hence which loadings are free to change, depends on $\mathcal R$, and this is why there are cases. There are four of them, as a set without a regressor exclusion either does not combine $\mathsf D$ with an outcome exclusion, which is the first case, or consists of $\mathsf D$ and one or both of the outcome exclusions, which is the fourth, while a set with a regressor exclusion includes either no outcome exclusion, which is the second case, or at least one, which is the third, so that the four cases cover every set that includes neither $\mathcal R_{\mathcal A\mathcal B}$ nor $\mathcal R_{\mathcal B\mathcal A}$.

Consider the first case, in which $\mathcal R$ is $\{\mathsf D\}$ or a subset of $\{\mathsf E_{\mathcal A},\mathsf E_{\mathcal B}\}$, so that the lines of \eqref{idncond} that are required are the first, the third for every group with $\mathsf E_{\mathcal S}\in\mathcal R$, and the fourth when $\mathcal R=\{\mathsf D\}$. Since no regressor exclusion is imposed, the loadings of $\*x_{i,t}$ are free to change, and we use this freedom to move the slope in any direction that we like. We take any $\*a\neq\*0$ and let $\+\vartheta\coloneqq\rho\*a$, and since $\+\gamma_i\neq\*0$, we can let
\begin{align}
\widetilde{\+\gamma}_i&\coloneqq\+\gamma_i,\notag\\
\widetilde{\+\Gamma}_i&\coloneqq\+\Gamma_i-(\+\gamma_i'\+\Sigma_f\+\gamma_i)^{-1}\+\gamma_i\+\vartheta'\+\Sigma_{xx,i},\notag\\
\widetilde{\*C}_{\mathcal S}&\coloneqq\*C_{\mathcal S}-(\+\gamma_i'\+\Sigma_f\+\gamma_i)^{-1}\+\gamma_i\+\vartheta'(\*0,\*I_k)\+\Upsilon_{i\mathcal S}\quad\text{if }\mathsf E_{\mathcal S}\in\mathcal R,\label{idncase1}
\end{align}
and $\widetilde{\*C}_{\mathcal S}\coloneqq\*C_{\mathcal S}$ otherwise. Since $\+\Sigma_{xx,i}$ is symmetric, the first two lines give
\begin{align}
\widetilde{\+\Gamma}_i'\+\Sigma_f\widetilde{\+\gamma}_i&=\+\Gamma_i'\+\Sigma_f\+\gamma_i-\+\Sigma_{xx,i}\+\vartheta(\+\gamma_i'\+\Sigma_f\+\gamma_i)^{-1}\+\gamma_i'\+\Sigma_f\+\gamma_i\notag\\
&=\+\Gamma_i'\+\Sigma_f\+\gamma_i-\+\Sigma_{xx,i}\+\vartheta,\label{idnown1}
\end{align}
which is the first line of \eqref{idncond}, and, for a group with $\mathsf E_{\mathcal S}\in\mathcal R$, the first and the third give
\begin{align}
\widetilde{\+\gamma}_i'\+\Sigma_f\widetilde{\*C}_{\mathcal S}&=\+\gamma_i'\+\Sigma_f\*C_{\mathcal S}-\+\gamma_i'\+\Sigma_f\+\gamma_i(\+\gamma_i'\+\Sigma_f\+\gamma_i)^{-1}\+\vartheta'(\*0,\*I_k)\+\Upsilon_{i\mathcal S}\notag\\
&=\+\gamma_i'\+\Sigma_f\*C_{\mathcal S}-\+\vartheta'(\*0,\*I_k)\+\Upsilon_{i\mathcal S},\label{idngrp1}
\end{align}
which is the third. The fourth line is required only when $\mathcal R=\{\mathsf D\}$, in which case the loadings of the groups are unchanged and it holds trivially. Moreover, $\+\vartheta=\rho\*a$ is nonzero, and since the changes in the loadings are proportional to $\+\vartheta$, we have $\+\vartheta\to\*0$ and $\widetilde{\*C}\to\*C$ as $\rho\to0$, which completes the first case.

Next up is the second case, in which $\mathcal R$ includes a regressor exclusion but no outcome exclusion, so that the lines that are required are the first, the second for every group with $\mathsf V_{\mathcal S}\in\mathcal R$, and the fourth when $\mathsf D\in\mathcal R$. Since no outcome exclusion is imposed, the loadings of $y_{i,t}$ are free to change, and we change them along the loadings of the regressors, which affects the first line and nothing else. Since $\+\Gamma_i\neq\*0$, there is an $\*a$ with $\+\Gamma_i\*a\neq\*0$, and we let
\begin{align}
\+\vartheta&\coloneqq\rho\+\Sigma_{xx,i}^{-1}\+\Gamma_i'\+\Sigma_f\+\Gamma_i\*a,\notag\\
\widetilde{\+\gamma}_i&\coloneqq\+\gamma_i-\rho\+\Gamma_i\*a,\label{idncase2}
\end{align}
and leave $\+\Gamma_i$ and the loadings of the groups unchanged, so that the second and the fourth line of \eqref{idncond} hold trivially, while
\begin{align}
\widetilde{\+\Gamma}_i'\+\Sigma_f\widetilde{\+\gamma}_i&=\+\Gamma_i'\+\Sigma_f\+\gamma_i-\rho\+\Gamma_i'\+\Sigma_f\+\Gamma_i\*a\notag\\
&=\+\Gamma_i'\+\Sigma_f\+\gamma_i-\+\Sigma_{xx,i}\+\vartheta,\label{idnown2}
\end{align}
which is the first line. Moreover, $\+\vartheta\neq\*0$, because $\*a'\+\Gamma_i'\+\Sigma_f\+\Gamma_i\*a>0$ implies $\+\Gamma_i'\+\Sigma_f\+\Gamma_i\*a\neq\*0$, and both $\+\vartheta$ and the change in $\+\gamma_i$ are proportional to $\rho$, so that $\+\vartheta\to\*0$ and $\widetilde{\*C}\to\*C$ as $\rho\to0$, which completes the second case.

In the third case, $\mathcal R$ includes a regressor exclusion and an outcome exclusion, so that all four lines of \eqref{idncond} may be required and neither the loadings of $\*x_{i,t}$ nor those of $y_{i,t}$ can be changed alone. What remains free is to transform the loadings of unit $i$ by a matrix $\*T_1$ and those of the groups by a matrix $\*T_2$ that are chosen such that the cross moments between unit $i$ and the groups do not change, while the product $\widetilde{\+\Gamma}_i'\+\Sigma_f\widetilde{\+\gamma}_i$ in the first line does. We take $\*a$ and $\+\vartheta$ as in the second case, so that $\+\vartheta\neq\*0$ and $\+\vartheta\to\*0$, let $\+\chi\coloneqq\+\gamma_i-\+\Gamma_i\+\vartheta$, which is nonzero for $\rho$ small enough because $\+\gamma_i\neq\*0$, and $\+\omega\coloneqq\+\Sigma_f\+\Gamma_i(\+\vartheta-\rho\*a)$, and define the symmetric $m\times m$ matrix
\begin{equation}\label{idnDel}
\+\Phi\coloneqq\frac{\+\omega\+\chi'+\+\chi\+\omega'}{\+\chi'\+\chi}-\frac{\+\chi'\+\omega}{(\+\chi'\+\chi)^2}\+\chi\+\chi',
\end{equation}
which goes to zero with $\rho$, because $\+\omega$ does, and which satisfies
\begin{align}
\+\Phi\+\chi&=\+\omega+\frac{\+\omega'\+\chi}{\+\chi'\+\chi}\+\chi-\frac{\+\chi'\+\omega}{\+\chi'\+\chi}\+\chi\notag\\
&=\+\omega.\label{idnPhip}
\end{align}
Since $\+\Sigma_f$ is positive definite by Assumption \ref{ass:factors}(b), so is $\+\Sigma_f+\+\Phi$ for $\rho$ small enough, and we let
\begin{align}
\*T_1&\coloneqq\+\Sigma_f^{-1/2}(\+\Sigma_f+\+\Phi)^{1/2},\notag\\
\*T_2&\coloneqq\+\Sigma_f^{-1/2}(\+\Sigma_f+\+\Phi)^{-1/2}\+\Sigma_f,\label{idnK}
\end{align}
where the square roots are the symmetric positive definite ones, so that both matrices are nonsingular, converge to $\*I_m$ as $\rho\to0$, and satisfy
\begin{align}
\*T_1'\+\Sigma_f\*T_1&=(\+\Sigma_f+\+\Phi)^{1/2}\+\Sigma_f^{-1/2}\+\Sigma_f\+\Sigma_f^{-1/2}(\+\Sigma_f+\+\Phi)^{1/2}\notag\\
&=\+\Sigma_f+\+\Phi,\notag\\
\*T_1'\+\Sigma_f\*T_2&=(\+\Sigma_f+\+\Phi)^{1/2}\+\Sigma_f^{-1/2}\+\Sigma_f\+\Sigma_f^{-1/2}(\+\Sigma_f+\+\Phi)^{-1/2}\+\Sigma_f\notag\\
&=\+\Sigma_f.\label{idnKK}
\end{align}
We transform the loadings of unit $i$ by $\*T_1$ and those of a group with a regressor exclusion by $\*T_2$, by letting
\begin{align}
\widetilde{\+\Gamma}_i&\coloneqq\*T_1\+\Gamma_i,\notag\\
\widetilde{\+\gamma}_i&\coloneqq\*T_1\+\chi,\notag\\
\widetilde{\*C}_{\mathcal S}&\coloneqq\*T_2\*C_{\mathcal S}\quad\text{if }\mathsf V_{\mathcal S}\in\mathcal R.\label{idncase3}
\end{align}
By the first line of \eqref{idnKK}, \eqref{idnPhip} and the definitions of $\+\chi$, $\+\omega$ and $\+\vartheta$, we then have
\begin{align}
\widetilde{\+\Gamma}_i'\+\Sigma_f\widetilde{\+\gamma}_i&=\+\Gamma_i'(\+\Sigma_f+\+\Phi)\+\chi\notag\\
&=\+\Gamma_i'\+\Sigma_f(\+\gamma_i-\+\Gamma_i\+\vartheta)+\+\Gamma_i'\+\Sigma_f\+\Gamma_i(\+\vartheta-\rho\*a)\notag\\
&=\+\Gamma_i'\+\Sigma_f\+\gamma_i-\rho\+\Gamma_i'\+\Sigma_f\+\Gamma_i\*a\notag\\
&=\+\Gamma_i'\+\Sigma_f\+\gamma_i-\+\Sigma_{xx,i}\+\vartheta,\label{idnown3}
\end{align}
which is the first line of \eqref{idncond}, and, for a group with $\mathsf V_{\mathcal S}\in\mathcal R$, the second line of \eqref{idnKK} gives
\begin{align}
\widetilde{\+\Gamma}_i'\+\Sigma_f\widetilde{\*C}_{\mathcal S}&=\+\Gamma_i'\*T_1'\+\Sigma_f\*T_2\*C_{\mathcal S}\notag\\
&=\+\Gamma_i'\+\Sigma_f\*C_{\mathcal S},\notag\\
\widetilde{\+\gamma}_i'\+\Sigma_f\widetilde{\*C}_{\mathcal S}&=\+\chi'\*T_1'\+\Sigma_f\*T_2\*C_{\mathcal S}\notag\\
&=\+\gamma_i'\+\Sigma_f\*C_{\mathcal S}-\+\vartheta'\+\Gamma_i'\+\Sigma_f\*C_{\mathcal S}\notag\\
&=\+\gamma_i'\+\Sigma_f\*C_{\mathcal S}-\+\vartheta'(\*0,\*I_k)\+\Upsilon_{i\mathcal S},\label{idngrp3}
\end{align}
where the last step uses the first line of \eqref{idns3} and $\mathsf V_{\mathcal S}$ under $\theta$, so that the second line of \eqref{idncond} holds for this group, and so does the third if $\mathsf E_{\mathcal S}\in\mathcal R$. It remains to choose the loadings of a group $\mathcal S$ with $\mathsf V_{\mathcal S}\notin\mathcal R$, and here we distinguish between three possibilities. If $\mathsf D\in\mathcal R$, then the regressor exclusion in $\mathcal R$ is with the other group, whose loadings are transformed by $\*T_2$, and $\mathsf E_{\mathcal S}\notin\mathcal R$, since $\mathcal R$ would otherwise include $\mathcal R_{\mathcal A\mathcal B}$ or $\mathcal R_{\mathcal B\mathcal A}$. We then let $\widetilde{\*C}_{\mathcal S}\coloneqq\*T_1\*C_{\mathcal S}$, so that the fourth line of \eqref{idncond} holds by the second line of \eqref{idnKK}, while the second and the third are not required for $\mathcal S$. For the same reason, $\mathcal R$ cannot include $\mathsf D$ and both regressor exclusions in this case, so that the loadings of the two groups are never both transformed by $\*T_2$ when $\mathsf D\in\mathcal R$. If $\mathsf D\notin\mathcal R$ and $\mathsf E_{\mathcal S}\in\mathcal R$, we let
\begin{equation}\label{idncase3b}
\widetilde{\*C}_{\mathcal S}\coloneqq\*C_{\mathcal S}+(\widetilde{\+\gamma}_i'\+\Sigma_f\widetilde{\+\gamma}_i)^{-1}\widetilde{\+\gamma}_i\left\{\+\gamma_i'\+\Sigma_f\*C_{\mathcal S}-\+\vartheta'(\*0,\*I_k)\+\Upsilon_{i\mathcal S}-\widetilde{\+\gamma}_i'\+\Sigma_f\*C_{\mathcal S}\right\},
\end{equation}
which converges to $\*C_{\mathcal S}$, because the term in braces goes to zero with $\rho$, and which gives
\begin{align}
\widetilde{\+\gamma}_i'\+\Sigma_f\widetilde{\*C}_{\mathcal S}&=\widetilde{\+\gamma}_i'\+\Sigma_f\*C_{\mathcal S}+\left\{\+\gamma_i'\+\Sigma_f\*C_{\mathcal S}-\+\vartheta'(\*0,\*I_k)\+\Upsilon_{i\mathcal S}-\widetilde{\+\gamma}_i'\+\Sigma_f\*C_{\mathcal S}\right\}\notag\\
&=\+\gamma_i'\+\Sigma_f\*C_{\mathcal S}-\+\vartheta'(\*0,\*I_k)\+\Upsilon_{i\mathcal S},\label{idngrp3b}
\end{align}
which is the third line of \eqref{idncond}. Otherwise, no line of \eqref{idncond} involves $\mathcal S$, and we let $\widetilde{\*C}_{\mathcal S}\coloneqq\*C_{\mathcal S}$. Every line that $\mathcal R$ requires therefore holds, and since $\*T_1$ and $\*T_2$ converge to $\*I_m$ and $\+\chi\to\+\gamma_i$, we have $\widetilde{\*C}\to\*C$ as $\rho\to0$, which completes the third case.

Only the fourth case remains, in which $\mathcal R$ consists of $\mathsf D$ and one or both of the outcome exclusions, and in which $\theta\in\Theta_i^\perp$, so that $(\*0,\*I_k)\+\Upsilon_{i\mathcal S}=\+\Gamma_i'\+\Sigma_f\*C_{\mathcal S}$ for both groups by the first line of \eqref{idns3}. The lines of \eqref{idncond} that are required are the first, the third for every group with $\mathsf E_{\mathcal S}\in\mathcal R$, and the fourth. Here, the loadings of the groups cannot be transformed without violating $\mathsf D$, but no regressor exclusion is imposed, so that the loadings of $\*x_{i,t}$ are free, and we change them along $\+\gamma_i$ and adjust $\+\gamma_i$ such that the outcome exclusions continue to hold. We take any $\*a\neq\*0$, leave the loadings of the groups unchanged, and let
\begin{align}
\+\vartheta&\coloneqq-\rho(\+\gamma_i'\+\Sigma_f\+\gamma_i)(\+\Sigma_{v,i}-\rho\*a\+\gamma_i'\+\Sigma_f\+\Gamma_i)^{-1}\*a,\notag\\
\widetilde{\+\Gamma}_i&\coloneqq\+\Gamma_i+\rho\+\gamma_i\*a',\notag\\
\widetilde{\+\gamma}_i&\coloneqq\+\gamma_i-\+\Gamma_i\+\vartheta,\label{idncase4}
\end{align}
where the inverse exists for $\rho$ small enough, $\+\vartheta\neq\*0$ because $\+\gamma_i\neq\*0$, and $\+\vartheta\to\*0$ and $\widetilde{\*C}\to\*C$ as $\rho\to0$. The fourth line of \eqref{idncond} holds trivially, and the third holds for both groups, because
\begin{align}
\widetilde{\+\gamma}_i'\+\Sigma_f\*C_{\mathcal S}&=\+\gamma_i'\+\Sigma_f\*C_{\mathcal S}-\+\vartheta'\+\Gamma_i'\+\Sigma_f\*C_{\mathcal S}\notag\\
&=\+\gamma_i'\+\Sigma_f\*C_{\mathcal S}-\+\vartheta'(\*0,\*I_k)\+\Upsilon_{i\mathcal S}.\label{idngrp4}
\end{align}
Only the first line remains, for which we use $\+\Sigma_{xx,i}=\+\Gamma_i'\+\Sigma_f\+\Gamma_i+\+\Sigma_{v,i}$ and the definition of $\+\vartheta$, which gives $(\+\Sigma_{v,i}-\rho\*a\+\gamma_i'\+\Sigma_f\+\Gamma_i)\+\vartheta=-\rho(\+\gamma_i'\+\Sigma_f\+\gamma_i)\*a$, so that
\begin{align}
\widetilde{\+\Gamma}_i'\+\Sigma_f\widetilde{\+\gamma}_i&=(\+\Gamma_i'+\rho\*a\+\gamma_i')\+\Sigma_f(\+\gamma_i-\+\Gamma_i\+\vartheta)\notag\\
&=\+\Gamma_i'\+\Sigma_f\+\gamma_i-\+\Gamma_i'\+\Sigma_f\+\Gamma_i\+\vartheta+\rho(\+\gamma_i'\+\Sigma_f\+\gamma_i)\*a-\rho\*a\+\gamma_i'\+\Sigma_f\+\Gamma_i\+\vartheta\notag\\
&=\+\Gamma_i'\+\Sigma_f\+\gamma_i-\+\Sigma_{xx,i}\+\vartheta+(\+\Sigma_{v,i}-\rho\*a\+\gamma_i'\+\Sigma_f\+\Gamma_i)\+\vartheta+\rho(\+\gamma_i'\+\Sigma_f\+\gamma_i)\*a\notag\\
&=\+\Gamma_i'\+\Sigma_f\+\gamma_i-\+\Sigma_{xx,i}\+\vartheta.\label{idnown4}
\end{align}
which completes the fourth case. Note that, under the new structure, the regressor errors of unit $i$ are correlated with both groups, as the first line of \eqref{idns2} gives
\begin{align}
(\*0,\*I_k)\widetilde{\+\Psi}_{i\mathcal S}&=\+\Gamma_i'\+\Sigma_f\*C_{\mathcal S}-(\+\Gamma_i'+\rho\*a\+\gamma_i')\+\Sigma_f\*C_{\mathcal S}\notag\\
&=-\rho\*a\+\gamma_i'\+\Sigma_f\*C_{\mathcal S},\label{idnV4}
\end{align}
which we use in the proof of Proposition \ref{prop:weak}.

This completes the second step, and it only remains to go back through the four items. In all four cases, the new loadings converge to the old ones as $\rho\to0$, so that Lemma \ref{lem:real} applies and gives a structure $\widetilde\theta$ for which (\textit{i}) and (\textit{ii}) hold. In all four cases, moreover, $\+\vartheta$ and the new loadings solve the lines of \eqref{idncond} that $\mathcal R$ requires, with $\+\vartheta\neq\*0$ for every $\rho>0$ that is small enough and $\+\vartheta\to\*0$ as $\rho\to0$, so that, by the first step, (\textit{iii}) and (\textit{iv}) hold as well. Hence, $\widetilde\theta\in\Theta_i(\mathcal R)$ has the same factor process and the same moments as $\theta$, and $0<\|\+\beta_i(\widetilde{\theta})-\+\beta_i(\theta)\|<c$ for $\rho$ small enough. Moreover, by part (d) of the lemma, if the factors and the errors are jointly Gaussian with mean zero and independent and identically distributed over time under $\theta$, the data have the same distribution under $\theta$ and $\widetilde\theta$, so that no estimator can tell the two slopes apart. This establishes (b) and completes the proof.
\end{proof}

\begin{remark}\label{rem:construction}
The conditions of part (b) of Proposition \ref{prop:id} on the loadings are used in different cases of the proof, as the first and the fourth case only require $\+\gamma_i\neq\*0$, the second only $\+\Gamma_i\neq\*0$, and the third both, and the condition on $\+\Gamma_i$ cannot be dropped. To see this, suppose that $\+\Gamma_i=\*0$ and that $\mathsf V_{\mathcal S}$ is imposed for a group $\mathcal S$. Then $(\*0,\*I_k)\+\Upsilon_{i\mathcal S}=\*0$ by the first line of \eqref{idns3}, under every structure with the same $\mathcal M$ under which $\mathsf V_{\mathcal S}$ holds, and since the loadings of $\mathcal S$ have rank $m$, the regressors of unit $i$ do not load on the factors under any of these structures, so that $(\*0,\*I_k)\+\Sigma_{ii}=(\*0,\*I_k)\+\Sigma_{u,i}$ and the slope is identified as $\+\Sigma_{xx,i}^{-1}(\*0,\*I_k)\+\Sigma_{ii}(1,\*0')'$. Moreover, the third case only uses that the errors of unit $i$ are uncorrelated with those of the other units, so that, with a single other unit, the slope is not identified even when the errors of the two units are uncorrelated, which is why at least three units are needed, and a factor on which no other unit loads enters $\mathcal M$ only through $\+\Sigma_{ii}$, where it cannot be told apart from the idiosyncratic component of unit $i$, which is why the groups have to span the factors.
\end{remark}

\subsection*{Further identification results}

We now turn to the first question of Section \ref{sec:id}, which is whether the nonsingularity of the matrix in \eqref{eq:rel} is needed for identification under $\mathcal R_{\mathcal A\mathcal B}$. To that end, we write $\Theta_i^{\mathcal A\mathcal B}\coloneqq\Theta_i(\mathcal R_{\mathcal A\mathcal B})$, let $\*Z_{\mathcal S}$ be the $T\times(k+1)|\mathcal S|$ matrix that places the $\*Z_j$ of the members of a group $\mathcal S$ side by side, and define $\*L_i$ through
\begin{equation}\label{eq:L}
\frac1T\begin{pmatrix}\*X_i'\*X_i&\*X_i'\*Z_{\mathcal A}\\\*Z_{\mathcal B}'\*X_i&\*Z_{\mathcal B}'\*Z_{\mathcal A}\end{pmatrix}\pto\*L_i,
\end{equation}
which is part of $\mathcal M$, and whose lower right block $\*L_{\mathcal B\mathcal A}$ has rank $m$ under $\mathsf D$. In the next proposition, we show that the slope is identified if and only if $\*L_i$ has rank $k+m$, which can hold even when the matrix in \eqref{eq:rel} is singular, as long as $\mathsf V_{\mathcal B}$ fails.

\needspace{8\baselineskip}
\begin{proposition}[Rank condition]\label{prop:rank}
Let $\theta\in\Theta_i^{\mathcal A\mathcal B}$ be such that $\+\Sigma_\xi$ is positive definite. Then
\begin{enumerate}[label=(\alph*),leftmargin=*,itemsep=2pt]
\item the slopes of the structures in $\Theta_i^{\mathcal A\mathcal B}$ with the same $\mathcal M$ as $\theta$ lie in an affine space through $\+\beta_i(\theta)$ of dimension $k+m-\mathrm{rank}(\*L_i)$ and fill a neighbourhood of $\+\beta_i(\theta)$ in it, so that $\+\beta_i$ is identified from $\mathcal M$ at $\theta$ over $\Theta_i^{\mathcal A\mathcal B}$ if and only if $\mathrm{rank}(\*L_i)=k+m$, and otherwise not even locally,
\item the rank of $\*L_i$ satisfies
\begin{equation}\label{eq:rankL}
\mathrm{rank}(\*L_i)=m+\mathrm{rank}\begin{pmatrix}\+\Sigma_{v,i}-\+\Gamma_i'(\*C_{\mathcal B}^+)'\mathbb E(\*u_{\mathcal B,t}\*v_{i,t}')\\(\*I-\*L_{\mathcal B\mathcal A}\*L_{\mathcal B\mathcal A}^+)\mathbb E(\*u_{\mathcal B,t}\*v_{i,t}')\end{pmatrix}.
\end{equation}
\end{enumerate}
\end{proposition}

\begin{proof}[Proof of Proposition \ref{prop:rank}]
We start with part (a), for which we construct a linear space $\mathcal D_i\subseteq\mathbb R^k$ and show that
\begin{enumerate}[label=(\textit{\roman*}),leftmargin=*,itemsep=1pt,topsep=3pt]
\item if $\widetilde{\theta}\in\Theta_i^{\mathcal A\mathcal B}$ and $\mathcal M(\widetilde{\theta})=\mathcal M(\theta)$, then $\+\beta_i(\widetilde{\theta})-\+\beta_i(\theta)\in\mathcal D_i$,
\item for every $\+\vartheta\in\mathcal D_i$ that is small enough, there is a $\widetilde{\theta}\in\Theta_i^{\mathcal A\mathcal B}$ with $\mathcal M(\widetilde{\theta})=\mathcal M(\theta)$ and $\+\beta_i(\widetilde{\theta})=\+\beta_i(\theta)+\+\vartheta$,
\item the dimension of $\mathcal D_i$ is $k+m-\mathrm{rank}(\*L_i)$.
\end{enumerate}
These three items give part (a), since, by (\textit{i}) and (\textit{ii}), the slopes lie in the affine space $\+\beta_i(\theta)+\mathcal D_i$ and fill a neighbourhood of $\+\beta_i(\theta)$ in it, and, by (\textit{iii}), this space reduces to the point $\+\beta_i(\theta)$ if and only if $\mathrm{rank}(\*L_i)=k+m$, whereas otherwise (\textit{ii}) gives slopes that are arbitrarily close to $\+\beta_i(\theta)$. All three items rest on a system of linear equations that links the slope to $\*L_i$, and we therefore proceed in three steps. In the first, we write $\*L_i$ in terms of the structure, in the second, we derive the system and define $\mathcal D_i$ from it, which gives (\textit{iii}), and in the third, we use the system to show (\textit{i}) and (\textit{ii}). Part (b) is then a computation of the rank of $\*L_i$.

We begin with $\*L_i$, and to that end we let $\*E_x\coloneqq(\*0,\*I_k)'$ and $\*e_y\coloneqq(1,\*0')'$, so that $\*x_{i,t}=\*E_x'\*z_{i,t}$ and $y_{i,t}=\*e_y'\*z_{i,t}$. By Lemma \ref{lem:moments}(d) and \eqref{idnUps}, $\*L_i$ and the limit $\*l_i$ of $T^{-1}(\*y_i'\*X_i,\*y_i'\*Z_{\mathcal B})'$ are
\begin{align}
\*L_i&=\begin{pmatrix}\*E_x'\+\Sigma_{ii}\*E_x&\*E_x'\+\Upsilon_{i\mathcal A}\\\+\Upsilon_{\mathcal B i}\*E_x&\+\Upsilon_{\mathcal B\mathcal A}\end{pmatrix},\notag\\
\*l_i&=\begin{pmatrix}\*E_x'\+\Sigma_{ii}\*e_y\\\+\Upsilon_{\mathcal B i}\*e_y\end{pmatrix},\label{idnL}
\end{align}
so that $\*L_{\mathcal B\mathcal A}=\+\Upsilon_{\mathcal B\mathcal A}$, which has rank $m$ by the second line of \eqref{idnUps2}, because $\*C_{\mathcal B}'$ has full column rank and $\+\Sigma_f\*C_{\mathcal A}$ has full row rank. Since $\*C_i\*E_x=\+\Gamma_i$ and $\*C_i\*e_y=\+\gamma_i+\+\Gamma_i\+\beta_i$, while $\*E_x'\+\Sigma_{u,i}\*E_x=\+\Sigma_{v,i}$ and $\*E_x'\+\Sigma_{u,i}\*e_y=\+\Sigma_{v,i}\+\beta_i$ by \eqref{eq:Su}, and since $\*E_x'\+\Psi_{i\mathcal A}=\*0$ and $\+\Psi_{\mathcal B i}\*e_y=\+\Psi_{\mathcal B i}\*E_x\+\beta_i$ by \eqref{idnzero}, \eqref{eq:SigmaTheta} and \eqref{idnUps2} give
\begin{align}
\*E_x'\+\Sigma_{ii}\*E_x&=\+\Gamma_i'\+\Sigma_f\+\Gamma_i+\+\Sigma_{v,i},\notag\\
\*E_x'\+\Sigma_{ii}\*e_y&=\+\Gamma_i'\+\Sigma_f(\+\gamma_i+\+\Gamma_i\+\beta_i)+\+\Sigma_{v,i}\+\beta_i,\notag\\
\*E_x'\+\Upsilon_{i\mathcal A}&=\+\Gamma_i'\+\Sigma_f\*C_{\mathcal A},\notag\\
\+\Upsilon_{\mathcal B i}\*E_x&=\*C_{\mathcal B}'\+\Sigma_f\+\Gamma_i+\+\Psi_{\mathcal B i}\*E_x,\notag\\
\+\Upsilon_{\mathcal B i}\*e_y&=\*C_{\mathcal B}'\+\Sigma_f(\+\gamma_i+\+\Gamma_i\+\beta_i)+\+\Psi_{\mathcal B i}\*E_x\+\beta_i,\label{idnLmom}
\end{align}
where $\+\Psi_{\mathcal B i}\*E_x=\mathbb E(\*u_{\mathcal B,t}\*v_{i,t}')$.

Next up is the second step, in which we derive the linear system. Since $\*C_{\mathcal A}\*C_{\mathcal A}^+=\*I_m$, the first and the third line of \eqref{idnLmom} give
\begin{align}
\*E_x'\+\Sigma_{ii}\*E_x\+\beta_i+\*E_x'\+\Upsilon_{i\mathcal A}\*C_{\mathcal A}^+\+\gamma_i&=(\+\Gamma_i'\+\Sigma_f\+\Gamma_i+\+\Sigma_{v,i})\+\beta_i+\+\Gamma_i'\+\Sigma_f\+\gamma_i\notag\\
&=\*E_x'\+\Sigma_{ii}\*e_y,\label{idnsys1}
\end{align}
by the second line, and the fourth line and the second line of \eqref{idnUps2} give
\begin{align}
\+\Upsilon_{\mathcal B i}\*E_x\+\beta_i+\+\Upsilon_{\mathcal B\mathcal A}\*C_{\mathcal A}^+\+\gamma_i&=(\*C_{\mathcal B}'\+\Sigma_f\+\Gamma_i+\+\Psi_{\mathcal B i}\*E_x)\+\beta_i+\*C_{\mathcal B}'\+\Sigma_f\+\gamma_i\notag\\
&=\+\Upsilon_{\mathcal B i}\*e_y,\label{idnsys2}
\end{align}
by the fifth line. In view of \eqref{idnL}, these two results are the two blocks of rows of
\begin{equation}\label{idnsys}
\*l_i=\*L_i\begin{pmatrix}\+\beta_i\\\*C_{\mathcal A}^+\+\gamma_i\end{pmatrix}.
\end{equation}
We write $\*L_i=(\*L_i^{x},\*L_i^{\mathcal A})$, where $\*L_i^{x}$ holds the first $k$ columns, so that $\*L_i^{\mathcal A}=(\+\Gamma_i,\*C_{\mathcal B})'\+\Sigma_f\*C_{\mathcal A}$, which has rank $m$, and let $\mathcal D_i$ be the set of all $\+\vartheta\in\mathbb R^k$ for which $\*L_i^{x}\+\vartheta+\*L_i^{\mathcal A}\+\varkappa=\*0$ for some $\+\varkappa$. This set is the image of the null space of $\*L_i$ under the linear map that takes $(\+\vartheta',\+\varkappa')'$ to $\+\vartheta$, and since the vectors of this null space that are mapped to zero are the $(\*0',\+\varkappa')'$ with $\*L_i^{\mathcal A}\+\varkappa=\*0$, $\mathcal D_i$ is a linear space of dimension
\begin{align}
\dim(\mathcal D_i)&=\left\{k+(k+1)|\mathcal A|-\mathrm{rank}(\*L_i)\right\}-\left\{(k+1)|\mathcal A|-\mathrm{rank}(\*L_i^{\mathcal A})\right\}\notag\\
&=k+m-\mathrm{rank}(\*L_i),\label{idndim}
\end{align}
which is (\textit{iii}).

Only the third step remains, in which we use the system to show (\textit{i}) and (\textit{ii}), and we start with (\textit{i}). If $\widetilde{\theta}\in\Theta_i^{\mathcal A\mathcal B}$ and $\mathcal M(\widetilde{\theta})=\mathcal M(\theta)$, then $\*L_i$ and $\*l_i$ are the same under the two structures, and \eqref{idnsys} holds under both, so that subtracting one from the other gives $\*L_i^{x}\{\+\beta_i(\widetilde{\theta})-\+\beta_i(\theta)\}+\*L_i^{\mathcal A}\+\varkappa=\*0$, where $\+\varkappa$ is the difference between the two values of $\*C_{\mathcal A}^+\+\gamma_i$, and hence $\+\beta_i(\widetilde{\theta})-\+\beta_i(\theta)\in\mathcal D_i$, which is (\textit{i}).

Next up is (\textit{ii}), for which we fix a $\+\vartheta\in\mathcal D_i$ and construct a structure in $\Theta_i^{\mathcal A\mathcal B}$ with the same $\mathcal M$ and slope $\+\beta_i(\theta)+\+\vartheta$. As in the proof of Proposition \ref{prop:id}(b), we do this by choosing new loadings and verifying that the covariance matrix in \eqref{idnPsit} satisfies the three restrictions and gives the new slope, after which Lemma \ref{lem:real} provides the structure. Let $\+\varkappa\coloneqq-(\*L_i^{\mathcal A})^+\*L_i^{x}\+\vartheta$, which satisfies $\*L_i^{x}\+\vartheta+\*L_i^{\mathcal A}\+\varkappa=\*0$, because $\*L_i^{x}\+\vartheta$ lies in the column space of $\*L_i^{\mathcal A}$, and let $\+\varrho\coloneqq\+\Gamma_i\+\vartheta+\*C_{\mathcal A}\+\varkappa$, which is linear in $\+\vartheta$. By \eqref{idnLmom} and the second line of \eqref{idnUps2}, the two blocks of rows of $\*L_i^{x}\+\vartheta+\*L_i^{\mathcal A}\+\varkappa=\*0$ are
\begin{align}
\+\Sigma_{v,i}\+\vartheta+\+\Gamma_i'\+\Sigma_f\+\varrho&=\*0,\notag\\
\+\Psi_{\mathcal B i}\*E_x\+\vartheta+\*C_{\mathcal B}'\+\Sigma_f\+\varrho&=\*0.\label{idnnull}
\end{align}
We change the loadings of $y_{i,t}$ only, by letting $\widetilde{\*C}_i\coloneqq\*C_i+\+\varrho\*e_y'$ and $\widetilde{\*C}_j\coloneqq\*C_j$ for $j\neq i$, and let $\widetilde{\+\Psi}$ be as in \eqref{idnPsit}, whose blocks are
\begin{align}
\widetilde{\+\Sigma}_{u,ii}&=\+\Sigma_{u,i}-\*e_y\+\varrho'\+\Sigma_f\*C_i-\*C_i'\+\Sigma_f\+\varrho\*e_y'-(\+\varrho'\+\Sigma_f\+\varrho)\*e_y\*e_y',\notag\\
\widetilde{\+\Sigma}_{u,i\ell}&=\+\Sigma_{u,i\ell}-\*e_y\+\varrho'\+\Sigma_f\*C_\ell\quad\text{for }\ell\neq i,\notag\\
\widetilde{\+\Sigma}_{u,j\ell}&=\+\Sigma_{u,j\ell}\quad\text{for }j,\ell\neq i.\label{idnPsitL}
\end{align}
By the third line, the exclusion between $\mathcal A$ and $\mathcal B$ still holds, and since $\*E_x'\*e_y=\*0$, the second line gives $\*E_x'\widetilde{\+\Sigma}_{u,i\ell}=\*E_x'\+\Sigma_{u,i\ell}$, so that the regressor exclusion between unit $i$ and $\mathcal A$ still holds as well. For the slope, the first line, $\*E_x'\*e_y=\*0$ and the first line of \eqref{idnnull} give
\begin{align}
\*E_x'\widetilde{\+\Sigma}_{u,ii}\*E_x&=\+\Sigma_{v,i},\notag\\
\*E_x'\widetilde{\+\Sigma}_{u,ii}\*e_y&=\+\Sigma_{v,i}\+\beta_i-\+\Gamma_i'\+\Sigma_f\+\varrho\notag\\
&=\+\Sigma_{v,i}(\+\beta_i+\+\vartheta),\label{idnllL}
\end{align}
so that the slope in Lemma \ref{lem:real}(b) is $\widetilde{\+\beta}_i=(\*E_x'\widetilde{\+\Sigma}_{u,ii}\*E_x)^{-1}\*E_x'\widetilde{\+\Sigma}_{u,ii}\*e_y=\+\beta_i+\+\vartheta$. For the outcome exclusion, we stack the transpose of the second line of \eqref{idnPsitL} over $\ell\in\mathcal B$, which gives $\widetilde{\+\Psi}_{\mathcal B i}=\+\Psi_{\mathcal B i}-\*C_{\mathcal B}'\+\Sigma_f\+\varrho\*e_y'$, and since $(1,-\widetilde{\+\beta}_i')'=(1,-\+\beta_i')'-\*E_x\+\vartheta$ and $\*e_y'(1,-\widetilde{\+\beta}_i')'=1$,
\begin{align}
\widetilde{\+\Psi}_{\mathcal B i}(1,-\widetilde{\+\beta}_i')'&=\+\Psi_{\mathcal B i}(1,-\+\beta_i')'-\+\Psi_{\mathcal B i}\*E_x\+\vartheta-\*C_{\mathcal B}'\+\Sigma_f\+\varrho\notag\\
&=\*0,\label{idnoutL}
\end{align}
by \eqref{idnzero} and the second line of \eqref{idnnull}, so that the outcome exclusion between unit $i$ and $\mathcal B$ holds with $\widetilde{\+\beta}_i$ in place of $\+\beta_i$. Since $\+\varrho\to\*0$ as $\+\vartheta\to\*0$, the new loadings converge to the old ones, so that Lemma \ref{lem:real} gives, for every $\+\vartheta\in\mathcal D_i$ that is small enough, a structure $\widetilde{\theta}\in\Theta_i^{\mathcal A\mathcal B}$ with the same factor process as $\theta$, $\mathcal M(\widetilde{\theta})=\mathcal M(\theta)$ and slope $\+\beta_i(\theta)+\+\vartheta$, which is (\textit{ii}). This establishes (a).

Only (b) remains, which gives the rank of $\*L_i$ in terms of the matrix in \eqref{eq:rel}, and for which we remove the common component from the first $k$ rows and columns of $\*L_i$ by two nonsingular transformations, which leave its rank unchanged. Let $\*P_{\mathcal B}\coloneqq\+\Upsilon_{\mathcal B\mathcal A}\+\Upsilon_{\mathcal B\mathcal A}^+$, which is the orthogonal projection on the column space of $\+\Upsilon_{\mathcal B\mathcal A}=\*C_{\mathcal B}'\+\Sigma_f\*C_{\mathcal A}$, and hence on that of $\*C_{\mathcal B}'$. By \eqref{idnLam} and \eqref{idnLmom},
\begin{align}
\*E_x'\+\Upsilon_{i\mathcal A}-\*E_x'\+\Upsilon_{i\mathcal A}\+\Upsilon_{\mathcal B\mathcal A}^+\+\Upsilon_{\mathcal B\mathcal A}&=\+\Gamma_i'\+\Sigma_f\*C_{\mathcal A}-\+\Gamma_i'(\*C_{\mathcal B}^+)'\*C_{\mathcal B}'\+\Sigma_f\*C_{\mathcal A}\notag\\
&=\*0,\notag\\
\+\Upsilon_{\mathcal B i}\*E_x-\+\Upsilon_{\mathcal B\mathcal A}\+\Upsilon_{\mathcal B\mathcal A}^+\+\Upsilon_{\mathcal B i}\*E_x&=(\*I-\*P_{\mathcal B})(\*C_{\mathcal B}'\+\Sigma_f\+\Gamma_i+\+\Psi_{\mathcal B i}\*E_x)\notag\\
&=(\*I-\*P_{\mathcal B})\mathbb E(\*u_{\mathcal B,t}\*v_{i,t}'),\label{idnrowcol}
\end{align}
while $\*E_x'\+\Sigma_{ii}\*E_x-\*E_x'\+\Upsilon_{i\mathcal A}\+\Upsilon_{\mathcal B\mathcal A}^+\+\Upsilon_{\mathcal B i}\*E_x=\*E_x'\+\Upsilon_i\*E_x$ is the matrix in \eqref{eq:rel} by the second line of \eqref{idnblocks}. These three results give
\begin{equation}\label{idnLtrans}
\begin{pmatrix}\*I_k&-\*E_x'\+\Upsilon_{i\mathcal A}\+\Upsilon_{\mathcal B\mathcal A}^+\\\*0&\*I\end{pmatrix}\*L_i\begin{pmatrix}\*I_k&\*0\\-\+\Upsilon_{\mathcal B\mathcal A}^+\+\Upsilon_{\mathcal B i}\*E_x&\*I\end{pmatrix}=\begin{pmatrix}\*E_x'\+\Upsilon_i\*E_x&\*0\\(\*I-\*P_{\mathcal B})\mathbb E(\*u_{\mathcal B,t}\*v_{i,t}')&\+\Upsilon_{\mathcal B\mathcal A}\end{pmatrix},
\end{equation}
and since the two matrices that multiply $\*L_i$ are nonsingular, the right hand side has the same rank as $\*L_i$. Its last columns are zero in the upper block, and their lower block $\+\Upsilon_{\mathcal B\mathcal A}$ is orthogonal to the lower block of the first $k$ columns, because $(\*I-\*P_{\mathcal B})\+\Upsilon_{\mathcal B\mathcal A}=\*0$. If a combination of the first $k$ columns equals a combination of the last columns, its upper block is therefore zero, and its lower block lies both in the column space of $\+\Upsilon_{\mathcal B\mathcal A}$ and in its orthogonal complement, so that both combinations are zero. The rank of the right hand side is therefore the rank of its first $k$ columns plus the rank of $\+\Upsilon_{\mathcal B\mathcal A}$, which is $m$, and since $\*P_{\mathcal B}=\*L_{\mathcal B\mathcal A}\*L_{\mathcal B\mathcal A}^+$, this is \eqref{eq:rankL}. This completes the proof.
\end{proof}

\begin{remark}\label{rem:example}
To see that the rank condition can fail, and that it is weaker than the nonsingularity of the matrix in \eqref{eq:rel}, let $k=m=1$, let each group consist of one unit, which we index by $\mathcal A$ and $\mathcal B$, and let $f_t$, $e_t$, $v_t$, $a_t$, $r_t$, $w_t$ and $g_t$ be independent standard normal variables that are independent over time. For a constant $\lambda$, let
\begin{align}
y_{i,t}&=f_t+e_t, & x_{i,t}&=f_t+v_t,\notag\\
y_{\mathcal A,t}&=f_t+a_t, & x_{\mathcal A,t}&=r_t,\notag\\
y_{\mathcal B,t}&=f_t+v_t+w_t, & x_{\mathcal B,t}&=g_t+\lambda(v_t-w_t),\label{exdgp}
\end{align}
so that all slopes are zero, $\gamma_i=\Gamma_i=1$, and $\*C_{\mathcal A}=\*C_{\mathcal B}=(1,0)$. The errors of the unit in $\mathcal B$ are $\varepsilon_{\mathcal B,t}=v_t+w_t$ and $v_{\mathcal B,t}=g_t+\lambda(v_t-w_t)$, which are uncorrelated with each other, $\+\Sigma_\xi$ is positive definite, because the six errors are linearly independent combinations of six independent variables, both groups span the factor, and $\mathsf D$, $\mathsf V_{\mathcal A}$, $\mathsf E_{\mathcal A}$ and $\mathsf E_{\mathcal B}$ hold, whereas $\mathsf V_{\mathcal B}$ fails, since $\varepsilon_{\mathcal B,t}$ contains $v_t$.

Since $\mathbb E(\*u_{\mathcal B,t}v_{i,t})=(1,\lambda)'$ and $\*C_{\mathcal B}^+=(1,0)'$, the matrix in \eqref{eq:rel} is $1-1=0$, while
\begin{equation}\label{exL}
\*L_i=\begin{pmatrix}2&1&0\\2&1&0\\\lambda&0&0\end{pmatrix},
\end{equation}
which has rank $1<k+m$ when $\lambda=0$ and rank $2$ when $\lambda\neq0$. By Proposition \ref{prop:rank}, the slope is therefore not identified over $\Theta_i(\mathcal R_{\mathcal A\mathcal B})$ when $\lambda=0$, even though four of the five restrictions hold, so that the rank condition cannot be dispensed with unless $\mathsf V_{\mathcal B}$ is imposed as well, and it is identified when $\lambda\neq0$, although the matrix in \eqref{eq:rel} is singular, because $x_{\mathcal B,t}$ does not load on the factor and is correlated with $v_{i,t}$, which makes it an instrument for $x_{i,t}$.
\end{remark}

Only the third question of Section \ref{sec:id} remains, which concerns the sets that consist of $\mathsf D$ and one or both of the outcome exclusions, for which part (b) of Proposition \ref{prop:id} requires all five restrictions to hold under $\theta$. In the next proposition, we show that this cannot be avoided, as such a set identifies the slope at almost every other structure, but that the slope that it identifies there has no continuous extension to the structures of part (b), whereas the slope that $\mathcal R_{\mathcal A\mathcal B}$ identifies does. We state the result for the sets that include $\mathsf E_{\mathcal A}$, and the same holds with $\mathcal A$ and $\mathcal B$ interchanged.

\needspace{8\baselineskip}
\begin{proposition}[The exclusion between the groups and outcome exclusions]\label{prop:weak}
Let $\mathcal R$ be $\{\mathsf D,\mathsf E_{\mathcal A}\}$ or $\{\mathsf D,\mathsf E_{\mathcal A},\mathsf E_{\mathcal B}\}$, and recall that $\*M_{\*C_{\mathcal A}'}=\*I-\*C_{\mathcal A}'(\*C_{\mathcal A}\*C_{\mathcal A}')^{-1}\*C_{\mathcal A}$.
\begin{enumerate}[label=(\alph*),leftmargin=*,itemsep=2pt]
\item At every $\theta\in\Theta_i(\mathcal R)$ under which $\*M_{\*C_{\mathcal A}'}\mathbb E(\*u_{\mathcal A,t}\*v_{i,t}')$ has rank $k$, $\+\beta_i$ is identified from $\mathcal M$ over $\Theta_i(\mathcal R)$.
\item Let $\theta\in\Theta_i^\perp$ be such that $\+\gamma_i\neq\*0$ and $\+\Sigma_\xi$ is positive definite, and suppose that $(k+1)|\mathcal A|\geq k+m$. Then there is a $\+\beta_i^{\ast}\neq\+\beta_i(\theta)$ and, for every $\tau>0$ that is small enough, there are structures $\theta_\tau$ and $\widetilde\theta_\tau$ in $\Theta_i(\mathcal R)$ at which the rank condition of part (a) holds, such that $\+\beta_i(\theta_\tau)=\+\beta_i(\theta)$ and $\+\beta_i(\widetilde\theta_\tau)=\+\beta_i^{\ast}$ for every $\tau$, while $\mathcal M(\theta_\tau)\to\mathcal M(\theta)$ and $\mathcal M(\widetilde\theta_\tau)\to\mathcal M(\theta)$ as $\tau\to0$.
\item Over the structures in $\Theta_i(\mathcal R_{\mathcal A\mathcal B})$ under which the matrix in \eqref{eq:rel} is nonsingular, $\+\beta_i$ is a continuous function of $\mathcal M$.
\end{enumerate}
\end{proposition}

\begin{proof}[Proof of Proposition \ref{prop:weak}]
Consider (a). To show that the slope is identified, it is enough to find a system of linear equations in $\+\beta_i$ whose coefficients are the same for all structures in $\Theta_i(\mathcal R)$ with the same $\mathcal M$, and whose solution is unique under the rank condition, because all these structures then have the same slope. To that end, we let $\theta\in\Theta_i(\mathcal R)$ and $\+\Upsilon_{\mathcal Ai}\coloneqq\+\Upsilon_{i\mathcal A}'$, and note that $\+\Psi_{\mathcal Ai}\coloneqq\+\Psi_{i\mathcal A}'$ satisfies $\+\Psi_{\mathcal Ai}(1,-\+\beta_i')'=\*0$ by \eqref{idnout} and $\+\Psi_{\mathcal Ai}(\*0,\*I_k)'=\mathbb E(\*u_{\mathcal A,t}\*v_{i,t}')$. Since $\+\Upsilon_{\mathcal Ai}=\*C_{\mathcal A}'\+\Sigma_f\*C_i+\+\Psi_{\mathcal Ai}$ by \eqref{eq:SigmaTheta}, where $\*C_i(1,-\+\beta_i')'=\+\gamma_i$ and $\*C_i(\*0,\*I_k)'=\+\Gamma_i$, and since $\*M_{\*C_{\mathcal A}'}\*C_{\mathcal A}'=\*0$,
\begin{align}
\*M_{\*C_{\mathcal A}'}\+\Upsilon_{\mathcal Ai}(1,-\+\beta_i')'&=\*M_{\*C_{\mathcal A}'}\*C_{\mathcal A}'\+\Sigma_f\+\gamma_i\notag\\
&=\*0,\notag\\
\*M_{\*C_{\mathcal A}'}\+\Upsilon_{\mathcal Ai}(\*0,\*I_k)'&=\*M_{\*C_{\mathcal A}'}\*C_{\mathcal A}'\+\Sigma_f\+\Gamma_i+\*M_{\*C_{\mathcal A}'}\mathbb E(\*u_{\mathcal A,t}\*v_{i,t}')\notag\\
&=\*M_{\*C_{\mathcal A}'}\mathbb E(\*u_{\mathcal A,t}\*v_{i,t}').\label{idnweak1}
\end{align}
Since $(1,-\+\beta_i')'=(1,\*0')'-(\*0,\*I_k)'\+\beta_i$, the first result is
\begin{equation}\label{idnweak2}
\*M_{\*C_{\mathcal A}'}\+\Upsilon_{\mathcal Ai}(1,\*0')'=\*M_{\*C_{\mathcal A}'}\+\Upsilon_{\mathcal Ai}(\*0,\*I_k)'\+\beta_i,
\end{equation}
which is a system of linear equations in $\+\beta_i$ whose coefficient matrix is $\*M_{\*C_{\mathcal A}'}\mathbb E(\*u_{\mathcal A,t}\*v_{i,t}')$ by the second. Under $\mathsf D$, the column space of $\*C_{\mathcal A}'$ is that of $\+\Upsilon_{\mathcal B\mathcal A}'=\*C_{\mathcal A}'\+\Sigma_f\*C_{\mathcal B}$, because $\+\Sigma_f\*C_{\mathcal B}$ has full row rank, so that $\*M_{\*C_{\mathcal A}'}$ is the same under every structure in $\Theta_i(\mathcal R)$ with the same $\mathcal M$ as $\theta$, and so are both sides of \eqref{idnweak2} apart from $\+\beta_i$. When the coefficient matrix has rank $k$, the system has a unique solution, so that all these structures have the same slope, which establishes (a). Since $\*M_{\*C_{\mathcal A}'}$ has rank $(k+1)|\mathcal A|-m$ and $\mathcal R$ leaves $\mathbb E(\*u_{\mathcal A,t}\*v_{i,t}')$ free, the rank condition requires $(k+1)|\mathcal A|\geq k+m$, and it then holds for almost every value of this covariance, as the matrices $\*G$ for which $\*M_{\*C_{\mathcal A}'}\*G$ has rank less than $k$ are the zeros of the polynomial $\det(\*G'\*M_{\*C_{\mathcal A}'}\*G)$, which is not identically zero, while it fails when all five restrictions hold, since $\mathbb E(\*u_{\mathcal A,t}\*v_{i,t}')=\*0$ then.

Next up is part (b), for which we need two structures with the same moments and different slopes, which Proposition \ref{prop:id}(b) provides, and which we then perturb such that the rank condition of part (a) holds, while their slopes are unchanged and their moments converge to those of $\theta$ as the perturbation vanishes. Let $\widetilde\theta$ be the structure that the fourth case of the proof of Proposition \ref{prop:id}(b) gives for a fixed $\rho$ that is small enough, so that $\widetilde\theta\in\Theta_i(\mathcal R)$, $\mathcal M(\widetilde\theta)=\mathcal M(\theta)$ and $\+\beta_i^{\ast}\coloneqq\+\beta_i(\widetilde\theta)\neq\+\beta_i(\theta)$, while the loadings of the two groups, and hence $\*M_{\*C_{\mathcal A}'}$, are the same under the two structures. The rank condition of part (a) fails under both, since $\mathbb E(\*u_{\mathcal A,t}\*v_{i,t}')=\*0$ under $\theta$, while under $\widetilde\theta$ the transpose of \eqref{idnV4} gives
\begin{align}
\*M_{\*C_{\mathcal A}'}\widetilde{\+\Psi}_{\mathcal Ai}(\*0,\*I_k)'&=-\rho\*M_{\*C_{\mathcal A}'}\*C_{\mathcal A}'\+\Sigma_f\+\gamma_i\*a'\notag\\
&=\*0.\label{idnweak3}
\end{align}
We therefore perturb the two structures. Since $\*M_{\*C_{\mathcal A}'}$ has rank $(k+1)|\mathcal A|-m\geq k$, there is a $(k+1)|\mathcal A|\times k$ matrix $\*G$ such that $\*M_{\*C_{\mathcal A}'}\*G$ has rank $k$. Consider first $\theta$, and, for $\tau>0$, let $\+\Psi_\tau$ be the matrix that is obtained from $\+\Psi$ by replacing $\+\Psi_{\mathcal Ai}$ by
\begin{equation}\label{idnweak4}
\+\Psi_{\mathcal Ai,\tau}\coloneqq\+\Psi_{\mathcal Ai}+\tau\*G(\+\beta_i,\*I_k),
\end{equation}
and $\+\Psi_{i\mathcal A}$ by its transpose, while all other blocks are kept, so that $\+\Psi_\tau\to\+\Psi$ as $\tau\to0$, and
\begin{align}
\+\Psi_{\mathcal Ai,\tau}(1,-\+\beta_i')'&=\+\Psi_{\mathcal Ai}(1,-\+\beta_i')'+\tau\*G(\+\beta_i-\+\beta_i)\notag\\
&=\*0,\notag\\
\+\Psi_{\mathcal Ai,\tau}(\*0,\*I_k)'&=\+\Psi_{\mathcal Ai}(\*0,\*I_k)'+\tau\*G\notag\\
&=\tau\*G.\label{idnweak5}
\end{align}
By Lemma \ref{lem:real}, applied with the loadings unchanged and with $\+\Psi_\tau$ in place of $\widetilde{\+\Psi}$, for every $\tau$ that is small enough there is a structure $\theta_\tau\in\Theta_i$ with the same loadings as $\theta$, whose idiosyncratic components have covariance matrix $\+\Psi_\tau$, and with $\mathcal M(\theta_\tau)=\*C'\+\Sigma_f\*C+\+\Psi_\tau$, which converges to $\mathcal M(\theta)$. Since the block of unit $i$ is kept, part (b) of the lemma gives $\+\beta_i(\theta_\tau)=\+\beta_i(\theta)$, and by part (c) of the lemma, $\mathsf E_{\mathcal A}$ holds under $\theta_\tau$ by the first result in \eqref{idnweak5}, while $\mathsf D$ and, if it is in $\mathcal R$, $\mathsf E_{\mathcal B}$ hold because the blocks that they concern are kept. Hence, $\theta_\tau\in\Theta_i(\mathcal R)$, and by the second result in \eqref{idnweak5}, the coefficient matrix of part (a) is $\tau\*M_{\*C_{\mathcal A}'}\*G$ under $\theta_\tau$, which has rank $k$. The same construction applies to $\widetilde\theta$, with $\widetilde{\+\Psi}$ and $\+\beta_i^{\ast}$ in place of $\+\Psi$ and $\+\beta_i$, and gives structures $\widetilde\theta_\tau\in\Theta_i(\mathcal R)$ with $\+\beta_i(\widetilde\theta_\tau)=\+\beta_i^{\ast}$ and $\mathcal M(\widetilde\theta_\tau)\to\mathcal M(\widetilde\theta)=\mathcal M(\theta)$, under which the coefficient matrix of part (a) is again $\tau\*M_{\*C_{\mathcal A}'}\*G$ by \eqref{idnweak3}. This establishes (b).

Only (c) remains. By \eqref{idnUpsi} and \eqref{idnbeta}, the slope of a structure in $\Theta_i(\mathcal R_{\mathcal A\mathcal B})$ under which the matrix in \eqref{eq:rel} is nonsingular is
\begin{align}
\+\beta_i&=\left\{(\*0,\*I_k)\+\Upsilon_i(\*0,\*I_k)'\right\}^{-1}(\*0,\*I_k)\+\Upsilon_i(1,\*0')',\notag\\
\+\Upsilon_i&=\+\Sigma_{ii}-\+\Upsilon_{i\mathcal A}\+\Upsilon_{\mathcal B\mathcal A}^+\+\Upsilon_{\mathcal B i},\label{idnweak6}
\end{align}
in which $\+\Upsilon_{\mathcal B\mathcal A}$ has rank $m$ under every structure in this class. Since the Moore--Penrose inverse is continuous on sets of matrices of the same rank \citep{stewart1969}, $\+\Upsilon_i$ is a continuous function of $\mathcal M$ over the class, and so is the slope, because the inverse of a nonsingular matrix is continuous. This establishes (c) and completes the proof.
\end{proof}

\section{Proofs for Section~\ref{sec:fail}}\label{app:fail}

The proxies are averages over groups of units, and in Lemma~\ref{lem:avg} in Appendix~\ref{app:aux} we extend the moment results of Lemma~\ref{lem:moments} to such averages, where, as in Section \ref{sec:cgconstruction}, $\overline{\*U}_{\mathcal S}=|\mathcal S|^{-1}\sum_{j\in\mathcal S}\*U_j$ for a nonempty set $\mathcal S\subseteq\{1,\ldots,N\}$, with $t$th row $\overline{\*u}_{\mathcal S,t}'$.

We will need Lemma \ref{lem:avg} in a few special cases. By Assumption \ref{ass:clusters}(c), part (c) applies to the two donor groups of target $i$, and part (d) to the regressor errors of the target with $\mathcal A_i$ and to its outcome error with $\mathcal B_i$, which gives
\begin{align}
\left\|\frac1T\overline{\*U}_{\mathcal B_i}'\overline{\*U}_{\mathcal A_i}\right\|&=O_p(T^{-1/2}),\notag\\
\left\|\frac1T\*V_i'\overline{\*U}_{\mathcal A_i}\right\|&=O_p(T^{-1/2}),\notag\\
\left\|\frac1T\overline{\*U}_{\mathcal B_i}'\+\varepsilon_i\right\|&=O_p(T^{-1/2}),\label{case4}
\end{align}
whereas $T^{-1}\overline{\*U}_{\mathcal B_i}'\*V_i\pto\+\Sigma_{\mathcal B v,i}$ by \eqref{ergodic}, as the regressor errors of the target may be correlated with its instrument group. When every unit is its own cluster, taking the full set $\{1,\ldots,N\}$ twice in part (b), and the singleton $\{i\}$ together with the full set, gives the two own noise moments of CCE,
\begin{align}
\frac1T\overline{\*U}'\overline{\*U}&\pto\frac1{N^2}\sum_{j=1}^N\+\Sigma_{u,j},\notag\\
\frac1T\*U_i'\overline{\*U}&\pto\frac1N\+\Sigma_{u,i}.\label{case12}
\end{align}

We now have what we need to characterise the estimators of Section~\ref{sec:fail}, where the errors of all units are independent, and we begin with general weights. Recall that $\widehat{\*F} = \*Z\widehat{\*H} = \*F\*C\widehat{\*H}+\*U\widehat{\*H}$ is the proxy in \eqref{eq:FhatH}, and that $\*H_j$ is the $j$th block of $k+1$ rows of $\*H$, with $\widehat{\*H}_j$ defined analogously. The own noise moments of the proxy are the counterparts of \eqref{case12}. Splitting the double sums into the terms with the same unit and all other pairs, as in \eqref{avgdecomp}, Lemma \ref{lem:moments}(a) and (c) give
\begin{align}
\frac1T\*U_i'\*U\widehat{\*H}
 &=\sum_{j=1}^N\frac1T\*U_i'\*U_j\widehat{\*H}_j\notag\\
 &=\+\Sigma_{u,i}\widehat{\*H}_i+o_p(1),\notag\\
\widehat{\*H}'\frac1T\*U'\*U\widehat{\*H}
 &=\sum_{j=1}^N\sum_{\ell=1}^N\widehat{\*H}_j'\frac1T\*U_j'\*U_\ell\widehat{\*H}_\ell\notag\\
 &=\sum_{j=1}^N\widehat{\*H}_j'\+\Sigma_{u,j}\widehat{\*H}_j+o_p(1),\label{genown}
\end{align}
whenever $\widehat{\*H} = O_p(1)$, and we collect the limits of the moments that enter \eqref{eq:generalest} in Lemma~\ref{lem:general} in Appendix~\ref{app:aux}.

\subsection*{Proof of Proposition~\ref{prop:general}}
\begin{proof}The proof consists in inserting the limits of Lemma~\ref{lem:general} into the estimator and simplifying the result. The matrix $\*H'\+\Sigma_{zz}\*H$ is positive definite by Lemma \ref{lem:general}(d), so that $(T^{-1}\widehat{\*F}'\widehat{\*F})^{-1}$ converges in probability to $(\*H'\+\Sigma_{zz}\*H)^{-1}$. Since $\*X_i = \*Z_i(\*0,\*I_k)'$ and $\*e_i = \*Z_i(1,-\+\beta_i')'$, the same lemma and \eqref{Sue} give the limits of $T^{-1}\*X_i'\widehat{\*F}$, $T^{-1}\widehat{\*F}'\*e_i$, $T^{-1}\*X_i'\*X_i$ and $T^{-1}\*X_i'\*e_i$, which are $\+\Sigma_{xz,i}\*H$, $\*H'\+\Sigma_{ze,i}$, $\+\Sigma_{xx,i}$ and $\+\Sigma_{xe,i}$, respectively. Since $\*y_i = \*X_i\+\beta_i+\*e_i$, the estimator in \eqref{eq:generalest} satisfies
\begin{align}
\widehat{\+\beta}_i(\widehat{\*H})-\+\beta_i
 &=\left(\frac1T\*X_i'\*M_{\widehat{\*F}}\*X_i\right)^{-1}\frac1T\*X_i'\*M_{\widehat{\*F}}\*e_i,\label{generr}
\end{align}
and inserting the limits into the denominator gives
\begin{align}
\frac1T\*X_i'\*M_{\widehat{\*F}}\*X_i
 &=\frac1T\*X_i'\*X_i
   -\left(\frac1T\*X_i'\widehat{\*F}\right)
    \left(\frac1T\widehat{\*F}'\widehat{\*F}\right)^{-1}
    \left(\frac1T\widehat{\*F}'\*X_i\right)\notag\\
 &\pto\+\Sigma_{xx,i}-\+\Sigma_{xz,i}\*H(\*H'\+\Sigma_{zz}\*H)^{-1}\*H'\+\Sigma_{xz,i}',\label{genden}
\end{align}
while inserting them into the numerator gives
\begin{align}
\frac1T\*X_i'\*M_{\widehat{\*F}}\*e_i
 &=\frac1T\*X_i'\*e_i
   -\left(\frac1T\*X_i'\widehat{\*F}\right)
    \left(\frac1T\widehat{\*F}'\widehat{\*F}\right)^{-1}
    \left(\frac1T\widehat{\*F}'\*e_i\right)\notag\\
 &\pto\+\Sigma_{xe,i}-\+\Sigma_{xz,i}\*H(\*H'\+\Sigma_{zz}\*H)^{-1}\*H'\+\Sigma_{ze,i}.\label{gennum}
\end{align}
The limit in \eqref{genden} is positive definite by Lemma \ref{lem:general}(d), so the inverse is continuous there, and \eqref{generr} gives $\widehat{\+\beta}_i(\widehat{\*H})-\+\beta_i\pto\+\Delta_i(\*H)$, which is \eqref{eq:DeltaH}. This completes the proof.
\end{proof}

\subsection*{Proof of Corollary~\ref{cor:size}}
\begin{proof}Both parts rest on Proposition~\ref{prop:general}, which gives $\widehat\beta_{i,q}(\widehat{\*H})-\beta_{i,q}\pto\Delta_{i,q}(\*H)$, with $\Delta_{i,q}(\*H)\neq0$ by assumption. Consider (a). The coverage event $\{|\tau_{i,q}|\leq c\}$ is the event $\{|\widehat\beta_{i,q}(\widehat{\*H})-\beta_{i,q}|\leq c\,\widehat\varsigma_{i,q}\}$, and on it either the estimation error is at most $|\Delta_{i,q}(\*H)|/2$ in absolute value, or $c\,\widehat\varsigma_{i,q}$ is at least $|\Delta_{i,q}(\*H)|/2$. Hence,
\begin{align}
\mathbb{P}(|\tau_{i,q}|\leq c)
 &\leq\mathbb{P}\left(|\widehat\beta_{i,q}(\widehat{\*H})-\beta_{i,q}|\leq\frac{|\Delta_{i,q}(\*H)|}2\right)+\mathbb{P}\left(c\,\widehat\varsigma_{i,q}\geq\frac{|\Delta_{i,q}(\*H)|}2\right)\notag\\
 &\to0,\label{coverage}
\end{align}
where the first probability goes to zero because $|\widehat\beta_{i,q}(\widehat{\*H})-\beta_{i,q}|\pto|\Delta_{i,q}(\*H)|>|\Delta_{i,q}(\*H)|/2$, and the second because $c\,\widehat\varsigma_{i,q}\pto0$. Only the shrinking of the standard error is used here, not its rate. This establishes (a). Part (b) follows from writing the scaled $t$ statistic as a ratio,
\begin{align}
\frac{|\tau_{i,q}|}{\sqrt T}
 &=\frac{|\widehat\beta_{i,q}(\widehat{\*H})-\beta_{i,q}|}{\sqrt T\,\widehat\varsigma_{i,q}}\notag\\
 &\pto\frac{|\Delta_{i,q}(\*H)|}{\varsigma_{i,q}},\label{tdiverge}
\end{align}
by the continuous mapping theorem, because the numerator converges in probability to $|\Delta_{i,q}(\*H)|$ and the denominator to $\varsigma_{i,q}>0$. The limit is positive, so $|\tau_{i,q}|$ diverges at the rate $\sqrt T$, which is what we wanted to show.
\end{proof}

\subsection*{Proof of Proposition~\ref{prop:cce}}
\begin{proof}We specialise Proposition~\ref{prop:general} to the averaging weights $\overline{\*H}$, which are nonrandom, in part (a), where, unlike for general weights, the positive definiteness of the limit of the joint second moment can be shown rather than assumed, because the average carries the noise of every unit, and in part (b) we show that the two own products cancel when all units are identical. Consider (a). With $\*H=\overline{\*H}$, we have $\*C\overline{\*H}=\overline{\*C}$ and $\overline{\*H}_j=N^{-1}\*I_{k+1}$, so that Lemma \ref{lem:general}(b) and (c) give $T^{-1}\*Z_i'\widehat{\*F}\pto\*C_i'\+\Sigma_f\overline{\*C}+N^{-1}\+\Sigma_{u,i}$ and $T^{-1}\widehat{\*F}'\widehat{\*F}\pto\+\Sigma_{\overline{z}\overline{z}}$, and, by \eqref{Sue}, the limits $\+\Sigma_{xz,i}\overline{\*H}$ and $\overline{\*H}'\+\Sigma_{ze,i}$ in Proposition~\ref{prop:general} are $\+\Sigma_{x\overline{z},i}$ and $\+\Sigma_{\overline{z}e,i}$. Hence, $\+\Delta_i(\overline{\*H})=\+\Delta_i$, and (a) follows from Proposition~\ref{prop:general} once we show that the limit of $T^{-1}(\*X_i,\widehat{\*F})'(\*X_i,\widehat{\*F})$ is positive definite. We begin with $\+\Sigma_{u,j}$. For any $\*b=(b_y,\*b_x')'\ne\*0$,
\begin{align}
\*b'\+\Sigma_{u,j}\*b
 &=\mathbb{E}\left[\left(b_y\varepsilon_{j,t}+(\*b_x+b_y\+\beta_j)'\*v_{j,t}\right)^2\right]\notag\\
 &=b_y^2\sigma_{\varepsilon,j}^2+(\*b_x+b_y\+\beta_j)'\+\Sigma_{v,j}(\*b_x+b_y\+\beta_j)\notag\\
 &>0,\label{uPD}
\end{align}
because the first term is positive if $b_y\ne0$, and the second is positive if $b_y=0$ and $\*b_x\ne\*0$. Now take $\*a\in\mathbb R^k$ and $\*b\in\mathbb R^{k+1}$, and note that, since $\*x_{i,t}=\+\Gamma_i'\*f_t+\*v_{i,t}$ and $\overline{\*z}_t=\overline{\*C}'\*f_t+\overline{\*u}_t$ with $\overline{\*u}_t=N^{-1}\*u_{i,t}+N^{-1}\sum_{j\ne i}\*u_{j,t}$, the limits above give
\begin{align}
\frac1T\sum_{t=1}^T(\*a'\*x_{i,t}+\*b'\overline{\*z}_t)^2
 &\pto(\+\Gamma_i\*a+\overline{\*C}\*b)'\+\Sigma_f(\+\Gamma_i\*a+\overline{\*C}\*b)\notag\\
 &\quad+\mathbb{E}\left[(\*a'\*v_{i,t}+N^{-1}\*b'\*u_{i,t})^2\right]+N^{-2}\sum_{j\ne i}\*b'\+\Sigma_{u,j}\*b.\label{jointPD}
\end{align}
If $\*b\ne\*0$, the last sum is positive by \eqref{uPD}, because $N>1$. If $\*b=\*0$ and $\*a\ne\*0$, the middle term is $\*a'\+\Sigma_{v,i}\*a>0$. Hence, the limit is positive for every nonzero $(\*a',\*b')'$, which establishes (a).

Only (b) remains, in which all units are identical, so that $\*C_j=\*C_1$ and $\+\Sigma_{u,j}=\+\Sigma_{u,1}$ for all $j$. Then $\overline{\*C}=\*C_1$, and $T^{-1}\*Z_i'\widehat{\*F}\pto\*C_1'\+\Sigma_f\*C_1+N^{-1}\+\Sigma_{u,1} = \+\Sigma_{\overline{z}\overline{z}}$, and therefore
\begin{align}
\frac1T\*Z_i'\*M_{\widehat{\*F}}\*Z_i
 &\pto\+\Sigma_{ii}-\+\Sigma_{\overline{z}\overline{z}}\+\Sigma_{\overline{z}\overline{z}}^{-1}\+\Sigma_{\overline{z}\overline{z}}\notag\\
 &=\*C_1'\+\Sigma_f\*C_1+\+\Sigma_{u,1}-\left(\*C_1'\+\Sigma_f\*C_1+N^{-1}\+\Sigma_{u,1}\right)\notag\\
 &=(1-N^{-1})\+\Sigma_{u,1}.\label{homog}
\end{align}
Since $\*X_i = \*Z_i(\*0,\*I_k)'$ and $\*e_i = \*Z_i(1,-\+\beta_i')'$, \eqref{Sue} gives $T^{-1}\*X_i'\*M_{\widehat{\*F}}\*e_i\pto(1-N^{-1})(\+\Sigma_{v,1}\+\beta_1-\+\Sigma_{v,1}\+\beta_i)=\*0$, as $\+\Sigma_{u,i}=\+\Sigma_{u,1}$ implies $\+\Sigma_{v,i}\+\beta_i=\+\Sigma_{v,1}\+\beta_1$ and $\+\Sigma_{v,i}=\+\Sigma_{v,1}$. Hence, $\+\Delta_i=\*0$ in this case, which completes the proof.
\end{proof}

\begin{remark}\label{rem:pc}
For principal components, $\widehat{\*H}\pto\*H$ holds, for example, when the $r$ largest eigenvalues of the limit of $T^{-1}\*Z'\*Z$ are distinct and the signs of the eigenvectors are normalised. Since $\*M_{\widehat{\*F}}$ depends only on the column space of $\widehat{\*F}$, however, it is enough for Proposition~\ref{prop:general} that $\widehat{\*H}=\widehat{\*H}_0\widehat{\*R}$, where $\widehat{\*H}_0\pto\*H$ and $\widehat{\*R}$ is nonsingular w.p.a.1, which only requires the $r$th largest eigenvalue of the limit to exceed the $(r+1)$th.
\end{remark}

\section{Proofs for Sections~\ref{sec:cg} and~\ref{sec:theory}}\label{app:cg}

\subsection*{Proof of Lemma~\ref{lem:id}}
\begin{proof}We need to show that $\+\Sigma_{u,i}=\+\Sigma_{ii}-\+\Sigma_{i\mathcal A}\+\Sigma_{\mathcal B\mathcal A}^{+}\+\Sigma_{\mathcal B i}$, which identifies the slope, because $\+\beta_i=\{(\*0,\*I_k)\+\Sigma_{u,i}(\*0,\*I_k)'\}^{-1}(\*0,\*I_k)\+\Sigma_{u,i}(1,\*0')'$ and the right hand side only contains moments of the observables. Under Assumption \ref{ass:independence}, the errors of different units are uncorrelated, so that $\+\Sigma_{ii}=\*C_i'\+\Sigma_f\*C_i+\+\Sigma_{u,i}$ and $\+\Sigma_{ij}=\*C_i'\+\Sigma_f\*C_j$ for $j\neq i$, and averaging the latter over the donor groups gives
\begin{align}
\+\Sigma_{i\mathcal A}&=\*C_i'\+\Sigma_f\overline{\*C}_{\mathcal A},\notag\\
\+\Sigma_{\mathcal B i}&=\overline{\*C}_{\mathcal B}'\+\Sigma_f\*C_i,\notag\\
\+\Sigma_{\mathcal B\mathcal A}&=\overline{\*C}_{\mathcal B}'\+\Sigma_f\overline{\*C}_{\mathcal A}.\label{idlemmom}
\end{align}
It is therefore enough to show that $\+\Sigma_{i\mathcal A}\+\Sigma_{\mathcal B\mathcal A}^{+}\+\Sigma_{\mathcal B i}=\*C_i'\+\Sigma_f\*C_i$, that is, that the term that is subtracted from $\+\Sigma_{ii}$ is its common component.

We start with $m\geq1$. By Assumption \ref{ass:rank}, $\overline{\*C}_{\mathcal A}$ and $\overline{\*C}_{\mathcal B}$ have rank $m$, so that $\overline{\*C}_{\mathcal A}\overline{\*C}_{\mathcal A}^+=\*I_m$ and $\overline{\*C}_{\mathcal B}\overline{\*C}_{\mathcal B}^+=\*I_m$, and \eqref{idlemmom} gives
\begin{align}
\+\Sigma_{i\mathcal A}&=\*C_i'(\overline{\*C}_{\mathcal B}^+)'\overline{\*C}_{\mathcal B}'\+\Sigma_f\overline{\*C}_{\mathcal A}\notag\\
&=\*C_i'(\overline{\*C}_{\mathcal B}^+)'\+\Sigma_{\mathcal B\mathcal A},\notag\\
\+\Sigma_{\mathcal B i}&=\overline{\*C}_{\mathcal B}'\+\Sigma_f\overline{\*C}_{\mathcal A}\overline{\*C}_{\mathcal A}^+\*C_i\notag\\
&=\+\Sigma_{\mathcal B\mathcal A}\overline{\*C}_{\mathcal A}^+\*C_i.\label{idlemfac}
\end{align}
Since $\+\Sigma_{\mathcal B\mathcal A}\+\Sigma_{\mathcal B\mathcal A}^+\+\Sigma_{\mathcal B\mathcal A}=\+\Sigma_{\mathcal B\mathcal A}$, we obtain
\begin{align}
\+\Sigma_{i\mathcal A}\+\Sigma_{\mathcal B\mathcal A}^+\+\Sigma_{\mathcal B i}&=\*C_i'(\overline{\*C}_{\mathcal B}^+)'\+\Sigma_{\mathcal B\mathcal A}\+\Sigma_{\mathcal B\mathcal A}^+\+\Sigma_{\mathcal B\mathcal A}\overline{\*C}_{\mathcal A}^+\*C_i\notag\\
&=\*C_i'(\overline{\*C}_{\mathcal B}^+)'\overline{\*C}_{\mathcal B}'\+\Sigma_f\overline{\*C}_{\mathcal A}\overline{\*C}_{\mathcal A}^+\*C_i\notag\\
&=\*C_i'\+\Sigma_f\*C_i,\label{idlem}
\end{align}
which is what we needed, whether $m=k+1$ or $1\leq m<k+1$. Since \eqref{idlemfac} and \eqref{idlem} only use that the loading matrices of the two groups have rank $m$, and not that they are averages, the identity extends to the general donor weights of Remark \ref{rem:weights}, and since \eqref{idlem} only uses $\+\Sigma_{\mathcal B\mathcal A}\+\Sigma_{\mathcal B\mathcal A}^+\+\Sigma_{\mathcal B\mathcal A}=\+\Sigma_{\mathcal B\mathcal A}$, it also holds with any other matrix that has this property in place of the Moore--Penrose inverse. Only $m=0$ remains, in which case there are no factors, so that the three matrices in \eqref{idlemmom} are zero and $\+\Sigma_{u,i}=\+\Sigma_{ii}$. This establishes the lemma.

Finally, we show what the identity becomes when Assumption \ref{ass:independence} is replaced by Assumption \ref{ass:clusters}, under which the estimator of Section \ref{sec:cg} is analysed. The limits of the cross moments of $\*z_{i,t}$ with the proxy and of the instrument with $\*z_{i,t}$ are then $\*C_i'\+\Sigma_f\overline{\*C}_{\mathcal A}+\mathbb E(\*u_{i,t}\overline{\*u}_{\mathcal A,t}')$ and $\overline{\*C}_{\mathcal B}'\+\Sigma_f\*C_i+\mathbb E(\overline{\*u}_{\mathcal B,t}\*u_{i,t}')$, while that of the instrument with the proxy is still $\+\Sigma_{\mathcal B\mathcal A}$. By part (c) of the assumption, $(\*0,\*I_k)\mathbb E(\*u_{i,t}\overline{\*u}_{\mathcal A,t}')=\mathbb E(\*v_{i,t}\overline{\*u}_{\mathcal A,t}')=\*0$ and $\mathbb E(\overline{\*u}_{\mathcal B,t}\varepsilon_{i,t})=\*0$, and since $\*u_{i,t}=(\varepsilon_{i,t}+\+\beta_i'\*v_{i,t},\*v_{i,t}')'$, the latter gives $\mathbb E(\overline{\*u}_{\mathcal B,t}\*u_{i,t}')=\+\Sigma_{\mathcal B v,i}(\+\beta_i,\*I_k)$. Moreover, $\+\Sigma_{\mathcal B\mathcal A}^+=\overline{\*C}_{\mathcal A}^+\+\Sigma_f^{-1}(\overline{\*C}_{\mathcal B}^+)'$, so that $\+\Gamma_i'\+\Sigma_f\overline{\*C}_{\mathcal A}\+\Sigma_{\mathcal B\mathcal A}^+=\+\Gamma_i'(\overline{\*C}_{\mathcal B}^+)'=\+\Lambda_i$ and $\+\Lambda_i\overline{\*C}_{\mathcal B}'\+\Sigma_f\*C_i=\+\Gamma_i'\+\Sigma_f\*C_i$. The last $k$ rows of the right hand side of \eqref{eq:identity}, with the three moments replaced by these limits, are therefore
\begin{align}
(\*0,\*I_k)\+\Sigma_{ii}-\+\Gamma_i'\+\Sigma_f\overline{\*C}_{\mathcal A}\+\Sigma_{\mathcal B\mathcal A}^+\left\{\overline{\*C}_{\mathcal B}'\+\Sigma_f\*C_i+\+\Sigma_{\mathcal B v,i}(\+\beta_i,\*I_k)\right\}
&=(\*0,\*I_k)\+\Sigma_{ii}-\+\Gamma_i'\+\Sigma_f\*C_i-\+\Lambda_i\+\Sigma_{\mathcal B v,i}(\+\beta_i,\*I_k)\notag\\
&=(\*0,\*I_k)\+\Sigma_{u,i}-\+\Lambda_i\+\Sigma_{\mathcal B v,i}(\+\beta_i,\*I_k)\notag\\
&=(\+\Sigma_{v,i}-\+\Lambda_i\+\Sigma_{\mathcal B v,i})(\+\beta_i,\*I_k)\notag\\
&=\+\Xi_i(\+\beta_i,\*I_k),\label{idlemXi}
\end{align}
where the third equality uses $(\*0,\*I_k)\+\Sigma_{u,i}=\+\Sigma_{v,i}(\+\beta_i,\*I_k)$. The last $k$ rows of the identity therefore hold with $\+\Xi_i$ in place of $\+\Sigma_{v,i}$, and since $\+\Xi_i$ is nonsingular by part (d) of the assumption, the slope is still the inverse of the last $k$ columns of these rows times their first column.
\end{proof}

\subsection*{Proof of Theorem~\ref{thm:cg}}
\begin{proof}We prove the four parts in turn, and since part (a) is part of Lemma~\ref{lem:svd}, we start with part (b), for which we fix $i$ and take $m\geq1$, leaving the case $m=0$ to the end of the proof. Since $\widehat{\+\beta}_i=(\*X_i'\*M_i\*X_i)^{-1}\*X_i'\*M_i\*y_i$,
\begin{align}
\sqrt T(\widehat{\+\beta}_i-\+\beta_i)
 &=\sqrt T(\*X_i'\*M_i\*X_i)^{-1}\*X_i'\*M_i(\*y_i-\*X_i\+\beta_i)\notag\\
 &=\left(\frac1T\*X_i'\*M_i\*X_i\right)^{-1}\frac1{\sqrt T}\*X_i'\*M_i(\*y_i-\*X_i\+\beta_i)\notag\\
 &=\+\Xi_{i,T}^{-1}\*Q_{i,T},\label{betaexp}
\end{align}
where
\begin{align}
\*Q_{i,T}&=\frac1{\sqrt T}\*X_i'\*M_i(\*y_i-\*X_i\+\beta_i),\notag\\
\+\Xi_{i,T}&=\frac1T\*X_i'\*M_i\*X_i\label{QR}
\end{align}
are the numerator and the denominator. Recall that $\*g_{i,t}=\*v_{i,t}-\+\Lambda_i\overline{\*u}_{\mathcal B_i,t}$ and $\eta_{i,t}=\varepsilon_{i,t}-\+\pi_i'\overline{\*u}_{\mathcal A_i,t}$ are the residuals of the regressors and of the outcome when the coefficients $\+\Lambda_i=\+\Gamma_i'(\overline{\*C}_{\mathcal B_i}^+)'$ of the instrument and $\+\pi_i=\overline{\*C}_{\mathcal A_i}^+\+\gamma_i$ of the proxy are known, and that $\+\psi_{i,t}=\+\Xi_i^{-1}\*g_{i,t}\eta_{i,t}$ is the score. To establish part (b), we show that
\begin{enumerate}[label=(\textit{\roman*}),leftmargin=*,itemsep=1pt,topsep=3pt]
\item $\*Q_{i,T}=\*Q_{0i,T}+O_p(T^{-1/2})$, where $\*Q_{0i,T}\coloneqq T^{-1/2}\sum_{t=1}^T\*g_{i,t}\eta_{i,t}$,
\item $\*Q_{0i,T}=O_p(1)$,
\item $\+\Xi_{i,T}\pto\+\Xi_i$.
\end{enumerate}
These three items give part (b), because, $\+\Xi_i$ being nonsingular, they imply that $\sqrt T(\widehat{\+\beta}_i-\+\beta_i)=\+\Xi_i^{-1}\*Q_{0i,T}+o_p(1)$, and $\+\Xi_i^{-1}\*Q_{0i,T}$ is the normalised sum of the score. Item (\textit{ii}) is given by Lemma~\ref{lem:score}(a), so that it remains to show (\textit{i}) and (\textit{iii}), and we do this in two steps. In the first, we remove the factors from $\*Q_{i,T}$ and $\+\Xi_{i,T}$, which is needed because both contain the factors through the regressors and the averages, whereas $\*Q_{0i,T}$ and $\+\Xi_i$ only involve the errors, and in the second, we bound the terms that this leaves.

Consider the first step. The singular value decomposition of the cross moment of the instrument and the proxy is
\begin{align}
\widehat{\+\Sigma}_{\mathcal B_i\mathcal A_i}
 &=\frac1T\widehat{\*F}_{\mathcal B_i}'\widehat{\*F}_{\mathcal A_i}\notag\\
 &=\sum_{p=1}^{k+1}\widehat\sigma_{i,p}\widehat{\*w}_{\mathcal{B}_i,p}\widehat{\*w}_{\mathcal{A}_i,p}',\label{svd}
\end{align}
with $\widehat\sigma_{i,p} \coloneqq \sigma_p(\widehat{\+\Sigma}_{\mathcal B_i\mathcal A_i})$ and orthonormal singular vectors, and we collect the retained singular vectors in $\widehat{\*W}_{\mathcal A_i} \coloneqq (\widehat{\*w}_{\mathcal{A}_i,1},\dots,\widehat{\*w}_{\mathcal{A}_i,\widehat m})$ and $\widehat{\*W}_{\mathcal B_i} \coloneqq (\widehat{\*w}_{\mathcal{B}_i,1},\dots,\widehat{\*w}_{\mathcal{B}_i,\widehat m})$, and the retained singular values in $\widehat{\*S}_i \coloneqq \operatorname{diag}(\widehat\sigma_{i,1},\ldots,\widehat\sigma_{i,\widehat m})$. To keep the notation light, we write $\mathcal A$ and $\mathcal B$ for $\mathcal A_i$ and $\mathcal B_i$ in the rest of the proof. The truncated inverse is then $\widehat{\+\Sigma}_{\mathcal B\mathcal A}^{\dagger}=\widehat{\*W}_{\mathcal A}\widehat{\*S}_i^{-1}\widehat{\*W}_{\mathcal B}'$, so that the residual maker $\*M_i=\*I_T-T^{-1}\widehat{\*F}_{\mathcal A}\widehat{\+\Sigma}_{\mathcal B\mathcal A}^{\dagger}\widehat{\*F}_{\mathcal B}'$ is
\begin{align}
\*M_i
 &=\*I_T-\frac1T\widehat{\*F}_{\mathcal A}\widehat{\*W}_{\mathcal A}\widehat{\*S}_i^{-1}\widehat{\*W}_{\mathcal B}'\widehat{\*F}_{\mathcal B}'.\label{Mstar}
\end{align}
By Lemma \ref{lem:svd}, w.p.a.1, $\widehat m = m$, the matrices $\overline{\*C}_{\mathcal A}\widehat{\*W}_{\mathcal A}$ and $\overline{\*C}_{\mathcal B}\widehat{\*W}_{\mathcal B}$ are nonsingular, and $\widehat\sigma_{i,m}>\widehat\sigma_{i,m+1}$ if $m<k+1$, so that the truncated inverse does not depend on which singular vectors are chosen. Let $\mathcal E_T$ be the event on which this is the case, and on which $\+\Xi_{i,T}$ is nonsingular too, which, as we show at the end of the second step, also happens w.p.a.1. We work on $\mathcal E_T$ throughout, which is without loss of generality, since two sequences of random variables that coincide on $\mathcal E_T$ have the same probability limits, stochastic orders and limiting distributions, so that how the estimator is completed off $\mathcal E_T$ does not matter.

Since $\widehat{\*F}_{\mathcal A}=\*F\overline{\*C}_{\mathcal A}+\overline{\*U}_{\mathcal A}$ and $\widehat{\*F}_{\mathcal B}=\*F\overline{\*C}_{\mathcal B}+\overline{\*U}_{\mathcal B}$, the reduced proxy and the reduced instrument are
\begin{align}
\widehat{\*F}_{\mathcal A}\widehat{\*W}_{\mathcal A}
 &=\*F\overline{\*C}_{\mathcal A}\widehat{\*W}_{\mathcal A}+\overline{\*U}_{\mathcal A}\widehat{\*W}_{\mathcal A},\notag\\
\widehat{\*F}_{\mathcal B}\widehat{\*W}_{\mathcal B}
 &=\*F\overline{\*C}_{\mathcal B}\widehat{\*W}_{\mathcal B}+\overline{\*U}_{\mathcal B}\widehat{\*W}_{\mathcal B}.\label{reduced}
\end{align}
Since $\overline{\*C}_{\mathcal A}\widehat{\*W}_{\mathcal A}$ is an $m\times m$ nonsingular matrix, we can postmultiply the first line by its inverse and solve for the factors, and the same can be done with the second line, which gives
\begin{align}
\*F&=(\widehat{\*F}_{\mathcal A}-\overline{\*U}_{\mathcal A})\widehat{\*W}_{\mathcal A}(\overline{\*C}_{\mathcal A}\widehat{\*W}_{\mathcal A})^{-1}\notag\\
 &=(\widehat{\*F}_{\mathcal B}-\overline{\*U}_{\mathcal B})\widehat{\*W}_{\mathcal B}(\overline{\*C}_{\mathcal B}\widehat{\*W}_{\mathcal B})^{-1}.\label{Fsolve}
\end{align}
The coefficients that appear when \eqref{Fsolve} is multiplied by the loadings of the target are
\begin{align}
\check{\+\pi}_i
 &=\widehat{\*W}_{\mathcal A}(\overline{\*C}_{\mathcal A}\widehat{\*W}_{\mathcal A})^{-1}\+\gamma_i,\notag\\
\check{\+\Pi}_i
 &=\+\Gamma_i'\left[\widehat{\*W}_{\mathcal A}(\overline{\*C}_{\mathcal A}\widehat{\*W}_{\mathcal A})^{-1}\right]',\notag\\
\check{\+\Lambda}_i
 &=\+\Gamma_i'\left[\widehat{\*W}_{\mathcal B}(\overline{\*C}_{\mathcal B}\widehat{\*W}_{\mathcal B})^{-1}\right]',\label{checks}
\end{align}
so that $\*F\+\gamma_i = (\widehat{\*F}_{\mathcal A}-\overline{\*U}_{\mathcal A})\check{\+\pi}_i$, $\*F\+\Gamma_i = (\widehat{\*F}_{\mathcal A}-\overline{\*U}_{\mathcal A})\check{\+\Pi}_i'$ and $\*F\+\Gamma_i = (\widehat{\*F}_{\mathcal B}-\overline{\*U}_{\mathcal B})\check{\+\Lambda}_i'$. Inserting these into the model, we obtain three exact representations,
\begin{align}
\*y_i-\*X_i\+\beta_i
 &=\*F\+\gamma_i+\+\varepsilon_i\notag\\
 &=\widehat{\*F}_{\mathcal A}\check{\+\pi}_i+\+\varepsilon_i-\overline{\*U}_{\mathcal A}\check{\+\pi}_i,\label{repy}\\
\*X_i
 &=\*F\+\Gamma_i+\*V_i\notag\\
 &=\widehat{\*F}_{\mathcal A}\check{\+\Pi}_i'+\*V_i-\overline{\*U}_{\mathcal A}\check{\+\Pi}_i'\label{repxA}\\
 &=\widehat{\*F}_{\mathcal B}\check{\+\Lambda}_i'+\*V_i-\overline{\*U}_{\mathcal B}\check{\+\Lambda}_i'.\label{repxB}
\end{align}
Next, we need the residual maker. Since the singular vectors are orthonormal,
\begin{align}
\frac1T\widehat{\*W}_{\mathcal B}'\widehat{\*F}_{\mathcal B}'\widehat{\*F}_{\mathcal A}\widehat{\*W}_{\mathcal A}
 &=\widehat{\*S}_i,\label{svdS}
\end{align}
so that $\*M_i$ annihilates the reduced proxy from the right,
\begin{align}
\*M_i\widehat{\*F}_{\mathcal A}\widehat{\*W}_{\mathcal A}
 &=\widehat{\*F}_{\mathcal A}\widehat{\*W}_{\mathcal A}
   -\widehat{\*F}_{\mathcal A}\widehat{\*W}_{\mathcal A}\widehat{\*S}_i^{-1}\left(\frac1T\widehat{\*W}_{\mathcal B}'\widehat{\*F}_{\mathcal B}'\widehat{\*F}_{\mathcal A}\widehat{\*W}_{\mathcal A}\right)\notag\\
 &=\widehat{\*F}_{\mathcal A}\widehat{\*W}_{\mathcal A}-\widehat{\*F}_{\mathcal A}\widehat{\*W}_{\mathcal A}\widehat{\*S}_i^{-1}\widehat{\*S}_i\notag\\
 &=\*0,\label{annA}
\end{align}
and the reduced instrument from the left,
\begin{align}
\widehat{\*W}_{\mathcal B}'\widehat{\*F}_{\mathcal B}'\*M_i
 &=\widehat{\*W}_{\mathcal B}'\widehat{\*F}_{\mathcal B}'
   -\left(\frac1T\widehat{\*W}_{\mathcal B}'\widehat{\*F}_{\mathcal B}'\widehat{\*F}_{\mathcal A}\widehat{\*W}_{\mathcal A}\right)\widehat{\*S}_i^{-1}\widehat{\*W}_{\mathcal B}'\widehat{\*F}_{\mathcal B}'\notag\\
 &=\widehat{\*W}_{\mathcal B}'\widehat{\*F}_{\mathcal B}'-\widehat{\*S}_i\widehat{\*S}_i^{-1}\widehat{\*W}_{\mathcal B}'\widehat{\*F}_{\mathcal B}'\notag\\
 &=\*0.\label{annB}
\end{align}
Since $\check{\+\pi}_i$ and $\check{\+\Pi}_i'$ are both $\widehat{\*W}_{\mathcal A}$ times a matrix, while $\check{\+\Lambda}_i$ is a matrix times $\widehat{\*W}_{\mathcal B}'$, this means that $\*M_i\widehat{\*F}_{\mathcal A}\check{\+\pi}_i$, $\*M_i\widehat{\*F}_{\mathcal A}\check{\+\Pi}_i'$ and $\check{\+\Lambda}_i\widehat{\*F}_{\mathcal B}'\*M_i$ are all zero. Hence, premultiplying \eqref{repy} and \eqref{repxA} by $\*M_i$, and postmultiplying the transpose of \eqref{repxB} by $\*M_i$, the factors drop out,
\begin{align}
\*M_i(\*y_i-\*X_i\+\beta_i)
 &=\*M_i(\+\varepsilon_i-\overline{\*U}_{\mathcal A}\check{\+\pi}_i),\notag\\
\*M_i\*X_i
 &=\*M_i(\*V_i-\overline{\*U}_{\mathcal A}\check{\+\Pi}_i'),\notag\\
\*X_i'\*M_i
 &=(\*V_i-\overline{\*U}_{\mathcal B}\check{\+\Lambda}_i')'\*M_i.\label{purged}
\end{align}
We denote the rows of the three purged errors by
\begin{align}
\check{\*g}_{i,t}&=\*v_{i,t}-\check{\+\Lambda}_i\overline{\*u}_{\mathcal B,t},\notag\\
\check\eta_{i,t}&=\varepsilon_{i,t}-\check{\+\pi}_i'\overline{\*u}_{\mathcal A,t},\notag\\
\check{\+\nu}_{i,t}&=\*v_{i,t}-\check{\+\Pi}_i\overline{\*u}_{\mathcal A,t}.\label{checkrows}
\end{align}
of which the first two differ from $\*g_{i,t}$ and $\eta_{i,t}$ only through the coefficients, as
\begin{align}
\check{\*g}_{i,t}&=\*g_{i,t}-(\check{\+\Lambda}_i-\+\Lambda_i)\overline{\*u}_{\mathcal B,t},\notag\\
\check\eta_{i,t}&=\eta_{i,t}-\overline{\*u}_{\mathcal A,t}'(\check{\+\pi}_i-\+\pi_i),\label{checkdiff}
\end{align}

We can now expand the numerator, by inserting \eqref{purged} and \eqref{Mstar} into $\*Q_{i,T}$, writing the products as sums over time, and then inserting \eqref{checkdiff} into the first sum,
\begin{align}
\*Q_{i,T}
 &=\frac1{\sqrt T}(\*V_i-\overline{\*U}_{\mathcal B}\check{\+\Lambda}_i')'\*M_i(\+\varepsilon_i-\overline{\*U}_{\mathcal A}\check{\+\pi}_i)\notag\\
 &=\frac1{\sqrt T}\sum_{t=1}^T\check{\*g}_{i,t}\check\eta_{i,t}
   -\sqrt T\left(\frac1T\sum_{t=1}^T\check{\*g}_{i,t}\widehat{\*f}_{\mathcal A,t}'\widehat{\*W}_{\mathcal A}\right)
   \widehat{\*S}_i^{-1}
   \left(\frac1T\sum_{t=1}^T\widehat{\*W}_{\mathcal B}'\widehat{\*f}_{\mathcal B,t}\check\eta_{i,t}\right)\notag\\
 &=\frac1{\sqrt T}\sum_{t=1}^T\*g_{i,t}\eta_{i,t}
   -\left(\frac1T\sum_{t=1}^T\*g_{i,t}\overline{\*u}_{\mathcal A,t}'\right)\sqrt T(\check{\+\pi}_i-\+\pi_i)\notag\\
 &\quad-\sqrt T(\check{\+\Lambda}_i-\+\Lambda_i)\left(\frac1T\sum_{t=1}^T\overline{\*u}_{\mathcal B,t}\eta_{i,t}\right)\notag\\
 &\quad+\sqrt T(\check{\+\Lambda}_i-\+\Lambda_i)\left(\frac1T\sum_{t=1}^T\overline{\*u}_{\mathcal B,t}\overline{\*u}_{\mathcal A,t}'\right)(\check{\+\pi}_i-\+\pi_i)\notag\\
 &\quad-\sqrt T\left(\frac1T\sum_{t=1}^T\check{\*g}_{i,t}\widehat{\*f}_{\mathcal A,t}'\widehat{\*W}_{\mathcal A}\right)
   \widehat{\*S}_i^{-1}
   \left(\frac1T\sum_{t=1}^T\widehat{\*W}_{\mathcal B}'\widehat{\*f}_{\mathcal B,t}\check\eta_{i,t}\right)\notag\\
 &=\*Q_{0i,T}-\*Q_{1i,T}-\*Q_{2i,T}+\*Q_{3i,T}-\*Q_{4i,T},\label{Qexp}
\end{align}
with implicit definitions of $\*Q_{0i,T},\ldots,\*Q_{4i,T}$. The denominator is expanded in the same way, except that there is no need to separate the checked coefficients from their limits, as we only need its probability limit, which gives
\begin{align}
\+\Xi_{i,T}
 &=\frac1T(\*V_i-\overline{\*U}_{\mathcal B}\check{\+\Lambda}_i')'\*M_i(\*V_i-\overline{\*U}_{\mathcal A}\check{\+\Pi}_i')\notag\\
 &=\frac1T\sum_{t=1}^T\check{\*g}_{i,t}\check{\+\nu}_{i,t}'
   -\left(\frac1T\sum_{t=1}^T\check{\*g}_{i,t}\widehat{\*f}_{\mathcal A,t}'\widehat{\*W}_{\mathcal A}\right)
   \widehat{\*S}_i^{-1}
   \left(\frac1T\sum_{t=1}^T\widehat{\*W}_{\mathcal B}'\widehat{\*f}_{\mathcal B,t}\check{\+\nu}_{i,t}'\right)\notag\\
 &=\frac1T\sum_{t=1}^T\*v_{i,t}\*v_{i,t}'
   -\left(\frac1T\sum_{t=1}^T\*v_{i,t}\overline{\*u}_{\mathcal A,t}'\right)\check{\+\Pi}_i'
\notag\\
 &\quad-\check{\+\Lambda}_i\left(\frac1T\sum_{t=1}^T\overline{\*u}_{\mathcal B,t}\*v_{i,t}'\right)
   +\check{\+\Lambda}_i\left(\frac1T\sum_{t=1}^T\overline{\*u}_{\mathcal B,t}\overline{\*u}_{\mathcal A,t}'\right)\check{\+\Pi}_i'\notag\\
 &\quad-\left(\frac1T\sum_{t=1}^T\check{\*g}_{i,t}\widehat{\*f}_{\mathcal A,t}'\widehat{\*W}_{\mathcal A}\right)
   \widehat{\*S}_i^{-1}
   \left(\frac1T\sum_{t=1}^T\widehat{\*W}_{\mathcal B}'\widehat{\*f}_{\mathcal B,t}\check{\+\nu}_{i,t}'\right)\notag\\
 &=\+\Xi_{0i,T}-\+\Xi_{1i,T}-\+\Xi_{2i,T}+\+\Xi_{3i,T}-\+\Xi_{4i,T},\label{Rexp}
\end{align}
again with implicit definitions. This completes the first step.

Consider the second step, in which we show that $\*Q_{1i,T},\ldots,\*Q_{4i,T}$ are all $O_p(T^{-1/2})$, which gives (\textit{i}), and that $\+\Xi_{0i,T}-\+\Xi_{2i,T}\pto\+\Xi_i$, while $\+\Xi_{1i,T}$, $\+\Xi_{3i,T}$ and $\+\Xi_{4i,T}$ are all $o_p(1)$, which gives (\textit{iii}). We will use two sets of rates repeatedly, the first of which concerns the checked coefficients, for which, with $\+\Pi_i \coloneqq \+\Gamma_i'(\overline{\*C}_{\mathcal A}^+)'$, Lemma \ref{lem:svd}(c) gives
\begin{align}
\|\check{\+\pi}_i-\+\pi_i\|
 &=\left\|\left[\widehat{\*W}_{\mathcal A}(\overline{\*C}_{\mathcal A}\widehat{\*W}_{\mathcal A})^{-1}-\overline{\*C}_{\mathcal A}^+\right]\+\gamma_i\right\|\notag\\
 &\le\left\|\widehat{\*W}_{\mathcal A}(\overline{\*C}_{\mathcal A}\widehat{\*W}_{\mathcal A})^{-1}-\overline{\*C}_{\mathcal A}^+\right\|\|\+\gamma_i\|\notag\\
 &=O_p(T^{-1/2}),\label{pirate}
\end{align}
and, in the same way,
\begin{align}
\|\check{\+\Pi}_i-\+\Pi_i\|
 &=\left\|\+\Gamma_i'\left[\widehat{\*W}_{\mathcal A}(\overline{\*C}_{\mathcal A}\widehat{\*W}_{\mathcal A})^{-1}-\overline{\*C}_{\mathcal A}^+\right]'\right\|\notag\\
 &\le\|\+\Gamma_i\|\left\|\widehat{\*W}_{\mathcal A}(\overline{\*C}_{\mathcal A}\widehat{\*W}_{\mathcal A})^{-1}-\overline{\*C}_{\mathcal A}^+\right\|\notag\\
 &=O_p(T^{-1/2}),\notag\\
\|\check{\+\Lambda}_i-\+\Lambda_i\|
 &=\left\|\+\Gamma_i'\left[\widehat{\*W}_{\mathcal B}(\overline{\*C}_{\mathcal B}\widehat{\*W}_{\mathcal B})^{-1}-\overline{\*C}_{\mathcal B}^+\right]'\right\|\notag\\
 &\le\|\+\Gamma_i\|\left\|\widehat{\*W}_{\mathcal B}(\overline{\*C}_{\mathcal B}\widehat{\*W}_{\mathcal B})^{-1}-\overline{\*C}_{\mathcal B}^+\right\|\notag\\
 &=O_p(T^{-1/2}),\label{coefrates}
\end{align}
so that, the limits being nonrandom, all three checked coefficients are $O_p(1)$. The second set concerns the sample moments. By Assumption \ref{ass:clusters}(c), the three products of idiosyncratic processes that the assumption makes uncorrelated satisfy
\begin{align}
\left\|\frac1T\sum_{t=1}^T\*v_{i,t}\overline{\*u}_{\mathcal A,t}'\right\|&=O_p(T^{-1/2}),\notag\\
\left\|\frac1T\sum_{t=1}^T\overline{\*u}_{\mathcal B,t}\varepsilon_{i,t}\right\|&=O_p(T^{-1/2}),\notag\\
\left\|\frac1T\sum_{t=1}^T\overline{\*u}_{\mathcal B,t}\overline{\*u}_{\mathcal A,t}'\right\|&=O_p(T^{-1/2}),\label{fourerrors}
\end{align}
which is \eqref{case4} written as sums over time, whereas the fourth such product, that of the noise of the instrument with the regressor errors of the target, is left unrestricted, and satisfies $T^{-1}\sum_{t=1}^T\overline{\*u}_{\mathcal B,t}\*v_{i,t}'\pto\+\Sigma_{\mathcal B v,i}$ by the ergodic theorem. By Lemma \ref{lem:moments}(b) and Lemma \ref{lem:avg}(a), the products of the factors and the errors satisfy
\begin{align}
\left\|\frac1T\sum_{t=1}^T\*f_t\varepsilon_{i,t}\right\|&=O_p(T^{-1/2}),\notag\\
\left\|\frac1T\sum_{t=1}^T\*f_t\*v_{i,t}'\right\|&=O_p(T^{-1/2}),\notag\\
\left\|\frac1T\sum_{t=1}^T\*f_t\overline{\*u}_{\mathcal A,t}'\right\|&=O_p(T^{-1/2}),\notag\\
\left\|\frac1T\sum_{t=1}^T\*f_t\overline{\*u}_{\mathcal B,t}'\right\|&=O_p(T^{-1/2}),\label{fourfactors}
\end{align}

We start with the numerator, for which Lemma \ref{lem:score}(a) gives
\begin{align}
\*Q_{0i,T}
 &=\frac1{\sqrt T}\sum_{t=1}^T\*g_{i,t}\eta_{i,t}\notag\\
 &=O_p(1).\label{Q0}
\end{align}
Next up is $\*Q_{1i,T}$, in which, since $\*g_{i,t} = \*v_{i,t}-\+\Lambda_i\overline{\*u}_{\mathcal B,t}$, the moment is a combination of two of the moments in \eqref{fourerrors}, so that
\begin{align}
\|\*Q_{1i,T}\|
 &\le\left\|\frac1T\sum_{t=1}^T\*g_{i,t}\overline{\*u}_{\mathcal A,t}'\right\|\sqrt T\|\check{\+\pi}_i-\+\pi_i\|\notag\\
 &\le\left(\left\|\frac1T\sum_{t=1}^T\*v_{i,t}\overline{\*u}_{\mathcal A,t}'\right\|+\|\+\Lambda_i\|\left\|\frac1T\sum_{t=1}^T\overline{\*u}_{\mathcal B,t}\overline{\*u}_{\mathcal A,t}'\right\|\right)\sqrt T\|\check{\+\pi}_i-\+\pi_i\|\notag\\
 &=O_p(T^{-1/2})O_p(1)\notag\\
 &=O_p(T^{-1/2}).\label{Q1rate}
\end{align}
The same steps apply to $\*Q_{2i,T}$, as, since $\eta_{i,t} = \varepsilon_{i,t}-\overline{\*u}_{\mathcal A,t}'\+\pi_i$,
\begin{align}
\|\*Q_{2i,T}\|
 &\le\sqrt T\|\check{\+\Lambda}_i-\+\Lambda_i\|\left\|\frac1T\sum_{t=1}^T\overline{\*u}_{\mathcal B,t}\eta_{i,t}\right\|\notag\\
 &\le\sqrt T\|\check{\+\Lambda}_i-\+\Lambda_i\|\left(\left\|\frac1T\sum_{t=1}^T\overline{\*u}_{\mathcal B,t}\varepsilon_{i,t}\right\|+\left\|\frac1T\sum_{t=1}^T\overline{\*u}_{\mathcal B,t}\overline{\*u}_{\mathcal A,t}'\right\|\|\+\pi_i\|\right)\notag\\
 &=O_p(1)O_p(T^{-1/2})\notag\\
 &=O_p(T^{-1/2}).\label{Q2rate}
\end{align}
The third term has a coefficient error on each side, and is therefore even smaller,
\begin{align}
\|\*Q_{3i,T}\|
 &\le\sqrt T\|\check{\+\Lambda}_i-\+\Lambda_i\|\left\|\frac1T\sum_{t=1}^T\overline{\*u}_{\mathcal B,t}\overline{\*u}_{\mathcal A,t}'\right\|\|\check{\+\pi}_i-\+\pi_i\|\notag\\
 &=O_p(1)O_p(T^{-1/2})O_p(T^{-1/2})\notag\\
 &=O_p(T^{-1}).\label{Q3rate}
\end{align}

Only the projection term $\*Q_{4i,T}$ remains, which is $\sqrt T$ times the product of three matrices, and we take them one at a time. The first is the moment of the purged regressor error and the reduced proxy. Using $\widehat{\*f}_{\mathcal A,t} = \overline{\*C}_{\mathcal A}'\*f_t+\overline{\*u}_{\mathcal A,t}$ and $\check{\*g}_{i,t}=\*v_{i,t}-\check{\+\Lambda}_i\overline{\*u}_{\mathcal B,t}$,
\begin{align}
\frac1T\sum_{t=1}^T\check{\*g}_{i,t}\widehat{\*f}_{\mathcal A,t}'\widehat{\*W}_{\mathcal A}
 &=\frac1T\sum_{t=1}^T(\*v_{i,t}-\check{\+\Lambda}_i\overline{\*u}_{\mathcal B,t})(\*f_t'\overline{\*C}_{\mathcal A}+\overline{\*u}_{\mathcal A,t}')\widehat{\*W}_{\mathcal A}\notag\\
 &=\frac1T\sum_{t=1}^T\*v_{i,t}\*f_t'\overline{\*C}_{\mathcal A}\widehat{\*W}_{\mathcal A}
   +\frac1T\sum_{t=1}^T\*v_{i,t}\overline{\*u}_{\mathcal A,t}'\widehat{\*W}_{\mathcal A}\notag\\
 &\quad-\check{\+\Lambda}_i\frac1T\sum_{t=1}^T\overline{\*u}_{\mathcal B,t}\*f_t'\overline{\*C}_{\mathcal A}\widehat{\*W}_{\mathcal A}
   -\check{\+\Lambda}_i\frac1T\sum_{t=1}^T\overline{\*u}_{\mathcal B,t}\overline{\*u}_{\mathcal A,t}'\widehat{\*W}_{\mathcal A}.\label{P1}
\end{align}
Since $\widehat{\*W}_{\mathcal A}$ has orthonormal columns, its spectral norm is one, and we can bound the four terms one by one,
\begin{align}
\left\|\frac1T\sum_{t=1}^T\check{\*g}_{i,t}\widehat{\*f}_{\mathcal A,t}'\widehat{\*W}_{\mathcal A}\right\|
 &\le\left\|\frac1T\sum_{t=1}^T\*v_{i,t}\*f_t'\right\|\|\overline{\*C}_{\mathcal A}\|
   +\left\|\frac1T\sum_{t=1}^T\*v_{i,t}\overline{\*u}_{\mathcal A,t}'\right\|\notag\\
 &\quad+\|\check{\+\Lambda}_i\|\left\|\frac1T\sum_{t=1}^T\overline{\*u}_{\mathcal B,t}\*f_t'\right\|\|\overline{\*C}_{\mathcal A}\|
   +\|\check{\+\Lambda}_i\|\left\|\frac1T\sum_{t=1}^T\overline{\*u}_{\mathcal B,t}\overline{\*u}_{\mathcal A,t}'\right\|\notag\\
 &=O_p(T^{-1/2}),\label{P1rate}
\end{align}
where the last step follows from the rates of the checked coefficients and of the sample moments in \eqref{fourerrors} and \eqref{fourfactors}. The third matrix is the moment of the reduced instrument and the purged error. Using $\widehat{\*f}_{\mathcal B,t} = \overline{\*C}_{\mathcal B}'\*f_t+\overline{\*u}_{\mathcal B,t}$ and $\check\eta_{i,t}=\varepsilon_{i,t}-\check{\+\pi}_i'\overline{\*u}_{\mathcal A,t}$,
\begin{align}
\frac1T\sum_{t=1}^T\widehat{\*W}_{\mathcal B}'\widehat{\*f}_{\mathcal B,t}\check\eta_{i,t}
 &=\widehat{\*W}_{\mathcal B}'\frac1T\sum_{t=1}^T(\overline{\*C}_{\mathcal B}'\*f_t+\overline{\*u}_{\mathcal B,t})(\varepsilon_{i,t}-\overline{\*u}_{\mathcal A,t}'\check{\+\pi}_i)\notag\\
 &=\widehat{\*W}_{\mathcal B}'\overline{\*C}_{\mathcal B}'\frac1T\sum_{t=1}^T\*f_t\varepsilon_{i,t}
   +\widehat{\*W}_{\mathcal B}'\frac1T\sum_{t=1}^T\overline{\*u}_{\mathcal B,t}\varepsilon_{i,t}\notag\\
 &\quad-\widehat{\*W}_{\mathcal B}'\overline{\*C}_{\mathcal B}'\frac1T\sum_{t=1}^T\*f_t\overline{\*u}_{\mathcal A,t}'\check{\+\pi}_i
   -\widehat{\*W}_{\mathcal B}'\frac1T\sum_{t=1}^T\overline{\*u}_{\mathcal B,t}\overline{\*u}_{\mathcal A,t}'\check{\+\pi}_i,\label{P2}
\end{align}
and the same reasoning gives
\begin{align}
\left\|\frac1T\sum_{t=1}^T\widehat{\*W}_{\mathcal B}'\widehat{\*f}_{\mathcal B,t}\check\eta_{i,t}\right\|
 &\le\|\overline{\*C}_{\mathcal B}\|\left\|\frac1T\sum_{t=1}^T\*f_t\varepsilon_{i,t}\right\|
   +\left\|\frac1T\sum_{t=1}^T\overline{\*u}_{\mathcal B,t}\varepsilon_{i,t}\right\|\notag\\
 &\quad+\|\overline{\*C}_{\mathcal B}\|\left\|\frac1T\sum_{t=1}^T\*f_t\overline{\*u}_{\mathcal A,t}'\right\|\|\check{\+\pi}_i\|
   +\left\|\frac1T\sum_{t=1}^T\overline{\*u}_{\mathcal B,t}\overline{\*u}_{\mathcal A,t}'\right\|\|\check{\+\pi}_i\|\notag\\
 &=O_p(T^{-1/2}).\label{P2rate}
\end{align}
The factors only enter through their products with the errors, which is why no rate for $\*S_{f,T}$ is needed. The matrix in the middle is the inverse of the retained singular values, and since $\widehat\sigma_{i,m}\pto\sigma_m(\+\Sigma_{\mathcal B\mathcal A})>0$ by Lemma \ref{lem:svd}(b),
\begin{align}
\|\widehat{\*S}_i^{-1}\|
 &=\left(\sum_{p=1}^m\widehat\sigma_{i,p}^{-2}\right)^{1/2}\notag\\
 &\le\sqrt m\,\widehat\sigma_{i,m}^{-1}\notag\\
 &=O_p(1).\label{Sinv}
\end{align}
which is where the truncation is needed, as only singular values with positive limits are inverted. Hence,
\begin{align}
\|\*Q_{4i,T}\|
 &\le\sqrt T\left\|\frac1T\sum_{t=1}^T\check{\*g}_{i,t}\widehat{\*f}_{\mathcal A,t}'\widehat{\*W}_{\mathcal A}\right\|\|\widehat{\*S}_i^{-1}\|\left\|\frac1T\sum_{t=1}^T\widehat{\*W}_{\mathcal B}'\widehat{\*f}_{\mathcal B,t}\check\eta_{i,t}\right\|\notag\\
 &=\sqrt T\,O_p(T^{-1/2})O_p(1)O_p(T^{-1/2})\notag\\
 &=O_p(T^{-1/2}).\label{Q4rate}
\end{align}
By adding the results, \eqref{Qexp} becomes
\begin{align}
\*Q_{i,T}
 &=\*Q_{0i,T}-\*Q_{1i,T}-\*Q_{2i,T}+\*Q_{3i,T}-\*Q_{4i,T}\notag\\
 &=\*Q_{0i,T}+O_p(T^{-1/2})+O_p(T^{-1/2})+O_p(T^{-1})+O_p(T^{-1/2})\notag\\
 &=\*Q_{0i,T}+O_p(T^{-1/2})\label{Qrate}\\
 &=O_p(1),\label{Qbounded}
\end{align}
where the last line uses $\*Q_{0i,T}=O_p(1)$. This establishes (\textit{i}).

We now move on to the denominator, and start with $\+\Xi_{0i,T}$ and $\+\Xi_{2i,T}$, the own moment of the regressor error and its moment with the noise of the instrument. Since $T^{-1}\sum_{t=1}^T\*v_{i,t}\*v_{i,t}'\pto\+\Sigma_{v,i}$ by Lemma \ref{lem:moments}(a), $T^{-1}\sum_{t=1}^T\overline{\*u}_{\mathcal B,t}\*v_{i,t}'\pto\+\Sigma_{\mathcal B v,i}$ and $\check{\+\Lambda}_i\pto\+\Lambda_i$,
\begin{align}
\+\Xi_{0i,T}-\+\Xi_{2i,T}&=\frac1T\sum_{t=1}^T\*v_{i,t}\*v_{i,t}'-\check{\+\Lambda}_i\left(\frac1T\sum_{t=1}^T\overline{\*u}_{\mathcal B,t}\*v_{i,t}'\right)\notag\\
&\pto\+\Sigma_{v,i}-\+\Lambda_i\+\Sigma_{\mathcal B v,i}\notag\\
&=\+\Xi_i.\label{R0}
\end{align}
The terms $\+\Xi_{1i,T}$ and $\+\Xi_{3i,T}$ are products of uncorrelated processes multiplied by checked coefficients that are $O_p(1)$, so that, by \eqref{fourerrors},
\begin{align}
\|\+\Xi_{1i,T}\|&\leq\left\|\frac1T\sum_{t=1}^T\*v_{i,t}\overline{\*u}_{\mathcal A,t}'\right\|\|\check{\+\Pi}_i\|\notag\\
&=O_p(T^{-1/2}),\notag\\
\|\+\Xi_{3i,T}\|&\leq\|\check{\+\Lambda}_i\|\left\|\frac1T\sum_{t=1}^T\overline{\*u}_{\mathcal B,t}\overline{\*u}_{\mathcal A,t}'\right\|\|\check{\+\Pi}_i\|\notag\\
&=O_p(T^{-1/2}).\label{R123}
\end{align}
Only the projection term $\+\Xi_{4i,T}$ remains. Its first two matrices are the same as in $\*Q_{4i,T}$, and are $O_p(T^{-1/2})$ and $O_p(1)$, respectively, while the third is
\begin{align}
\frac1T\sum_{t=1}^T\widehat{\*W}_{\mathcal B}'\widehat{\*f}_{\mathcal B,t}\check{\+\nu}_{i,t}'
 &=\widehat{\*W}_{\mathcal B}'\overline{\*C}_{\mathcal B}'\frac1T\sum_{t=1}^T\*f_t\*v_{i,t}'
   +\widehat{\*W}_{\mathcal B}'\frac1T\sum_{t=1}^T\overline{\*u}_{\mathcal B,t}\*v_{i,t}'\notag\\
 &\quad-\widehat{\*W}_{\mathcal B}'\overline{\*C}_{\mathcal B}'\frac1T\sum_{t=1}^T\*f_t\overline{\*u}_{\mathcal A,t}'\check{\+\Pi}_i'
   -\widehat{\*W}_{\mathcal B}'\frac1T\sum_{t=1}^T\overline{\*u}_{\mathcal B,t}\overline{\*u}_{\mathcal A,t}'\check{\+\Pi}_i',\label{P3}
\end{align}
which has the same structure as \eqref{P2}, with $\*v_{i,t}'$ and $\check{\+\Pi}_i'$ in place of $\varepsilon_{i,t}$ and $\check{\+\pi}_i$, except that the moment in its second term, that of the noise of the instrument with the regressor errors of the target, converges to $\+\Sigma_{\mathcal B v,i}$, which need not be zero. The third matrix is therefore $O_p(1)$ rather than $O_p(T^{-1/2})$, and so
\begin{align}
\|\+\Xi_{4i,T}\|&\leq\left\|\frac1T\sum_{t=1}^T\check{\*g}_{i,t}\widehat{\*f}_{\mathcal A,t}'\widehat{\*W}_{\mathcal A}\right\|\|\widehat{\*S}_i^{-1}\|\left\|\frac1T\sum_{t=1}^T\widehat{\*W}_{\mathcal B}'\widehat{\*f}_{\mathcal B,t}\check{\+\nu}_{i,t}'\right\|\notag\\
&=O_p(T^{-1/2})O_p(1)O_p(1)\notag\\
&=O_p(T^{-1/2}).\label{R4rate}
\end{align}
By adding the results, \eqref{Rexp} becomes
\begin{align}
\+\Xi_{i,T}&=\+\Xi_{0i,T}-\+\Xi_{2i,T}-\+\Xi_{1i,T}+\+\Xi_{3i,T}-\+\Xi_{4i,T}\notag\\
&=\+\Xi_i+o_p(1)+O_p(T^{-1/2})\notag\\
&=\+\Xi_i+o_p(1).\label{denrate}
\end{align}
which establishes (\textit{iii}). Since $\+\Xi_i$ is nonsingular by Assumption \ref{ass:clusters}(d), $\+\Xi_{i,T}$ is nonsingular w.p.a.1, which is the last part of the event $\mathcal E_T$, and its inverse is $O_p(1)$. Hence, by the identity $\*A^{-1}-\*B^{-1}=\*A^{-1}(\*B-\*A)\*B^{-1}$,
\begin{align}
\|\+\Xi_{i,T}^{-1}-\+\Xi_i^{-1}\|&=\|\+\Xi_{i,T}^{-1}(\+\Xi_i-\+\Xi_{i,T})\+\Xi_i^{-1}\|\notag\\
&\leq\|\+\Xi_{i,T}^{-1}\|\|\+\Xi_i-\+\Xi_{i,T}\|\|\+\Xi_i^{-1}\|\notag\\
&=O_p(1)o_p(1)O(1)\notag\\
&=o_p(1).\label{invrate}
\end{align}

We can now put the three items together. Since $\*Q_{i,T}=\*Q_{0i,T}+O_p(T^{-1/2})$, $\*Q_{0i,T}=O_p(1)$ and $\|\+\Xi_{i,T}^{-1}-\+\Xi_i^{-1}\|=o_p(1)$,
\begin{align}
\sqrt T(\widehat{\+\beta}_i-\+\beta_i)&=\+\Xi_{i,T}^{-1}\*Q_{i,T}\notag\\
&=\+\Xi_i^{-1}\*Q_{0i,T}+\+\Xi_{i,T}^{-1}(\*Q_{i,T}-\*Q_{0i,T})+(\+\Xi_{i,T}^{-1}-\+\Xi_i^{-1})\*Q_{0i,T}\notag\\
&=\+\Xi_i^{-1}\*Q_{0i,T}+O_p(1)O_p(T^{-1/2})+o_p(1)O_p(1)\notag\\
&=\frac1{\sqrt T}\sum_{t=1}^T\+\psi_{i,t}+o_p(1),\label{betarem}
\end{align}
and dividing by $\sqrt T$ gives the expansion in part (b). Since the leading term is $O_p(1)$, we also have $\sqrt T(\widehat{\+\beta}_i-\+\beta_i) = O_p(1)$.

Next up is part (c). Since $N$ is fixed, we can stack the expansion in part (b) over $i$, and Lemma \ref{lem:score}(b) together with Slutsky's theorem gives
\begin{align}
\sqrt T\begin{pmatrix}
\widehat{\+\beta}_1-\+\beta_1\\ \vdots\\
\widehat{\+\beta}_N-\+\beta_N
\end{pmatrix}
 &=\frac1{\sqrt T}\sum_{t=1}^T\+\psi_t+o_p(1)\notag\\
 &\dto \mathcal N(\*0,\+\Omega).\label{jointlimit}
\end{align}
where $\+\Omega$ need not be nonsingular. Only part (d) remains. Averaging the expansion in part (b) over $i$ gives
\begin{align}
\sqrt T(\widehat{\+\beta}_{\mathrm{MG}}-\overline{\+\beta})
 &=\frac1{\sqrt T}\sum_{t=1}^T\frac1N\sum_{i=1}^N\+\psi_{i,t}+o_p(1)\notag\\
 &\dto \mathcal N(\*0,\+\Omega_{\mathrm{MG}}),\label{MGlimit}
\end{align}
because the average of the scores is a fixed linear combination of $\+\psi_t$, so that, by Lemma \ref{lem:score}(b) and the continuous mapping theorem, its limit is normal with covariance matrix $N^{-2}\sum_{i=1}^N\sum_{j=1}^N\+\Omega_{ij}=\+\Omega_{\mathrm{MG}}$.

Finally, consider the case $m=0$, in which there are no factors, so that $\*X_i=\*V_i$, $\*y_i-\*X_i\+\beta_i=\+\varepsilon_i$, $\*g_{i,t}=\*v_{i,t}$, $\eta_{i,t}=\varepsilon_{i,t}$ and $\+\Xi_i=\+\Sigma_{v,i}$, because $\+\Lambda_i=\*0$. On the event $\{\widehat m=0\}$, whose probability goes to one by Lemma \ref{lem:svd}(b), $\widehat{\+\Sigma}_{\mathcal B_i\mathcal A_i}^{\dagger}=\*0$ and $\*M_i=\*I_T$, and therefore
\begin{align}
\sqrt T(\widehat{\+\beta}_i-\+\beta_i)
 &=\left(\frac1T\*V_i'\*V_i\right)^{-1}\frac1{\sqrt T}\sum_{t=1}^T\*v_{i,t}\varepsilon_{i,t}\notag\\
 &=\+\Sigma_{v,i}^{-1}\frac1{\sqrt T}\sum_{t=1}^T\*v_{i,t}\varepsilon_{i,t}+o_p(1)\notag\\
 &=\frac1{\sqrt T}\sum_{t=1}^T\+\psi_{i,t}+o_p(1),\label{nofactor}
\end{align}
by Lemma \ref{lem:moments}(a) and Lemma \ref{lem:score}(a), which is the expansion in part (b), and parts (c) and (d) follow from it as before. On the same event, $\*Q_{i,T}=\*Q_{0i,T}$ and $\+\Xi_{i,T}=T^{-1}\*V_i'\*V_i$, so that \eqref{Qrate}, \eqref{Qbounded} and \eqref{denrate} hold in this case too. This completes the proof.
\end{proof}

\subsection*{Proof of Proposition~\ref{prop:hac}}
\begin{proof}The proposition states that $\widehat{\+\Omega}\pto\+\Omega$. To show this, we first reduce the problem to the long run covariance matrix of the product $\+\phi_{i,t}=\*g_{i,t}\eta_{i,t}$ of the residuals, and then bound the error of its Bartlett estimator by three terms, each of which we show to be $o_p(1)$. Let $\widehat{\+\phi}_{i,t} \coloneqq (\*x_{i,t}-\widehat{\+\Lambda}_i\widehat{\*f}_{\mathcal B_i,t})\widehat\eta_{i,t}$, and let $\+\phi_t$ and $\widehat{\+\phi}_t$ stack $\+\phi_{i,t}$ and $\widehat{\+\phi}_{i,t}$ over $i$. With $\*D=\operatorname{diag}(\+\Xi_1^{-1},\ldots,\+\Xi_N^{-1})$ and $\widehat{\*D} \coloneqq \operatorname{diag}(\+\Xi_{1,T}^{-1},\ldots,\+\Xi_{N,T}^{-1})$, where $\+\Xi_{i,T}=T^{-1}\*X_i'\*M_i\*X_i$, we have $\+\psi_t=\*D\+\phi_t$ and $\widehat{\+\psi}_t=\widehat{\*D}\widehat{\+\phi}_t$, so that
\begin{align}
\+\Omega&=\*D\+\Omega_\phi\*D',\notag\\
\widehat{\+\Omega}&=\widehat{\*D}\widehat{\+\Omega}_\phi\widehat{\*D}',\label{hacsandwich}
\end{align}
where $\+\Omega_\phi$ is the long run covariance matrix of $\+\phi_t$ and $\widehat{\+\Omega}_\phi$ is the Bartlett estimator \eqref{eq:hac} with $\widehat{\+\phi}_t$ in place of $\widehat{\+\psi}_t$. Since $\+\Xi_{i,T}\pto\+\Xi_i$ for every $i$, as we show in the proof of Theorem~\ref{thm:cg}, $\widehat{\*D}\pto\*D$, and it therefore suffices to show that $\widehat{\+\Omega}_\phi\pto\+\Omega_\phi$. Let
\begin{align}
\widehat{\*G}^\phi_h& \coloneqq \frac1T\sum_{t=h+1}^T\widehat{\+\phi}_t\widehat{\+\phi}_{t-h}',\notag\\
\widetilde{\*G}^\phi_h& \coloneqq \frac1T\sum_{t=h+1}^T\+\phi_t\+\phi_{t-h}',\notag\\
\*G^\phi_h& \coloneqq \mathbb E(\+\phi_t\+\phi_{t-h}'),\label{hacG}
\end{align}
and let $\widetilde{\+\Omega}_\phi$ be \eqref{eq:hac} with $\widetilde{\*G}^\phi_h$ in place of $\widehat{\*G}_h$. Since the Bartlett weights lie in $[0,1]$,
\begin{align}
\|\widehat{\+\Omega}_\phi-\+\Omega_\phi\|
 &\le\|\mathbb E\widetilde{\+\Omega}_\phi-\+\Omega_\phi\|+\|\widetilde{\+\Omega}_\phi-\mathbb E\widetilde{\+\Omega}_\phi\|+2\sum_{h=0}^{b_T}\|\widehat{\*G}^\phi_h-\widetilde{\*G}^\phi_h\|,\label{hacdecomp}
\end{align}
where the three terms are the bias of the infeasible estimator $\widetilde{\+\Omega}_\phi$, its sampling error, and the effect of replacing the residuals by their feasible versions.

Consider the first term. Since $\mathbb E\widetilde{\*G}^\phi_h=(1-h/T)\*G^\phi_h$,
\begin{align}
\|\mathbb E\widetilde{\+\Omega}_\phi-\+\Omega_\phi\|
 &\le2\sum_{h=1}^{b_T}\left|\left(1-\frac{h}{b_T+1}\right)\left(1-\frac hT\right)-1\right|\|\*G^\phi_h\|+2\sum_{h=b_T+1}^\infty\|\*G^\phi_h\|\notag\\
 &=o(1),\label{hacbias}
\end{align}
by dominated convergence, as each summand goes to zero when $b_T\to\infty$ and $b_T/T\to0$, and as $\sum_{h=0}^\infty\|\*G^\phi_h\|<\infty$ by \eqref{summ}, since $\+\phi_t$ is a fixed function of $\+\xi_t$ with mean zero and finite $2+\delta$ moments by Lemma \ref{lem:score}(a).

Next up is the second term. For fixed $h$, $\*a_t \coloneqq \operatorname{vec}(\+\phi_t\+\phi_{t-h}')$ is a function of $(\+\xi_{t-h},\ldots,\+\xi_t)$, and is therefore strictly stationary with mixing coefficients $\alpha_a(j)\le\alpha_\xi(j-h)$ for $j>h$. Since $\+\phi_{i,t}=\*v_{i,t}\varepsilon_{i,t}-\*v_{i,t}\overline{\*u}_{\mathcal A_i,t}'\+\pi_i-\+\Lambda_i\overline{\*u}_{\mathcal B_i,t}\varepsilon_{i,t}+\+\Lambda_i\overline{\*u}_{\mathcal B_i,t}\overline{\*u}_{\mathcal A_i,t}'\+\pi_i$, Minkowski's inequality gives
\begin{align}
\|\+\phi_{i,t}\|_{4+\nu}
 &\le\|\*v_{i,t}\varepsilon_{i,t}\|_{4+\nu}+\|\+\pi_i\|\|\*v_{i,t}\overline{\*u}_{\mathcal A_i,t}'\|_{4+\nu}\notag\\
 &\quad+\|\+\Lambda_i\|\|\overline{\*u}_{\mathcal B_i,t}\varepsilon_{i,t}\|_{4+\nu}+\|\+\Lambda_i\|\|\+\pi_i\|\|\overline{\*u}_{\mathcal B_i,t}\overline{\*u}_{\mathcal A_i,t}'\|_{4+\nu}\notag\\
 &<\infty,\label{hacmom}
\end{align}
where the first term is finite by the moment conditions of Proposition~\ref{prop:hac}, and so are the other three, since each is at most a constant times a sum of terms $\|\+\xi_{j,t}\+\xi_{\ell,t}'\|_{4+\nu}$ with $j\neq\ell$. Hence, $\|\*a_t\|_{2+\nu/2}\le\|\+\phi_t\|_{4+\nu}^2\le C$, and using Davydov's inequality \eqref{davydov} with both exponents equal to $2+\nu/2$ for $j>h$, and the Cauchy--Schwarz inequality for $j\le h$,
\begin{align}
\mathbb E\left(\|\widetilde{\*G}^\phi_h-\mathbb E\widetilde{\*G}^\phi_h\|^2\right)
 &\le\frac CT\sum_{j=0}^{T-1}\left\|\mathbb E(\*a_t\*a_{t+j}')-\mathbb E(\*a_t)\mathbb E(\*a_t)'\right\|\notag\\
 &\le\frac CT\left\{(h+1)+\sum_{j=h+1}^{\infty}\alpha_\xi(j-h)^{\nu/(4+\nu)}\right\}\notag\\
 &\le\frac{C(h+1)}T,\label{hacvar}
\end{align}
where the last step uses the summability condition on $\alpha_\xi(h)^{\nu/(4+\nu)}$ in Proposition~\ref{prop:hac}. Hence,
\begin{align}
\mathbb E\|\widetilde{\+\Omega}_\phi-\mathbb E\widetilde{\+\Omega}_\phi\|
 &\le2\sum_{h=0}^{b_T}\left\{\mathbb E\left(\|\widetilde{\*G}^\phi_h-\mathbb E\widetilde{\*G}^\phi_h\|^2\right)\right\}^{1/2}\notag\\
 &\le\frac{C}{\sqrt T}\sum_{h=0}^{b_T}(h+1)^{1/2}\notag\\
 &\le C\frac{(b_T+1)^{3/2}}{\sqrt T}\notag\\
 &=o(1),\label{hacsamp}
\end{align}
since $b_T=o(T^{1/3})$, and the second term in \eqref{hacdecomp} is $o_p(1)$ by Markov's inequality.

Only the third term remains, for which we fix $i$, write $\mathcal A$ and $\mathcal B$ for $\mathcal A_i$ and $\mathcal B_i$, and take $m\geq1$. Recall from the proof of Theorem~\ref{thm:cg} that we work on an event $\mathcal E_T$ whose probability goes to one and on which $\widehat m=m$, that $\check{\+\pi}_i$ and $\check{\+\Lambda}_i$ are the coefficients of the proxy and the instrument that are computed from the retained singular vectors, which satisfy $\|\check{\+\pi}_i-\+\pi_i\|=O_p(T^{-1/2})$ and $\|\check{\+\Lambda}_i-\+\Lambda_i\|=O_p(T^{-1/2})$, and that, with $\check{\*g}_{i,t}=\*g_{i,t}-(\check{\+\Lambda}_i-\+\Lambda_i)\overline{\*u}_{\mathcal B,t}$ and $\check\eta_{i,t}=\eta_{i,t}-\overline{\*u}_{\mathcal A,t}'(\check{\+\pi}_i-\+\pi_i)$, the residual maker removes the factors as $\*M_i'\*X_i=\*M_i'(\*V_i-\overline{\*U}_{\mathcal B}\check{\+\Lambda}_i')$ and $\*M_i(\*y_i-\*X_i\+\beta_i)=\*M_i(\+\varepsilon_i-\overline{\*U}_{\mathcal A}\check{\+\pi}_i)$. Since $(\*x_{i,t}-\widehat{\+\Lambda}_i\widehat{\*f}_{\mathcal B,t})'$ is the $t$th row of $\*M_i'\*X_i$, and $\widehat\eta_{i,t}$ is the $t$th element of $\*M_i(\*y_i-\*X_i\widehat{\+\beta}_i)=\*M_i(\+\varepsilon_i-\overline{\*U}_{\mathcal A}\check{\+\pi}_i)-\*M_i\*X_i(\widehat{\+\beta}_i-\+\beta_i)$, writing out $\*M_i=\*I_T-T^{-1}\widehat{\*F}_{\mathcal A}\widehat{\+\Sigma}_{\mathcal B\mathcal A}^{\dagger}\widehat{\*F}_{\mathcal B}'$ gives
\begin{align}
\*x_{i,t}-\widehat{\+\Lambda}_i\widehat{\*f}_{\mathcal B,t}
 &=\*g_{i,t}-(\check{\+\Lambda}_i-\+\Lambda_i)\overline{\*u}_{\mathcal B,t}-\left(\frac1T\sum_{s=1}^T\check{\*g}_{i,s}\widehat{\*f}_{\mathcal A,s}'\right)\widehat{\+\Sigma}_{\mathcal B\mathcal A}^{\dagger}\widehat{\*f}_{\mathcal B,t},\notag\\
\widehat\eta_{i,t}
 &=\eta_{i,t}-\overline{\*u}_{\mathcal A,t}'(\check{\+\pi}_i-\+\pi_i)-\*x_{i,t}'(\widehat{\+\beta}_i-\+\beta_i)\notag\\
 &\quad-\widehat{\*f}_{\mathcal A,t}'\widehat{\+\Sigma}_{\mathcal B\mathcal A}^{\dagger}\frac1T\sum_{s=1}^T\widehat{\*f}_{\mathcal B,s}\left\{\check\eta_{i,s}-\*x_{i,s}'(\widehat{\+\beta}_i-\+\beta_i)\right\}.\label{hacres}
\end{align}
Let $r_{i,t} \coloneqq \|\overline{\*u}_{\mathcal A,t}\|+\|\overline{\*u}_{\mathcal B,t}\|+\|\*x_{i,t}\|+\|\widehat{\*f}_{\mathcal A,t}\|+\|\widehat{\*f}_{\mathcal B,t}\|$, for which $\sup_t\mathbb E(r_{i,t}^2)$ and $\sup_t\mathbb E\{r_{i,t}^2(\eta_{i,t}^2+\|\*g_{i,t}\|^2)\}$ are finite by Assumption~\ref{ass:factors}, the independence of the factors and the errors, the Cauchy--Schwarz inequality and the $4+\nu$ moments of the errors in Proposition~\ref{prop:hac}, and let
\begin{align}
c_T
 & \coloneqq \|\check{\+\Lambda}_i-\+\Lambda_i\|+\|\check{\+\pi}_i-\+\pi_i\|+\|\widehat{\+\beta}_i-\+\beta_i\|\notag\\
 &\quad+\|\widehat{\+\Sigma}_{\mathcal B\mathcal A}^{\dagger}\|\left\|\frac1T\sum_{s=1}^T\check{\*g}_{i,s}\widehat{\*f}_{\mathcal A,s}'\right\|\notag\\
 &\quad+\|\widehat{\+\Sigma}_{\mathcal B\mathcal A}^{\dagger}\|\left\|\frac1T\sum_{s=1}^T\widehat{\*f}_{\mathcal B,s}\left\{\check\eta_{i,s}-\*x_{i,s}'(\widehat{\+\beta}_i-\+\beta_i)\right\}\right\|,\label{hacc}
\end{align}
so that, by \eqref{hacres}, $\|\*x_{i,t}-\widehat{\+\Lambda}_i\widehat{\*f}_{\mathcal B,t}-\*g_{i,t}\|\le c_Tr_{i,t}$ and $|\widehat\eta_{i,t}-\eta_{i,t}|\le c_Tr_{i,t}$. We now show that $c_T=O_p(T^{-1/2})$. Its first two terms are of this order by the rates of the checked coefficients, and so is the third by Theorem~\ref{thm:cg}(b). In the last two, $\|\widehat{\+\Sigma}_{\mathcal B\mathcal A}^{\dagger}\|=\|\widehat{\*W}_{\mathcal A}\widehat{\*S}_i^{-1}\widehat{\*W}_{\mathcal B}'\|=\|\widehat{\*S}_i^{-1}\|$, which is $O_p(1)$ because only singular values with positive limits are inverted, and inserting $\widehat{\*f}_{\mathcal A,s}=\overline{\*C}_{\mathcal A}'\*f_s+\overline{\*u}_{\mathcal A,s}$ and $\check{\*g}_{i,s}=\*v_{i,s}-\check{\+\Lambda}_i\overline{\*u}_{\mathcal B,s}$ into the first moment,
\begin{align}
\left\|\frac1T\sum_{s=1}^T\check{\*g}_{i,s}\widehat{\*f}_{\mathcal A,s}'\right\|
 &\le\left\|\frac1T\sum_{s=1}^T\*v_{i,s}\*f_s'\right\|\|\overline{\*C}_{\mathcal A}\|
   +\left\|\frac1T\sum_{s=1}^T\*v_{i,s}\overline{\*u}_{\mathcal A,s}'\right\|\notag\\
 &\quad+\|\check{\+\Lambda}_i\|\left\|\frac1T\sum_{s=1}^T\overline{\*u}_{\mathcal B,s}\*f_s'\right\|\|\overline{\*C}_{\mathcal A}\|
   +\|\check{\+\Lambda}_i\|\left\|\frac1T\sum_{s=1}^T\overline{\*u}_{\mathcal B,s}\overline{\*u}_{\mathcal A,s}'\right\|\notag\\
 &=O_p(T^{-1/2}),\label{haccone}
\end{align}
while inserting $\widehat{\*f}_{\mathcal B,s}=\overline{\*C}_{\mathcal B}'\*f_s+\overline{\*u}_{\mathcal B,s}$ and $\check\eta_{i,s}=\varepsilon_{i,s}-\check{\+\pi}_i'\overline{\*u}_{\mathcal A,s}$ into the second gives
\begin{align}
\left\|\frac1T\sum_{s=1}^T\widehat{\*f}_{\mathcal B,s}\left\{\check\eta_{i,s}-\*x_{i,s}'(\widehat{\+\beta}_i-\+\beta_i)\right\}\right\|
 &\le\|\overline{\*C}_{\mathcal B}\|\left\|\frac1T\sum_{s=1}^T\*f_s\varepsilon_{i,s}\right\|
   +\left\|\frac1T\sum_{s=1}^T\overline{\*u}_{\mathcal B,s}\varepsilon_{i,s}\right\|\notag\\
 &\quad+\|\overline{\*C}_{\mathcal B}\|\left\|\frac1T\sum_{s=1}^T\*f_s\overline{\*u}_{\mathcal A,s}'\right\|\|\check{\+\pi}_i\|
   +\left\|\frac1T\sum_{s=1}^T\overline{\*u}_{\mathcal B,s}\overline{\*u}_{\mathcal A,s}'\right\|\|\check{\+\pi}_i\|\notag\\
 &\quad+\left(\frac1T\sum_{s=1}^Tr_{i,s}^2\right)\|\widehat{\+\beta}_i-\+\beta_i\|\notag\\
 &=O_p(T^{-1/2}).\label{hacctwo}
\end{align}
Here we have used that the sample moments of the factors with the errors, and of the errors that Assumption~\ref{ass:clusters}(c) makes uncorrelated, are $O_p(T^{-1/2})$, as in \eqref{fourerrors} and \eqref{fourfactors}, that the checked coefficients are $O_p(1)$, and that $\|\widehat{\*f}_{\mathcal B,s}\*x_{i,s}'\|\le r_{i,s}^2$, where $T^{-1}\sum_{s=1}^Tr_{i,s}^2=O_p(1)$ by Markov's inequality. Hence, $c_T=O_p(T^{-1/2})$, and therefore
\begin{align}
\frac1T\sum_{t=1}^T\|\widehat{\+\phi}_{i,t}-\+\phi_{i,t}\|^2
 &\le\frac1T\sum_{t=1}^T\left\{c_Tr_{i,t}(|\eta_{i,t}|+\|\*g_{i,t}\|)+c_T^2r_{i,t}^2\right\}^2\notag\\
 &\le4c_T^2\frac1T\sum_{t=1}^Tr_{i,t}^2(\eta_{i,t}^2+\|\*g_{i,t}\|^2)+2c_T^4\frac1T\sum_{t=1}^Tr_{i,t}^4\notag\\
 &\le4c_T^2\frac1T\sum_{t=1}^Tr_{i,t}^2(\eta_{i,t}^2+\|\*g_{i,t}\|^2)+2c_T^4T\left(\frac1T\sum_{t=1}^Tr_{i,t}^2\right)^2\notag\\
 &=O_p(T^{-1}),\label{hacphibound}
\end{align}
where the first line holds because $\widehat{\+\phi}_{i,t}-\+\phi_{i,t}=(\*x_{i,t}-\widehat{\+\Lambda}_i\widehat{\*f}_{\mathcal B,t}-\*g_{i,t})\widehat\eta_{i,t}+\*g_{i,t}(\widehat\eta_{i,t}-\eta_{i,t})$, the third because $\max_tr_{i,t}^2\le\sum_{t=1}^Tr_{i,t}^2$, and the last because the two averages are $O_p(1)$, again by Markov's inequality. Since $N$ is fixed, the same holds for the stacked $\widehat{\+\phi}_t-\+\phi_t$, and therefore, uniformly in $h$,
\begin{align}
\|\widehat{\*G}^\phi_h-\widetilde{\*G}^\phi_h\|
 &\le\frac1T\sum_{t=h+1}^T\left(\|\widehat{\+\phi}_t-\+\phi_t\|\|\widehat{\+\phi}_{t-h}\|+\|\+\phi_t\|\|\widehat{\+\phi}_{t-h}-\+\phi_{t-h}\|\right)\notag\\
 &\le\left(\frac1T\sum_{t=1}^T\|\widehat{\+\phi}_t-\+\phi_t\|^2\right)^{1/2}\left\{\left(\frac1T\sum_{t=1}^T\|\widehat{\+\phi}_t\|^2\right)^{1/2}+\left(\frac1T\sum_{t=1}^T\|\+\phi_t\|^2\right)^{1/2}\right\}\notag\\
 &=O_p(T^{-1/2}).\label{hacfeas}
\end{align}
where $T^{-1}\sum_{t=1}^T\|\+\phi_t\|^2=O_p(1)$ by \eqref{hacmom}, and therefore also $T^{-1}\sum_{t=1}^T\|\widehat{\+\phi}_t\|^2=O_p(1)$. The third term in \eqref{hacdecomp} is thus $O_p((b_T+1)T^{-1/2})=o_p(1)$. If $m=0$, then, on the event $\{\widehat m=0\}$, whose probability goes to one, $\*M_i=\*I_T$, so that $\*x_{i,t}-\widehat{\+\Lambda}_i\widehat{\*f}_{\mathcal B,t}=\*v_{i,t}=\*g_{i,t}$ and $\widehat\eta_{i,t}=\eta_{i,t}-\*x_{i,t}'(\widehat{\+\beta}_i-\+\beta_i)$, and the two bounds that lead to \eqref{hacphibound} hold with $c_T=\|\widehat{\+\beta}_i-\+\beta_i\|$ and $r_{i,t}=\|\*x_{i,t}\|$, so that the third term is $o_p(1)$ in this case too. Hence, $\widehat{\+\Omega}_\phi\pto\+\Omega_\phi$, which by \eqref{hacsandwich} implies that $\widehat{\+\Omega}\pto\+\Omega$. This completes the proof.
\end{proof}

\subsection*{Proof of Corollary~\ref{cor:weights}}
\begin{proof}The corollary states that the conclusions of Theorem~\ref{thm:cg} and Proposition~\ref{prop:hac} continue to hold when the proxy and the instrument are combinations $\widehat{\*F}_{\mathcal S}=\*Z_{\mathcal S}\widehat{\*H}_{\mathcal S}$ of the observables of the donor groups. We show this in three steps. In the first, we write $\widehat{\*F}_{\mathcal S}$ in the same form as the averages in \eqref{eq:proxies}, which is needed because the proofs of Lemma~\ref{lem:svd} and Theorem~\ref{thm:cg} start from this form. In the second, we show that these proofs go through, except that the leading term of the numerator then contains the estimated weights, and in the third, we replace these weights by their limits, first in the numerator and then in the Bartlett estimator. We take $m\geq1$, and leave the case $m=0$ to the end of the proof.

Consider the first step. The estimator does not change when $\widehat{\*F}_{\mathcal S}$ is replaced by $\widehat{\*F}_{\mathcal S}\*R_{\mathcal S}$ for orthogonal matrices $\*R_{\mathcal A}$ and $\*R_{\mathcal B}$, since $\*R_{\mathcal B}'\widehat{\+\Sigma}_{\mathcal B\mathcal A}\*R_{\mathcal A}$ has the same singular values as $\widehat{\+\Sigma}_{\mathcal B\mathcal A}$ and the singular vectors $\*R_{\mathcal A}'\widehat{\*w}_{\mathcal A,p}$ and $\*R_{\mathcal B}'\widehat{\*w}_{\mathcal B,p}$, so that its truncated inverse is $\*R_{\mathcal A}'\widehat{\+\Sigma}_{\mathcal B\mathcal A}^{\dagger}\*R_{\mathcal B}$, and $\*M_i=\*I_T-T^{-1}\widehat{\*F}_{\mathcal A}\widehat{\+\Sigma}_{\mathcal B\mathcal A}^{\dagger}\widehat{\*F}_{\mathcal B}'$ is unchanged. We may therefore take $\widehat{\*R}_{\mathcal S}=\*I$, so that $\widehat{\*H}_{\mathcal S}\pto\*H_{\mathcal S}$. Next, let $\*Z_{\mathcal S}$, $\*C_{\mathcal S}$ and $\*U_{\mathcal S}$ place the $\*Z_j$, $\*C_j$ and $\*U_j$ of the members of $\mathcal S$ side by side, and let $\*u_{\mathcal S,t}$ stack the $\*u_{j,t}$, so that $\*Z_{\mathcal S}=\*F\*C_{\mathcal S}+\*U_{\mathcal S}$, and therefore
\begin{align}
\widehat{\*F}_{\mathcal S}
 &=\*F\widehat{\*C}_{\mathcal S}+\widehat{\*U}_{\mathcal S},\label{wrep}
\end{align}
with $\widehat{\*C}_{\mathcal S} \coloneqq \*C_{\mathcal S}\widehat{\*H}_{\mathcal S}$ and $\widehat{\*U}_{\mathcal S} \coloneqq \*U_{\mathcal S}\widehat{\*H}_{\mathcal S}$, whose $t$th row is $\*u_{\mathcal S,t}'\widehat{\*H}_{\mathcal S}$. This is \eqref{eq:proxies} with $\widehat{\*C}_{\mathcal S}$ and $\widehat{\*U}_{\mathcal S}$ in place of $\overline{\*C}_{\mathcal S}$ and $\overline{\*U}_{\mathcal S}$, the only difference being that $\widehat{\*C}_{\mathcal S}$ is random. It converges to $\*C_{\mathcal S}\*H_{\mathcal S}$, which has full row rank $m$, so that $\widehat{\*C}_{\mathcal S}$ has rank $m$ w.p.a.1, and
\begin{align}
\widehat{\*C}_{\mathcal S}^{+}
 &=\widehat{\*C}_{\mathcal S}'(\widehat{\*C}_{\mathcal S}\widehat{\*C}_{\mathcal S}')^{-1}\notag\\
 &\pto(\*C_{\mathcal S}\*H_{\mathcal S})'\{\*C_{\mathcal S}\*H_{\mathcal S}(\*C_{\mathcal S}\*H_{\mathcal S})'\}^{-1}\notag\\
 &=(\*C_{\mathcal S}\*H_{\mathcal S})^{+}.\label{wplus}
\end{align}
In what follows, $\+\pi_i=(\*C_{\mathcal A}\*H_{\mathcal A})^+\+\gamma_i$ and $\+\Lambda_i=\+\Gamma_i'\{(\*C_{\mathcal B}\*H_{\mathcal B})^+\}'$ are the coefficients of the corollary, and $\widetilde{\+\pi}_i \coloneqq \widehat{\*C}_{\mathcal A}^{+}\+\gamma_i$ and $\widetilde{\+\Lambda}_i \coloneqq \+\Gamma_i'(\widehat{\*C}_{\mathcal B}^{+})'$ are their counterparts with the estimated weights, which converge to $\+\pi_i$ and $\+\Lambda_i$ by \eqref{wplus}.

Next up is the second step. The proofs of Lemma~\ref{lem:svd} and Theorem~\ref{thm:cg} use the averages through four properties only, namely
\begin{enumerate}[label=(\textit{\roman*}),leftmargin=*,itemsep=1pt,topsep=3pt]
\item the representation \eqref{eq:proxies},
\item the loading averages have rank $m$, so that the signal $\overline{\*C}_{\mathcal B}'\*S_{f,T}\overline{\*C}_{\mathcal A}$ has rank at most $m$ and its limit has rank $m$,
\item $\sigma_m(\overline{\*C}_{\mathcal A})$ and $\sigma_m(\overline{\*C}_{\mathcal B})$ are positive, which is what the proof of Lemma~\ref{lem:svd}(c) uses to show that the checked coefficients are within $O_p(T^{-1/2})$ of $\overline{\*C}_{\mathcal A}^+\+\gamma_i$ and $\+\Gamma_i'(\overline{\*C}_{\mathcal B}^+)'$,
\item the sample moments of $\overline{\*U}_{\mathcal S}$ satisfy \eqref{case4}, \eqref{fourerrors} and \eqref{fourfactors}, and $T^{-1}\overline{\*U}_{\mathcal B}'\*V_i$ converges,
\end{enumerate}
and neither proof uses that $\overline{\*C}_{\mathcal S}$ is nonrandom, as the loadings and the coefficients only multiply the sample moments from the outside. We therefore only need to verify (\textit{i}) to (\textit{iv}) with $\widehat{\*C}_{\mathcal S}$ and $\widehat{\*U}_{\mathcal S}$. Property (\textit{i}) is \eqref{wrep}. For (\textit{ii}), since $\widehat{\*C}_{\mathcal S}$ has full row rank w.p.a.1, the argument of \eqref{populationrank} gives $(\widehat{\*C}_{\mathcal B}^+)'\widehat{\*C}_{\mathcal B}'\*S_{f,T}\widehat{\*C}_{\mathcal A}\widehat{\*C}_{\mathcal A}^+=\*S_{f,T}$, so that the signal has rank $m$ when $\*S_{f,T}$ is nonsingular, and the same argument with $\+\Sigma_f$ shows that its limit $\*H_{\mathcal B}'\*C_{\mathcal B}'\+\Sigma_f\*C_{\mathcal A}\*H_{\mathcal A}$ has rank $m$. For (\textit{iii}), $\sigma_m(\widehat{\*C}_{\mathcal S})\pto\sigma_m(\*C_{\mathcal S}\*H_{\mathcal S})>0$, so that the checked coefficients are within $O_p(T^{-1/2})$ of $\widetilde{\+\pi}_i$ and $\widetilde{\+\Lambda}_i$. For (\textit{iv}), every sample moment that involves $\widehat{\*U}_{\mathcal S}$ is a moment of $\*U_{\mathcal S}$ multiplied from the outside by $\widehat{\*H}_{\mathcal S}=O_p(1)$, as in
\begin{align}
\frac1T\*F'\widehat{\*U}_{\mathcal S}
 &=\left(\frac1T\*F'\*U_{\mathcal S}\right)\widehat{\*H}_{\mathcal S},\label{wmomF}\\
\frac1T\widehat{\*U}_{\mathcal B}'\widehat{\*U}_{\mathcal A}
 &=\widehat{\*H}_{\mathcal B}'\left(\frac1T\*U_{\mathcal B}'\*U_{\mathcal A}\right)\widehat{\*H}_{\mathcal A},\label{wmomU}
\end{align}
and in the same way for $T^{-1}\*V_i'\widehat{\*U}_{\mathcal A}$, $T^{-1}\widehat{\*U}_{\mathcal B}'\+\varepsilon_i$ and $T^{-1}\widehat{\*U}_{\mathcal B}'\*V_i$. The blocks of $T^{-1}\*F'\*U_{\mathcal S}$ are $O_p(T^{-1/2})$ by Lemma~\ref{lem:moments}(b), and, since Assumption~\ref{ass:clusters}(c) makes the errors of every member of $\mathcal A$ uncorrelated with those of every member of $\mathcal B$, the regressor errors of unit $i$ uncorrelated with the errors of every member of $\mathcal A$, and its outcome error uncorrelated with those of every member of $\mathcal B$, the blocks of $T^{-1}\*U_{\mathcal B}'\*U_{\mathcal A}$, $T^{-1}\*V_i'\*U_{\mathcal A}$ and $T^{-1}\*U_{\mathcal B}'\+\varepsilon_i$ are $O_p(T^{-1/2})$ by Lemma~\ref{lem:moments}(c) and (e). Hence, \eqref{case4}, \eqref{fourerrors} and \eqref{fourfactors} hold with $\widehat{\*U}_{\mathcal S}$, while $T^{-1}\widehat{\*U}_{\mathcal B}'\*V_i\pto\*H_{\mathcal B}'\mathbb E(\*u_{\mathcal B,t}\*v_{i,t}')$ by the ergodic theorem.

With (\textit{i}) to (\textit{iv}) in place, Lemma~\ref{lem:svd} holds as stated, with $\widetilde{\+\pi}_i$ and $\widetilde{\+\Lambda}_i$ in place of $\overline{\*C}_{\mathcal A}^+\+\gamma_i$ and $\+\Gamma_i'(\overline{\*C}_{\mathcal B}^+)'$ in part (c), and the first and second steps of the proof of Theorem~\ref{thm:cg} give
\begin{align}
\*Q_{i,T}&=\widetilde{\*Q}_{0i,T}+O_p(T^{-1/2}),\notag\\
\+\Xi_{i,T}&\pto\+\Sigma_{v,i}-\+\Lambda_i\*H_{\mathcal B}'\mathbb E(\*u_{\mathcal B,t}\*v_{i,t}')=\+\Xi_i,\label{wsteps}
\end{align}
where $\widetilde{\*Q}_{0i,T} \coloneqq T^{-1/2}\sum_{t=1}^T\widetilde{\*g}_{i,t}\widetilde\eta_{i,t}$, with $\widetilde{\*g}_{i,t} \coloneqq \*v_{i,t}-\widetilde{\+\Lambda}_i\widehat{\*H}_{\mathcal B}'\*u_{\mathcal B,t}$ and $\widetilde\eta_{i,t} \coloneqq \varepsilon_{i,t}-\widetilde{\+\pi}_i'\widehat{\*H}_{\mathcal A}'\*u_{\mathcal A,t}$, is the numerator with the coefficients $\widetilde{\+\pi}_i$ and $\widetilde{\+\Lambda}_i$. These coefficients are random, and Lemma~\ref{lem:score} does not apply to $\widetilde{\*Q}_{0i,T}$ directly, which leads us to the third step.

Consider the third step, for which we let $\+\varpi_{i,t}$ stack $\*v_{i,t}\varepsilon_{i,t}$, $\operatorname{vec}(\*v_{i,t}\*u_{\mathcal A,t}')$, $\*u_{\mathcal B,t}\varepsilon_{i,t}$ and $\operatorname{vec}(\*u_{\mathcal B,t}\*u_{\mathcal A,t}')$, and let
\begin{align}
\*J_i&\coloneqq\left(\*I_k,\,-\+\pi_i'\*H_{\mathcal A}'\otimes\*I_k,\,-\+\Lambda_i\*H_{\mathcal B}',\,\+\pi_i'\*H_{\mathcal A}'\otimes\+\Lambda_i\*H_{\mathcal B}'\right),\notag\\
\widetilde{\*J}_i&\coloneqq\left(\*I_k,\,-\widetilde{\+\pi}_i'\widehat{\*H}_{\mathcal A}'\otimes\*I_k,\,-\widetilde{\+\Lambda}_i\widehat{\*H}_{\mathcal B}',\,\widetilde{\+\pi}_i'\widehat{\*H}_{\mathcal A}'\otimes\widetilde{\+\Lambda}_i\widehat{\*H}_{\mathcal B}'\right),\label{wJ}
\end{align}
so that $\widetilde{\*J}_i\pto\*J_i$ by \eqref{wplus}. With $\*g_{i,t}=\*v_{i,t}-\+\Lambda_i\*H_{\mathcal B}'\*u_{\mathcal B,t}$ and $\eta_{i,t}=\varepsilon_{i,t}-\+\pi_i'\*H_{\mathcal A}'\*u_{\mathcal A,t}$ the residuals of the corollary, the identity $\operatorname{vec}(\*A\*B\*c)=(\*c'\otimes\*A)\operatorname{vec}(\*B)$ gives
\begin{align}
\*g_{i,t}\eta_{i,t}
 &=\*v_{i,t}\varepsilon_{i,t}-\*v_{i,t}\*u_{\mathcal A,t}'\*H_{\mathcal A}\+\pi_i-\+\Lambda_i\*H_{\mathcal B}'\*u_{\mathcal B,t}\varepsilon_{i,t}+\+\Lambda_i\*H_{\mathcal B}'\*u_{\mathcal B,t}\*u_{\mathcal A,t}'\*H_{\mathcal A}\+\pi_i\notag\\
 &=\*J_i\+\varpi_{i,t},\label{wK}
\end{align}
and in the same way $\widetilde{\*g}_{i,t}\widetilde\eta_{i,t}=\widetilde{\*J}_i\+\varpi_{i,t}$. Each element of $\+\varpi_{i,t}$ is an element of $\*v_{i,t}\varepsilon_{i,t}$ or of a product $\+\xi_{j,t}\+\xi_{\ell,t}'$ with $j\neq\ell$, so that $\+\varpi_{i,t}$ is a fixed function of $\+\xi_t$ with finite $2+\delta$ moments, and it has mean zero by parts (b) and (c) of Assumption~\ref{ass:clusters}. Hence, as in \eqref{Q0bound}, $T^{-1/2}\sum_{t=1}^T\+\varpi_{i,t}=O_p(1)$, and therefore
\begin{align}
\widetilde{\*Q}_{0i,T}
 &=\*J_i\frac1{\sqrt T}\sum_{t=1}^T\+\varpi_{i,t}+(\widetilde{\*J}_i-\*J_i)\frac1{\sqrt T}\sum_{t=1}^T\+\varpi_{i,t}\notag\\
 &=\frac1{\sqrt T}\sum_{t=1}^T\*g_{i,t}\eta_{i,t}+o_p(1)O_p(1)\notag\\
 &=\frac1{\sqrt T}\sum_{t=1}^T\*g_{i,t}\eta_{i,t}+o_p(1).\label{wscore}
\end{align}
Since $\*J_i$ is nonrandom, $\*g_{i,t}\eta_{i,t}=\*J_i\+\varpi_{i,t}$ is a fixed function of $\+\xi_t$ with mean zero and finite $2+\delta$ moments, which is all that the proof of Lemma~\ref{lem:score} uses, so that the lemma holds for the residuals and the score of the corollary. By \eqref{wsteps} and \eqref{wscore}, the three items in the proof of Theorem~\ref{thm:cg} hold, and its last two paragraphs give parts (b) to (d), while part (a) is part of Lemma~\ref{lem:svd}.

Only Proposition~\ref{prop:hac} remains. In its proof, the feasible residuals only enter through \eqref{hacres} and the bound \eqref{hacphibound}, whose steps use the rates of the checked coefficients around their limits, now $\widetilde{\+\pi}_i$ and $\widetilde{\+\Lambda}_i$, and the moments in (\textit{iv}), with $\|\widehat{\*H}_{\mathcal A}\|$ and $\|\widehat{\*H}_{\mathcal B}\|$, which are $O_p(1)$, absorbed into $c_T$. Hence, \eqref{hacphibound} holds with $\widetilde{\+\phi}_{i,t} \coloneqq \widetilde{\*g}_{i,t}\widetilde\eta_{i,t}$ in place of $\+\phi_{i,t}$, and, by \eqref{hacfeas}, the Bartlett estimator of the long run covariance matrix of $\widehat{\+\phi}_t$ differs from that of $\widetilde{\+\phi}_t$ by $o_p(1)$. With $\+\varpi_t$ stacking $\+\varpi_{i,t}$ over $i$, $\*J \coloneqq \operatorname{diag}(\*J_1,\ldots,\*J_N)$ and $\widetilde{\*J} \coloneqq \operatorname{diag}(\widetilde{\*J}_1,\ldots,\widetilde{\*J}_N)$, we have $\widetilde{\+\phi}_t=\widetilde{\*J}\+\varpi_t$, and since $\widetilde{\*J}$ does not depend on $t$, the Bartlett estimator of $\widetilde{\+\phi}_t$ is $\widetilde{\*J}\widetilde{\+\Omega}_\varpi\widetilde{\*J}'$, where $\widetilde{\+\Omega}_\varpi$ is the Bartlett estimator of $\+\varpi_t$. Under the moment conditions of Proposition~\ref{prop:hac}, $\+\varpi_t$ has finite $4+\nu$ moments, and since it also has mean zero, the bounds on the first two terms in \eqref{hacdecomp}, applied to $\+\varpi_t$, give $\widetilde{\+\Omega}_\varpi\pto\+\Omega_\varpi$, the long run covariance matrix of $\+\varpi_t$. Hence,
\begin{align}
\widetilde{\*J}\widetilde{\+\Omega}_\varpi\widetilde{\*J}'
 &\pto\*J\+\Omega_\varpi\*J'\notag\\
 &=\+\Omega_\phi,\label{whac}
\end{align}
the long run covariance matrix of $\+\phi_t=\*J\+\varpi_t$, and the rest of the proof of Proposition~\ref{prop:hac} applies as it stands, with $\+\Xi_{i,T}\pto\+\Xi_i$ by \eqref{wsteps}.

Finally, consider the case $m=0$, in which there are no factors, so that, by \eqref{wmomU} and the second step,
\begin{align}
\widehat{\+\Sigma}_{\mathcal B\mathcal A}
 &=\widehat{\*H}_{\mathcal B}'\left(\frac1T\*U_{\mathcal B}'\*U_{\mathcal A}\right)\widehat{\*H}_{\mathcal A}\notag\\
 &=O_p(T^{-1/2}).\label{wmzero}
\end{align}
This is all that the case $m=0$ in the proof of Lemma~\ref{lem:svd} uses, so that $\widehat m=0$ w.p.a.1. On this event, $\widehat{\+\Sigma}_{\mathcal B\mathcal A}^{\dagger}=\*0$ and $\*M_i=\*I_T$, so that the estimator is least squares and does not involve the weights, and the case $m=0$ in the proofs of Theorem~\ref{thm:cg} and Proposition~\ref{prop:hac} applies without change. This completes the proof.
\end{proof}

\subsection*{Proof of Corollary~\ref{cor:homog}}
\begin{proof}Under the null hypothesis, $\*R(\+\beta_1',\ldots,\+\beta_N')'=\*0$, so that Theorem~\ref{thm:cg}(c) gives
\begin{align}
\sqrt T\*R\widehat{\+\beta}
 &=\*R\sqrt T\left((\widehat{\+\beta}_1-\+\beta_1)',\ldots,(\widehat{\+\beta}_N-\+\beta_N)'\right)'\notag\\
 &\dto \mathcal N(\*0,\*R\+\Omega\*R').\label{waldnum}
\end{align}
Since $\widehat{\+\Omega}\pto\+\Omega$ by Proposition~\ref{prop:hac} and $\*R\+\Omega\*R'$ is positive definite, $(\*R\widehat{\+\Omega}\*R')^{-1}\pto(\*R\+\Omega\*R')^{-1}$, and therefore
\begin{align}
\mathcal W
 &=(\sqrt T\*R\widehat{\+\beta})'(\*R\widehat{\+\Omega}\*R')^{-1}(\sqrt T\*R\widehat{\+\beta})\notag\\
 &=(\sqrt T\*R\widehat{\+\beta})'(\*R\+\Omega\*R')^{-1}(\sqrt T\*R\widehat{\+\beta})+o_p(1)\notag\\
 &\dto\chi^2_{k(N-1)},\label{waldnull}
\end{align}
by \eqref{waldnum} and the continuous mapping theorem, because $\*R$ has $k(N-1)$ rows. If the slopes are not all equal, $\*R(\+\beta_1',\ldots,\+\beta_N')'\neq\*0$, and since $\widehat{\+\beta}_i\pto\+\beta_i$ for every $i$ by Theorem~\ref{thm:cg},
\begin{align}
\frac{\mathcal W}T
 &=(\*R\widehat{\+\beta})'(\*R\widehat{\+\Omega}\*R')^{-1}\*R\widehat{\+\beta}\notag\\
 &\pto(\+\beta_1',\ldots,\+\beta_N')\*R'(\*R\+\Omega\*R')^{-1}\*R(\+\beta_1',\ldots,\+\beta_N')',\label{waldalt}
\end{align}
which is positive. Hence, $\mathcal W\pto\infty$.
\end{proof}

\subsection*{Proof of Theorem~\ref{thm:pooled}}
\begin{proof}The pooled estimator is built from the same numerators and denominators as the unit estimators, and the proof therefore reuses the expansions in the proof of Theorem~\ref{thm:cg}, averaged over the targets. Consider $\widehat{\+\beta}_{\mathrm{P}}-\+\beta$. Since $\+\beta_i = \+\beta$ for all $i$, \eqref{eq:pooled} gives
\begin{align}
\sqrt T(\widehat{\+\beta}_{\mathrm{P}}-\+\beta)
 &=\sqrt T\left(\sum_{i=1}^N\*X_i'\*M_i\*X_i\right)^{-1}\sum_{i=1}^N\*X_i'\*M_i(\*y_i-\*X_i\+\beta)\notag\\
 &=\left(\frac1N\sum_{i=1}^N\frac1T\*X_i'\*M_i\*X_i\right)^{-1}\frac1N\sum_{i=1}^N\frac1{\sqrt T}\*X_i'\*M_i(\*y_i-\*X_i\+\beta)\notag\\
 &=\left(\frac1N\sum_{i=1}^N\+\Xi_{i,T}\right)^{-1}\frac1N\sum_{i=1}^N\*Q_{i,T},\label{pooledexp}
\end{align}
where $\*Q_{i,T}=T^{-1/2}\*X_i'\*M_i(\*y_i-\*X_i\+\beta_i)$ and $\+\Xi_{i,T}=T^{-1}\*X_i'\*M_i\*X_i$ are the numerator and the denominator in the proof of Theorem~\ref{thm:cg}, for which we show there that, for every $i$, $\*Q_{i,T}=\*Q_{0i,T}+O_p(T^{-1/2})$, with $\*Q_{0i,T}=T^{-1/2}\sum_{t=1}^T\+\phi_{i,t}$, and $\+\Xi_{i,T}\pto\+\Xi_i$. Since $N$ is fixed, averaging over targets gives
\begin{align}
\frac1N\sum_{i=1}^N\+\Xi_{i,T}
 &=\frac1N\sum_{i=1}^N\+\Xi_i+o_p(1)\notag\\
 &=\overline{\+\Xi}+o_p(1),\label{pooledden}
\end{align}
and
\begin{align}
\frac1N\sum_{i=1}^N\*Q_{i,T}
 &=\frac1N\sum_{i=1}^N\*Q_{0i,T}+O_p(T^{-1/2})\notag\\
 &=\frac1{\sqrt T}\sum_{t=1}^T\frac1N\sum_{i=1}^N\+\phi_{i,t}+O_p(T^{-1/2})\notag\\
 &=\frac1{\sqrt T}\sum_{t=1}^T\overline{\+\phi}_t+O_p(T^{-1/2}).\label{pooledQ}
\end{align}
The averaged numerator is $O_p(1)$ by Lemma \ref{lem:score}(a), and $\overline{\+\Xi}$ is nonsingular by assumption, so that inserting \eqref{pooledden} and \eqref{pooledQ} into \eqref{pooledexp} gives
\begin{align}
\sqrt T(\widehat{\+\beta}_{\mathrm{P}}-\+\beta)
 &=\overline{\+\Xi}^{-1}\frac1{\sqrt T}\sum_{t=1}^T\overline{\+\phi}_t+o_p(1).\label{pooledrem}
\end{align}
We move on to the limit, and since $\overline{\+\phi}_t=N^{-1}\sum_{i=1}^N\+\Xi_i\+\psi_{i,t}$ is a fixed linear combination of the stacked score, Lemma \ref{lem:score}(b) and the continuous mapping theorem give
\begin{align}
\frac1{\sqrt T}\sum_{t=1}^T\overline{\+\phi}_t
 &\dto \mathcal N(\*0,\+\Omega_{\mathrm{P}}),\label{pooledclt}
\end{align}
where the covariance matrix is $\+\Omega_{\mathrm{P}}$ because, by \eqref{Omegalimit}, the long run covariance matrix of a fixed linear combination of $\+\psi_t$ is the same combination of $\+\Omega$, and \eqref{pooledrem}, \eqref{pooledclt} and Slutsky's theorem give the result. It remains to verify the asymptotic representation in \eqref{eq:pooledweights} and the limit in \eqref{eq:pooledhet}. By the proof of Theorem~\ref{thm:cg}, $\sqrt T(\widehat{\+\beta}_i-\+\beta)=\+\Xi_i^{-1}\*Q_{0i,T}+o_p(1)$, and hence $\+\Xi_i\sqrt T(\widehat{\+\beta}_i-\+\beta) = \*Q_{0i,T}+o_p(1)$, for every $i$, so that
\begin{align}
\overline{\+\Xi}^{-1}\frac1N\sum_{i=1}^N\+\Xi_i\sqrt T(\widehat{\+\beta}_i-\+\beta)
 &=\overline{\+\Xi}^{-1}\frac1N\sum_{i=1}^N\*Q_{0i,T}+o_p(1)\notag\\
 &=\sqrt T(\widehat{\+\beta}_{\mathrm{P}}-\+\beta)+o_p(1),\label{pooledweightsproof}
\end{align}
by \eqref{pooledQ} and \eqref{pooledrem}. Finally, consider \eqref{eq:pooledhet}, in which the slopes may differ. Since $\*y_i=\*X_i\+\beta_i+\*e_i$, we have $\sum_{i=1}^N\*X_i'\*M_i\*y_i = \sum_{i=1}^N\*X_i'\*M_i\*X_i\+\beta_i+\sqrt T\sum_{i=1}^N\*Q_{i,T}$, and dividing by $NT$ gives
\begin{align}
\widehat{\+\beta}_{\mathrm{P}}
 &=\left(\frac1N\sum_{i=1}^N\+\Xi_{i,T}\right)^{-1}\frac1N\sum_{i=1}^N\+\Xi_{i,T}\+\beta_i+\frac1{\sqrt T}\left(\frac1N\sum_{i=1}^N\+\Xi_{i,T}\right)^{-1}\frac1N\sum_{i=1}^N\*Q_{i,T}\notag\\
 &=\overline{\+\Xi}^{-1}\frac1N\sum_{i=1}^N\+\Xi_i\+\beta_i+o_p(1),\label{pooledhetproof}
\end{align}
where we have used that $\+\Xi_{i,T}\pto\+\Xi_i$ and $\*Q_{i,T}=O_p(1)$, as shown in the proof of Theorem~\ref{thm:cg}, neither of which uses that the slopes are equal, and that $\overline{\+\Xi}$ is nonsingular. This is \eqref{eq:pooledhet}, and the proof is therefore complete.
\end{proof}

\subsection*{Proof of Theorem~\ref{thm:random}}
\begin{proof}We prove the three parts in turn. Part (a) follows from Theorem~\ref{thm:cg} once we condition on the deviations, together with a tightness argument that removes the conditioning, part (b) follows from (a) and a decomposition of the mean group estimator into the average estimation error and the average deviation, and part (c) follows from (b) and the continuous mapping theorem.

Consider (a). We condition on $\+\zeta\coloneqq(\+\zeta_1',\ldots,\+\zeta_N')'$, and since the deviations are independent of the errors and the factors, conditioning does not change the joint distribution of $\{\varepsilon_{j,t}\}$, $\{\*v_{j,t}\}$ and $\{\*f_t\}$, so that Assumptions~\ref{ass:errors} and~\ref{ass:factors} and parts (a) to (c) of Assumption~\ref{ass:clusters} hold conditionally, while Assumption~\ref{ass:rank} and part (d) of Assumption~\ref{ass:clusters} hold for almost every realisation. Conditionally, the slopes $\+\beta_1,\ldots,\+\beta_N$ are therefore nonrandom and unit specific, which is the setting of Theorem~\ref{thm:cg}, and so the conclusions of that theorem hold conditionally on $\+\zeta$. In particular, for almost every $\+\zeta$, $\sqrt T(\widehat{\+\beta}_i-\+\beta_i)$ converges in distribution conditionally on $\+\zeta$ to a normal vector $\*z_i$, whose covariance matrix depends on $\+\zeta$, so that, by the portmanteau theorem,
\begin{align}
\limsup_{T\to\infty}\mathbb{P}(\sqrt T\|\widehat{\+\beta}_i-\+\beta_i\|>M\mid\+\zeta)
 &\le\mathbb{P}(\|\*z_i\|\ge M\mid\+\zeta),\label{hM}
\end{align}
which goes to zero as $M\to\infty$. Since conditional probabilities are bounded by one, the reverse Fatou lemma gives
\begin{align}
\limsup_{T\to\infty}\mathbb{P}(\sqrt T\|\widehat{\+\beta}_i-\+\beta_i\|>M)
 &=\limsup_{T\to\infty}\mathbb{E}\left\{\mathbb{P}(\sqrt T\|\widehat{\+\beta}_i-\+\beta_i\|>M\mid\+\zeta)\right\}\notag\\
 &\le\mathbb{E}\left\{\limsup_{T\to\infty}\mathbb{P}(\sqrt T\|\widehat{\+\beta}_i-\+\beta_i\|>M\mid\+\zeta)\right\}\notag\\
 &\le\mathbb{E}\left\{\mathbb{P}(\|\*z_i\|\ge M\mid\+\zeta)\right\},\label{uncondtight}
\end{align}
which goes to zero as $M\to\infty$ by dominated convergence. Hence, $\widehat{\+\beta}_i-\+\beta_i = O_p(T^{-1/2})$ unconditionally as well, which establishes (a).

Next up is part (b). By adding and subtracting the realised slopes, and since $\+\beta_i-\+\beta=\+\zeta_i$,
\begin{align}
\widehat{\+\beta}_{\mathrm{MG}}-\+\beta
 &=\frac1N\sum_{i=1}^N(\widehat{\+\beta}_i-\+\beta_i)+\frac1N\sum_{i=1}^N(\+\beta_i-\+\beta)\notag\\
 &=\frac1N\sum_{i=1}^N(\widehat{\+\beta}_i-\+\beta_i)+\frac1N\sum_{i=1}^N\+\zeta_i\notag\\
 &=\frac1N\sum_{i=1}^N\+\zeta_i+O_p(T^{-1/2}),\label{MGrandom}
\end{align}
where the last line holds by (a), since $N$ is fixed. This establishes (b).

Only (c) remains. Fix $q$ and collect the $q$th elements of the unit estimates and of the realised slopes in
\begin{align}
\widehat{\+\beta}_{\cdot q}&\coloneqq(\widehat\beta_{1,q},\ldots,\widehat\beta_{N,q})',\notag\\
\+\beta_{\cdot q}&\coloneqq(\beta_q+\zeta_{1,q},\ldots,\beta_q+\zeta_{N,q})',\label{bvectors}
\end{align}
where $\zeta_{i,q}$ is the $q$th element of $\+\zeta_i$, so that $\|\widehat{\+\beta}_{\cdot q}-\+\beta_{\cdot q}\| = O_p(T^{-1/2})$ by (a). With $\overline{r} \coloneqq N^{-1}\sum_{i=1}^Nr_i$ for $\*r = (r_1,\ldots,r_N)'$, let
\begin{align}
\varphi(\*r)&\coloneqq\frac{\sqrt N(\overline{r}-\beta_q)}{\{(N-1)^{-1}\sum_{i=1}^N(r_i-\overline{r})^2\}^{1/2}},\label{gdef}
\end{align}
so that $\tau_q = \varphi(\widehat{\+\beta}_{\cdot q})$. The function $\varphi$ is continuous wherever its denominator is positive, and since the $\zeta_{i,q}$ are independent normal with positive variance and $N\ge2$, the denominator is positive at $\+\beta_{\cdot q}$ with probability one. The continuous mapping theorem \citep[Theorem 2.3]{vdv1998} therefore gives $\tau_q-\varphi(\+\beta_{\cdot q})\pto0$, where
\begin{align}
\varphi(\+\beta_{\cdot q})
 &=\frac{\sqrt N\,N^{-1}\sum_{i=1}^N\zeta_{i,q}}{\{(N-1)^{-1}\sum_{i=1}^N(\zeta_{i,q}-N^{-1}\sum_{j=1}^N\zeta_{j,q})^2\}^{1/2}}\label{gb}
\end{align}
is the $t$ statistic of $N$ independent draws from $\mathcal N(0,\omega_{qq})$, with $\omega_{qq}$ the $q$th diagonal element of $\+\Omega_\zeta$, and therefore has the $t_{N-1}$ distribution exactly. Hence, $\tau_q\dto t_{N-1}$, which completes the proof.
\end{proof}

\subsection*{Proof of Proposition~\ref{prop:misspec}}
\begin{proof}Recall that $\*e_i=\*y_i-\*X_i\+\beta_i$ and $\*M_i=\*I_T-T^{-1}\widehat{\*F}_{\mathcal A}\widehat{\+\Sigma}_{\mathcal B\mathcal A}^{\dagger}\widehat{\*F}_{\mathcal B}'$, so that $\widehat{\+\beta}_i-\+\beta_i=(T^{-1}\*X_i'\*M_i\*X_i)^{-1}T^{-1}\*X_i'\*M_i\*e_i$, where
\begin{align}
\frac1T\*X_i'\*M_i\*X_i
 &=\frac1T\*X_i'\*X_i-\left(\frac1T\*X_i'\widehat{\*F}_{\mathcal A}\right)\widehat{\+\Sigma}_{\mathcal B\mathcal A}^{\dagger}\left(\frac1T\widehat{\*F}_{\mathcal B}'\*X_i\right),\notag\\
\frac1T\*X_i'\*M_i\*e_i
 &=\frac1T\*X_i'\*e_i-\left(\frac1T\*X_i'\widehat{\*F}_{\mathcal A}\right)\widehat{\+\Sigma}_{\mathcal B\mathcal A}^{\dagger}\left(\frac1T\widehat{\*F}_{\mathcal B}'\*e_i\right).\label{msdecomp}
\end{align}
We need to show that these two brackets converge to $\+\Xi_i^*$ and $\+\mu_i$ in \eqref{eq:Xi} and \eqref{eq:misspec}, as the continuous mapping theorem then gives the result, $\+\Xi_i^*$ being nonsingular. We do this in three steps. In the first, we show that $\widehat{\+\Sigma}_{\mathcal B\mathcal A}^{\dagger}\pto\+\Sigma_{\mathcal B\mathcal A}^{+}$, which is needed because the truncated inverse is not a continuous function of $\widehat{\+\Sigma}_{\mathcal B\mathcal A}$, in the second, we derive the limits of the five sample moments in \eqref{msdecomp}, and in the third, we insert these limits and simplify.

Consider the first step. The proof of Lemma~\ref{lem:svd} uses part (c) of Assumption~\ref{ass:clusters} only through $T^{-1}\overline{\*U}_{\mathcal B_{i'}}'\overline{\*U}_{\mathcal A_{i'}}=O_p(T^{-1/2})$ for every $i'$, which holds under the conditions of the proposition by Lemma~\ref{lem:avg}(c). Hence, $\widehat m=m$ w.p.a.1, and, on this event, $\widehat{\+\Sigma}_{\mathcal B\mathcal A}^{\dagger}$ is the Moore--Penrose inverse of the best rank $m$ approximation $\widehat{\+\Sigma}_{\mathcal B\mathcal A,m}$ of $\widehat{\+\Sigma}_{\mathcal B\mathcal A}$. By the same lemma, $\widehat{\+\Sigma}_{\mathcal B\mathcal A}=\overline{\*C}_{\mathcal B}'\*S_{f,T}\overline{\*C}_{\mathcal A}+O_p(T^{-1/2})\pto\+\Sigma_{\mathcal B\mathcal A}$, and since $\sigma_{m+1}(\+\Sigma_{\mathcal B\mathcal A})=0$, Weyl's inequality gives $\widehat\sigma_{i,m+1}\le\|\widehat{\+\Sigma}_{\mathcal B\mathcal A}-\+\Sigma_{\mathcal B\mathcal A}\|=o_p(1)$. The Eckart--Young theorem therefore gives
\begin{align}
\|\widehat{\+\Sigma}_{\mathcal B\mathcal A,m}-\+\Sigma_{\mathcal B\mathcal A}\|
 &\le\|\widehat{\+\Sigma}_{\mathcal B\mathcal A,m}-\widehat{\+\Sigma}_{\mathcal B\mathcal A}\|+\|\widehat{\+\Sigma}_{\mathcal B\mathcal A}-\+\Sigma_{\mathcal B\mathcal A}\|\notag\\
 &\le\sqrt{k+1}\,\widehat\sigma_{i,m+1}+\|\widehat{\+\Sigma}_{\mathcal B\mathcal A}-\+\Sigma_{\mathcal B\mathcal A}\|\notag\\
 &=o_p(1),\label{msEY}
\end{align}
and since $\widehat{\+\Sigma}_{\mathcal B\mathcal A,m}$ and $\+\Sigma_{\mathcal B\mathcal A}$ both have rank $m$, the continuity of the Moore--Penrose inverse along sequences of constant rank \citep{stewart1969} gives $\widehat{\+\Sigma}_{\mathcal B\mathcal A}^{\dagger}\pto\+\Sigma_{\mathcal B\mathcal A}^{+}$. This completes the first step.

Next up is the second step. Since $\*X_i=\*F\+\Gamma_i+\*V_i$ and $\widehat{\*F}_{\mathcal A}=\*F\overline{\*C}_{\mathcal A}+\overline{\*U}_{\mathcal A}$,
\begin{align}
\frac1T\*X_i'\widehat{\*F}_{\mathcal A}
 &=\+\Gamma_i'\*S_{f,T}\overline{\*C}_{\mathcal A}+\+\Gamma_i'\frac1T\*F'\overline{\*U}_{\mathcal A}+\frac1T\*V_i'\*F\overline{\*C}_{\mathcal A}+\frac1T\*V_i'\overline{\*U}_{\mathcal A}\notag\\
 &\pto\+\Gamma_i'\+\Sigma_f\overline{\*C}_{\mathcal A}+\+\Sigma_{v\mathcal A,i},\label{msexp}
\end{align}
because $\*S_{f,T}\pto\+\Sigma_f$ by Assumption~\ref{ass:factors}(b), the two middle terms are $O_p(T^{-1/2})$ by Lemma~\ref{lem:moments}(b) and Lemma~\ref{lem:avg}(a), and the last term converges to $\+\Sigma_{v\mathcal A,i}$ by the ergodic theorem, none of which uses part (c) of Assumption~\ref{ass:clusters}. Expanding the other four moments in the same way, with $\widehat{\*F}_{\mathcal B}=\*F\overline{\*C}_{\mathcal B}+\overline{\*U}_{\mathcal B}$ and $\*e_i=\*F\+\gamma_i+\+\varepsilon_i$, gives
\begin{align}
\frac1T\widehat{\*F}_{\mathcal B}'\*X_i&\pto\overline{\*C}_{\mathcal B}'\+\Sigma_f\+\Gamma_i+\+\Sigma_{\mathcal Bv,i},\notag\\
\frac1T\widehat{\*F}_{\mathcal B}'\*e_i&\pto\overline{\*C}_{\mathcal B}'\+\Sigma_f\+\gamma_i+\+\Sigma_{\mathcal B\varepsilon,i},\notag\\
\frac1T\*X_i'\*X_i&\pto\+\Gamma_i'\+\Sigma_f\+\Gamma_i+\+\Sigma_{v,i},\notag\\
\frac1T\*X_i'\*e_i&\pto\+\Gamma_i'\+\Sigma_f\+\gamma_i,\label{mslimits}
\end{align}
where the last limit uses $\mathbb E(\*v_{i,t}\varepsilon_{i,t})=\*0$, by Assumption~\ref{ass:clusters}(b). This completes the second step.

Only the third step remains. Since $\+\Sigma_{\mathcal B\mathcal A}=\overline{\*C}_{\mathcal B}'\+\Sigma_f\overline{\*C}_{\mathcal A}$ is the product of the $(k+1)\times m$ matrix $\overline{\*C}_{\mathcal B}'$, which has full column rank, and the $m\times(k+1)$ matrix $\+\Sigma_f\overline{\*C}_{\mathcal A}$, which has full row rank, its Moore--Penrose inverse is
\begin{align}
\+\Sigma_{\mathcal B\mathcal A}^{+}
 &=(\+\Sigma_f\overline{\*C}_{\mathcal A})^{+}(\overline{\*C}_{\mathcal B}')^{+}\notag\\
 &=\overline{\*C}_{\mathcal A}^{+}\+\Sigma_f^{-1}(\overline{\*C}_{\mathcal B}^{+})',\label{msplus}
\end{align}
and since $\overline{\*C}_{\mathcal S}\overline{\*C}_{\mathcal S}^{+}=\*I_m$, $\+\Lambda_i=\+\Gamma_i'(\overline{\*C}_{\mathcal B}^{+})'$ and $\+\pi_i=\overline{\*C}_{\mathcal A}^{+}\+\gamma_i$, this gives the three identities
\begin{align}
\+\Gamma_i'\+\Sigma_f\overline{\*C}_{\mathcal A}\+\Sigma_{\mathcal B\mathcal A}^{+}
 &=\+\Gamma_i'\+\Sigma_f\overline{\*C}_{\mathcal A}\overline{\*C}_{\mathcal A}^{+}\+\Sigma_f^{-1}(\overline{\*C}_{\mathcal B}^{+})'=\+\Lambda_i,\notag\\
\+\Sigma_{\mathcal B\mathcal A}^{+}\overline{\*C}_{\mathcal B}'\+\Sigma_f
 &=\overline{\*C}_{\mathcal A}^{+}\+\Sigma_f^{-1}(\overline{\*C}_{\mathcal B}\overline{\*C}_{\mathcal B}^{+})'\+\Sigma_f=\overline{\*C}_{\mathcal A}^{+},\notag\\
\+\Lambda_i\overline{\*C}_{\mathcal B}'
 &=\+\Gamma_i'(\overline{\*C}_{\mathcal B}\overline{\*C}_{\mathcal B}^{+})'=\+\Gamma_i'.\label{msident}
\end{align}
Inserting the first step, \eqref{msexp} and \eqref{mslimits} into the first bracket of \eqref{msdecomp}, and multiplying out with \eqref{msident},
\begin{align}
\frac1T\*X_i'\*M_i\*X_i
 &\pto\+\Gamma_i'\+\Sigma_f\+\Gamma_i+\+\Sigma_{v,i}-(\+\Gamma_i'\+\Sigma_f\overline{\*C}_{\mathcal A}+\+\Sigma_{v\mathcal A,i})\+\Sigma_{\mathcal B\mathcal A}^{+}(\overline{\*C}_{\mathcal B}'\+\Sigma_f\+\Gamma_i+\+\Sigma_{\mathcal Bv,i})\notag\\
 &=\+\Gamma_i'\+\Sigma_f\+\Gamma_i+\+\Sigma_{v,i}-\+\Lambda_i\overline{\*C}_{\mathcal B}'\+\Sigma_f\+\Gamma_i-\+\Lambda_i\+\Sigma_{\mathcal Bv,i}-\+\Sigma_{v\mathcal A,i}\overline{\*C}_{\mathcal A}^{+}\+\Gamma_i-\+\Sigma_{v\mathcal A,i}\+\Sigma_{\mathcal B\mathcal A}^{+}\+\Sigma_{\mathcal Bv,i}\notag\\
 &=\+\Sigma_{v,i}-\+\Lambda_i\+\Sigma_{\mathcal Bv,i}-\+\Sigma_{v\mathcal A,i}\overline{\*C}_{\mathcal A}^{+}\+\Gamma_i-\+\Sigma_{v\mathcal A,i}\+\Sigma_{\mathcal B\mathcal A}^{+}\+\Sigma_{\mathcal Bv,i}\notag\\
 &=\+\Xi_i^*,\label{msXi}
\end{align}
where the last line uses $\+\Xi_i=\+\Sigma_{v,i}-\+\Lambda_i\+\Sigma_{\mathcal Bv,i}$, and in the same way,
\begin{align}
\frac1T\*X_i'\*M_i\*e_i
 &\pto\+\Gamma_i'\+\Sigma_f\+\gamma_i-(\+\Gamma_i'\+\Sigma_f\overline{\*C}_{\mathcal A}+\+\Sigma_{v\mathcal A,i})\+\Sigma_{\mathcal B\mathcal A}^{+}(\overline{\*C}_{\mathcal B}'\+\Sigma_f\+\gamma_i+\+\Sigma_{\mathcal B\varepsilon,i})\notag\\
 &=\+\Gamma_i'\+\Sigma_f\+\gamma_i-\+\Lambda_i\overline{\*C}_{\mathcal B}'\+\Sigma_f\+\gamma_i-\+\Lambda_i\+\Sigma_{\mathcal B\varepsilon,i}-\+\Sigma_{v\mathcal A,i}\overline{\*C}_{\mathcal A}^{+}\+\gamma_i-\+\Sigma_{v\mathcal A,i}\+\Sigma_{\mathcal B\mathcal A}^{+}\+\Sigma_{\mathcal B\varepsilon,i}\notag\\
 &=-\+\Sigma_{v\mathcal A,i}\+\pi_i-\+\Lambda_i\+\Sigma_{\mathcal B\varepsilon,i}-\+\Sigma_{v\mathcal A,i}\+\Sigma_{\mathcal B\mathcal A}^{+}\+\Sigma_{\mathcal B\varepsilon,i}\notag\\
 &=\+\mu_i.\label{msbrackets}
\end{align}
Hence, $\widehat{\+\beta}_i-\+\beta_i\pto(\+\Xi_i^*)^{-1}\+\mu_i$, which completes the proof.
\end{proof}

\subsection*{Proof of Corollary~\ref{cor:split}}
\begin{proof}For (a), every division has the expansion in Theorem~\ref{thm:cg}(b), so that the stacked estimators are driven by the stacked scores, and we show that these satisfy the central limit theorem and that their Bartlett estimator is consistent, after which (a) follows from the algebra of minimum distance, whereas (b) only uses the definition of $\mathcal J_i$ and the conditions that it states, and therefore does not require the exclusions to hold for any division.

Consider (a). Since Assumptions~\ref{ass:rank} and~\ref{ass:clusters} hold for every division, and since $\widehat m$ is the same for all of them, Lemmas \ref{lem:svd} and \ref{lem:score} and Theorem~\ref{thm:cg}(b) apply with $(\mathcal A_{i,d},\mathcal B_{i,d})$ in place of $(\mathcal A_i,\mathcal B_i)$, which gives $\sqrt T(\widehat{\+\beta}_{i,d}-\+\beta_i)=T^{-1/2}\sum_{t=1}^T\+\psi_{i,t,d}+o_p(1)$ for $d=1,\ldots,D$, and, stacking these expansions,
\begin{align}
\sqrt T(\widehat{\+\beta}_i^{\mathcal D}-\*E\+\beta_i)
 &=\frac1{\sqrt T}\sum_{t=1}^T\+\psi_{i,t}^{\mathcal D}+o_p(1).\label{splitexp}
\end{align}
The process $\+\psi_{i,t}^{\mathcal D}$ is a fixed function of $\+\xi_t$, and, by Lemma \ref{lem:score}(a) applied to each division, it has mean zero and finite $2+\delta$ moments. The argument for Lemma \ref{lem:score}(b), which only uses these properties of the score, therefore applies to it, and gives that $\+\Omega_i^{\mathcal D}$ exists and that
\begin{align}
\frac1{\sqrt T}\sum_{t=1}^T\+\psi_{i,t}^{\mathcal D}
 &\dto \mathcal N(\*0,\+\Omega_i^{\mathcal D}).\label{splitclt}
\end{align}
Next, we need $\widehat{\+\Omega}_i^{\mathcal D}\pto\+\Omega_i^{\mathcal D}$, and here we note that the proof of Proposition~\ref{prop:hac} uses three properties of the vector $\+\phi_t$ and its feasible version, namely that $\+\phi_t$ is a fixed function of $\+\xi_t$ with mean zero and finite $4+\nu$ moments, that the feasible version $\widehat{\+\phi}_t$ satisfies $T^{-1}\sum_{t=1}^T\|\widehat{\+\phi}_t-\+\phi_t\|^2=O_p(T^{-1})$, as in \eqref{hacphibound}, and that the matrix that turns it into the score is estimated consistently, since $\+\Xi_{i,T}\pto\+\Xi_i$. All three hold for the vector that stacks $\*g_{i,t}\eta_{i,t}$ over the $D$ divisions of target $i$, because they are derived for a given target and a given division that satisfies Assumptions~\ref{ass:rank} and~\ref{ass:clusters}, so that $\widehat{\+\Omega}_i^{\mathcal D}\pto\+\Omega_i^{\mathcal D}$, and, as $\+\Omega_i^{\mathcal D}$ is positive definite, $(\widehat{\+\Omega}_i^{\mathcal D})^{-1}\pto(\+\Omega_i^{\mathcal D})^{-1}$.

To ease the notation, we write $\+\Omega$ for $\+\Omega_i^{\mathcal D}$ and $\widehat{\+\Omega}$ for $\widehat{\+\Omega}_i^{\mathcal D}$ in the rest of the proof, and we let $\widehat{\*P} \coloneqq (\*E'\widehat{\+\Omega}^{-1}\*E)^{-1}\*E'\widehat{\+\Omega}^{-1}$ and $\*P \coloneqq (\*E'\+\Omega^{-1}\*E)^{-1}\*E'\+\Omega^{-1}$, so that $\widehat{\*P}\pto\*P$ and $\widehat{\*P}\*E=\*P\*E=\*I_k$. The last property gives $\widehat{\+\beta}_i^{\mathrm{MD}}-\+\beta_i=\widehat{\*P}(\widehat{\+\beta}_i^{\mathcal D}-\*E\+\beta_i)$, and hence, by \eqref{splitexp}, \eqref{splitclt} and the continuous mapping theorem,
\begin{align}
\sqrt T(\widehat{\+\beta}_i^{\mathrm{MD}}-\+\beta_i)
 &=\*P\sqrt T(\widehat{\+\beta}_i^{\mathcal D}-\*E\+\beta_i)+o_p(1)\notag\\
 &\dto\mathcal N(\*0,\*P\+\Omega\*P'),\label{mdclt}
\end{align}
where $\*P\+\Omega\*P'=(\*E'\+\Omega^{-1}\*E)^{-1}$. Each $\widehat{\+\beta}_{i,d}$ is $\*A\widehat{\+\beta}_i^{\mathcal D}$ for a $k\times kD$ matrix $\*A$ with $\*A\*E=\*I_k$, namely the one that selects the $d$th block, and its asymptotic covariance matrix is $\*A\+\Omega\*A'$. For any such $\*A$, we have $\*P\+\Omega(\*A-\*P)'=(\*E'\+\Omega^{-1}\*E)^{-1}(\*A\*E-\*P\*E)'=\*0$, so that
\begin{align}
\*A\+\Omega\*A'-\*P\+\Omega\*P'
 &=(\*A-\*P)\+\Omega(\*A-\*P)',\label{mdeff}
\end{align}
which is positive semidefinite, and the covariance matrix in \eqref{mdclt} is therefore no larger than that of any $\widehat{\+\beta}_{i,d}$. Next up is $\mathcal J_i$, for which we note that $\widehat{\+\beta}_i^{\mathcal D}-\*E\widehat{\+\beta}_i^{\mathrm{MD}}=(\*I_{kD}-\*E\widehat{\*P})(\widehat{\+\beta}_i^{\mathcal D}-\*E\+\beta_i)$ and that
\begin{align}
(\*I_{kD}-\*E\*P)'\+\Omega^{-1}(\*I_{kD}-\*E\*P)
 &=\+\Omega^{-1}-\+\Omega^{-1}\*E(\*E'\+\Omega^{-1}\*E)^{-1}\*E'\+\Omega^{-1}\notag\\
 &=\+\Omega^{-1/2}\*M_{\+\Omega^{-1/2}\*E}\+\Omega^{-1/2},\label{mdq}
\end{align}
where $\*M_{\+\Omega^{-1/2}\*E}=\*I_{kD}-\+\Omega^{-1/2}\*E(\*E'\+\Omega^{-1}\*E)^{-1}\*E'\+\Omega^{-1/2}$ is symmetric and idempotent with rank $kD-k$. Since $\+\Omega^{-1/2}\sqrt T(\widehat{\+\beta}_i^{\mathcal D}-\*E\+\beta_i)\dto\mathcal N(\*0,\*I_{kD})$ by \eqref{splitexp} and \eqref{splitclt}, \eqref{mdq} and the continuous mapping theorem give
\begin{align}
\mathcal J_i
 &=T(\widehat{\+\beta}_i^{\mathcal D}-\*E\+\beta_i)'\+\Omega^{-1/2}\*M_{\+\Omega^{-1/2}\*E}\+\Omega^{-1/2}(\widehat{\+\beta}_i^{\mathcal D}-\*E\+\beta_i)+o_p(1)\notag\\
 &\dto\chi^2_{k(D-1)},\label{splitnull}
\end{align}
since a quadratic form of a standard normal vector in a symmetric and idempotent matrix of rank $kD-k$ has the $\chi^2_{kD-k}$ distribution. This establishes (a).

Only (b) remains. By its definition, $\widehat{\+\beta}_i^{\mathrm{MD}}$ minimises $(\widehat{\+\beta}_i^{\mathcal D}-\*E\*c)'\widehat{\+\Omega}^{-1}(\widehat{\+\beta}_i^{\mathcal D}-\*E\*c)$ over $\*c\in\mathbb R^k$, and, when $\widehat{\+\Omega}$ is nonsingular, the smallest eigenvalue of $\widehat{\+\Omega}^{-1}$ is $1/\lambda_{\max}(\widehat{\+\Omega})$. Hence, with $\overline{\+\beta}_i^{\mathcal D} \coloneqq D^{-1}\sum_{d=1}^D\widehat{\+\beta}_{i,d}$, which minimises $\|\widehat{\+\beta}_i^{\mathcal D}-\*E\*c\|^2$ over $\*c$, we have w.p.a.1
\begin{align}
\mathcal J_i
 &=\min_{\*c}T(\widehat{\+\beta}_i^{\mathcal D}-\*E\*c)'\widehat{\+\Omega}^{-1}(\widehat{\+\beta}_i^{\mathcal D}-\*E\*c)\notag\\
 &\geq\min_{\*c}\frac{T\|\widehat{\+\beta}_i^{\mathcal D}-\*E\*c\|^2}{\lambda_{\max}(\widehat{\+\Omega})}\notag\\
 &=\frac{\sum_{d=1}^D\|\widehat{\+\beta}_{i,d}-\overline{\+\beta}_i^{\mathcal D}\|^2}{T^{-1}\lambda_{\max}(\widehat{\+\Omega})},\label{splitalt}
\end{align}
where the numerator converges in probability to $\sum_{d=1}^D\|\+\beta_{i,d}^{\ast}-\overline{\+\beta}_i^{\ast}\|^2$, with $\+\beta_{i,d}^{\ast}$ the probability limit of $\widehat{\+\beta}_{i,d}$ and $\overline{\+\beta}_i^{\ast}$ their average, which is positive because the limits are not all equal, and the denominator converges to zero. Hence, $\mathcal J_i\pto\infty$, which completes the proof.
\end{proof}

\section{Auxiliary lemmas}\label{app:aux}

We collect here the lemmas that the proofs above rely on, the first five in the order in which they are first used. Lemma~\ref{lem:moments} gives the moments of the errors of individual units and Lemma~\ref{lem:avg} extends them to averages over groups of units, Lemma~\ref{lem:general} gives the limits of the moments that enter the estimators of Section~\ref{sec:fail}, and Lemmas~\ref{lem:svd} and~\ref{lem:score} concern the singular value decomposition of the cross moment of the proxy and the instrument and the score of the CG estimator, while Lemma~\ref{lem:real}, which we state last because it uses the notation of Appendix~\ref{app:id}, constructs the structures on which the proofs of that appendix are based.

\begin{lemma}\label{lem:moments}
Suppose that Assumptions~\ref{ass:errors} and~\ref{ass:factors} and parts (a) and (b) of Assumption~\ref{ass:clusters} hold. Then, for every $j$ and $\ell$, as $T\to\infty$,
\begin{enumerate}[label=(\alph*),leftmargin=*,itemsep=4pt]
\item $T^{-1}\*U_j'\*U_\ell\pto\+\Sigma_{u,j\ell}$, and in particular $T^{-1}\*U_j'\*U_j\pto\+\Sigma_{u,j}$ and $T^{-1}\*V_j'\*V_j\pto\+\Sigma_{v,j}$,
\item the moments of the factors and the errors of unit $j$ satisfy
\begin{enumerate}[label=(\textit{\roman*}),leftmargin=*,itemsep=2pt,topsep=2pt]
\item $\displaystyle\left\|\frac1T\*F'\+\varepsilon_j\right\|=O_p(T^{-1/2})$,
\item $\displaystyle\left\|\frac1T\*F'\*V_j\right\|=O_p(T^{-1/2})$,
\item $\displaystyle\left\|\frac1T\*F'\*U_j\right\|=O_p(T^{-1/2})$,
\end{enumerate}
\item if $j\neq\ell$ and $\mathbb E(\+\xi_{j,t}\+\xi_{\ell,t}')=\*0$, the moments of their errors satisfy
\begin{enumerate}[label=(\textit{\roman*}),leftmargin=*,itemsep=2pt,topsep=2pt]
\item $\displaystyle\left\|\frac1T\*U_j'\*U_\ell\right\|=O_p(T^{-1/2})$,
\item $\displaystyle\left|\frac1T\+\varepsilon_j'\+\varepsilon_\ell\right|=O_p(T^{-1/2})$,
\item $\displaystyle\left\|\frac1T\*V_j'\+\varepsilon_\ell\right\|=O_p(T^{-1/2})$,
\item $\displaystyle\left\|\frac1T\*V_j'\*V_\ell\right\|=O_p(T^{-1/2})$,
\end{enumerate}
\item $T^{-1}\*Z_j'\*Z_\ell\pto\+\Sigma_{j\ell}$, as defined in \eqref{eq:SigmaTheta}, with $\+\Sigma_{u,j\ell}=\*0$ under the condition in (c),
\item if $j\neq\ell$ and $\mathbb E(\*v_{j,t}\+\xi_{\ell,t}')=\*0$, then $\|T^{-1}\*V_j'\*U_\ell\|=O_p(T^{-1/2})$, and if $j\neq\ell$ and $\mathbb E(\varepsilon_{j,t}\+\xi_{\ell,t}')=\*0$, then $\|T^{-1}\+\varepsilon_j'\*U_\ell\|=O_p(T^{-1/2})$.
\end{enumerate}
\end{lemma}

\begin{proof}Consider (a). The process $\*u_{j,t}\*u_{\ell,t}'$ is a fixed function of $\+\xi_t$, and $\mathbb E(\|\*u_{j,t}\*u_{\ell,t}'\|)\le\|\*u_{j,t}\|_{2}\|\*u_{\ell,t}\|_{2}<\infty$ by the Cauchy--Schwarz inequality and Assumption~\ref{ass:errors}(c). Hence, \eqref{ergodic} gives
\begin{align}
\frac1T\*U_j'\*U_\ell
 &=\frac1T\sum_{t=1}^T\*u_{j,t}\*u_{\ell,t}'\notag\\
 &\pto\mathbb E(\*u_{j,t}\*u_{\ell,t}')\notag\\
 &=\+\Sigma_{u,j\ell}.\label{ownlimits}
\end{align}
For $j = \ell$, Assumption~\ref{ass:clusters}(b) gives $\mathbb E(\varepsilon_{j,t}\*v_{j,t}')=\*0'$, and since $\*u_{j,t}=(\varepsilon_{j,t}+\+\beta_j'\*v_{j,t},\*v_{j,t}')'$,
\begin{align}
\+\Sigma_{u,jj}
 &=\begin{pmatrix}
 \mathbb{E}[(\varepsilon_{j,t}+\+\beta_j'\*v_{j,t})^2]&\mathbb{E}[(\varepsilon_{j,t}+\+\beta_j'\*v_{j,t})\*v_{j,t}']\\
 \mathbb{E}[\*v_{j,t}(\varepsilon_{j,t}+\+\beta_j'\*v_{j,t})]&\mathbb{E}(\*v_{j,t}\*v_{j,t}')
 \end{pmatrix}\notag\\
 &=\begin{pmatrix}
 \sigma^2_{\varepsilon,j}+\+\beta_j'\+\Sigma_{v,j}\+\beta_j&\+\beta_j'\+\Sigma_{v,j}\\
 \+\Sigma_{v,j}\+\beta_j&\+\Sigma_{v,j}
 \end{pmatrix},\label{idform}
\end{align}
which is \eqref{eq:Su}, so that $\+\Sigma_{u,jj}=\+\Sigma_{u,j}$, and $T^{-1}\*V_j'\*V_j\pto\+\Sigma_{v,j}$ because it is the lower right block of $T^{-1}\*U_j'\*U_j$. This establishes (a).

Next up is part (b), where the factors are independent of the errors by Assumption~\ref{ass:factors}(c), and the Cauchy--Schwarz inequality gives $|\mathbb{E}(\*f_t'\*f_s)|\le M_f$, where $M_f \coloneqq \sup_t\mathbb{E}(\|\*f_t\|^2)$ is finite by Assumption~\ref{ass:factors}(a). Expanding the squared norm,
\begin{align}
\mathbb{E}\left(\left\|\frac1T\*F'\+\varepsilon_j\right\|^2\right)
 &=\frac1{T^2}\sum_{t=1}^T\sum_{s=1}^T\mathbb{E}(\*f_t'\*f_s\varepsilon_{j,t}\varepsilon_{j,s})\notag\\
 &=\frac1{T^2}\sum_{t=1}^T\sum_{s=1}^T\mathbb{E}(\*f_t'\*f_s)\mathbb{E}(\varepsilon_{j,t}\varepsilon_{j,s})\notag\\
 &\le\frac{M_f}T\frac1T\sum_{t=1}^T\sum_{s=1}^T|\mathbb{E}(\varepsilon_{j,t}\varepsilon_{j,s})|\notag\\
 &=O(T^{-1}),\label{Feps}
\end{align}
by \eqref{sumbound} and \eqref{summ}. By Markov's inequality, for every $c>0$,
\begin{align}
\mathbb{P}\left(\sqrt T\left\|\frac1T\*F'\+\varepsilon_j\right\|>c\right)
 &\le\frac T{c^2}\mathbb{E}\left(\left\|\frac1T\*F'\+\varepsilon_j\right\|^2\right)\notag\\
 &\le\frac C{c^2},\label{markov}
\end{align}
which shows that $\|T^{-1}\*F'\+\varepsilon_j\| = O_p(T^{-1/2})$. For the regressor error, we keep both vectors inside the trace, and since $\operatorname{tr}(\*v_{j,t}\*f_t'\*f_s\*v_{j,s}') = (\*f_t'\*f_s)(\*v_{j,s}'\*v_{j,t})$,
\begin{align}
\mathbb{E}\left(\left\|\frac1T\*F'\*V_j\right\|^2\right)
 &=\frac1{T^2}\sum_{t=1}^T\sum_{s=1}^T\mathbb{E}\{\operatorname{tr}(\*v_{j,t}\*f_t'\*f_s\*v_{j,s}')\}\notag\\
 &=\frac1{T^2}\sum_{t=1}^T\sum_{s=1}^T\mathbb{E}(\*f_t'\*f_s)\operatorname{tr}\{\mathbb{E}(\*v_{j,t}\*v_{j,s}')\}\notag\\
 &\le\frac{\sqrt kM_f}T\frac1T\sum_{t=1}^T\sum_{s=1}^T\|\mathbb{E}(\*v_{j,t}\*v_{j,s}')\|\notag\\
 &=O(T^{-1}),\label{FV}
\end{align}
where the inequality uses $|\operatorname{tr}(\*B)|\le\sqrt k\|\*B\|$, and the last step uses \eqref{sumbound} and \eqref{summ}. The factors need neither stationarity nor summable autocovariances here, as all the summability comes from the errors. Finally, $\*F'\*U_j = (\*F'\+\varepsilon_j+\*F'\*V_j\+\beta_j,\*F'\*V_j)$, so that
\begin{align}
\left\|\frac1T\*F'\*U_j\right\|
 &\le\left\|\frac1T\*F'\+\varepsilon_j\right\|+(\|\+\beta_j\|+1)\left\|\frac1T\*F'\*V_j\right\|\notag\\
 &=O_p(T^{-1/2}),\label{FUdecomp}
\end{align}
by \eqref{Feps}, \eqref{FV} and Markov's inequality. This establishes (b).

We move on to (c), where, since $\*u_{j,t}=\*Q_j\+\xi_{j,t}$ with $\*Q_j=\begin{psmallmatrix}1&\+\beta_j'\\\*0&\*I_k\end{psmallmatrix}$, as in Appendix \ref{app:id}, the condition in (c) gives $\mathbb E(\*u_{j,t}\*u_{\ell,t}')=\*0$, so that $\*a_t \coloneqq \operatorname{vec}(\*u_{j,t}\*u_{\ell,t}')$ is a fixed function of $\+\xi_t$ with mean zero, and, by Assumption~\ref{ass:clusters}(b),
\begin{align}
\|\*a_t\|_{2+\delta}
 &\le\|\*Q_j\|\|\*Q_\ell\|\|\+\xi_{j,t}\+\xi_{\ell,t}'\|_{2+\delta}\notag\\
 &<\infty.\label{UUmom}
\end{align}
Hence, \eqref{summ} applies to $\*a_t$, and, since $\|T^{-1}\*U_j'\*U_\ell\|^2=\|T^{-1}\sum_{t=1}^T\*a_t\|^2=T^{-2}\sum_{t=1}^T\sum_{s=1}^T\operatorname{tr}(\*a_t\*a_s')$,
\begin{align}
\mathbb{E}\left(\left\|\frac1T\*U_j'\*U_\ell\right\|^2\right)
 &\le\frac{k+1}T\frac1T\sum_{t=1}^T\sum_{s=1}^T\|\mathbb{E}(\*a_t\*a_s')\|\notag\\
 &=O(T^{-1}),\label{UUbound}
\end{align}
where we have used $|\operatorname{tr}(\*B)|\le(k+1)\|\*B\|$ for the $(k+1)^2\times(k+1)^2$ matrix $\*B=\mathbb E(\*a_t\*a_s')$, and \eqref{sumbound}, so that neither independence nor any restriction on the dependence of the two units at different dates is needed. By Markov's inequality, $\|T^{-1}\*U_j'\*U_\ell\| = O_p(T^{-1/2})$. The other three moments in (c) are submatrices of $T^{-1}\*U_j'\*U_\ell$, and since $\+\varepsilon_j = \*U_j(1,-\+\beta_j')'$,
\begin{align}
\left|\frac1T\+\varepsilon_j'\+\varepsilon_\ell\right|
 &=\left|(1,-\+\beta_j')\frac1T\*U_j'\*U_\ell(1,-\+\beta_\ell')'\right|\notag\\
 &\le\sqrt{1+\|\+\beta_j\|^2}\,\left\|\frac1T\*U_j'\*U_\ell\right\|\sqrt{1+\|\+\beta_\ell\|^2}\notag\\
 &=O_p(T^{-1/2}),\label{epscross}
\end{align}
and, since $\*V_j = \*U_j(\*0,\*I_k)'$, where the selection matrix $(\*0,\*I_k)$ has spectral norm one,
\begin{align}
\left\|\frac1T\*V_j'\+\varepsilon_\ell\right\|
 &=\left\|(\*0,\*I_k)\frac1T\*U_j'\*U_\ell(1,-\+\beta_\ell')'\right\|\notag\\
 &\le\left\|\frac1T\*U_j'\*U_\ell\right\|\sqrt{1+\|\+\beta_\ell\|^2}\notag\\
 &=O_p(T^{-1/2}),\label{Vepscross}
\end{align}
while $\|T^{-1}\*V_j'\*V_\ell\|\le\|T^{-1}\*U_j'\*U_\ell\| = O_p(T^{-1/2})$ in the same way. This establishes (c).

Next up is (d). By \eqref{eq:mat},
\begin{align}
\frac1T\*Z_j'\*Z_\ell
 &=\*C_j'\*S_{f,T}\*C_\ell+\*C_j'\frac1T\*F'\*U_\ell+\frac1T\*U_j'\*F\*C_\ell+\frac1T\*U_j'\*U_\ell,\label{ZjZl}
\end{align}
where the first term converges to $\*C_j'\+\Sigma_f\*C_\ell$ by Assumption~\ref{ass:factors}(b), the second and third are $O_p(T^{-1/2})$ by (b), and the last converges to $\+\Sigma_{u,j\ell}$ by (a), which is zero under the condition in (c). This establishes (d).

Only (e) remains, and we begin with its first claim. Since $\*v_{j,t}=(\*0,\*I_k)\+\xi_{j,t}$ and $\*u_{\ell,t}=\*Q_\ell\+\xi_{\ell,t}$, the first condition gives
\begin{align}
\mathbb E(\*v_{j,t}\*u_{\ell,t}')
 &=\mathbb E(\*v_{j,t}\+\xi_{\ell,t}')\*Q_\ell'\notag\\
 &=\*0,\label{VUmean}
\end{align}
so that $\*a_t\coloneqq\operatorname{vec}(\*v_{j,t}\*u_{\ell,t}')$ is a fixed function of $\+\xi_t$ with mean zero, and, by Assumption~\ref{ass:clusters}(b),
\begin{align}
\|\*a_t\|_{2+\delta}
 &=\|(\*0,\*I_k)\+\xi_{j,t}\+\xi_{\ell,t}'\*Q_\ell'\|_{2+\delta}\notag\\
 &\le\|\*Q_\ell\|\|\+\xi_{j,t}\+\xi_{\ell,t}'\|_{2+\delta}\notag\\
 &<\infty.\label{VUmom}
\end{align}
Hence, \eqref{summ} applies to $\*a_t$, and, as in \eqref{UUbound},
\begin{align}
\mathbb{E}\left(\left\|\frac1T\*V_j'\*U_\ell\right\|^2\right)
 &=\frac1{T^2}\sum_{t=1}^T\sum_{s=1}^T\operatorname{tr}\{\mathbb E(\*a_t\*a_s')\}\notag\\
 &\le\frac{k+1}T\frac1T\sum_{t=1}^T\sum_{s=1}^T\|\mathbb{E}(\*a_t\*a_s')\|\notag\\
 &=O(T^{-1}),\label{VUbound}
\end{align}
by \eqref{sumbound}, so that $\|T^{-1}\*V_j'\*U_\ell\|=O_p(T^{-1/2})$ by Markov's inequality. For the second claim, $\varepsilon_{j,t}=(1,\*0')\+\xi_{j,t}$, so that the second condition gives $\mathbb E(\varepsilon_{j,t}\*u_{\ell,t}')=\mathbb E(\varepsilon_{j,t}\+\xi_{\ell,t}')\*Q_\ell'=\*0'$, and the three displays above hold with $\varepsilon_{j,t}\*u_{\ell,t}$, $(1,\*0')$ and $\+\varepsilon_j$ in place of $\operatorname{vec}(\*v_{j,t}\*u_{\ell,t}')$, $(\*0,\*I_k)$ and $\*V_j$, which gives $\|T^{-1}\+\varepsilon_j'\*U_\ell\|=O_p(T^{-1/2})$. This establishes (e) and completes the proof.
\end{proof}

Since the estimators combine the errors of several units through averages over groups, we also need the moments of such averages, which follow from Lemma~\ref{lem:moments} and which we give in the next lemma.

\begin{lemma}\label{lem:avg}
Suppose that Assumptions~\ref{ass:errors} and~\ref{ass:factors} and parts (a) and (b) of Assumption~\ref{ass:clusters} hold. Then, for nonempty sets $\mathcal S,\mathcal S'\subseteq\{1,\ldots,N\}$, as $T\to\infty$,
\begin{enumerate}[label=(\alph*),leftmargin=*,itemsep=4pt]
\item $\displaystyle\left\|\frac1T\*F'\overline{\*U}_{\mathcal S}\right\|=O_p(T^{-1/2})$,
\item under Assumption~\ref{ass:independence}, $\displaystyle\frac1T\overline{\*U}_{\mathcal S}'\overline{\*U}_{\mathcal S'}\pto\frac1{|\mathcal S||\mathcal S'|}\sum_{j\in\mathcal S\cap\mathcal S'}\+\Sigma_{u,j}$,
\item if $\mathbb E(\+\xi_{j,t}\+\xi_{\ell,t}')=\*0$ for all $j\in\mathcal S$ and $\ell\in\mathcal S'$, $\displaystyle\left\|\frac1T\overline{\*U}_{\mathcal S}'\overline{\*U}_{\mathcal S'}\right\|=O_p(T^{-1/2})$,
\item if $\mathbb E(\*v_{i,t}\+\xi_{\ell,t}')=\*0$ for all $\ell\in\mathcal S$, then $\|T^{-1}\*V_i'\overline{\*U}_{\mathcal S}\|=O_p(T^{-1/2})$, and if $\mathbb E(\varepsilon_{i,t}\+\xi_{\ell,t}')=\*0$ for all $\ell\in\mathcal S$, then $\|T^{-1}\overline{\*U}_{\mathcal S}'\+\varepsilon_i\|=O_p(T^{-1/2})$.
\end{enumerate}
\end{lemma}

\begin{proof}Consider (a). By the triangle inequality and Lemma \ref{lem:moments}(b), and since $N$ is fixed,
\begin{align}
\left\|\frac1T\*F'\overline{\*U}_{\mathcal S}\right\|
 &\le\frac1{|\mathcal S|}\sum_{j\in\mathcal S}\left\|\frac1T\*F'\*U_j\right\|\notag\\
 &=O_p(T^{-1/2}).\label{avgF}
\end{align}
Next up is part (b), for which we separate the units that the two sets have in common from all other pairs,
\begin{align}
\frac1T\overline{\*U}_{\mathcal S}'\overline{\*U}_{\mathcal S'}
 &=\frac1{|\mathcal S||\mathcal S'|}\sum_{j\in\mathcal S\cap\mathcal S'}\frac1T\*U_j'\*U_j
 +\frac1{|\mathcal S||\mathcal S'|}\sum_{\substack{j\in\mathcal S,\ \ell\in\mathcal S'\\j\ne \ell}}\frac1T\*U_j'\*U_\ell.\label{avgdecomp}
\end{align}
By Lemma \ref{lem:moments}(a), every moment in the first sum converges to $\+\Sigma_{u,j}$, and since the errors of different units are independent under Assumption~\ref{ass:independence}, every moment in the second sum is $O_p(T^{-1/2})$ by Lemma \ref{lem:moments}(c). Both sums have finitely many terms, and so (b) follows. Next up is (c). Under the condition in (c), every pair $(j,\ell)$ with $j\in\mathcal S$ and $\ell\in\mathcal S'$ satisfies the condition in Lemma \ref{lem:moments}(c), and that lemma and the triangle inequality give
\begin{align}
\left\|\frac1T\overline{\*U}_{\mathcal S}'\overline{\*U}_{\mathcal S'}\right\|
 &\le\frac1{|\mathcal S||\mathcal S'|}\sum_{j\in\mathcal S}\sum_{\ell\in\mathcal S'}\left\|\frac1T\*U_j'\*U_\ell\right\|\notag\\
 &=O_p(T^{-1/2}),\label{avgUU}
\end{align}
which establishes (c). Only (d) remains, which follows from Lemma \ref{lem:moments}(e) and the triangle inequality in the same way as (c), since $\|T^{-1}\*V_i'\overline{\*U}_{\mathcal S}\|\leq|\mathcal S|^{-1}\sum_{\ell\in\mathcal S}\|T^{-1}\*V_i'\*U_\ell\|$, and similarly for $T^{-1}\overline{\*U}_{\mathcal S}'\+\varepsilon_i$. This completes the proof.
\end{proof}

With these moments at hand, we can derive the limits of the moments that enter the estimators of Section~\ref{sec:fail} with general weights, which we state in the next lemma.

\begin{lemma}\label{lem:general}
Suppose that Assumptions~\ref{ass:errors}--\ref{ass:independence} hold and that $\widehat{\*H}\pto\*H$. Then, as $T\to\infty$,
\begin{enumerate}[label=(\alph*),leftmargin=*,itemsep=4pt]
\item $\displaystyle\frac1T\*Z_i'\*Z_i\pto\+\Sigma_{ii}$,
\item $\displaystyle\frac1T\*Z_i'\widehat{\*F}\pto\*C_i'\+\Sigma_f\*C\*H+\+\Sigma_{u,i}\*H_i$,
\item $\displaystyle\frac1T\widehat{\*F}'\widehat{\*F}\pto\*H'\+\Sigma_{zz}\*H$,
\item if, in addition, the limit of $T^{-1}(\*X_i,\*Z\widehat{\*H})'(\*X_i,\*Z\widehat{\*H})$ is positive definite, then $\*H'\+\Sigma_{zz}\*H$ and $\+\Sigma_{xx,i}-\+\Sigma_{xz,i}\*H(\*H'\+\Sigma_{zz}\*H)^{-1}\*H'\+\Sigma_{xz,i}'$ are positive definite.
\end{enumerate}
\end{lemma}

\begin{proof}Part (a) is Lemma \ref{lem:moments}(d) with $j=\ell=i$. For (b) and (c), we expand each moment and insert the limits of its pieces. For the target and the proxy,
\begin{align}
\frac1T\*Z_i'\widehat{\*F}
 &=\*C_i'\frac1T\*F'\*F\*C\widehat{\*H}+\*C_i'\frac1T\*F'\*U\widehat{\*H}+\frac1T\*U_i'\*F\*C\widehat{\*H}+\frac1T\*U_i'\*U\widehat{\*H}\notag\\
 &=\*C_i'\*S_{f,T}\*C\widehat{\*H}+\+\Sigma_{u,i}\widehat{\*H}_i+o_p(1)\notag\\
 &\pto\*C_i'\+\Sigma_f\*C\*H+\+\Sigma_{u,i}\*H_i,\label{genmom2}
\end{align}
where we have used Assumption~\ref{ass:factors}(b), Lemma \ref{lem:moments}(b), the first limit in \eqref{genown}, and $\widehat{\*H}\pto\*H$. For the proxy itself,
\begin{align}
\frac1T\widehat{\*F}'\widehat{\*F}
 &=\widehat{\*H}'\*C'\frac1T\*F'\*F\*C\widehat{\*H}+\widehat{\*H}'\*C'\frac1T\*F'\*U\widehat{\*H}+\widehat{\*H}'\frac1T\*U'\*F\*C\widehat{\*H}+\widehat{\*H}'\frac1T\*U'\*U\widehat{\*H}\notag\\
 &=\widehat{\*H}'\*C'\*S_{f,T}\*C\widehat{\*H}+\sum_{j=1}^N\widehat{\*H}_j'\+\Sigma_{u,j}\widehat{\*H}_j+o_p(1)\notag\\
 &\pto(\*C\*H)'\+\Sigma_f(\*C\*H)+\sum_{j=1}^N\*H_j'\+\Sigma_{u,j}\*H_j,\label{genmom3}
\end{align}
by the second limit in \eqref{genown}, which is $\*H'\+\Sigma_{zz}\*H$ by \eqref{eq:Sigmazz}.

Only (d) remains. Since $\*X_i = \*Z_i(\*0,\*I_k)'$ and $\*e_i = \*Z_i(1,-\+\beta_i')'$, and since $(\*0,\*I_k)\*C_i' = \+\Gamma_i'$ and $\*C_i(1,-\+\beta_i')' = \+\gamma_i$, the limits of the moments of the regressors follow from (a) and (b) once we note that, by \eqref{eq:Su},
\begin{align}
(\*0,\*I_k)\+\Sigma_{u,i}&=(\+\Sigma_{v,i}\+\beta_i,\+\Sigma_{v,i}),\notag\\
\+\Sigma_{u,i}(1,-\+\beta_i')'&=(\sigma^2_{\varepsilon,i},\*0')'.\label{Sue}
\end{align}
In particular, $T^{-1}\*X_i'\*X_i\pto\+\Sigma_{xx,i}$ and $T^{-1}\*X_i'\widehat{\*F}\pto\+\Sigma_{xz,i}\*H$, and for $\*a\in\mathbb R^k$ and $\*b\in\mathbb R^r$, since $\*X_i\*a+\widehat{\*F}\*b$ is linear in $\*X_i$ and $\widehat{\*F}$, these limits and \eqref{genmom3} give
\begin{align}
\frac1T(\*X_i\*a+\widehat{\*F}\*b)'(\*X_i\*a+\widehat{\*F}\*b)
 &\pto\*a'\+\Sigma_{xx,i}\*a+2\*a'\+\Sigma_{xz,i}\*H\*b+\*b'\*H'\+\Sigma_{zz}\*H\*b,\label{genjoint}
\end{align}
which is the quadratic form of the limit of $T^{-1}(\*X_i,\widehat{\*F})'(\*X_i,\widehat{\*F})$, and therefore positive for every nonzero $(\*a',\*b')'$ under the condition in (d). With $\*a=\*0$, this gives $\*b'\*H'\+\Sigma_{zz}\*H\*b>0$ for every $\*b\ne\*0$, so that $\*H'\+\Sigma_{zz}\*H$ is positive definite. Now pick any $\*a\ne\*0$ and set $\*b=-(\*H'\+\Sigma_{zz}\*H)^{-1}\*H'\+\Sigma_{xz,i}'\*a$, so that the limit in \eqref{genjoint} becomes
\begin{align}
0&<\*a'\+\Sigma_{xx,i}\*a-2\*a'\+\Sigma_{xz,i}\*H(\*H'\+\Sigma_{zz}\*H)^{-1}\*H'\+\Sigma_{xz,i}'\*a\notag\\
 &\quad+\*a'\+\Sigma_{xz,i}\*H(\*H'\+\Sigma_{zz}\*H)^{-1}\*H'\+\Sigma_{zz}\*H(\*H'\+\Sigma_{zz}\*H)^{-1}\*H'\+\Sigma_{xz,i}'\*a\notag\\
 &=\*a'\left(\+\Sigma_{xx,i}-\+\Sigma_{xz,i}\*H(\*H'\+\Sigma_{zz}\*H)^{-1}\*H'\+\Sigma_{xz,i}'\right)\*a,\label{gendenPD}
\end{align}
which is what we wanted to show.
\end{proof}

We now turn to the CG estimator, whose first step is the singular value decomposition \eqref{svd} of the cross moment of the instrument and the proxy. With the singular values $\widehat\sigma_{i,p}$ and the retained singular vectors $\widehat{\*W}_{\mathcal A_i}$ and $\widehat{\*W}_{\mathcal B_i}$ as defined there, and with $\*S_{0i,T} \coloneqq \overline{\*C}_{\mathcal B_i}'\*S_{f,T}\overline{\*C}_{\mathcal A_i}$ denoting the signal part of the sample cross moment, which keeps the realised second moment $\*S_{f,T}=T^{-1}\*F'\*F$ of the factors, we show in the next lemma that the singular values converge at the rate $T^{-1/2}$, that the rank is selected consistently and that the retained singular vectors recover the pseudoinverses of the loading averages.

\begin{lemma}\label{lem:svd}
Suppose that Assumptions~\ref{ass:errors}, \ref{ass:factors}, \ref{ass:rank} and~\ref{ass:clusters} hold, and that $\vartheta_T\to0$ and $\sqrt T\vartheta_T\to\infty$. Then, for every $i$, as $T\to\infty$,
\begin{enumerate}[label=(\alph*),leftmargin=*,itemsep=4pt]
\item the cross moment of the instrument and the proxy satisfies
\begin{enumerate}[label=(\textit{\roman*}),leftmargin=*,itemsep=2pt,topsep=2pt]
\item $\widehat{\+\Sigma}_{\mathcal B_i\mathcal A_i}=\*S_{0i,T}+O_p(T^{-1/2})$,
\item $\*S_{0i,T}\pto\+\Sigma_{\mathcal B\mathcal A}$,
\end{enumerate}
\item the singular values and the selected rank satisfy
\begin{enumerate}[label=(\textit{\roman*}),leftmargin=*,itemsep=2pt,topsep=2pt]
\item $\widehat\sigma_{i,p}=\sigma_p(\*S_{0i,T})+O_p(T^{-1/2})$ for $p=1,\ldots,k+1$,
\item $\sigma_p(\*S_{0i,T})\pto\sigma_p(\+\Sigma_{\mathcal B\mathcal A})>0$ for $p=1,\ldots,m$,
\item $\sigma_p(\*S_{0i,T})=0$ for $p=m+1,\ldots,k+1$,
\item $\mathbb{P}(\widehat m=m)\to1$,
\end{enumerate}
\item if $m\geq1$, the retained singular vectors satisfy
\begin{enumerate}[label=(\textit{\roman*}),leftmargin=*,itemsep=2pt,topsep=2pt]
\item $\overline{\*C}_{\mathcal A_i}\widehat{\*W}_{\mathcal A_i}$ and $\overline{\*C}_{\mathcal B_i}\widehat{\*W}_{\mathcal B_i}$ are nonsingular w.p.a.1,
\item $\widehat{\*W}_{\mathcal A_i}(\overline{\*C}_{\mathcal A_i}\widehat{\*W}_{\mathcal A_i})^{-1}=\overline{\*C}_{\mathcal A_i}^++O_p(T^{-1/2})$,
\item $\widehat{\*W}_{\mathcal B_i}(\overline{\*C}_{\mathcal B_i}\widehat{\*W}_{\mathcal B_i})^{-1}=\overline{\*C}_{\mathcal B_i}^++O_p(T^{-1/2})$.
\end{enumerate}
\end{enumerate}
\end{lemma}

\begin{proof}Suppose first that $m=0$, so that there are no factors. Then $\widehat{\+\Sigma}_{\mathcal B_i\mathcal A_i}=T^{-1}\overline{\*U}_{\mathcal B_i}'\overline{\*U}_{\mathcal A_i}$, which is $O_p(T^{-1/2})$ by \eqref{case4}, and $\*S_{0i,T}=\*0$ and $\+\Sigma_{\mathcal B\mathcal A}=\*0$, so that (a) holds, (b)(\textit{i}) follows from Weyl's inequality as in \eqref{Weyl1} below, (b)(\textit{iii}) holds for every $p$, and (b)(\textit{ii}) is void. Part (b)(\textit{iv}) follows from \eqref{ranksmall} and \eqref{rankprob} below, which then apply to every $p$, with the first sum in \eqref{rankprob} empty. In the rest of the proof, we take $m\geq1$.

Consider (a). By \eqref{eq:proxies}, the cross moment of the instrument and the proxy has four terms,
\begin{align}
\widehat{\+\Sigma}_{\mathcal B_i\mathcal A_i}
 &=\frac1T(\*F\overline{\*C}_{\mathcal B_i}+\overline{\*U}_{\mathcal B_i})'(\*F\overline{\*C}_{\mathcal A_i}+\overline{\*U}_{\mathcal A_i})\notag\\
 &=\overline{\*C}_{\mathcal B_i}'\frac1T\*F'\*F\overline{\*C}_{\mathcal A_i}
 +\overline{\*C}_{\mathcal B_i}'\frac1T\*F'\overline{\*U}_{\mathcal A_i}
 +\frac1T\overline{\*U}_{\mathcal B_i}'\*F\overline{\*C}_{\mathcal A_i}
 +\frac1T\overline{\*U}_{\mathcal B_i}'\overline{\*U}_{\mathcal A_i}\notag\\
 &=\*S_{0i,T}+O_p(T^{-1/2}),\label{crossrate}
\end{align}
where the first term is $\*S_{0i,T}$, and the other three are $O_p(T^{-1/2})$ by Lemma \ref{lem:avg}(a) and \eqref{case4}. Moreover, $\*S_{0i,T}\pto\overline{\*C}_{\mathcal B_i}'\+\Sigma_f\overline{\*C}_{\mathcal A_i} = \+\Sigma_{\mathcal B\mathcal A}$ by Assumption~\ref{ass:factors}(b), and no rate is needed for this convergence. This establishes (a).

Next up is part (b), and we begin by pinning down the rank of the signal term. By Assumption~\ref{ass:rank}, $(\overline{\*C}_{\mathcal B_i}^+)'\overline{\*C}_{\mathcal B_i}' = \*I_m$ and $\overline{\*C}_{\mathcal A_i}\overline{\*C}_{\mathcal A_i}^+ = \*I_m$, so that
\begin{align}
(\overline{\*C}_{\mathcal B_i}^+)'\*S_{0i,T}\overline{\*C}_{\mathcal A_i}^+
 &=(\overline{\*C}_{\mathcal B_i}^+)'\overline{\*C}_{\mathcal B_i}'\*S_{f,T}\overline{\*C}_{\mathcal A_i}\overline{\*C}_{\mathcal A_i}^+\notag\\
 &=\*S_{f,T}.\label{populationrank}
\end{align}
Hence, $\operatorname{rank}(\*S_{f,T})\le\operatorname{rank}(\*S_{0i,T})\le m$, where the upper bound holds because the middle factor of $\*S_{0i,T}$ is $m\times m$. In particular, $\sigma_p(\*S_{0i,T}) = 0$ for $p>m$, and the same argument with $\+\Sigma_f$ in place of $\*S_{f,T}$ shows that $\+\Sigma_{\mathcal B\mathcal A}$ has rank $m$, so its first $m$ singular values are positive. We now use Weyl's inequality for singular values, which states that $|\sigma_p(\*A)-\sigma_p(\*B)|\le\|\*A-\*B\|_2$ for matrices $\*A$ and $\*B$ of the same dimension. Applied to the sample cross moment and its signal term, it gives
\begin{align}
|\widehat\sigma_{i,p}-\sigma_p(\*S_{0i,T})|
 &\le\|\widehat{\+\Sigma}_{\mathcal B_i\mathcal A_i}-\*S_{0i,T}\|_2\notag\\
 &\le\|\widehat{\+\Sigma}_{\mathcal B_i\mathcal A_i}-\*S_{0i,T}\|\notag\\
 &=O_p(T^{-1/2}),\label{Weyl1}
\end{align}
by \eqref{crossrate}, and applied to the signal term and its limit, it gives
\begin{align}
|\sigma_p(\*S_{0i,T})-\sigma_p(\+\Sigma_{\mathcal B\mathcal A})|
 &\le\|\*S_{0i,T}-\+\Sigma_{\mathcal B\mathcal A}\|\notag\\
 &\le\|\overline{\*C}_{\mathcal B_i}\|\|\*S_{f,T}-\+\Sigma_f\|\|\overline{\*C}_{\mathcal A_i}\|\notag\\
 &=o_p(1),\label{Weyl2}
\end{align}
by Assumption~\ref{ass:factors}(b). Since $N$ is fixed, we can average over targets, and for $p\le m$, this gives
\begin{align}
\frac1N\sum_{i=1}^N\widehat\sigma_{i,p}
 &=\frac1N\sum_{i=1}^N\sigma_p(\+\Sigma_{\mathcal B_i\mathcal A_i})+o_p(1),\label{rankbig}
\end{align}
where the leading term is positive, while for $p>m$, $\sigma_p(\*S_{0i,T}) = 0$, and so
\begin{align}
\frac1{\vartheta_T}\frac1N\sum_{i=1}^N\widehat\sigma_{i,p}
 &=\frac1{\vartheta_T}O_p(T^{-1/2})\notag\\
 &=O_p\left((\sqrt T\vartheta_T)^{-1}\right)\notag\\
 &=o_p(1).\label{ranksmall}
\end{align}
Since $\vartheta_T\to0$, \eqref{rankbig} and \eqref{ranksmall} imply
\begin{align}
\mathbb{P}(\widehat m\ne m)
 &\le\sum_{p=1}^m \mathbb{P}\left(\frac1N\sum_{i=1}^N\widehat\sigma_{i,p}\le\vartheta_T\right)
 +\sum_{p=m+1}^{k+1}\mathbb{P}\left(\frac1N\sum_{i=1}^N\widehat\sigma_{i,p}>\vartheta_T\right)\notag\\
 &\to0,\label{rankprob}
\end{align}
which establishes (b).

Only (c) remains. We work on the event $\{\widehat m=m\}$, whose probability goes to one by (b), and use the projections
\begin{align}
\*M_{\overline{\*C}_{\mathcal A_i}'} &= \*I_{k+1}-\overline{\*C}_{\mathcal A_i}^+\overline{\*C}_{\mathcal A_i},\notag\\
\*M_{\overline{\*C}_{\mathcal B_i}'} &= \*I_{k+1}-\overline{\*C}_{\mathcal B_i}^+\overline{\*C}_{\mathcal B_i}\label{Mnull}
\end{align}
on the null spaces of $\overline{\*C}_{\mathcal A_i}$ and $\overline{\*C}_{\mathcal B_i}$. They satisfy $\*M_{\overline{\*C}_{\mathcal A_i}'}\overline{\*C}_{\mathcal A_i}' = \*0$ and $\*M_{\overline{\*C}_{\mathcal B_i}'}\overline{\*C}_{\mathcal B_i}' = \*0$, and they are zero when $m = k+1$. Consider the first fact. The singular vectors satisfy $\widehat{\*W}_{\mathcal A_i}\widehat{\*S}_i = \widehat{\+\Sigma}_{\mathcal B_i\mathcal A_i}'\widehat{\*W}_{\mathcal B_i}$, and since $\*M_{\overline{\*C}_{\mathcal A_i}'}\*S_{0i,T}' = \*M_{\overline{\*C}_{\mathcal A_i}'}\overline{\*C}_{\mathcal A_i}'\*S_{f,T}\overline{\*C}_{\mathcal B_i} = \*0$, we may subtract the signal term for free,
\begin{align}
\*M_{\overline{\*C}_{\mathcal A_i}'}\widehat{\*W}_{\mathcal A_i}
 &=\*M_{\overline{\*C}_{\mathcal A_i}'}\widehat{\+\Sigma}_{\mathcal B_i\mathcal A_i}'\widehat{\*W}_{\mathcal B_i}\widehat{\*S}_i^{-1}\notag\\
 &=\*M_{\overline{\*C}_{\mathcal A_i}'}(\widehat{\+\Sigma}_{\mathcal B_i\mathcal A_i}-\*S_{0i,T})'\widehat{\*W}_{\mathcal B_i}\widehat{\*S}_i^{-1}.\label{nullA}
\end{align}
The singular vectors have orthonormal columns, the projection has spectral norm at most one, and $\widehat\sigma_{i,m}\pto\sigma_m(\+\Sigma_{\mathcal B\mathcal A})>0$ by (b). Hence,
\begin{align}
\|\*M_{\overline{\*C}_{\mathcal A_i}'}\widehat{\*W}_{\mathcal A_i}\|_2
 &\le\|\widehat{\+\Sigma}_{\mathcal B_i\mathcal A_i}-\*S_{0i,T}\|_2\widehat\sigma_{i,m}^{-1}\notag\\
 &=O_p(T^{-1/2}),\label{nullArate}
\end{align}
by \eqref{crossrate}. The other singular vector equation, $\widehat{\*W}_{\mathcal B_i}\widehat{\*S}_i = \widehat{\+\Sigma}_{\mathcal B_i\mathcal A_i}\widehat{\*W}_{\mathcal A_i}$, together with $\*M_{\overline{\*C}_{\mathcal B_i}'}\*S_{0i,T} = \*0$, gives $\|\*M_{\overline{\*C}_{\mathcal B_i}'}\widehat{\*W}_{\mathcal B_i}\|_2 = O_p(T^{-1/2})$ in the same way.

We move on to the second fact, invertibility, for which we split the right singular vectors into their components in the row space and in the null space of $\overline{\*C}_{\mathcal A_i}$,
\begin{align}
\widehat{\*W}_{\mathcal A_i}
 &=\overline{\*C}_{\mathcal A_i}^+\overline{\*C}_{\mathcal A_i}\widehat{\*W}_{\mathcal A_i}+\*M_{\overline{\*C}_{\mathcal A_i}'}\widehat{\*W}_{\mathcal A_i}.\label{Wdecomp}
\end{align}
For any $\*a\in\mathbb R^m$, the two components of $\widehat{\*W}_{\mathcal A_i}\*a$ are orthogonal, and $\|\widehat{\*W}_{\mathcal A_i}\*a\| = \|\*a\|$, so that
\begin{align}
\|\overline{\*C}_{\mathcal A_i}\widehat{\*W}_{\mathcal A_i}\*a\|^2
 &\ge\sigma_m(\overline{\*C}_{\mathcal A_i})^2\|\overline{\*C}_{\mathcal A_i}^+\overline{\*C}_{\mathcal A_i}\widehat{\*W}_{\mathcal A_i}\*a\|^2\notag\\
 &=\sigma_m(\overline{\*C}_{\mathcal A_i})^2\left(\|\*a\|^2-\|\*M_{\overline{\*C}_{\mathcal A_i}'}\widehat{\*W}_{\mathcal A_i}\*a\|^2\right)\notag\\
 &\ge\sigma_m(\overline{\*C}_{\mathcal A_i})^2\left(1-\|\*M_{\overline{\*C}_{\mathcal A_i}'}\widehat{\*W}_{\mathcal A_i}\|_2^2\right)\|\*a\|^2.\label{invertA}
\end{align}
The first inequality holds because $\overline{\*C}_{\mathcal A_i}\widehat{\*W}_{\mathcal A_i}\*a = \overline{\*C}_{\mathcal A_i}(\overline{\*C}_{\mathcal A_i}^+\overline{\*C}_{\mathcal A_i}\widehat{\*W}_{\mathcal A_i}\*a)$, and the vector in brackets lies in the row space of $\overline{\*C}_{\mathcal A_i}$, on which $\overline{\*C}_{\mathcal A_i}$ stretches every vector by at least its smallest singular value. By \eqref{nullArate}, the coefficient in the last line converges in probability to $\sigma_m(\overline{\*C}_{\mathcal A_i})^2>0$. Thus, $\overline{\*C}_{\mathcal A_i}\widehat{\*W}_{\mathcal A_i}$ is nonsingular w.p.a.1, with an inverse that is $O_p(1)$, and the same is true for $\overline{\*C}_{\mathcal B_i}\widehat{\*W}_{\mathcal B_i}$.

Postmultiplying \eqref{Wdecomp} by the inverse of $\overline{\*C}_{\mathcal A_i}\widehat{\*W}_{\mathcal A_i}$ and then subtracting the right inverse $\overline{\*C}_{\mathcal A_i}^+$ from both sides,
\begin{align}
&\left\|\widehat{\*W}_{\mathcal A_i}(\overline{\*C}_{\mathcal A_i}\widehat{\*W}_{\mathcal A_i})^{-1}-\overline{\*C}_{\mathcal A_i}^+\right\|_2\notag\\
 &=\left\|\*M_{\overline{\*C}_{\mathcal A_i}'}\widehat{\*W}_{\mathcal A_i}(\overline{\*C}_{\mathcal A_i}\widehat{\*W}_{\mathcal A_i})^{-1}\right\|_2\notag\\
 &\le\|\*M_{\overline{\*C}_{\mathcal A_i}'}\widehat{\*W}_{\mathcal A_i}\|_2\|(\overline{\*C}_{\mathcal A_i}\widehat{\*W}_{\mathcal A_i})^{-1}\|_2\notag\\
 &=O_p(T^{-1/2}),\label{Wplus}
\end{align}
and the same steps apply to $\mathcal B_i$. Since the dimensions are fixed, the Frobenius norm gives the same rate. Repeated singular values cause no trouble, as the argument only involves column spaces, and if $m=k+1$ the projections are zero, so that \eqref{Wplus} is exactly zero. This establishes (c) and completes the proof.
\end{proof}

The last lemma concerns the score of the CG estimator, which drives its limiting distribution, and it shows that the score has mean zero and that the stacked score satisfies a central limit theorem.

\begin{lemma}\label{lem:score}
Suppose that Assumptions~\ref{ass:errors}, \ref{ass:factors}, \ref{ass:rank} and~\ref{ass:clusters} hold. Then, as $T\to\infty$,
\begin{enumerate}[label=(\alph*),leftmargin=*,itemsep=4pt]
\item for every $i$, the product $\+\phi_{i,t} \coloneqq \*g_{i,t}\eta_{i,t}$ of the two residuals satisfies
\begin{enumerate}[label=(\textit{\roman*}),leftmargin=*,itemsep=2pt,topsep=2pt]
\item $\mathbb E(\+\phi_{i,t})=\*0$ and $\|\+\phi_{i,t}\|_{2+\delta}<\infty$,
\item $\displaystyle\frac1{\sqrt T}\sum_{t=1}^T\+\phi_{i,t}=O_p(1)$,
\end{enumerate}
\item the stacked score satisfies
\begin{enumerate}[label=(\textit{\roman*}),leftmargin=*,itemsep=2pt,topsep=2pt]
\item the long run covariance $\+\Omega$ in \eqref{eq:Omega} exists,
\item $\displaystyle\frac1{\sqrt T}\sum_{t=1}^T\+\psi_t\dto \mathcal N(\*0,\+\Omega)$.
\end{enumerate}
\end{enumerate}
\end{lemma}

\begin{proof}Consider (a). Fix $i$, and write $\mathcal A$ and $\mathcal B$ for $\mathcal A_i$ and $\mathcal B_i$. By \eqref{eq:residuals}, $\*g_{i,t}=\*v_{i,t}-\+\Lambda_i\overline{\*u}_{\mathcal B,t}$ and $\eta_{i,t}=\varepsilon_{i,t}-\+\pi_i'\overline{\*u}_{\mathcal A,t}$, where the coefficients are nonrandom, so that
\begin{align}
\+\phi_{i,t}
 &=\*v_{i,t}\varepsilon_{i,t}-\*v_{i,t}\overline{\*u}_{\mathcal A,t}'\+\pi_i-\+\Lambda_i\overline{\*u}_{\mathcal B,t}\varepsilon_{i,t}+\+\Lambda_i\overline{\*u}_{\mathcal B,t}\overline{\*u}_{\mathcal A,t}'\+\pi_i.\label{phidecomp}
\end{align}
By Assumption \ref{ass:clusters}(c), the last three terms in \eqref{phidecomp} have mean zero, the first because the regressor errors of unit $i$ are uncorrelated with the errors of the units in $\mathcal A$, the second because its outcome error is uncorrelated with those of the units in $\mathcal B$, and the third because the errors of the two groups are uncorrelated with each other, while $\mathbb E(\*v_{i,t}\varepsilon_{i,t})=\*0$ by Assumption \ref{ass:clusters}(b). Hence, $\mathbb E(\+\phi_{i,t})=\*0$. For the moments, Minkowski's inequality applied to \eqref{phidecomp} gives
\begin{align}
\|\+\phi_{i,t}\|_{2+\delta}
 &\le\|\*v_{i,t}\varepsilon_{i,t}\|_{2+\delta}+\|\+\pi_i\|\|\*v_{i,t}\overline{\*u}_{\mathcal A,t}'\|_{2+\delta}\notag\\
 &\quad+\|\+\Lambda_i\|\|\overline{\*u}_{\mathcal B,t}\varepsilon_{i,t}\|_{2+\delta}+\|\+\Lambda_i\|\|\+\pi_i\|\|\overline{\*u}_{\mathcal B,t}\overline{\*u}_{\mathcal A,t}'\|_{2+\delta},\label{gmink}
\end{align}
where the first term is finite by Assumption~\ref{ass:clusters}(b). The other three are finite as well, since each is at most a constant times a sum of terms $\|\+\xi_{j,t}\+\xi_{\ell,t}'\|_{2+\delta}$ with $j\neq\ell$, as, for example, $\|\*v_{i,t}\overline{\*u}_{\mathcal A,t}'\|_{2+\delta}\le|\mathcal A|^{-1}\sum_{\ell\in\mathcal A}\|\*Q_\ell\|\|\+\xi_{i,t}\+\xi_{\ell,t}'\|_{2+\delta}$, with $\*Q_\ell$ as in the proof of Lemma \ref{lem:moments}, and the three blocks are disjoint. This establishes (\textit{i}).

Consider (\textit{ii}). Since $\+\phi_{i,t}$ is a fixed function of $\+\xi_t$ with mean zero and $2+\delta$ moments, \eqref{summ} applies to it. Hence, by $|\operatorname{tr}(\*B)|\le\sqrt k\|\*B\|$ and \eqref{sumbound},
\begin{align}
\mathbb{E}\left(\left\|\frac1{\sqrt T}\sum_{t=1}^T\+\phi_{i,t}\right\|^2\right)
 &=\frac1T\sum_{t=1}^T\sum_{s=1}^T\operatorname{tr}\{\mathbb{E}(\+\phi_{i,t}\+\phi_{i,s}')\}\notag\\
 &\le\sqrt k\,\frac1T\sum_{t=1}^T\sum_{s=1}^T\|\mathbb{E}(\+\phi_{i,t}\+\phi_{i,s}')\|\notag\\
 &=O(1),\label{Q0bound}
\end{align}
and Markov's inequality gives $T^{-1/2}\sum_{t=1}^T\+\phi_{i,t} = O_p(1)$, which establishes (a).

We will also use the stacked version of the score, and since $\+\psi_{i,t}=\+\Xi_i^{-1}\+\phi_{i,t}$, stacking over targets gives $\+\psi_t=\*D\+\phi_t$, with $\+\phi_t\coloneqq(\+\phi_{1,t}',\ldots,\+\phi_{N,t}')'$ and $\*D\coloneqq\operatorname{diag}(\+\Xi_1^{-1},\ldots,\+\Xi_N^{-1})$.

Next up is part (b), and since $\+\psi_t$ is a fixed function of $\+\xi_t$, the preliminaries apply to it once we know its moments. By (a), $\mathbb E(\+\psi_t)=\*0$ and $\|\+\psi_t\|_{2+\delta}\le\sum_{i=1}^N\|\+\Xi_i^{-1}\|\|\+\phi_{i,t}\|_{2+\delta}<\infty$. Hence, with $\*G_h = \mathbb{E}(\+\psi_t\+\psi_{t-h}')$, which does not depend on $t$ by stationarity, \eqref{davydov} and \eqref{mixxi} give $\sum_{h=0}^\infty\|\*G_h\|<\infty$, and counting the pairs $(t,s)$ with $t-s = h$, as in \eqref{sumbound},
\begin{align}
\frac1T\sum_{t=1}^T\sum_{s=1}^T\mathbb{E}(\+\psi_t\+\psi_s')
 &=\*G_0+\sum_{h=1}^{T-1}\left(1-\frac hT\right)(\*G_h+\*G_h')\notag\\
 &\to\*G_0+\sum_{h=1}^{\infty}(\*G_h+\*G_h')\notag\\
 &=\+\Omega,\label{Omegalimit}
\end{align}
by dominated convergence, which shows that the long run covariance in \eqref{eq:Omega} exists.

It remains to establish the central limit theorem. By the Cram\'er--Wold device, it is enough to show that every fixed linear combination of the stacked score is asymptotically normal. Fix $\*a\in\mathbb R^{Nk}$ with $\|\*a\| = 1$, and consider the scalar process $\chi_t \coloneqq \*a'\+\psi_t$. We use the central limit theorem of \citet{ibragimov1962} for stationary strongly mixing sequences, in the form given by \citet[Corollary 5.1]{hh1980}, which states that if $\chi_t$ is strictly stationary with $\mathbb{E}(\chi_t) = 0$, strongly mixing with coefficients $\alpha_\chi(h)$ such that $\sum_{h=1}^\infty\alpha_\chi(h)^{\delta/(2+\delta)}<\infty$, and $\mathbb{E}(|\chi_t|^{2+\delta})<\infty$, then $T^{-1}\mathbb{E}[(\sum_{t=1}^T\chi_t)^2]\to\sigma^2$ for some $0\le\sigma^2<\infty$, and, if $\sigma^2>0$, $T^{-1/2}\sum_{t=1}^T\chi_t\dto \mathcal N(0,\sigma^2)$. All four conditions hold, as $\chi_t$ is a fixed function of $\+\xi_t$, so that it is strictly stationary and strongly mixing with $\alpha_\chi(h)\le\alpha_\xi(h)$, which satisfies \eqref{mixxi}, while $\mathbb{E}(\chi_t) = \*a'\mathbb E(\+\psi_t)=0$ and $\|\chi_t\|_{2+\delta}\le\|\+\psi_t\|_{2+\delta}<\infty$. By \eqref{Omegalimit},
\begin{align}
\frac1T\mathbb{E}\left[\left(\sum_{t=1}^T\chi_t\right)^2\right]
 &=\*a'\left\{\frac1T\sum_{t=1}^T\sum_{s=1}^T\mathbb{E}(\+\psi_t\+\psi_s')\right\}\*a\notag\\
 &\to\*a'\+\Omega\*a,\label{xivar}
\end{align}
so that $\sigma^2 = \*a'\+\Omega\*a$. If $\*a'\+\Omega\*a>0$, the central limit theorem gives $T^{-1/2}\sum_{t=1}^T\chi_t\dto \mathcal N(0,\*a'\+\Omega\*a)$. If $\*a'\+\Omega\*a = 0$, the same conclusion holds trivially, because the second moment in \eqref{xivar} goes to zero, so that $T^{-1/2}\sum_{t=1}^T\chi_t\pto0$ by Chebyshev's inequality. Since $\*a$ was arbitrary, the Cram\'er--Wold device gives
\begin{align}
\frac1{\sqrt T}\sum_{t=1}^T\+\psi_t&\dto \mathcal N(\*0,\+\Omega),\label{scoreclt}
\end{align}
which establishes (b) and completes the proof.
\end{proof}

The last lemma of this appendix is used in Appendix \ref{app:id}, where part (b) of Proposition \ref{prop:id} and Propositions \ref{prop:rank} and \ref{prop:weak} are proved by construction. In each case, new loadings and a new covariance matrix of the idiosyncratic components are given, and the lemma provides a structure that has them. Recall from Appendix \ref{app:id} that $\+\Psi\coloneqq\mathbb E(\*u_t\*u_t')$, that $\mathcal M(\theta)=\*C'\+\Sigma_f\*C+\+\Psi$ by \eqref{idnM}, that $\*u_{j,t}=\*Q_j\+\xi_{j,t}$ with $\*Q_j=\begin{psmallmatrix}1&\+\beta_j'\\\*0&\*I_k\end{psmallmatrix}$, and that the five restrictions are characterised by \eqref{idnreg} and \eqref{idnout}.

\begin{lemma}\label{lem:real}
Let $\theta\in\Theta_i$ be such that $\+\Sigma_\xi$ is positive definite, and, for $\rho>0$, let $\widetilde{\*C}\coloneqq(\widetilde{\*C}_1,\ldots,\widetilde{\*C}_N)$ be nonrandom loadings and $\widetilde{\+\Psi}$ a symmetric matrix with $(j,\ell)$ block $\widetilde{\+\Sigma}_{u,j\ell}$ such that $\widetilde{\*C}\to\*C$ and $\widetilde{\+\Psi}\to\+\Psi$ as $\rho\to0$. Then, for every $\rho$ that is small enough, there is a structure $\widetilde\theta\in\Theta_i$ with the same factor process as $\theta$ and with loadings $\widetilde{\*C}$ such that
\begin{enumerate}[label=(\alph*),leftmargin=*,itemsep=2pt]
\item the idiosyncratic components $\widetilde{\*u}_{j,t}$ of $\widetilde\theta$ satisfy $\mathbb E(\widetilde{\*u}_{j,t}\widetilde{\*u}_{\ell,t}')=\widetilde{\+\Sigma}_{u,j\ell}$ for all $j$ and $\ell$, the covariance matrix of its errors is positive definite, and $\mathcal M(\widetilde\theta)=\widetilde{\*C}'\+\Sigma_f\widetilde{\*C}+\widetilde{\+\Psi}$, so that $\mathcal M(\widetilde\theta)=\mathcal M(\theta)$ when $\widetilde{\+\Psi}=\mathcal M(\theta)-\widetilde{\*C}'\+\Sigma_f\widetilde{\*C}$,
\item the slope of unit $j$ under $\widetilde\theta$ is $\widetilde{\+\beta}_j=\{(\*0,\*I_k)\widetilde{\+\Sigma}_{u,jj}(\*0,\*I_k)'\}^{-1}(\*0,\*I_k)\widetilde{\+\Sigma}_{u,jj}(1,\*0')'$, and $\widetilde{\+\beta}_j\to\+\beta_j$ as $\rho\to0$,
\item $\mathsf V_{\mathcal S}$, $\mathsf E_{\mathcal S}$ and $\mathsf D$ hold under $\widetilde\theta$ if and only if \eqref{idnreg}, \eqref{idnout} and $\widetilde{\+\Sigma}_{u,j\ell}=\*0$ for all $j\in\mathcal A$ and $\ell\in\mathcal B$ hold, respectively, with $\widetilde{\+\Sigma}_{u,i\ell}$ and $\widetilde{\+\beta}_i$ in place of $\+\Sigma_{u,i\ell}$ and $\+\beta_i$,
\item if $\{\*f_t\}$ and $\{\+\xi_t\}$ are jointly Gaussian with mean zero and independent and identically distributed over time under $\theta$, then they are under $\widetilde\theta$ as well, and, when $\mathcal M(\widetilde\theta)=\mathcal M(\theta)$, the data have the same distribution under the two structures.
\end{enumerate}
\end{lemma}

\begin{proof}
The lemma asks for a structure with given loadings and a given covariance matrix of its idiosyncratic components. Since a structure consists of the parameters and the joint law of the factors and the errors, and since the factor process and the loadings are given, what we need to construct are the slopes and the errors, and we do this in three steps. In the first, we show that $\widetilde{\+\Psi}$ is a covariance matrix whose diagonal blocks have the form \eqref{eq:Su}, which is needed because this form is what defines the slopes and the variances of the errors. In the second, we construct errors with this covariance matrix, and in the third, we verify that the resulting structure is in $\Theta_i$ and has the four properties.

Consider the first step. With $\*Q\coloneqq\operatorname{diag}(\*Q_1,\ldots,\*Q_N)$, which is nonsingular, we have $\*u_t=\*Q\+\xi_t$, and hence
\begin{align}
\+\Psi&=\*Q\mathbb E(\+\xi_t\+\xi_t')\*Q'\notag\\
&=\*Q\+\Sigma_\xi\*Q',\label{idnQ}
\end{align}
which is positive definite, because $\+\Sigma_\xi$ is. Since $\widetilde{\+\Psi}\to\+\Psi$ as $\rho\to0$, and since the smallest eigenvalue of a symmetric matrix is a continuous function of its elements, $\widetilde{\+\Psi}$ is positive definite for every $\rho$ that is small enough, and then so is every diagonal block $\widetilde{\+\Sigma}_{u,jj}$. For every unit $j$, we can therefore let
\begin{align}
\widetilde{\+\Sigma}_{v,j}&\coloneqq(\*0,\*I_k)\widetilde{\+\Sigma}_{u,jj}(\*0,\*I_k)',\notag\\
\widetilde{\+\beta}_j&\coloneqq\widetilde{\+\Sigma}_{v,j}^{-1}(\*0,\*I_k)\widetilde{\+\Sigma}_{u,jj}(1,\*0')',\notag\\
\widetilde{\sigma}^2_{\varepsilon,j}&\coloneqq(1,\*0')\widetilde{\+\Sigma}_{u,jj}(1,\*0')'-\widetilde{\+\beta}_j'\widetilde{\+\Sigma}_{v,j}\widetilde{\+\beta}_j,\label{idndefs}
\end{align}
where $\widetilde{\+\Sigma}_{v,j}$ is positive definite, and $\widetilde{\sigma}^2_{\varepsilon,j}$ is positive, because it is the Schur complement of $\widetilde{\+\Sigma}_{v,j}$ in $\widetilde{\+\Sigma}_{u,jj}$. The second line gives $(\*0,\*I_k)\widetilde{\+\Sigma}_{u,jj}(1,\*0')'=\widetilde{\+\Sigma}_{v,j}\widetilde{\+\beta}_j$, so that
\begin{equation}\label{idnform}
\widetilde{\+\Sigma}_{u,jj}=\begin{pmatrix}\widetilde{\sigma}^2_{\varepsilon,j}+\widetilde{\+\beta}_j'\widetilde{\+\Sigma}_{v,j}\widetilde{\+\beta}_j&\widetilde{\+\beta}_j'\widetilde{\+\Sigma}_{v,j}\\\widetilde{\+\Sigma}_{v,j}\widetilde{\+\beta}_j&\widetilde{\+\Sigma}_{v,j}\end{pmatrix},
\end{equation}
which is the form \eqref{eq:Su}. Moreover, $\widetilde{\+\beta}_j\to\+\beta_j$, because $\widetilde{\+\Sigma}_{u,jj}\to\+\Sigma_{u,j}$, for which the first two lines of \eqref{idndefs} are $\+\Sigma_{v,j}$ and $\+\Sigma_{v,j}^{-1}\+\Sigma_{v,j}\+\beta_j=\+\beta_j$. We also let $\widetilde{\+\Gamma}_j\coloneqq\widetilde{\*C}_j(\*0,\*I_k)'$ and $\widetilde{\+\gamma}_j\coloneqq\widetilde{\*C}_j(1,-\widetilde{\+\beta}_j')'$, so that the new loadings have the form $\widetilde{\*C}_j=(\widetilde{\+\gamma}_j+\widetilde{\+\Gamma}_j\widetilde{\+\beta}_j,\widetilde{\+\Gamma}_j)$ that the model requires.

Next up are the errors, for which we fix a $\rho>0$ that is small enough for everything above to hold, and let
\begin{equation}\label{idnut}
\widetilde{\*u}_t\coloneqq\widetilde{\+\Psi}^{1/2}\+\Psi^{-1/2}\*u_t,
\end{equation}
where the square roots are the symmetric positive definite ones, so that the new idiosyncratic components are linear combinations of the old ones, with covariance matrix
\begin{align}
\mathbb E(\widetilde{\*u}_t\widetilde{\*u}_t')&=\widetilde{\+\Psi}^{1/2}\+\Psi^{-1/2}\+\Psi\+\Psi^{-1/2}\widetilde{\+\Psi}^{1/2}\notag\\
&=\widetilde{\+\Psi}.\label{idncovut}
\end{align}
We write the block of $\widetilde{\*u}_t$ that belongs to unit $j$ as $\widetilde{\*u}_{j,t}=(\widetilde{u}^y_{j,t},\widetilde{\*v}_{j,t}')'$, and let $\widetilde{\varepsilon}_{j,t}\coloneqq\widetilde{u}^y_{j,t}-\widetilde{\+\beta}_j'\widetilde{\*v}_{j,t}$ and $\widetilde{\+\xi}_{j,t}\coloneqq(\widetilde{\varepsilon}_{j,t},\widetilde{\*v}_{j,t}')'$, so that, with $\widetilde{\*Q}_j\coloneqq\begin{psmallmatrix}1&\widetilde{\+\beta}_j'\\\*0&\*I_k\end{psmallmatrix}$,
\begin{equation}\label{idnuxi}
\widetilde{\*u}_{j,t}=\widetilde{\*Q}_j\widetilde{\+\xi}_{j,t},
\end{equation}
just as $\*u_{j,t}=\*Q_j\+\xi_{j,t}$ under $\theta$. The structure $\widetilde{\theta}$ consists of the parameters $\{\widetilde{\+\beta}_j,\widetilde{\+\gamma}_j,\widetilde{\+\Gamma}_j\}_{j=1}^N$ and the joint law of $\{\*f_t\}$ and $\{\widetilde{\+\xi}_t\}$, where $\widetilde{\+\xi}_t$ stacks the $\widetilde{\+\xi}_{j,t}$.

Only the verification remains. With $\widetilde{\*Q}\coloneqq\operatorname{diag}(\widetilde{\*Q}_1,\ldots,\widetilde{\*Q}_N)$, \eqref{idnuxi}, \eqref{idnut} and $\*u_t=\*Q\+\xi_t$ give
\begin{align}
\widetilde{\+\xi}_t&=\widetilde{\*Q}^{-1}\widetilde{\*u}_t\notag\\
&=\widetilde{\*Q}^{-1}\widetilde{\+\Psi}^{1/2}\+\Psi^{-1/2}\*Q\+\xi_t\notag\\
&=\*A\+\xi_t,\label{idnA}
\end{align}
with $\*A\coloneqq\widetilde{\*Q}^{-1}\widetilde{\+\Psi}^{1/2}\+\Psi^{-1/2}\*Q$, which is a nonrandom and nonsingular matrix, and we use this to verify the conditions that define $\Theta_i$ one at a time. We begin with Assumption \ref{ass:errors}. Since $\widetilde{\+\xi}_t$ is a fixed function of $\+\xi_t$, $\{\widetilde{\+\xi}_t\}$ is strictly stationary and strongly mixing with mixing coefficients that are at most $\alpha_\xi(h)$, and so are $\{\widetilde{\varepsilon}_{j,t}\}$ and $\{\widetilde{\*v}_{j,t}\}$ for every $j$, which is part (a) of the assumption and the mixing condition in Definition \ref{def:Theta}. For part (c), \eqref{idnA} gives
\begin{equation}\label{idnmom}
\|\widetilde{\+\xi}_t\|_{2+\delta}\leq\|\*A\|\|\+\xi_t\|_{2+\delta},
\end{equation}
which is finite by Assumption \ref{ass:errors}(c) under $\theta$ and Minkowski's inequality, and for part (b), the new errors have mean zero by \eqref{idnA}, while \eqref{idncovut} and \eqref{idnform} give $\mathbb E\{(\widetilde{u}^y_{j,t})^2\}=\widetilde{\sigma}^2_{\varepsilon,j}+\widetilde{\+\beta}_j'\widetilde{\+\Sigma}_{v,j}\widetilde{\+\beta}_j$, $\mathbb E(\widetilde{u}^y_{j,t}\widetilde{\*v}_{j,t}')=\widetilde{\+\beta}_j'\widetilde{\+\Sigma}_{v,j}$ and $\mathbb E(\widetilde{\*v}_{j,t}\widetilde{\*v}_{j,t}')=\widetilde{\+\Sigma}_{v,j}$, which is positive definite, and therefore
\begin{align}
\mathbb E(\widetilde{\varepsilon}_{j,t}\widetilde{\*v}_{j,t}')&=\mathbb E(\widetilde{u}^y_{j,t}\widetilde{\*v}_{j,t}')-\widetilde{\+\beta}_j'\mathbb E(\widetilde{\*v}_{j,t}\widetilde{\*v}_{j,t}')\notag\\
&=\widetilde{\+\beta}_j'\widetilde{\+\Sigma}_{v,j}-\widetilde{\+\beta}_j'\widetilde{\+\Sigma}_{v,j}\notag\\
&=\*0',\label{idnorth}\\
\mathbb E(\widetilde{\varepsilon}_{j,t}^2)&=\mathbb E\{(\widetilde{u}^y_{j,t})^2\}-2\mathbb E(\widetilde{u}^y_{j,t}\widetilde{\*v}_{j,t}')\widetilde{\+\beta}_j+\widetilde{\+\beta}_j'\mathbb E(\widetilde{\*v}_{j,t}\widetilde{\*v}_{j,t}')\widetilde{\+\beta}_j\notag\\
&=\widetilde{\sigma}^2_{\varepsilon,j}+\widetilde{\+\beta}_j'\widetilde{\+\Sigma}_{v,j}\widetilde{\+\beta}_j-2\widetilde{\+\beta}_j'\widetilde{\+\Sigma}_{v,j}\widetilde{\+\beta}_j+\widetilde{\+\beta}_j'\widetilde{\+\Sigma}_{v,j}\widetilde{\+\beta}_j\notag\\
&=\widetilde{\sigma}^2_{\varepsilon,j},\label{idnsig}
\end{align}
which is positive. The first result is also the orthogonality that Definition \ref{def:Theta} requires. Next up is Assumption \ref{ass:factors}, whose parts (a) and (b) only concern the factor process, which is kept, while part (c) holds because $\{\*f_t\}$ is independent of $\{\+\xi_t\}$, and hence of $\{\widetilde{\+\xi}_t\}$ by \eqref{idnA}. Finally, $\widetilde{\*C}_{\mathcal A}$ and $\widetilde{\*C}_{\mathcal B}$ have rank $m$ for $\rho$ small enough, because $\*C_{\mathcal A}$ and $\*C_{\mathcal B}$ have full row rank and $\widetilde{\*C}\to\*C$, so that both groups span the factors, and hence $\widetilde\theta\in\Theta_i$.

It remains to verify the four properties. For (a), \eqref{idncovut} gives $\mathbb E(\widetilde{\*u}_{j,t}\widetilde{\*u}_{\ell,t}')=\widetilde{\+\Sigma}_{u,j\ell}$, the covariance matrix of $\widetilde{\+\xi}_t$ is $\widetilde{\*Q}^{-1}\widetilde{\+\Psi}(\widetilde{\*Q}^{-1})'$ by \eqref{idnuxi}, which is positive definite, and \eqref{idnM} applied to $\widetilde{\theta}$ gives $\mathcal M(\widetilde{\theta})=\widetilde{\*C}'\+\Sigma_f\widetilde{\*C}+\widetilde{\+\Psi}$. Part (b) holds by the first two lines of \eqref{idndefs} and the convergence shown above, and part (c) because \eqref{idnreg}, \eqref{idnout} and the condition for $\mathsf D$ were derived for an arbitrary structure in $\Theta_i$, and therefore apply to $\widetilde\theta$ with its own idiosyncratic covariances and its own slope. For (d), note that, if $\{\*f_t\}$ and $\{\+\xi_t\}$ are jointly Gaussian with mean zero and independent and identically distributed over time, then so are $\{\*f_t\}$ and $\{\widetilde{\+\xi}_t\}$ by \eqref{idnA}, in which case the observables are independent over time and Gaussian with mean zero and covariance matrix $\mathcal M(\theta)$ at every date under $\theta$, and $\mathcal M(\widetilde\theta)$ under $\widetilde\theta$, so that the data have the same distribution under the two structures when $\mathcal M(\widetilde\theta)=\mathcal M(\theta)$. This completes the proof.
\end{proof}

\section{Data}\label{app:data}

In the first application, returns are computed from the closing prices of the twelve stocks from Yahoo Finance, adjusted for dividends and splits, the factors and the risk free rate are taken from the data library of Kenneth French, and the exchange rates are the noon buying rates of the Federal Reserve Board, obtained from the Federal Reserve Economic Data of the Federal Reserve Bank of St.\ Louis. Returns are 100 times the simple return on the adjusted close minus the risk free rate, and exchange rate changes are 100 times the log change in dollars per unit, which is missing, and the day dropped, when the fixing of that day or of the previous trading day is missing. The sample consists of the 6171 trading days between 2 January 2001 and 31 December 2025 on which all series are available. The target and the peer returns are divided by their standard deviations, pooled over the six firms over the full sample after the eleven kept controls are partialled out, and the bandwidth is $b_T=10$, which is $4(T/100)^{2/9}$ rounded to the nearest integer.

In the second application, returns are 100 times the log change of the adjusted closing prices of the funds, also from Yahoo Finance, minus the U.S.\ risk free rate, and the sample runs from 3 January 2001 to 31 August 2026. We measure returns from Wednesday to Wednesday, or from the last earlier trading day on which every price and exchange rate is observed when the Wednesday is a holiday or its H.10 fixing is missing, so that the fund returns, the log changes in the exchange rates and the factor returns, which we sum over the trading days in between, all cover exactly the same interval, and this gives 1340 weekly observations, the first for the week that ends on 3 January 2001 and the last for the trading days after 26 August 2026. With daily data, a common factor remains even when the developed market factors are included, which we attribute to the different closing times of the markets. The fund returns and the exchange rate changes are divided by their standard deviations, pooled over the 15 targets over the full sample after the three kept U.S.\ factors are partialled out, so that the withheld factors play no role in the scaling, and the bandwidth is $b_T=7$. The moving block bootstrap for PC uses blocks of $\lceil T^{1/3}\rceil$ dates, 19 in the first application and 12 in the second, and 499 draws. The code and a description of every cleaning step accompany the paper.

\end{document}